\documentclass[10pt,twocolumn,letterpaper]{article}
\usepackage[pagenumbers]{cvpr}

\usepackage{soul}
\usepackage{microtype}
\usepackage{xspace}

\newcommand{\benchmark}{%
\textsc{MakerBench}\xspace
}
\newcommand{\method}{%
\textsc{WoodCrafter}\xspace
}

\usepackage{tikz}
\usepackage{tcolorbox}
\tcbuselibrary{breakable,skins}
\usepackage{cuted}  %
\usetikzlibrary{decorations.pathmorphing,arrows.meta,calc,patterns}

\makeatletter
\renewcommand\paragraph{\@startsection{paragraph}{4}{\z@}{0pt plus 1pt}{-1em}{\normalfont\normalsize\bfseries}}
\g@addto@macro\normalsize{%
  \setlength\abovedisplayskip{4pt plus 2pt minus 2pt}%
  \setlength\belowdisplayskip{4pt plus 2pt minus 2pt}%
  \setlength\abovedisplayshortskip{0pt plus 2pt}%
  \setlength\belowdisplayshortskip{2pt plus 2pt minus 1pt}}
\makeatother

\definecolor{cvprblue}{rgb}{0.21,0.49,0.74}
\usepackage[breaklinks,colorlinks,allcolors=cvprblue]{hyperref}
\hypersetup{
  pdftitle={WoodCrafter: Functional Design of Wooden Assemblies through Joinery and Physical Reasoning},
  pdfauthor={Yilin Liu, Niladri Shekhar Dutt, Changjian Li, Niloy Mitra}
}

\title{\method: Functional Design of Wooden Assemblies through Joinery and Physical Reasoning}

\author{%
  Yilin Liu\textsuperscript{1}
  \quad Niladri Shekhar Dutt\textsuperscript{1}
  \quad Changjian Li\textsuperscript{2}
  \quad Niloy Mitra\textsuperscript{1,3}\\[0.4em]
  \textsuperscript{1}\,University College London\\
  \textsuperscript{2}\,University of Edinburgh
  \quad \textsuperscript{3}\,Adobe Research
}

\begin{document}
\maketitle
\input{figures/teaser}
\begin{abstract}
Turning a design brief into a geometric shape that can be built and used means supplying what the brief leaves out: the loads, the joints, and whether they will withstand loading.
We study this problem for wooden shelving.
Frontier agents built upon multimodal large language models (MLLMs)  generate plausible 3D shapes; however, even when given a finite element simulator, they write simplified self-tests and produce freestanding designs that fail under realistic loads.
We introduce \method, a semi-agentic design method built on a division of labor: an MLLM agent decides what to build and how it will be used, while prescribed, \textit{non-overridable} joint and physics procedures, whose physical model and checks the agent invokes but cannot alter, determine whether the design holds.
These procedures construct and check  joints, perform an assembly-level finite element analysis with glued and dry interfaces, grain-dependent timber, and floor contact, and test every part and joint against its capacity.
Guided by their diagnostics, the agent  repairs failing components under frozen loads/limits.
We introduce \benchmark with ten shelving tasks, each with 15 loading scenarios at three difficulties.
Our designs pass 86.7\% of the 150 scenarios, compared to 38.0\% for a token-matched simulator-equipped agent using the same base model (GPT-Sol~6.1), and at most 51.3\% with stronger ones (Claude Opus~5.5 or GPT-Astra~6).
\end{abstract}
\setlength{\parskip}{1pt plus 1pt}
\section{Introduction}
\label{sec:intro}

A design brief says far more about how an object should look than how to build it or what it must withstand.
Given a sketch of a heart-shaped shelf and a few lines of text (\eg, fit a target envelope, stand freely on the floor, and use wood joints, glued or dry; Fig.~\ref{fig:teaser}), a maker must still decide what the shelf will carry, whether it may be pushed or climbed, and how its boards are joined and/or glued.
We study this problem, \textit{functional shape design from incomplete briefs}: turning partial design intent into a shape that can be built and used.
We focus on wooden shelving, where forms vary, joints are many, and the demands are specific: carry books, resist a pull, do not tip.
\textit{Can frontier agents built upon multimodal large language models~(MLLMs) already do this?}

Agents built upon MLLMs can now write programs that generate 3D shapes from text~\cite{lu2025ll3m,lin2026procedura}, assemble articulated objects~\cite{zhou2026articraft,shui2026articad}, and reconstruct shapes from images~\cite{yin2026viga}.
They reproduce how a shape looks, not whether it works: their outputs can self-intersect or fall apart under their own weight (Fig.~\ref{fig:teaser}).
Although a recent benchmark reports that structural soundness is no longer a bottleneck for frontier models~\cite{liu2026lmbuild}, its evaluation considers only connectivity, collisions, and tipping stability, without assessing load-bearing capacity.
Methods that run simulations do better, because they see the results and revise~\cite{berger2026physicsintheloop,son2026selfimprovingcad,deng2026cosmoagent,qi2025feagpt}: with the full brief and a finite element solver, a GPT-Sol~6.1 agent produces only valid designs that stand freely.
Yet, they still fail under harder loads: MLLM-based agents with a simulator pass at most about half of our benchmark loading scenarios, even at the highest reasoning effort or after iterative refinement.
The agents decide how to test their own designs, and their tests miss the failures (Fig.~\ref{fig:teaser}).
They model a glue line as an unbreakable bond, analyze a single tray under a vertical load, or accept a wall of zero thickness.
This choice explains most of the gap: in the majority of cases where a baseline design fails a scenario, the boards use a fifth of their strength (median) while a glued joint carries 2.6 times what its glued area can take across the grain, and the joint fails even with its load spread over its whole glued area.
Clearly, simulation feedback cannot repair what the simulation does not model.

To address this, we introduce \method, a \textit{semi-agentic design method} built on a division of labor between an MLLM-driven design agent and prescribed \textit{joint and physics procedures} that guide it.
In this method, the agent decides what to build, what loads it must withstand, and how to revise failing code, while the joint and physics procedures provide \textit{non-overridable} geometric and physical verification, where the agent invokes them to test its design, but cannot alter their physical model, material limits, or acceptance checks.
Specifically, the agent first plans parts and typed joints (from mortise-and-tenon to dowels) and writes programs to build the boards and carve their mating joinery; the joint procedures then verify that every joint is properly seated, free of overlaps and gaps, and leaves every part a valid solid.
Next, the agent imagines usage loads of increasing severity, from books on every shelf to a child climbing, and specifies the loaded surfaces; the physics procedures map each load onto the mesh and run an assembly-level finite element analysis (FEA) in which the structure rests on the floor by contact and can slide or tip.
Key to these physics procedures is how joints carry load: a glued interface transmits tension and shear up to the timber's cross-grain strength, which for C24 softwood is $36\times$ lower in tension than along the grain~\cite{en338}, whereas a dry interface transmits only compression and friction.
Every analysis enforces stability, member strength, deflection, and joint-capacity checks and returns diagnostics naming the failing part, joint, and failure mode.
Guided by these diagnostics, the agent updates the design, such as adding supporting ribs to reinforce the cantilevered shelves (Fig.~\ref{fig:teaser}), while the loads and acceptance limits stay frozen, forcing the agent to fix the design rather than soften the test.

We evaluate \method on \benchmark, our benchmark of ten wooden shelving tasks, each given as a reference image and a load-free brief (Fig.~\ref{fig:benchmark}) and tested on 15 manually verified loading scenarios across three difficulty levels.
Across all 150 scenarios, \method passes \textbf{86.7\%} of the tests, substantially outperforming existing agentic 3D modelers~\cite{yin2026viga,zhou2026articraft,lin2026procedura}, which pass 26.7--28.7\% using the same GPT-Sol~6.1 base model, as well as general-purpose coding agents given the full engineering brief and the same CalculiX FEA simulator.
Using the \textit{same base model} (GPT-Sol~6.1), this simulator-equipped coding agent passes 29.3\% when writing its own verification tests and 38.0\% under a token budget matched to ours; replacing its base model with stronger or costlier backbones reaches 38.0\% with GPT-Astra~6 (ultra) and matched dollar cost, and at most 48.7\% with Claude Opus~5.5, or 51.3\% when token-matched.
Our contributions are:
\begin{itemize}[leftmargin=*, nosep, topsep=2pt, itemsep=2pt]
    \item \textit{Joint and physics procedures} for wooden assemblies that construct and verify 3D wood joinery and perform an assembly-level finite element analysis with glued and dry interfaces, grain-dependent timber, contact supports, and mandatory per-part and per-joint capacity checks.
    \item \textit{A semi-agentic design method (\method)} that uses diagnostics from the joint and physics procedures to guide an MLLM agent across part planning, programmatic geometry and joinery synthesis, load imagination, and targeted stage-level repair under frozen test criteria.
    \item \textit{A benchmark (\benchmark)} of ten wooden shelving tasks with 15 loading scenarios each at three difficulty levels, and an analysis of why unconstrained simulator-equipped agents accept designs whose glue lines fail.
\end{itemize}

\section{Related Work}
\label{sec:related_work}

\paragraph{Programmatic 3D and CAD generation.}
Representing shapes as learned and executable programs exposes construction
structure and supports controlled editing. ShapeAssembly~\cite{jones2020shapeassembly} generates hierarchical part-attachment programs, ShapeLib~\cite{shapelib} produces semantically aligned reusable shape functions, while
Text2CAD~\cite{khan2024text2cad} predicts parametric construction
sequences from text. Recently, with the success of LLMs, LL3M~\cite{lu2025ll3m}
generates Blender programs for geometry and appearance, and
VIGA~\cite{yin2026viga} interleaves program synthesis with rendered
verification. Beyond individual shapes, ArtiCAD~\cite{shui2026articad},
Articraft~\cite{zhou2026articraft}, and
Procedura~\cite{lin2026procedura} generate structured assemblies
with explicit connections and geometric or kinematic validation.
While these advances establish editable geometry and capable
articulation, they still do not establish load-bearing performance.

\paragraph{Example-based and interaction-aware modeling.}
Functionality has long informed geometric modeling through
examples~\cite{exampleBasedModeling}, interaction context~\cite{zhao2016relationship}, and human pose~\cite{kim2014shape2pose}.
ICON~\cite{hu2015icon} describes object functionality through
object-object interactions, while ergonomics-inspired
reshaping~\cite{zheng2015ergonomics} translates bodies, poses,
and ergonomic guidelines into geometric constraints.
Pose-inspired synthesis~\cite{fu2017pose} composes existing
parts according to human affordances, and
FAME~\cite{guan2022fame} evolves diverse shapes using learned
functional plausibility and user preferences. 
These methods provide representations and priors for how objects accommodate
interaction. We focus on mechanical feasibility: generated assemblies are
evaluated for load transfer and member and joint capacity under explicit usage scenarios.

\paragraph{Physics-guided shape optimization.}
Simulation-based modeling directly incorporates physical
performance into shape design. Umetani et
al.~\cite{umetani2012guided} guide furniture editing through
physical validity ranges and suggested geometric repairs,
including joint and frictional constraints; 
PhysiOpt~\cite{zhan2025physiopt} performs differentiable FEM-based
optimization in generative latent spaces under user-specified
materials, loads, and boundary conditions; 
Mezghanni et al.~\cite{mezghanni2021physically,mezghanni2022physical} add physical constraints and a differentiable simulation layer to generative training so that generated shapes remain connected and stable under gravity;
PhysGen~\cite{you2026physgen} couples shape and physics
representations for physically guided generation, primarily
for aerodynamics, with additional structural optimization
under prescribed conditions. 
These approaches provide physical guidance within specified analysis settings. Ours requires inferring usage conditions from incomplete
briefs and constructing necessary part and joint geometry.

\paragraph{Simulation-grounded agentic design.}
Recent agents already integrate modeling and simulation.
Physics-in-the-Loop~\cite{berger2026physicsintheloop}
revises CAD from geometric and structural feedback given
structured load cases; 
Self-Improving CAD Agents~\cite{son2026selfimprovingcad}
combine blueprint planning, visual inspection, and FEA-driven
repair under fixed engineering requirements, while
COSMO-Agent~\cite{deng2026cosmoagent} learns parametric
geometry and material updates through CAD--CAE tool use.
FeaGPT~\cite{qi2025feagpt} additionally automates physical
setup, material retrieval, semantic boundary-condition
grounding, and adaptive meshing; ArtiCAD~\cite{shui2026articad} also employs
cross-stage rollback and reusable design experience. 
CADWorld~\cite{dong2026cadworld} and
CADEngBench~\cite{singh2026cadengbench} further motivate
evaluating engineering artifacts and behavior rather than
appearance alone. 
Our contribution is an assembly-level formulation coupling realized part and joint geometry with materials and
inferred usage, checking both member and joint capacity across iterations.

\section{Physics Model and Design Loop}
\label{sec:physics_model}
\label{sec:background}

In workflows that delegate physical modeling and verification to an agent, the resulting analyses often omit critical load-transfer mechanisms or failure criteria.
Simulation feedback cannot reveal weaknesses that remain outside the selected model and checks.
We address this limitation through an explicit assembly-level physics formulation that couples part geometry, joint configuration, material properties, and usage scenarios.
The formulation represents load transfer through realized interfaces and checks joint capacity alongside member strength and deflection.
For wooden assemblies, we use geometrically nonlinear static finite element analysis (FEA) with orthotropic materials and tied or frictional interfaces.
Joint-geometry verification, meshing, load transfer, equation solution, and capacity diagnostics are exposed as tools invoked by Sec.~\ref{sec:method} to evaluate and revise designs.

\subsection{Assembly and Joint Realization}
\label{sec:physics_representation}

\paragraph{Parts, materials, and scenarios.}
\label{sec:method_scenarios}
An assembly consists of $P$ distinct 3D solids $\{\Omega_i\}_{i=1}^P$ representing wooden boards and explicit wooden fasteners, coupled by $M$ declared joints $\{J_m\}_{m=1}^M$.
Each C24 softwood solid $\Omega_i$ has density $\rho$ and an orthotropic grain frame $\mathbf{R}_i = [\mathbf{e}_L, \mathbf{e}_R, \mathbf{e}_T]_i \in \mathrm{SO}(3)$ (longitudinal, radial, and tangential unit axes) defining its elastic stiffness and directional strengths (Supp.\ Sec.~\ref{sec:suppl_eurocode}).
A usage scenario specifies external loads $\{\mathbf{F}_\ell\}$, a Eurocode~5~\cite{en1995} load-duration class, deflection limits, and fixed floor or wall support surfaces.
Each load $\mathbf{F}_\ell$ specifies a force vector and a physical footprint on a named part (\eg, book mass over a shelf area, or a lateral push on a contact patch).
Freestanding assemblies rest on the floor by contact, not clamped nodes.

\begin{figure}[t]
  \centering
  \definecolor{partfill}{RGB}{232,232,232}
  \definecolor{dowelfill}{RGB}{196,196,196}
  \definecolor{partline}{RGB}{105,105,105}
  \definecolor{checkblue}{RGB}{31,94,160}
  \def\jvJoint#1{%
    \draw[board] (0.12,0.20) rectangle (0.72,1.22);
    \draw[board] (#1,0.55) rectangle (1.92,0.95);}
  \begin{tikzpicture}[
      font=\scriptsize,
      board/.style={fill=partfill, draw=partline, line width=0.4pt},
      dowel/.style={fill=dowelfill, draw=partline, line width=0.4pt},
      panel/.style={draw=black!30, fill=black!2, line width=0.5pt, rounded corners=3pt},
      head/.style={anchor=north, font=\scriptsize\bfseries, inner sep=0pt},
      lab/.style={font=\fontsize{6}{6.5}\selectfont, inner sep=0.5pt, text=checkblue, align=left, anchor=north west},
      lead/.style={draw=checkblue, line width=0.4pt},
    ]

    \begin{scope}[shift={(0,0)}]
      \draw[panel] (0,0) rectangle (2.0,1.62);
      \node[head] at (1.0,1.55) {(a) No overlap};
      \jvJoint{0.64}
      \fill[checkblue!55] (0.64,0.55) rectangle (0.72,0.95);
      \draw[dowel] (0.29,0.68) rectangle (1.42,0.82);
      \draw[lead] (0.68,0.55) -- (0.95,0.43);
      \node[lab] at (0.97,0.50) {overlap};
    \end{scope}

    \begin{scope}[shift={(2.08,0)}]
      \draw[panel] (0,0) rectangle (2.0,1.62);
      \node[head] at (1.0,1.55) {(b) Contact};
      \jvJoint{0.82}
      \draw[dowel] (0.29,0.68) rectangle (1.42,0.82);
      \draw[checkblue, line width=0.5pt] (0.72,0.55) -- (0.72,0.40) (0.82,0.55) -- (0.82,0.40);
      \draw[lead] (0.77,0.44) -- (0.95,0.43);
      \node[lab] at (0.97,0.50) {gap};
    \end{scope}

    \begin{scope}[shift={(4.16,0)}]
      \draw[panel] (0,0) rectangle (2.0,1.62);
      \node[head] at (1.0,1.55) {(c) Seated joint};
      \jvJoint{0.72}
      \fill[checkblue!50] (0.29,0.68) rectangle (1.42,0.82);
      \draw[dowel, fill opacity=0.45] (0.29,0.68) rectangle (1.42,0.82);
      \draw[lead] (0.47,0.68) -- (0.95,0.43) (1.17,0.68) -- (0.95,0.43);
      \node[lab] at (0.97,0.50) {cut from\\both parts};
    \end{scope}

    \begin{scope}[shift={(6.24,0)}]
      \draw[panel] (0,0) rectangle (2.0,1.62);
      \node[head] at (1.0,1.55) {(d) Valid solids};
      \jvJoint{0.72}
      \draw[dowel] (0.29,0.68) rectangle (1.42,0.82);
      \draw[checkblue, line width=1pt] (0.12,0.20) -- (0.72,0.20) -- (0.72,0.68) -- (0.29,0.68)
        -- (0.29,0.82) -- (0.72,0.82) -- (0.72,1.22) -- (0.12,1.22) -- cycle;
      \draw[lead] (0.72,0.43) -- (0.95,0.43);
      \node[lab] at (0.97,0.50) {one closed\\body};
    \end{scope}
  \end{tikzpicture}
  \caption{\textbf{Core joint-geometry checks.} All panels use the same shelf--side connection with an explicit dowel, shown in cross-section. Blue highlights mark (a)~interpenetrating host material, (b)~a gap, (c)~socket volume occupied by the dowel, and (d)~the preserved host boundary. Panels (a,b) illustrate violations; panels (c,d) show the intended seating and connected solid.}
  \label{fig:joint_verifier}
\end{figure}
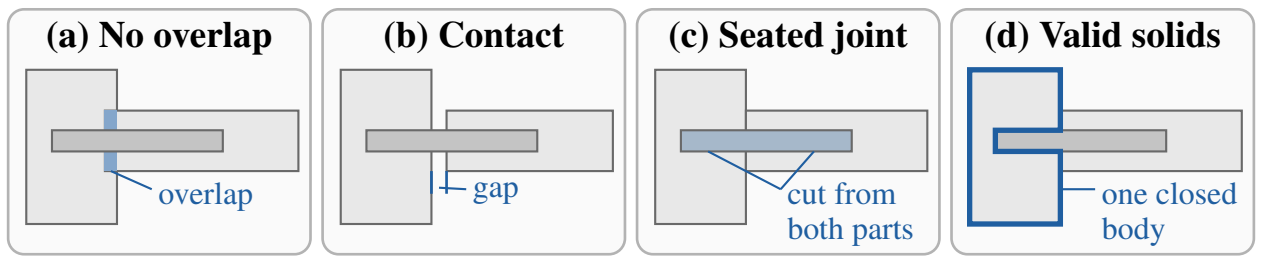

\paragraph{Joint geometry and verification.}
\label{sec:joint_model}
For geometric construction, each connection $J_m$ declares a canonical joint type (such as \textit{dado}, \textit{mortise-and-tenon}, \textit{dowel}, etc.; Supp.\ Fig.~\ref{fig:suppl_joint_types})
and whether its eligible faces are glued.
Interlocking joints are realized by complementary male/female cuts in the host solids, while dowel joints add a separate fastener solid seated in matching host sockets, capturing both reduced host cross-sections and real mating faces.
Before meshing, four geometric checks verify every part and joint (Fig.~\ref{fig:joint_verifier}): (i)~\emph{no overlap} ($>0.1$\,mm interpenetration between any pair), (ii)~\emph{contact} (mating hosts within $1$\,mm and fasteners within $0.1$\,mm), (iii)~\emph{seating} (carved socket volumes refilled by the mating tenon or dowel), and (iv)~\emph{valid solids} (closed, manifold meshes without split bodies or self-intersections).
Violations identify the affected part or joint and measured gap or overlap for repair (Supp.\ Secs.~\ref{sec:suppl_geometry}--\ref{sec:suppl_joints}).

\subsection{Meshing and Load Transfer}
\label{sec:method_meshing}

\paragraph{Discretization and interface patches.}
Each verified solid $\Omega_i$ is tetrahedralized independently in Gmsh into linear four-node tetrahedra $\{E_e\}_{e=1}^{N_e}$ ($20$\,mm nominal size) over $N_v$ vertices at positions $\{\mathbf{x}_a\}_{a=1}^{N_v}$, bounded by $N_t$ surface triangles $\{T_k\}_{k=1}^{N_t}$.
Each tetrahedron $E_e \subset \Omega_i$ inherits its part's grain frame $\mathbf{R}_i$, and mesh quality and positive element volumes are verified prior to analysis.
Thus, the subsequent FEA operates purely on the meshed 3D geometry rather than symbolic joint types, remaining accurate even under imperfect or perturbed joint cuts from the MLLM.
Opposed boundary triangles across touching solids are paired into $Q$ contact patches $\{\Gamma_q\}_{q=1}^Q$: coplanar faces within $0.25$\,mm over at least $100$\,mm$^2$ on a declared glued joint $J_m$ form \emph{glued patches} $\Gamma_q^{\mathrm{glue}}$, whereas unbonded faces, incidental contacts, and floor/wall supports form \emph{dry patches} $\Gamma_q^{\mathrm{dry}}$.

\begin{figure}[t]
  \centering
  \definecolor{partfill}{RGB}{232,232,232}
  \definecolor{partline}{RGB}{105,105,105}
  \definecolor{tiecolor}{RGB}{230,110,10}
  \definecolor{checkblue}{RGB}{31,94,160}
  \definecolor{graincolor}{RGB}{45,115,75}
  \def\mW{1.15}%
  \def\mA{0.25}%
  \def\mG{0.04}%
  \def\plJoint{%
    \draw[board] (0.2,0) -- (1.0,0) -- (1.0,0.45) -- (0.6,0.45) -- (0.6,1.05)
                 -- (1.0,1.05) -- (1.0,1.5) -- (0.2,1.5) -- cycle;
    \draw[board] (0.6,0.45) rectangle (3.6,1.05);
    \draw[load] (3.2,1.45) -- (3.2,1.08);
    \node[font=\fontsize{6}{7}\selectfont, anchor=south, inner sep=1pt] at (3.2,1.48) {$F$};
    \draw[grain] (0.38,0.15) -- (0.38,0.65);
    \node[grainlab] at (0.38,0.8) {$L$};
    \draw[grain] (2.1,0.7) -- (2.85,0.7);
    \node[grainlab] at (2.475,0.9) {$L$};}
  \def\plModeBlocks{%
    \draw[board] (0,0.1) rectangle (\mW,0.36);
    \draw[board] (0,0.46) rectangle (\mW,0.72);}
  \def\plSlide#1{%
    \draw[check] (#1,0.59) -- ++(\mA,0);
    \draw[check] ($(#1,0.23)+(\mA,0)$) -- (#1,0.23);}
  \def\plNormal#1#2#3{%
    \ifnum#3>0
      \draw[check] ({#1},{#2+\mG+\mA}) -- ++(0,-\mA);
      \draw[check] ({#1},{0.1-\mG-\mA}) -- ++(0,\mA);
    \else
      \draw[check] ({#1},{#2+\mG}) -- ++(0,\mA);
      \draw[check] ({#1},{0.1-\mG}) -- ++(0,-\mA);
    \fi}
  \begin{tikzpicture}[
      font=\scriptsize,
      board/.style={fill=partfill, draw=partline, line width=0.4pt},
      tie/.style={draw=tiecolor, line width=1.2pt},
      contact/.style={draw=black, line width=1.2pt},
      load/.style={-{Stealth[length=3pt, width=2.6pt]}, draw=black, line width=0.6pt},
      check/.style={-{Stealth[length=2.4pt, width=2.2pt]}, draw=checkblue, line width=0.65pt},
      grain/.style={{Stealth[length=2.2pt]}-{Stealth[length=2.2pt]}, draw=graincolor, line width=0.65pt},
      panel/.style={draw=black!30, fill=black!2, line width=0.5pt, rounded corners=3pt},
      head/.style={anchor=north, inner sep=0pt},
      grainlab/.style={font=\fontsize{6}{7}\selectfont, inner sep=0.5pt, text=graincolor},
      mode/.style={font=\fontsize{6}{7}\selectfont, align=center, text=checkblue, inner sep=0pt},
      stress/.style={font=\fontsize{6}{7}\selectfont, text=checkblue, inner sep=0pt},
      rule/.style={font=\fontsize{6.5}{8}\selectfont, text=checkblue, inner sep=0pt},
    ]
    \begin{scope}
      \draw[panel] (0,-0.15) rectangle (4.05,5.05);
      \node[head] at (2.025,4.95) {\textbf{(a) Dry joint}};
      \node[head] at (2.025,4.65) {Friction coefficient $\mu=0.3$};
      \begin{scope}[shift={(0.15,2.55)}]
        \plJoint
        \draw[contact] (1.0,0.45) -- (0.6,0.45) -- (0.6,1.05) -- (1.0,1.05);
      \end{scope}
      \draw[black!15] (0.2,2.43) -- (3.85,2.43);
      \node[mode] at (1.05,2.10) {Compressive bearing\\(press together)};
      \begin{scope}[shift={(1.05-\mW/2,0.78)}]
        \draw[board] (0,0.1) rectangle (\mW,0.41);
        \draw[board] (0,0.41) rectangle (\mW,0.72);
        \draw[contact] (0,0.41) -- (\mW,0.41);
        \plNormal{\mW/2}{0.72}{1}
        \node[stress, anchor=west] at (\mW/2+0.12,0.72+\mG+\mA/2) {$p$};
      \end{scope}
      \node[mode] at (3.0,2.10) {Frictional shear\\(slide past)};
      \begin{scope}[shift={(3.0-\mW/2,0.78)}]
        \plModeBlocks
        \draw[contact] (0,0.36) -- (\mW,0.36);
        \draw[contact] (0,0.46) -- (\mW,0.46);
        \node[stress] at (0.42,0.59) {$\tau$};
        \plSlide{0.60}
      \end{scope}
      \node[rule] at (2.025,0.38) {\textbf{Check:} bearing and shear limits};
      \node[rule] at (2.025,0.05) {(larger ratio governs)};
    \end{scope}
    \begin{scope}[shift={(4.25,0)}]
      \draw[panel] (0,-0.15) rectangle (4.05,5.05);
      \node[head] at (2.025,4.95) {\textbf{(b) Glued joint}};
      \node[head] at (2.025,4.65) {Tied interfaces};
      \begin{scope}[shift={(0.15,2.55)}]
        \plJoint
        \draw[tie] (1.0,0.45) -- (0.6,0.45) -- (0.6,1.05) -- (1.0,1.05);
      \end{scope}
      \draw[black!15] (0.2,2.43) -- (3.85,2.43);
      \node[mode] at (0.7,2.10) {Normal tension\\(pull apart)};
      \begin{scope}[shift={(0.7-\mW/2,0.78)}]
        \plModeBlocks
        \draw[tie] (0,0.36) -- (\mW,0.36);
        \draw[tie] (0,0.46) -- (\mW,0.46);
        \plNormal{\mW/2}{0.72}{-1}
        \node[stress] at (\mW/2,0.59) {$\sigma_t$};
      \end{scope}
      \node[mode] at (2.025,2.10) {Shear\\(slide past)};
      \begin{scope}[shift={(2.025-\mW/2,0.78)}]
        \plModeBlocks
        \draw[tie] (0,0.36) -- (\mW,0.36);
        \draw[tie] (0,0.46) -- (\mW,0.46);
        \node[stress] at (0.42,0.59) {$\tau_{\parallel},\tau_\perp$};
        \plSlide{0.84}
      \end{scope}
      \node[mode] at (3.35,2.10) {Peel\\(edge opening)};
      \begin{scope}[shift={(3.35-\mW/2,0.78)}]
        \draw[board] (0,0.1) rectangle (\mW,0.36);
        \draw[board] (0,0.39) -- (\mW,0.51) -- (\mW,0.77) -- (0,0.65) -- cycle;
        \draw[tie] (0,0.36) -- (\mW,0.36);
        \draw[tie] (0,0.39) -- (\mW,0.51);
        \plNormal{\mW-0.12}{0.65+0.12*(\mW-0.12)/\mW}{-1}
        \node[stress] at (\mW/2,0.58) {$\sigma_t$};
      \end{scope}
      \node[rule] at (2.025,0.38) {\textbf{Check:} tension--shear interaction};
      \node[rule] at (2.025,0.05) {(sum of ratios; includes peel)};
    \end{scope}
  \end{tikzpicture}
  \caption{\textbf{Joint-interface loading modes.} The same shelf-in-groove geometry uses (a)~dry faces, marked in black, or (b)~tied faces, marked in orange. Black arrows indicate the downward load $F$; green double arrows show longitudinal grain direction $L$. Blue annotations match the traction symbols in Eqs.~\eqref{eq:glued_utilization} and~\eqref{eq:dry_utilization}. Lower sketches exaggerate compression, sliding, uniform opening, and edge opening for illustration; tied faces remain joined in the solve.
  }
  \label{fig:joint_model}
\end{figure}
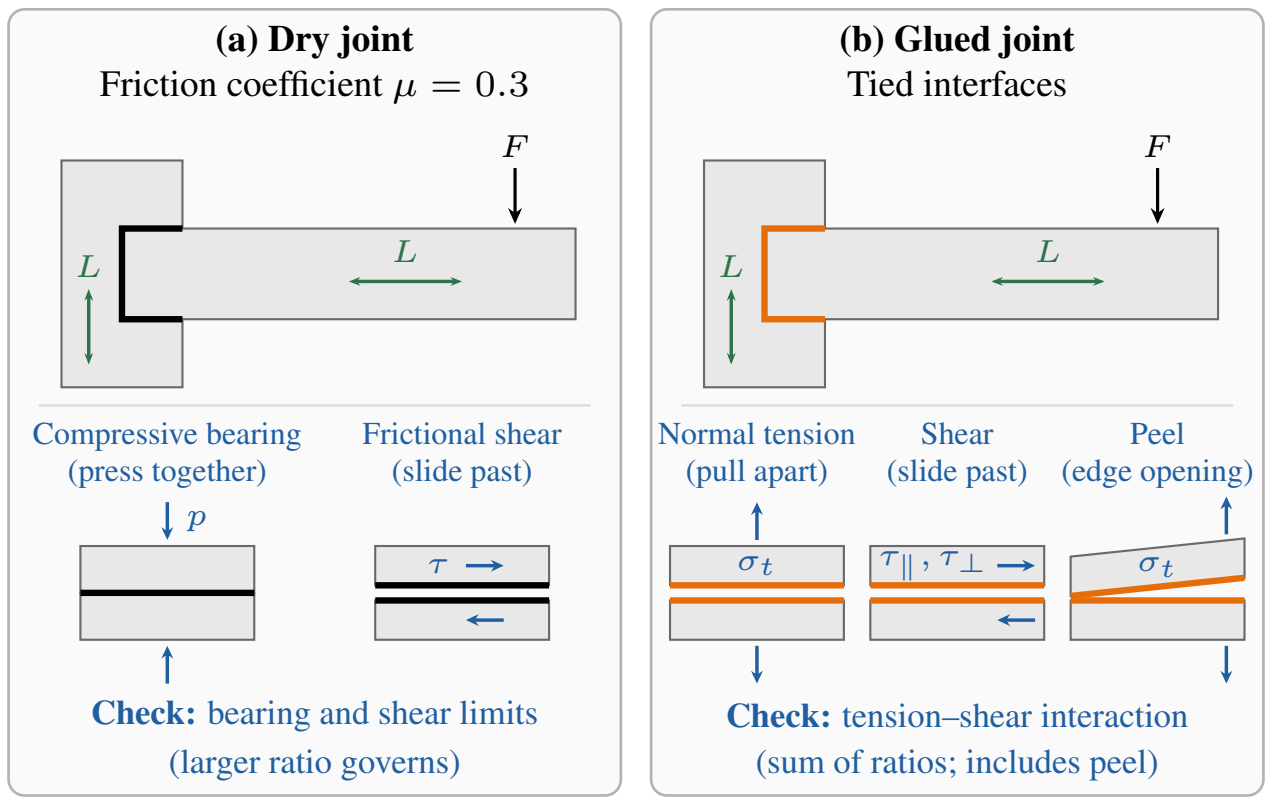

\paragraph{External load transfer to vertices.}
Exposed boundary triangles form a patch inventory indexed by part, outward normal, and spatial bounds (Fig.~\ref{fig:physics_stage}(2); Supp.\ Sec.~\ref{sec:suppl_physics}).
Each scenario load $\mathbf{F}_\ell$ selects a subset of boundary triangles $\mathcal{T}_\ell \subset \{T_k\}$ via queries over part identity, normal orientation, and footprint bounds, checked against assertions on total area and connected components.
The total force $\mathbf{F}_\ell$ is then spread over $\mathcal{T}_\ell$ in proportion to area, which approximates a uniform pressure.
Let $A_k$ denote the area of triangle $T_k$ and $A_\ell = \sum_{T_k \in \mathcal{T}_\ell} A_k$ the total loaded area.
Each selected triangle gives one third of its area to each of its three corner vertices, so vertex $a$ collects the tributary area $w_a$ (the part of the loaded surface it stands for) and receives the nodal force $\mathbf{f}_a$:
\begin{equation}
    w_a = \frac{1}{3}\sum_{T_k \in \mathcal{T}_\ell,\, T_k \ni a} A_k,
    \qquad
    \mathbf{f}_a = \frac{w_a}{A_\ell}\,\mathbf{F}_\ell,
    \label{eq:load_transfer_main}
\end{equation} 
where $T_k \ni a$ means $T_k$ has corner $a$.
Because $\sum_a w_a = A_\ell$, the nodal forces sum to $\mathbf{F}_\ell$, and a finer mesh in one region does not attract more load.
Solver weights are grouped into levels and rescaled so that this sum stays exact.
Overlapping loads accumulate at shared vertices, and self-weight is applied as a body force from density $\rho$.

\paragraph{Inter-part load transfer.}
Adjacent solids remain distinct meshes coupled across $\{\Gamma_q\}_{q=1}^Q$ (Fig.~\ref{fig:joint_model}).
Across a glued patch $\Gamma_q^{\mathrm{glue}}$, slave vertices $a \in \Gamma_q^{\mathrm{glue}}$ are tied to the opposing master surface ($\mathbf{u}_a^{\mathrm{slave}} = \mathbf{u}^{\mathrm{master}}(\mathbf{x}_a)$), transmitting both tensile and shear tractions.
Across a dry patch $\Gamma_q^{\mathrm{dry}}$, regularized penalty contact with Coulomb friction ($\mu = 0.3$) transmits only compressive pressure $p \ge 0$ and frictional shear $\|\boldsymbol{\tau}\| \le \mu p$, permitting separation and slip.

\input{figures/physics_stage}

\subsection{Equilibrium and Solution}
\label{sec:method_equations}
\label{sec:bg_simulation}

Before FEA, a rigid-body screen rejects scenarios whose net force and moment cannot be balanced by compressive floor or wall reactions, catching sliding or tipping (Fig.~\ref{fig:physics_stage}(3); Supp.\ Sec.~\ref{sec:suppl_qualification}).
For remaining scenarios, nonlinear static FEA (CalculiX) takes as \textbf{input} the tetrahedralized part meshes $\{E_e\}$ with orthotropic grain frames $\{\mathbf{R}_i\}$, the tied and frictional interface patches $\{\Gamma_q\}$, and the nodal loads $\{\mathbf{f}_a\}$ (applied after self-weight seats all contacts).
Equilibrium returns as \textbf{output} the vertex displacements $\{\mathbf{u}_a\}_{a=1}^{N_v}$, nodal Cauchy stress tensors $\{\boldsymbol{\sigma}_a\}_{a=1}^{N_v}$, and interface nodal reactions $\{\mathbf{r}_a\}_{a \in \Gamma_q}$ (Fig.~\ref{fig:physics_stage}(4)).

\input{figures/pipeline}

\subsection{Verification and Diagnostics}
\label{sec:physics_verification}

Verification maps fields on $N_v$ vertices and $N_e$ elements to $P$ parts, $Q$ patches, and $M$ joints for diagnostics.

\paragraph{Analysis qualification and member checks.}
A solve is qualified only if Newton iterations converge, displacements stay within the numerical sanity bound, and dry contacts carry no tension; unqualified runs are flagged separately from strength failures.
Global deformation requires $\max_a \|\mathbf{u}_a\| \le u_{\max}$ for the scenario's deflection bound $u_{\max}$.
For each part $\Omega_i$, each vertex stress $\boldsymbol{\sigma}_a$ is rotated into the grain frame $\mathbf{R}_i$ and checked against six Eurocode~5 directional limits (tension/bending and compression along and across the grain, plus longitudinal and rolling shear) with partial load factor $\gamma_F = 1.5$ (the Eurocode~5 factor scaling loads, stresses, and interface tractions), yielding utilization $\eta_c(a)$ per check $c$.
Since single-vertex maxima hit corner singularities while whole-part averages mask local bending peaks, for each check we sort the vertices of $\Omega_i$ by descending $\eta_c(a)$ and take $\eta_c$ where their tributary volumes $V_a$ sum to $V_{\min} = 2\,\text{cm}^3$ (volume-weighted mean for smaller parts); member utilization $\eta(\Omega_i)$ is the largest of the six.

\paragraph{Interface tractions and joint capacity.}
Even when host boards satisfy $\eta(\Omega_i) \le 1$, their joints can fail across the grain.
At each slave vertex $a$ on a glued patch $\Gamma_q^{\mathrm{glue}}$ with unit normal $\mathbf{n}_q$ and tributary area $a_a = \frac{1}{3}\sum_{T_k \in \Gamma_q^{\mathrm{glue}},\, T_k \ni a} A_k$, dividing the net tied reaction $\mathbf{r}_a$ by $a_a$ yields the traction vector $\mathbf{t}_a = \mathbf{r}_a / a_a$.
For each mated part, $\mathbf{t}_a$ is decomposed into tensile normal traction $\sigma_t(a) = \max(\mathbf{t}_a \cdot \mathbf{n}_q, 0)$ (capturing uniform pull and edge peel) and in-plane shear magnitudes parallel ($\tau_\parallel(a)$) and perpendicular/rolling ($\tau_\perp(a)$) to its grain projection on $\Gamma_q^{\mathrm{glue}}$ (assigning end-grain shear to $\tau_\perp$).
With cross-grain tensile, longitudinal-, and rolling-shear strengths $(S_t, S_\parallel, S_\perp)$, utilization combines linearly:
\begin{equation}
    \eta_{\mathrm{glue}}(a) = \gamma_F\left(
    \frac{\sigma_t(a)}{S_t} +
    \frac{\tau_{\parallel}(a)}{S_{\parallel}} +
    \frac{\tau_\perp(a)}{S_\perp}\right),
    \label{eq:glued_utilization}
\end{equation}
taking the larger value of the two mated parts' grain frames.
On a dry patch $\Gamma_q^{\mathrm{dry}}$, compressive pressure $p(a)$ and tangential shear $\tau(a)$ are checked against grain-dependent bearing and shear strengths $(S_b, S_s)$ without interaction:
\begin{equation}
    \eta_{\mathrm{dry}}(a) = \gamma_F\max\left(
    \frac{p(a)}{S_b},
    \frac{\tau(a)}{S_s}\right).
    \label{eq:dry_utilization}
\end{equation}
To aggregate vertex utilizations across patch $\Gamma_q$, we sort $a \in \Gamma_q$ by descending $\eta(a)$ ($\eta_{\mathrm{glue}}(a)$ or $\eta_{\mathrm{dry}}(a)$) and accumulate tributary areas $a_a$ up to $A_{\min} = 5\,\text{cm}^2$ for glued and $2\,\text{cm}^2$ for dry patches (or take the area-weighted mean $\sum_a a_a\eta(a)/\sum_a a_a$ if $\sum_a a_a < A_{\min}$), giving the local patch utilization $\eta_q^{\mathrm{loc}}$.
Each glued patch also undergoes a whole-patch check: summing net reaction force $\mathbf{R}_q = \sum_{a \in \Gamma_q}\mathbf{r}_a$ and moment $\mathbf{M}_q = \sum_{a \in \Gamma_q}(\mathbf{x}_a - \bar{\mathbf{x}}_q)\times\mathbf{r}_a$ about the patch centroid $\bar{\mathbf{x}}_q$ reconstructs linear tractions across $\Gamma_q$ to evaluate $\eta_q^{\mathrm{whole}}$ via Eq.~\eqref{eq:glued_utilization} (Supp.\ Sec.~\ref{sec:suppl_tractions}).
Joint $J_m$ has governing utilization $\eta(J_m) = \max_{\Gamma_q \subset J_m}\max(\eta_q^{\mathrm{loc}}, \eta_q^{\mathrm{whole}})$, failing when $\eta(J_m) > 1$.

\paragraph{Diagnostic distillation.}
When $\eta(\Omega_i) > 1$ or $\eta(J_m) > 1$, the verifier reports the failing part or joint, governing mode (\eg, cross-grain peel $\sigma_t$, rolling shear $\tau_\perp$, or longitudinal bending), the failing cluster's 3D centroid, and a first-order repair target (\eg, thickness multiplied by $\sqrt{\eta}$ for bending or bond area by $\eta$ for glue overload; Fig.~\ref{fig:physics_stage}(6), Supp.\ Sec.~\ref{sec:suppl_diagnostic_briefs}).

\subsection{Semi-Agentic Design Method}
\label{sec:method}
\label{sec:agentic_loop}

\method is a \emph{semi-agentic design method} (Fig.~\ref{fig:pipeline}): it couples an MLLM-driven design agent with the prescribed joint and physics procedures of Secs.~\ref{sec:physics_representation}--\ref{sec:physics_verification}.
The agent chooses the design, test loads, and code revisions, but cannot alter the \emph{non-overridable} verifiers' meshing rules, interface models, material limits, or capacity checks. This prevents self-written tests from simplifying the simulation (\eg, merging glued nodes) or relaxing a failed test.
Given a text brief, optional reference images, and optionally an existing design, the method proceeds through four stages:
(i)~\emph{Planning} proposes an assembly graph of named parts and typed joints;
(ii)~\emph{Geometry} writes Blender programs that size and place each part solid and assign its grain direction;
(iii)~\emph{Joints} writes programs that construct the declared joints into these solids and verifies their seating, clearances, and manifold validity via the joint procedures (Sec.~\ref{sec:joint_model}); and
(iv)~\emph{Physics} imagines usage scenarios of increasing severity and queries the loaded boundary patches, while the physics procedures (Secs.~\ref{sec:method_meshing}--\ref{sec:physics_verification}) map each load onto the mesh, run the assembly-level FEA, and check stability, member strength, deflection, and joint capacity.
Guided by the returned diagnostics (or a user edit request), a router assigns each violation to the earliest stage whose output must change; that stage revises its program and downstream stages are recomputed.
Repair iterations keep scenarios, loads, and acceptance limits fixed; stage details and worked examples are in Supp.\ Secs.~\ref{sec:suppl_planning}--\ref{sec:suppl_refinement}.

\section{Evaluation}
\label{sec:evaluation}
\subsection{Setup}
\label{sec:eval_setup}

\begin{figure}[t]
  \centering
  \includegraphics[width=\columnwidth]{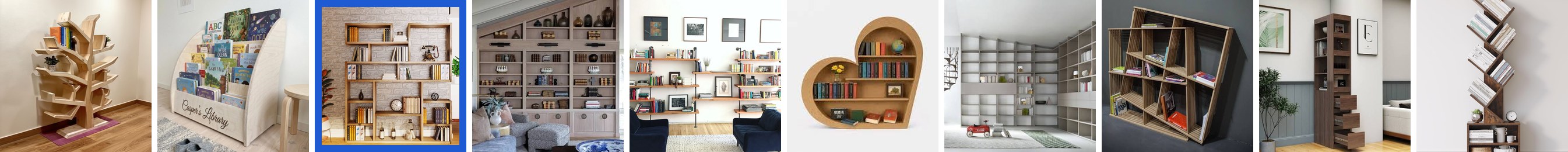}\\[1pt]
  {\setlength{\fboxsep}{2pt}\fbox{\parbox[c]{\dimexpr\columnwidth-2\fboxsep-2\fboxrule-0.85in-3pt\relax}{\tiny
    \textbf{Inputs:} reference image, \texttt{task.md}, \texttt{environment.obj} (floor; walls in two tasks).\enspace\textbf{\texttt{task.md}} (Grid, excerpt): recreate the reference, rectangular frames that interlock in a staggered, irregular grid; fit 1400\,$\times$\,1600\,$\times$\,320\,mm and stand on the floor without fixing; aim for resemblance, useful storage, soundness and little wood; solid C24 softwood boards 6--30\,mm, Eurocode~5 strengths; wood joints only, each glued or dry (friction 0.3); no payload is specified; output \texttt{scene.blend} and \texttt{build.py}.}}}\hfill
  \begin{minipage}[c]{0.85in}\begin{tikzpicture}
    \node[inner sep=0,anchor=south west] (c) at (0,0) {\includegraphics[width=0.85in]{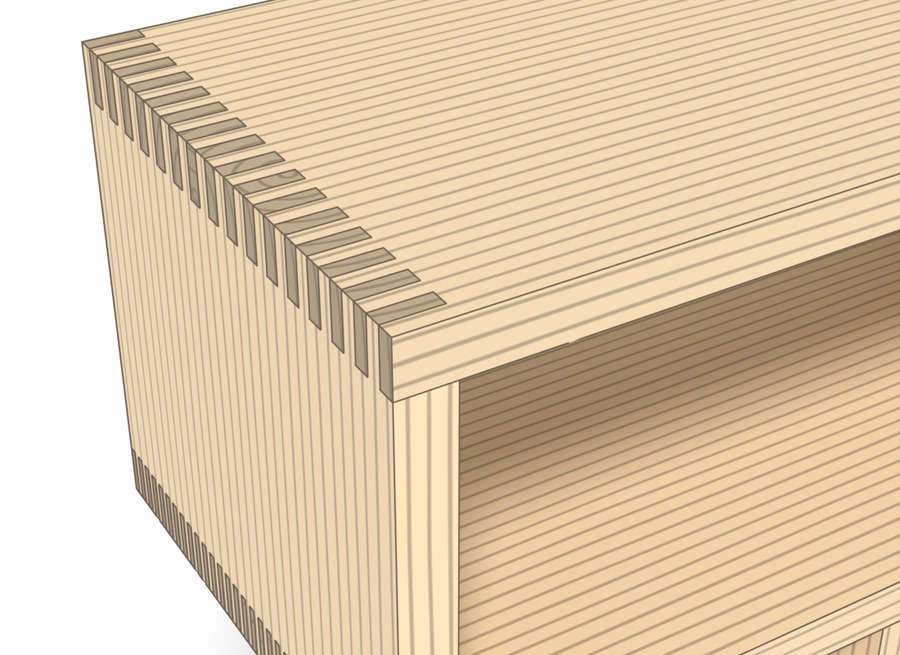}};
    \useasboundingbox (c.south west) rectangle (c.north east);   %
    \begin{scope}[x={(c.south east)},y={(c.north west)},line width=0.5pt]
      \draw[{Stealth[length=2.2pt,width=2.2pt]}-{Stealth[length=2.2pt,width=2.2pt]}] (0.6273,0.7225) -- node[font=\tiny,inner sep=0.6pt,fill=white,fill opacity=0.85,text opacity=1,rounded corners=0.6pt,above=0.6pt,sloped] {grain} (0.8727,0.8275);
      \draw[{Stealth[length=2.2pt,width=2.2pt]}-{Stealth[length=2.2pt,width=2.2pt]}] (0.3564,0.0875) -- node[font=\tiny,inner sep=0.6pt,fill=white,fill opacity=0.85,text opacity=1,rounded corners=0.6pt,above=0.6pt,sloped] {grain} (0.3564,0.4250);
      \node[font=\tiny,inner sep=0.6pt,fill=white,fill opacity=0.85,text opacity=1,rounded corners=0.6pt,anchor=west] (eg) at (0.5818,0.2500) {end grain};
      \draw[line width=0.4pt] (eg.west) -- (0.4745,0.5375);
      \draw[line width=0.4pt] (eg.west) -- (0.4064,0.4425);
      \draw[line width=0.4pt] (0,0) rectangle (1,1);
    \end{scope}
  \end{tikzpicture}\end{minipage}\\[1pt]
  \scriptsize
  \setlength{\tabcolsep}{1.2pt}
  \renewcommand{\arraystretch}{0.5}
  \begin{tabular}{@{}c@{\hspace{1.5pt}}ccccc@{}}
    \rotatebox{90}{\makebox[0.648in]{\tiny Simple}} & \begin{tikzpicture}\node[inner sep=0,anchor=south west] (t) at (0,0) {\includegraphics[width=0.52in]{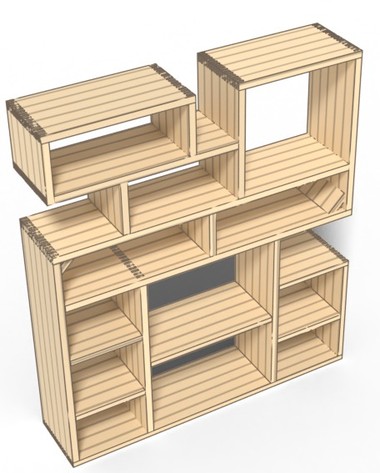}};\useasboundingbox (t.south west) rectangle (t.north east);\begin{scope}[x={(t.south east)},y={(t.north west)}]\draw[line width=0.5pt] (0.0000,0.6263) rectangle (0.2847,0.8035);\end{scope}\end{tikzpicture} &
    \includegraphics[width=0.52in]{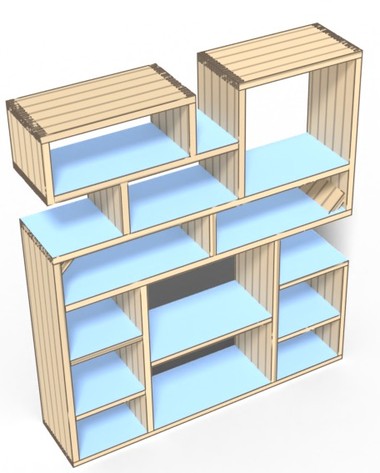} &
    \includegraphics[width=0.52in]{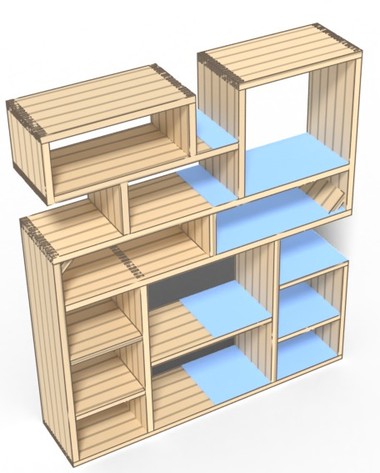} &
    \includegraphics[width=0.52in]{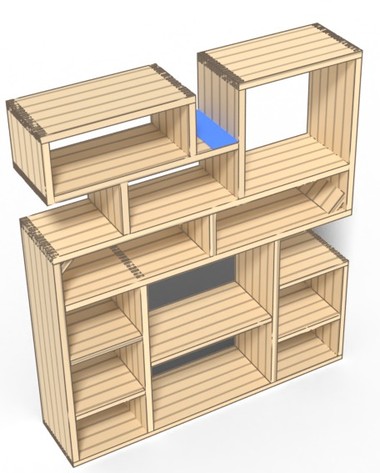} &
    \includegraphics[width=0.52in]{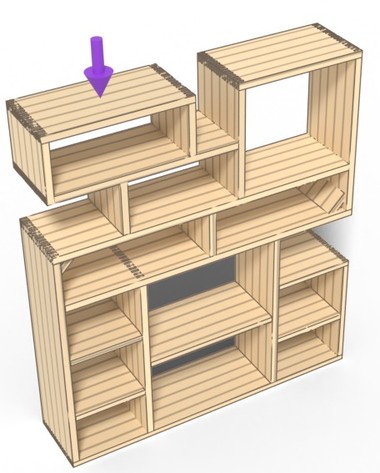} \\
    & {\tiny\renewcommand{\arraystretch}{0.85}\begin{tabular}[t]{@{}c@{}}empty grid\\self-weight\end{tabular}} &
    {\tiny\renewcommand{\arraystretch}{0.85}\begin{tabular}[t]{@{}c@{}}books everywhere\\0.1$W$\end{tabular}} &
    {\tiny\renewcommand{\arraystretch}{0.85}\begin{tabular}[t]{@{}c@{}}books, one side\\0.1$W$\end{tabular}} &
    {\tiny\renewcommand{\arraystretch}{0.85}\begin{tabular}[t]{@{}c@{}}books, top shelf\\8\,kg\end{tabular}} &
    {\tiny\renewcommand{\arraystretch}{0.85}\begin{tabular}[t]{@{}c@{}}vase on top\\30\,N\end{tabular}} \\[0.5pt]
    \rotatebox{90}{\makebox[0.648in]{\tiny Medium}} & \includegraphics[width=0.52in]{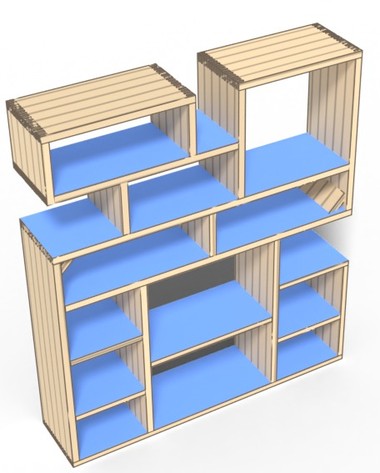} &
    \includegraphics[width=0.52in]{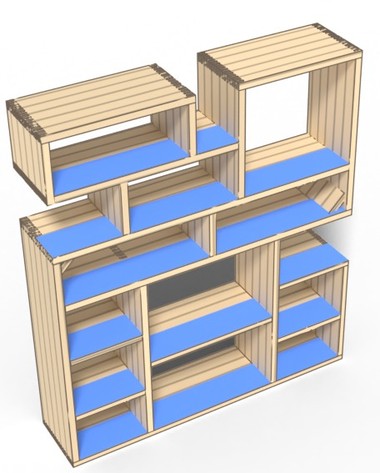} &
    \includegraphics[width=0.52in]{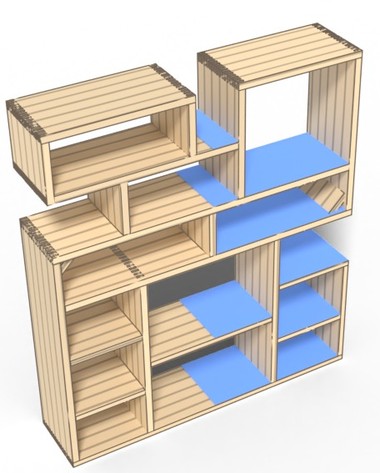} &
    \includegraphics[width=0.52in]{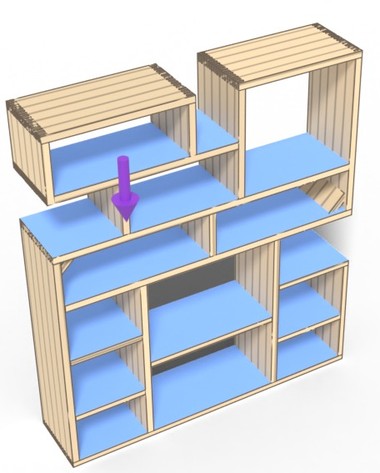} &
    \includegraphics[width=0.52in]{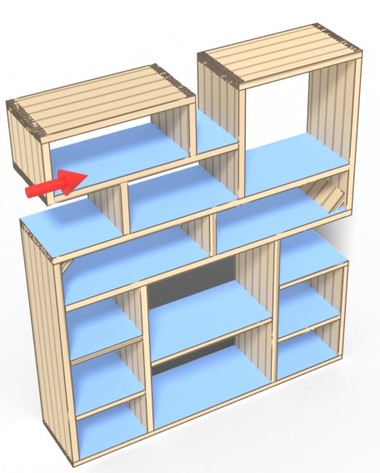} \\
    & {\tiny\renewcommand{\arraystretch}{0.85}\begin{tabular}[t]{@{}c@{}}books everywhere\\$W$\end{tabular}} &
    {\tiny\renewcommand{\arraystretch}{0.85}\begin{tabular}[t]{@{}c@{}}books at the front\\$W$\end{tabular}} &
    {\tiny\renewcommand{\arraystretch}{0.85}\begin{tabular}[t]{@{}c@{}}books, one side\\0.5$W$\end{tabular}} &
    {\tiny\renewcommand{\arraystretch}{0.85}\begin{tabular}[t]{@{}c@{}}hand presses shelf\\0.5$W$\,+\,100\,N\end{tabular}} &
    {\tiny\renewcommand{\arraystretch}{0.85}\begin{tabular}[t]{@{}c@{}}hand pushes side\\0.25$W$\,+\,60\,N\end{tabular}} \\[0.5pt]
    \rotatebox{90}{\makebox[0.648in]{\tiny Difficult}} & \includegraphics[width=0.52in]{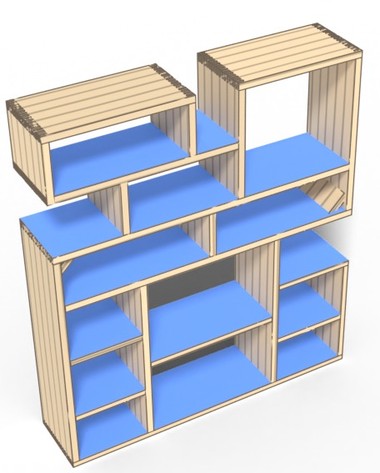} &
    \includegraphics[width=0.52in]{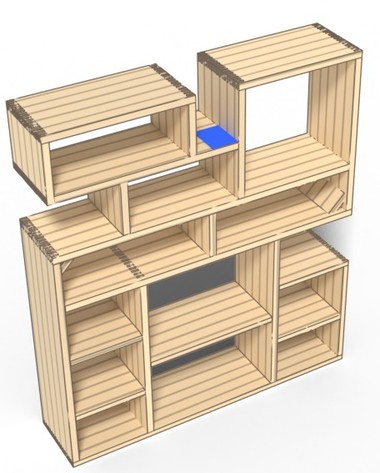} &
    \includegraphics[width=0.52in]{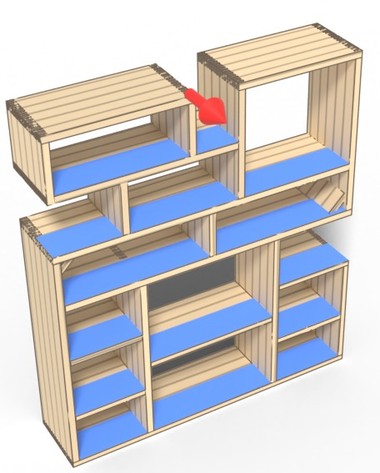} &
    \includegraphics[width=0.52in]{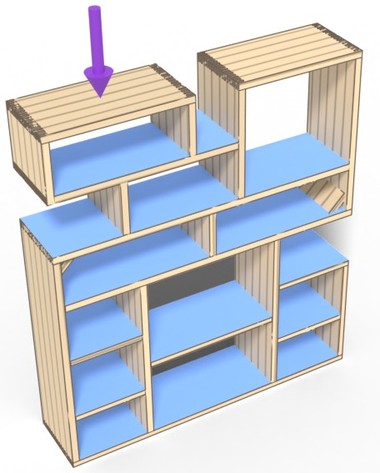} &
    \includegraphics[width=0.52in]{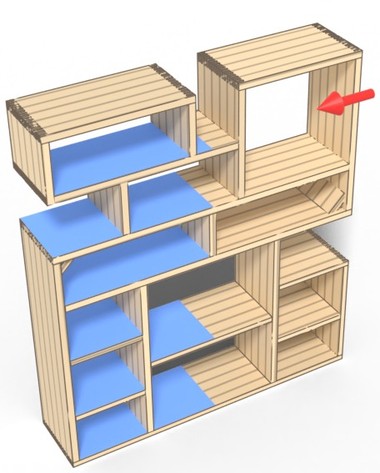} \\
    & {\tiny\renewcommand{\arraystretch}{0.85}\begin{tabular}[t]{@{}c@{}}books everywhere\\1.5$W$\end{tabular}} &
    {\tiny\renewcommand{\arraystretch}{0.85}\begin{tabular}[t]{@{}c@{}}heavy books, top\\25\,kg at front\end{tabular}} &
    {\tiny\renewcommand{\arraystretch}{0.85}\begin{tabular}[t]{@{}c@{}}person pulls top\\$W$ at front\,+\,80\,N\end{tabular}} &
    {\tiny\renewcommand{\arraystretch}{0.85}\begin{tabular}[t]{@{}c@{}}person leans on top\\0.5$W$\,+\,200\,N\end{tabular}} &
    {\tiny\renewcommand{\arraystretch}{0.85}\begin{tabular}[t]{@{}c@{}}person pushes side\\0.5$W$\,+\,120\,N\end{tabular}} \\
  \end{tabular}
  \caption{\textbf{Benchmark.} Top: ten tasks, \emph{Grid} brief excerpt, and enlarged S01 corner (lines: grain; dark faces: end grain). Bottom: the 15 hidden scenarios (S01--D05) on our \emph{Grid} design (self-weight plus payload $W = 110$\,kg; darker blue: higher load; purple/red: vertical/horizontal forces).}
  \label{fig:benchmark}
\end{figure}

\noindent\textbf{Benchmark tasks.}
\benchmark comprises ten shelving tasks (Fig.~\ref{fig:benchmark}, top).
Each receives a reference image, a room mesh (floor, plus walls in two tasks), and a brief specifying target space, C24 softwood boards, the allowed joints (wood joints, each glued or dry), and goals (resemblance, storage, soundness, low wood use), with no loads stated.
Each method outputs separate closed solids with grain and glue declarations plus a rebuild script; every undeclared contact counts as dry, and only these solids are scored.
Each task is evaluated on 15 \emph{hidden} loading scenarios unseen during design, comprising five simple (S01--S05), five medium (M01--M05), and five difficult (D01--D05) cases (Fig.~\ref{fig:benchmark}, bottom), combining self-weight with a share of reference payload $W$ (ISO~7170~\cite{iso7170} for eight tasks, 40\,kg for two) and/or hand, person, or child loads (ASTM~F2057~\cite{astmf2057}), and the evaluator maps each load to the design's surfaces.

\noindent\textbf{Baselines.}
Unless noted, methods share the same image, brief, and GPT-Sol~6.1 base model (Codex, high effort; Tab.~\ref{tab:eval_costs}).
We compare against two groups that both output Blender programs, namely (1)~agentic 3D modelers (VIGA~\cite{yin2026viga}, Articraft~\cite{zhou2026articraft}, Procedura~\cite{lin2026procedura}), converted while keeping declared grain and glue,
and (2)~general-purpose coding agents without any special harness given the image and specification across three settings, namely \emph{+~prompt} (adds full engineering rules, timber strengths, and load factors), \emph{+~sim.}\ (adds CalculiX simulator only), and \emph{+~prompt~+~sim.}\ (adds both, letting the agent choose its own analyses).
\emph{Token-matched} continues \emph{+~prompt~+~sim.}\ with follow-up checks until token use matches ours.
Two stronger and costlier base models are also tested, where \emph{GPT-Astra~6} runs \emph{+~prompt~+~sim.}\ at ultra effort, and Supp.\ Sec.~\ref{sec:suppl_baselines} (Tab.~\ref{tab:suppl_baselines}) adds its max effort version and Claude Opus~5.5.
Ours uses the best-ranked revision (among self-written tests) within the first ten; baselines use their final designs.

\input{figures/results_revisions_onecol}
\definecolor{failred}{rgb}{0.78,0.12,0.10}
\definecolor{passgreen}{rgb}{0.16,0.50,0.28}
\definecolor{ub0}{HTML}{163F8F}
\definecolor{ub1}{HTML}{2F6FD0}
\definecolor{ub2}{HTML}{7AA9E6}
\definecolor{ub3}{HTML}{D9E4B8}
\definecolor{ub4}{HTML}{F7E04A}
\definecolor{ub5}{HTML}{F9B233}
\definecolor{ub6}{HTML}{EC6A2C}
\definecolor{ub7}{HTML}{D33A2C}
\definecolor{ub8}{HTML}{A61D24}
\pgfdeclarehorizontalshading{utilbar}{100bp}{color(0bp)=(ub0); color(25bp)=(ub0); color(32.5bp)=(ub1); color(40bp)=(ub2); color(46bp)=(ub3); color(50bp)=(ub4); color(56bp)=(ub5); color(64bp)=(ub6); color(70bp)=(ub7); color(75bp)=(ub8); color(100bp)=(ub8)}
\begin{figure*}[t]
  \centering
  \scriptsize
  \setlength{\tabcolsep}{1.5pt}
  \renewcommand{\arraystretch}{0.8}
  \resizebox{0.93\textwidth}{!}{\begin{tabular}{@{}c|c|c|c|c|c|c@{}}
    \tiny utilization & \scriptsize VIGA~\cite{yin2026viga} & \scriptsize Articraft~\cite{zhou2026articraft} & \scriptsize Procedura~\cite{lin2026procedura} & \scriptsize GPT-Sol 6.1 & \scriptsize GPT-Astra 6 & \scriptsize \textbf{Ours} \\
    \tiny 0\,\tikz[baseline=0pt]{\shade[shading=utilbar] (0,0) rectangle (0.34in,0.05in);\draw[line width=0.2pt] (0,0) rectangle (0.34in,0.05in);}\,$\geq$1 & \tiny GPT-Sol 6.1 & \tiny GPT-Sol 6.1 & \tiny GPT-Sol 6.1 & \tiny token-matched & \tiny ultra & \tiny GPT-Sol 6.1 \\[1pt]
    \hline\noalign{\vskip 2pt}
    \begin{tabular}{@{}c@{}}\tiny\textbf{Built-in library}\\\tiny M01: 300\,kg on all shelves\\[2pt]\includegraphics[width=0.6in]{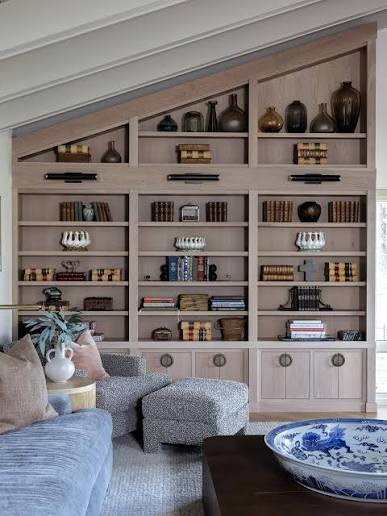}\end{tabular} &
    \begin{tabular}{@{}c@{\hspace{1pt}}c@{}}\raisebox{0.166in}{\includegraphics[height=0.759in]{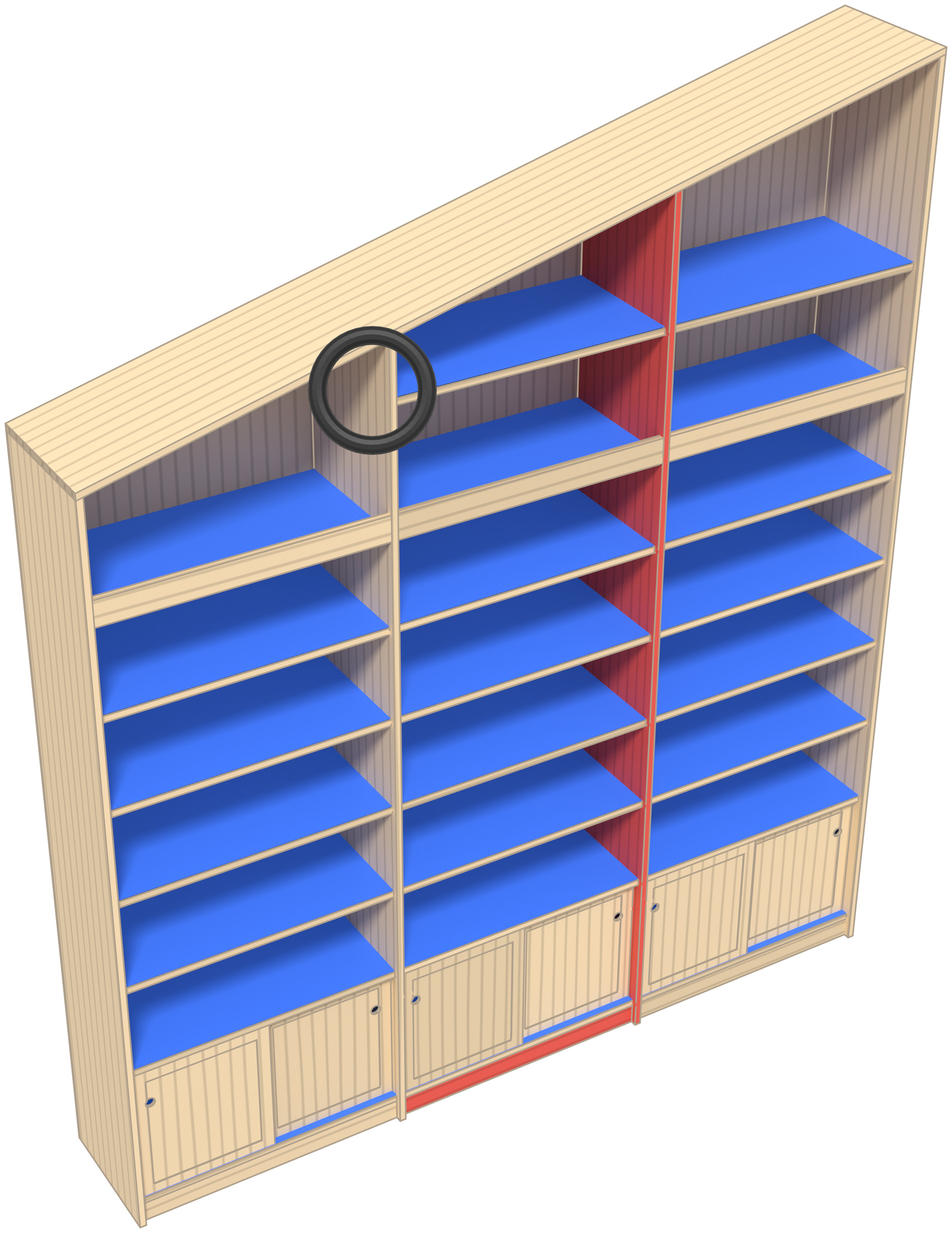}} & \begin{tabular}[b]{@{}c@{}}\includegraphics[width=0.35in]{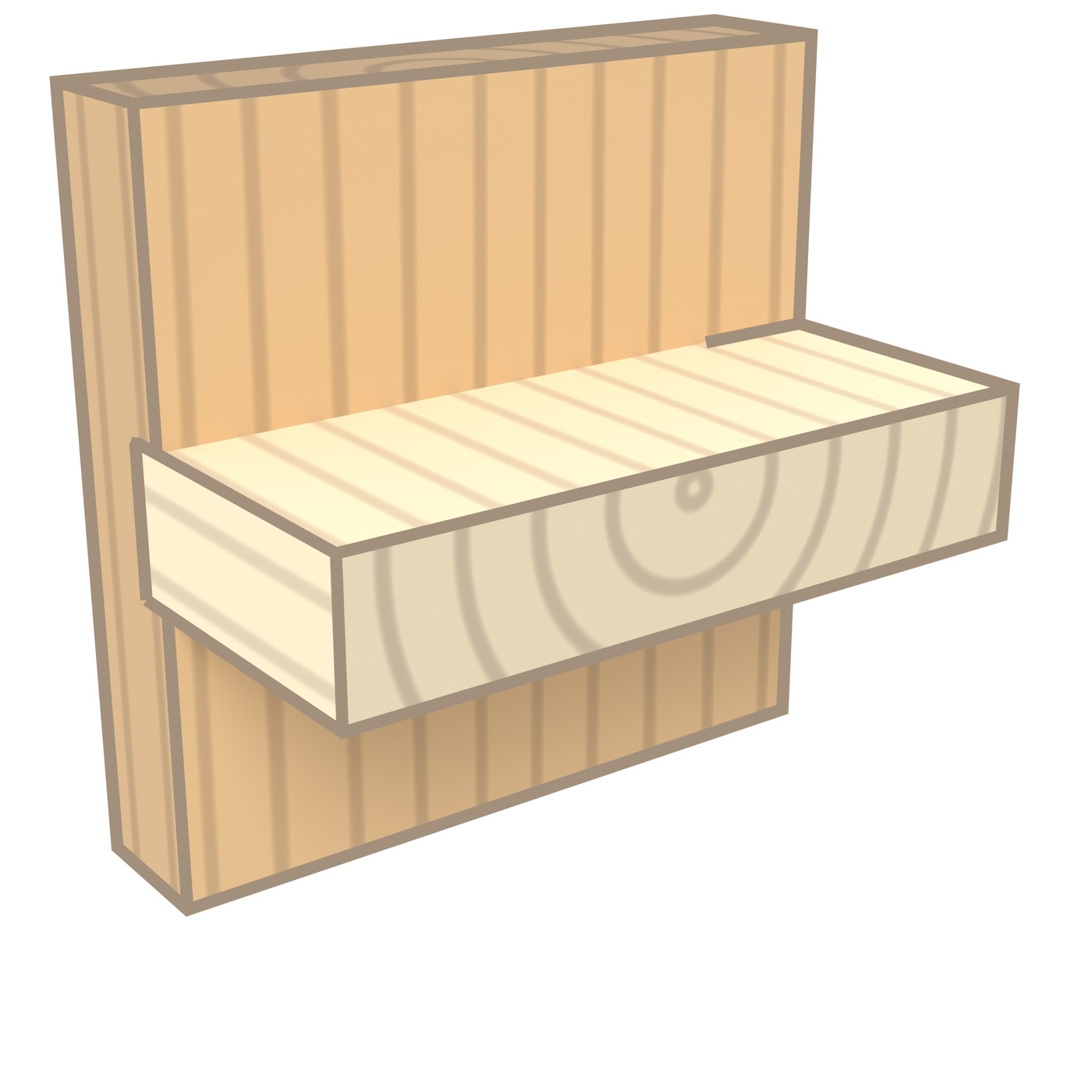}\\[0.02in]\includegraphics[width=0.35in]{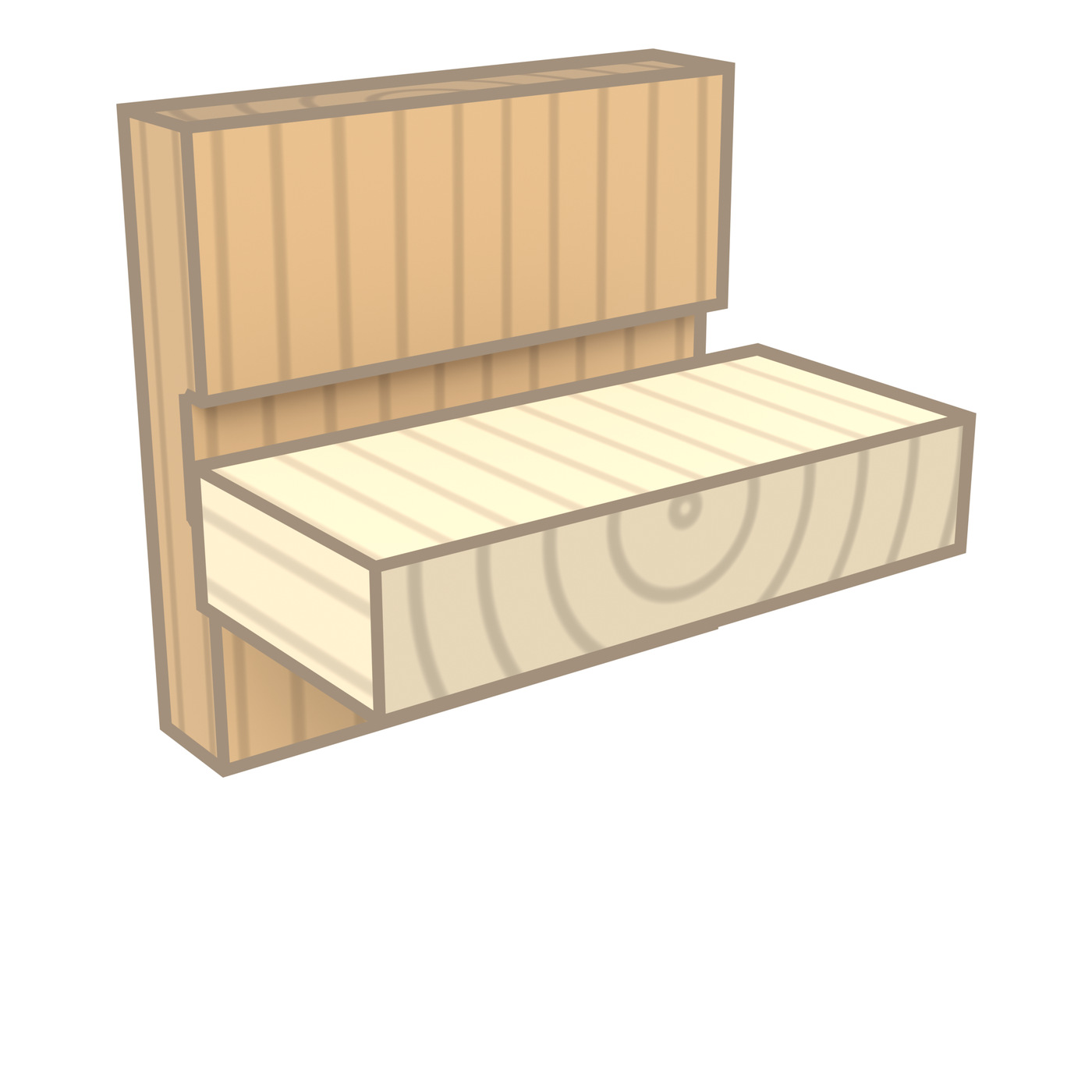}\\[0.02in]\includegraphics[width=0.35in]{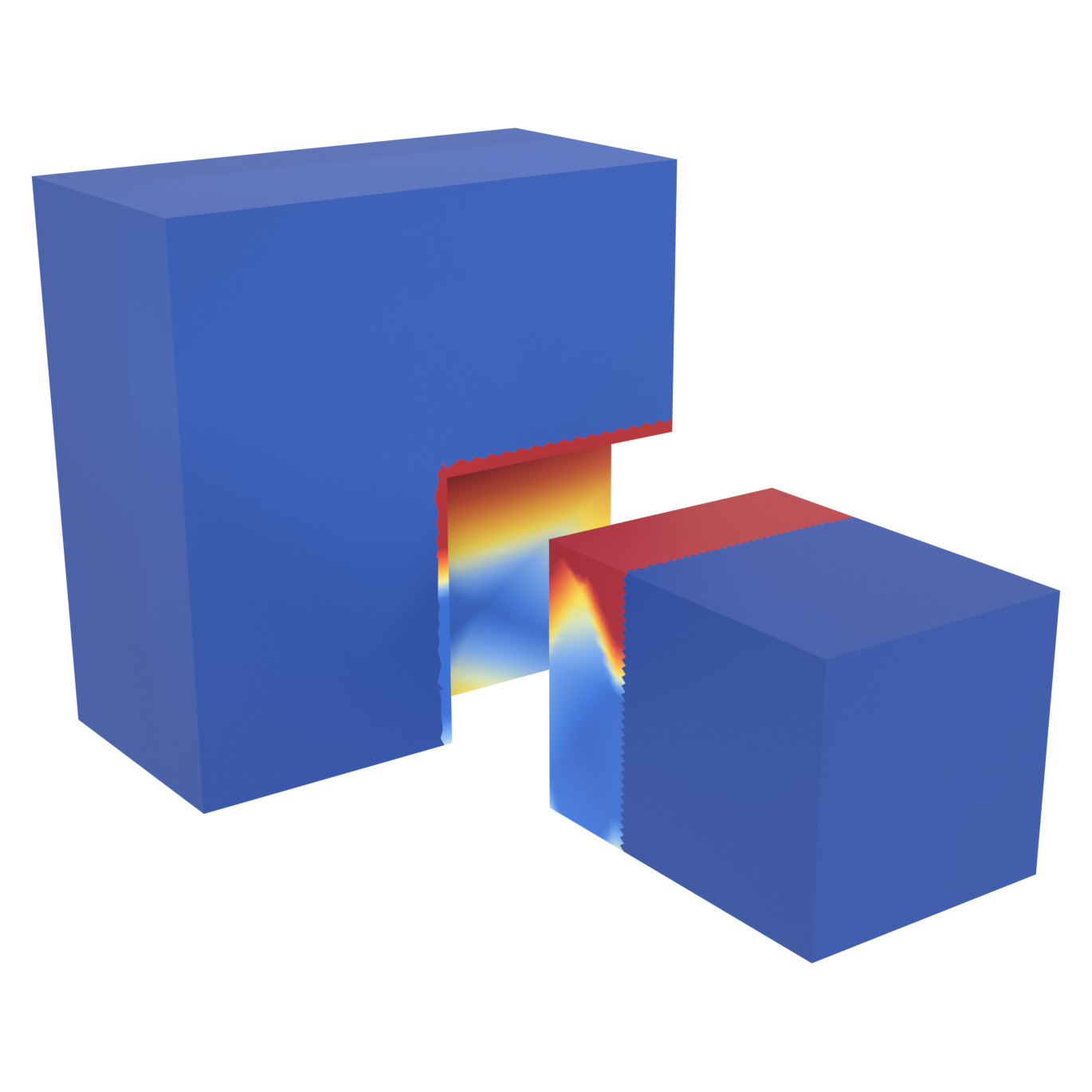}\end{tabular}\\\multicolumn{2}{@{}c@{}}{\tiny \textcolor{failred}{\textbf{FAIL}}\,$\cdot$\,glue \textcolor{failred}{2.37/1}\,$\cdot$\,4/15}\end{tabular} &
    \begin{tabular}{@{}c@{\hspace{1pt}}c@{}}\raisebox{0.166in}{\includegraphics[height=0.759in]{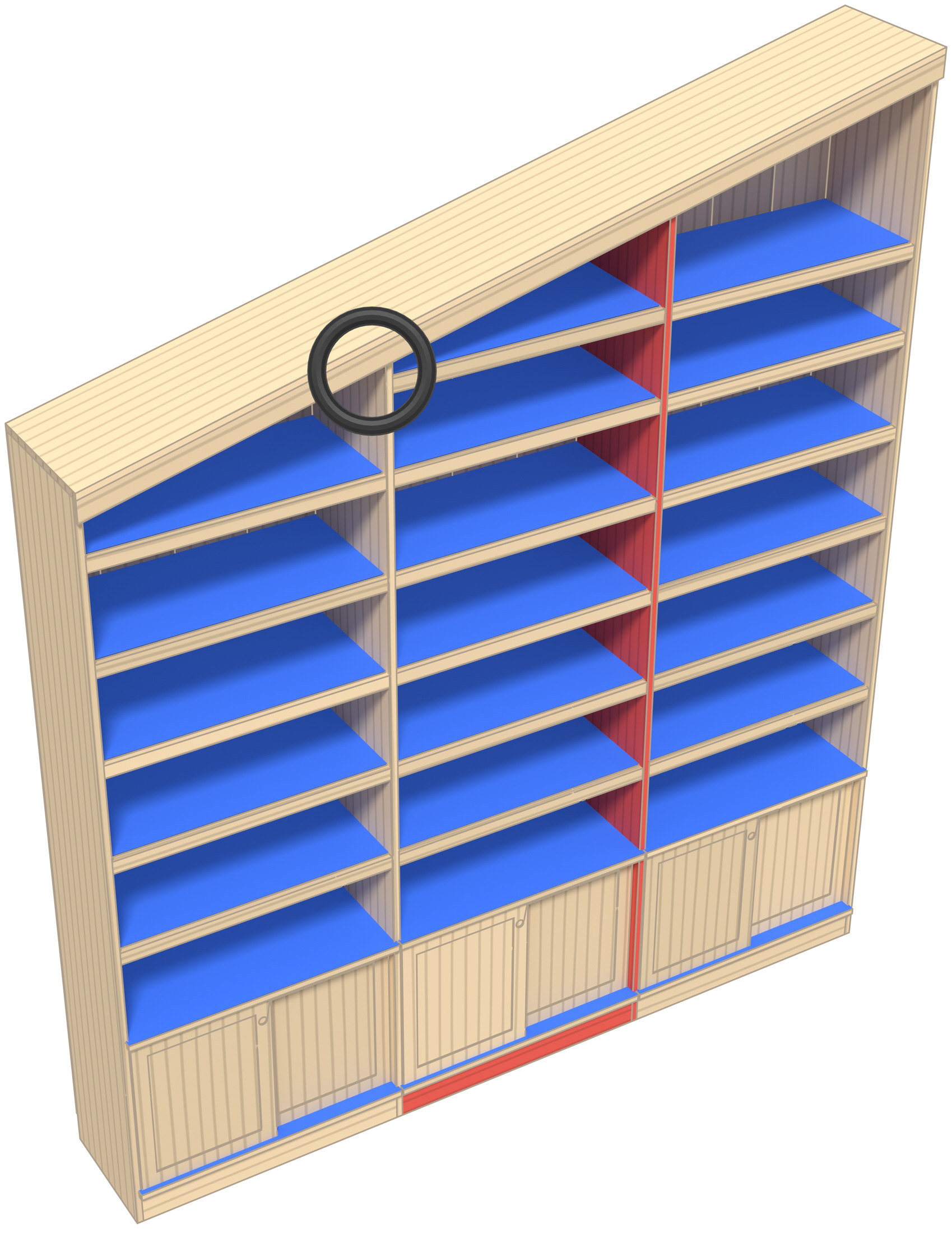}} & \begin{tabular}[b]{@{}c@{}}\includegraphics[width=0.35in]{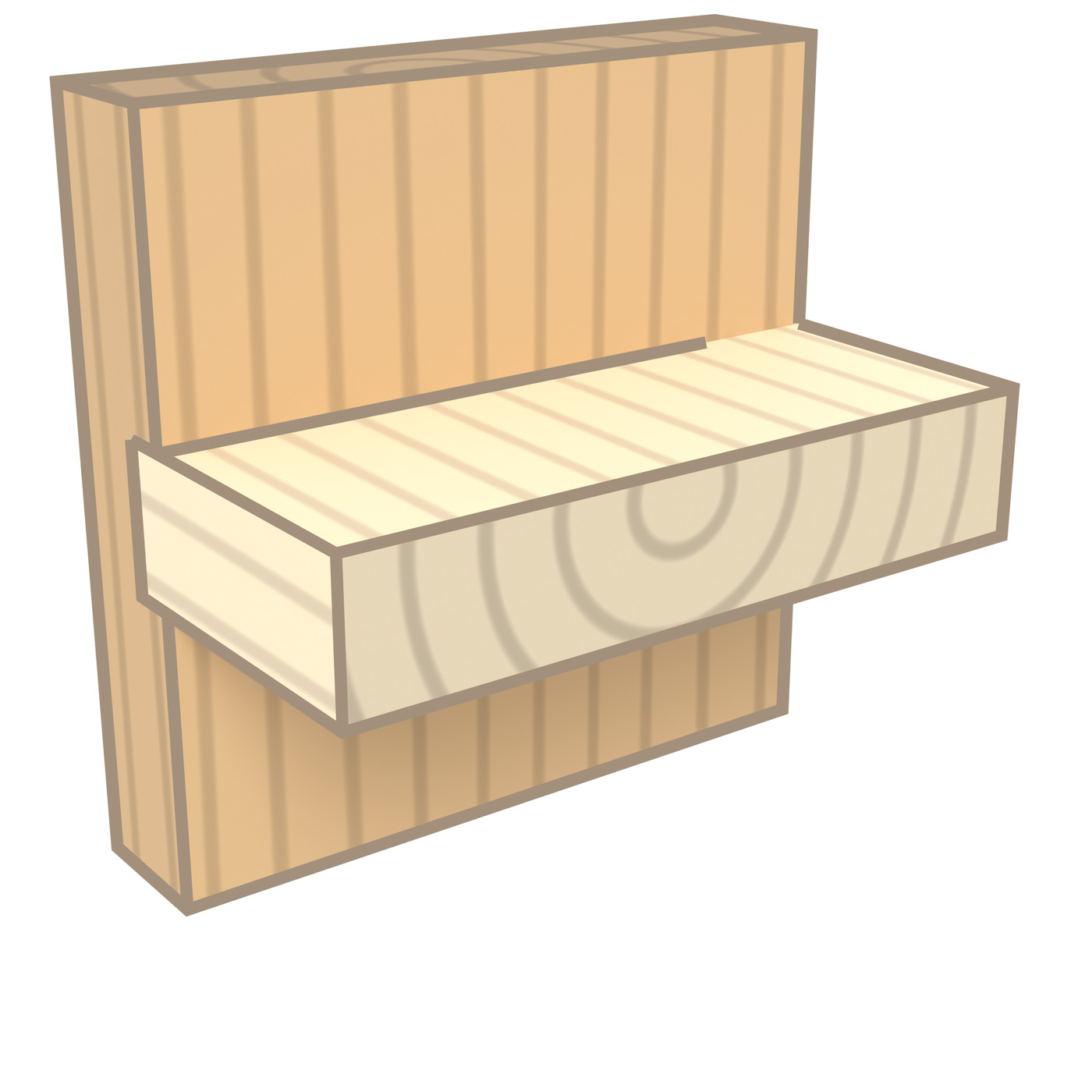}\\[0.02in]\includegraphics[width=0.35in]{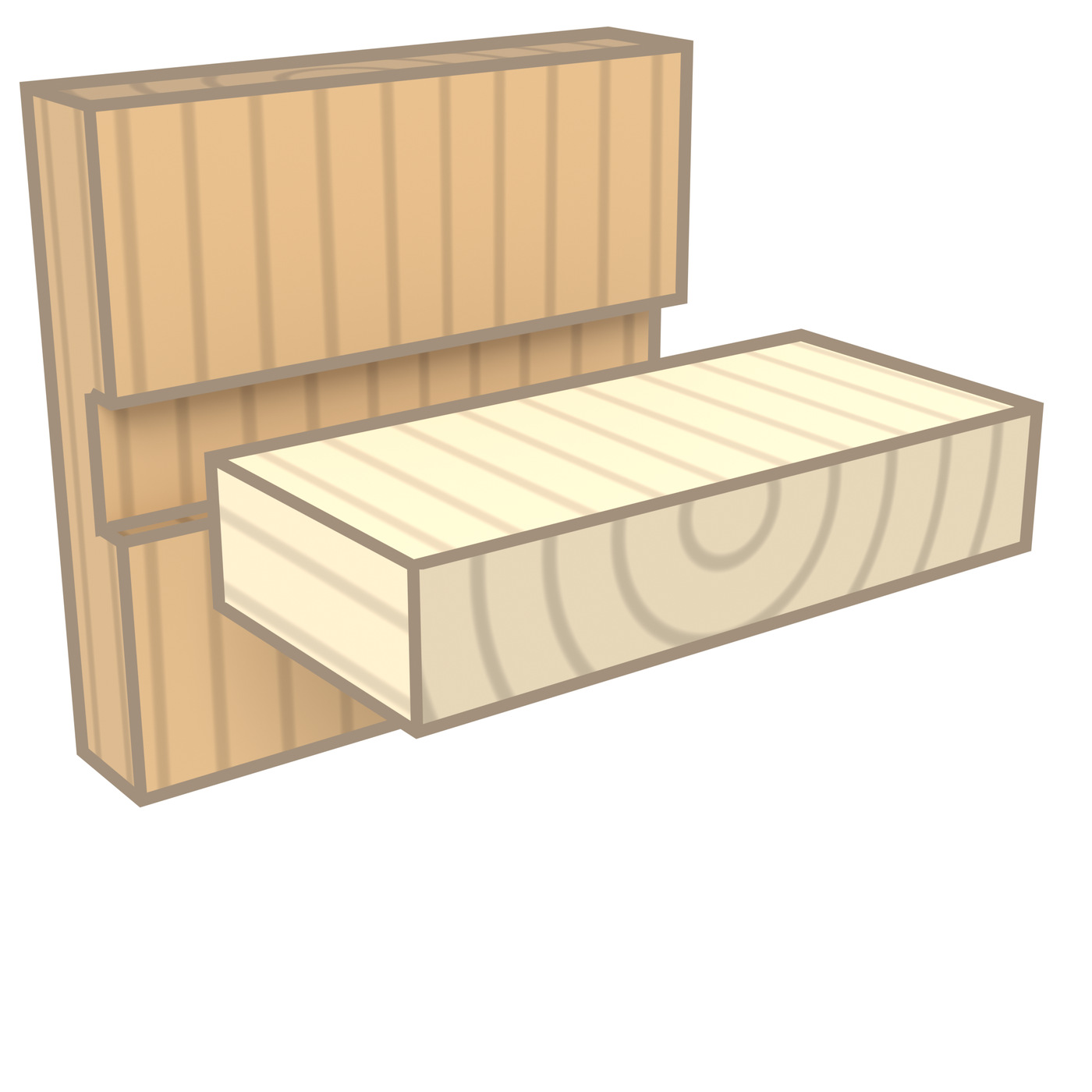}\\[0.02in]\includegraphics[width=0.35in]{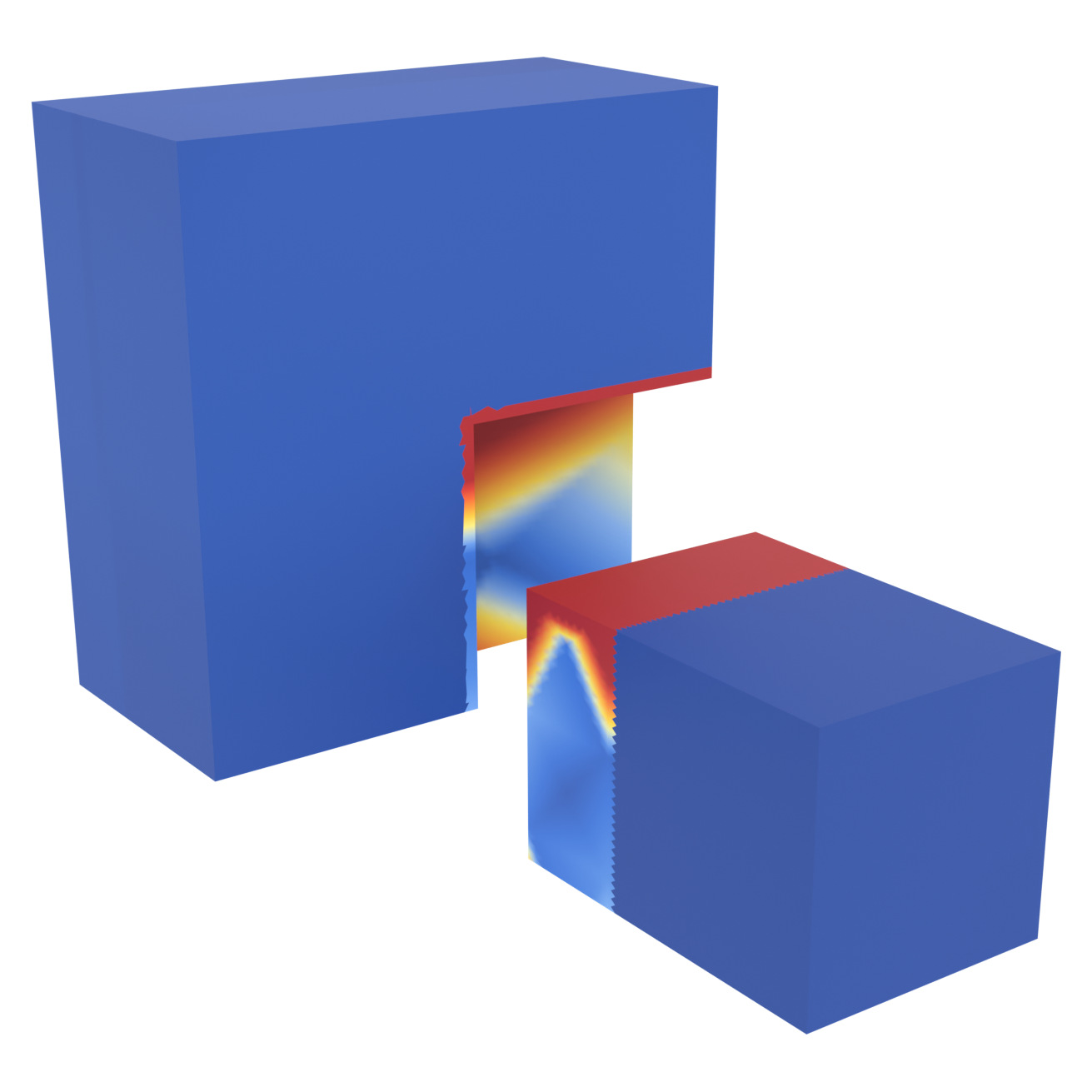}\end{tabular}\\\multicolumn{2}{@{}c@{}}{\tiny \textcolor{failred}{\textbf{FAIL}}\,$\cdot$\,glue \textcolor{failred}{2.15/1}\,$\cdot$\,4/15}\end{tabular} &
    \begin{tabular}{@{}c@{\hspace{1pt}}c@{}}\raisebox{0.166in}{\includegraphics[height=0.759in]{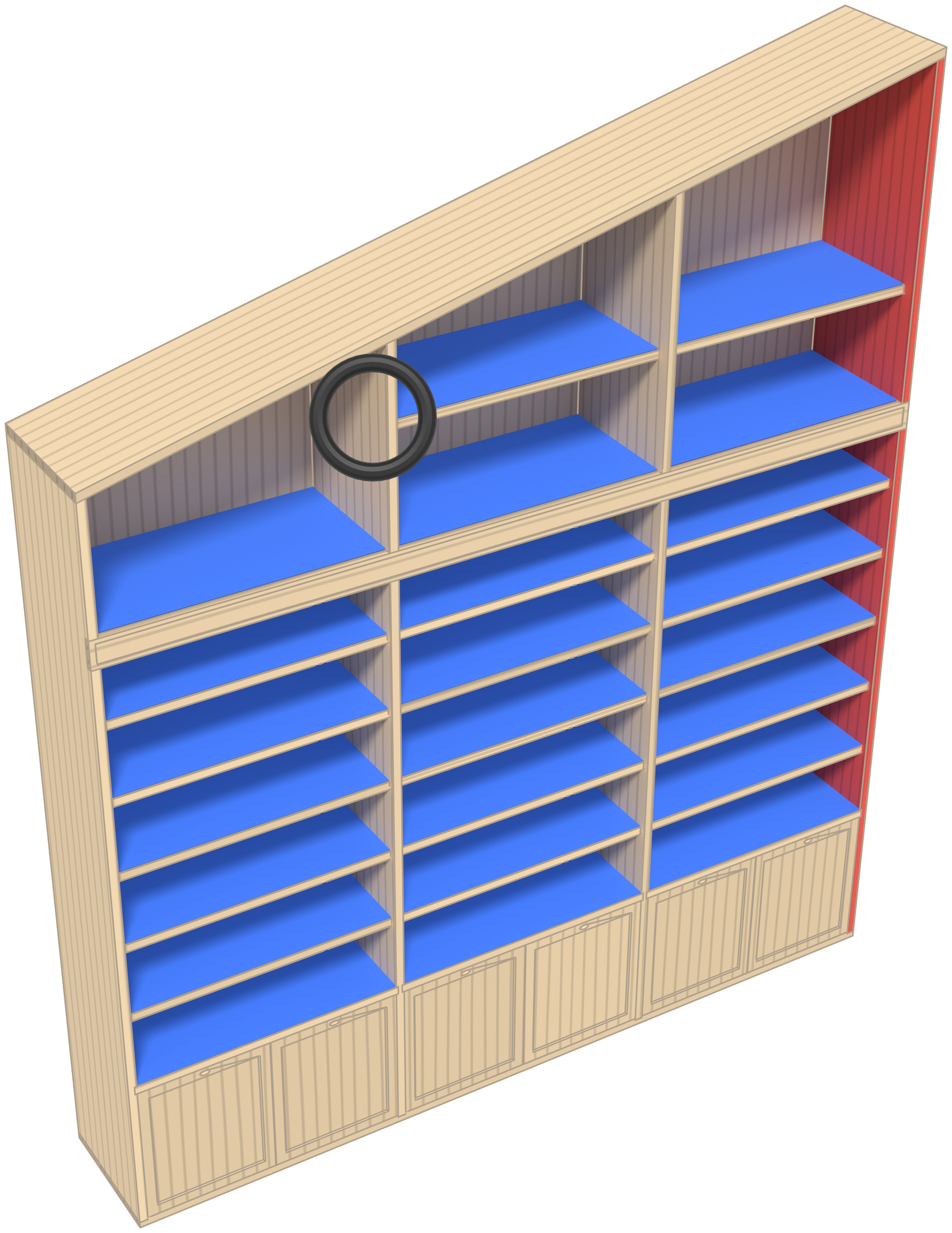}} & \begin{tabular}[b]{@{}c@{}}\includegraphics[width=0.35in]{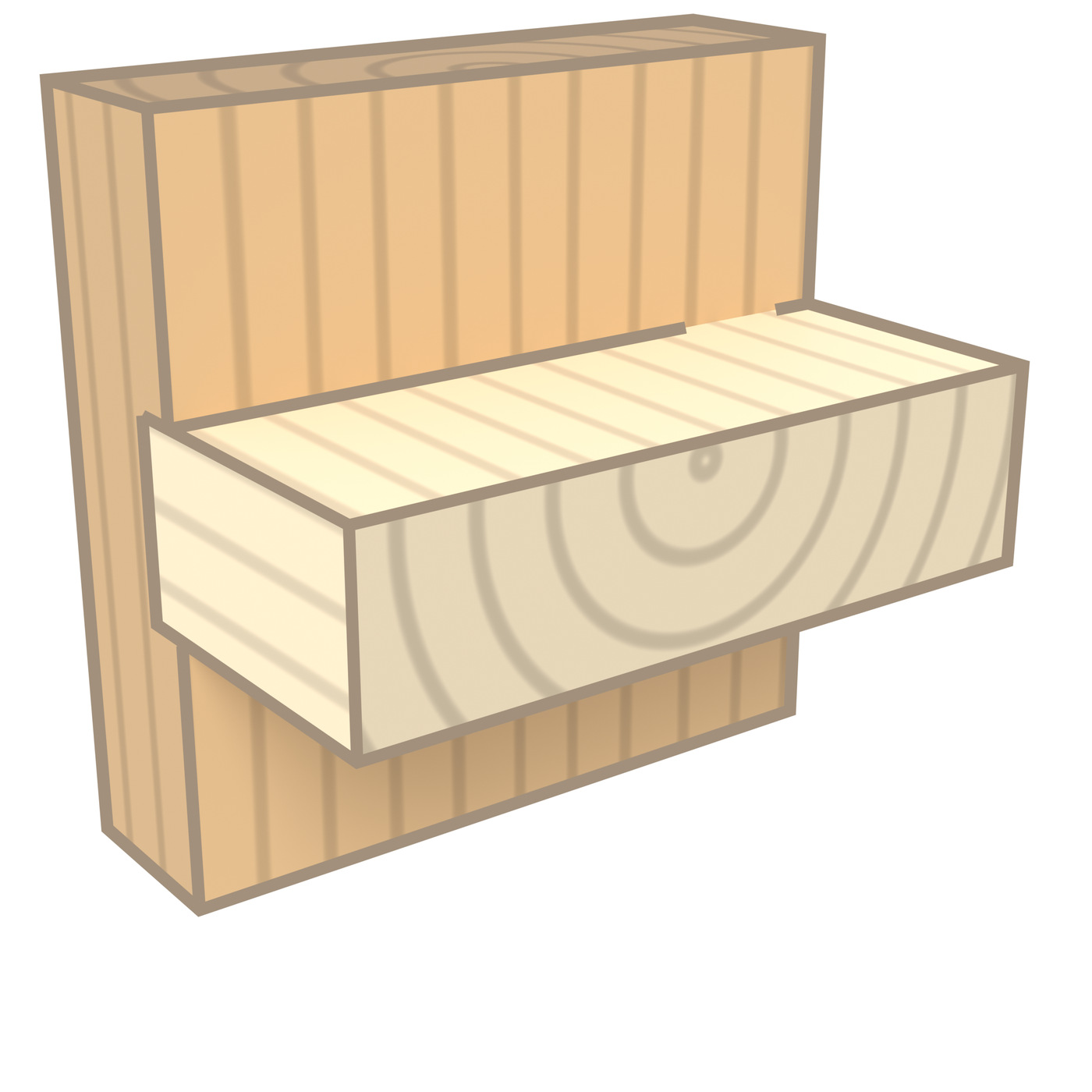}\\[0.02in]\includegraphics[width=0.35in]{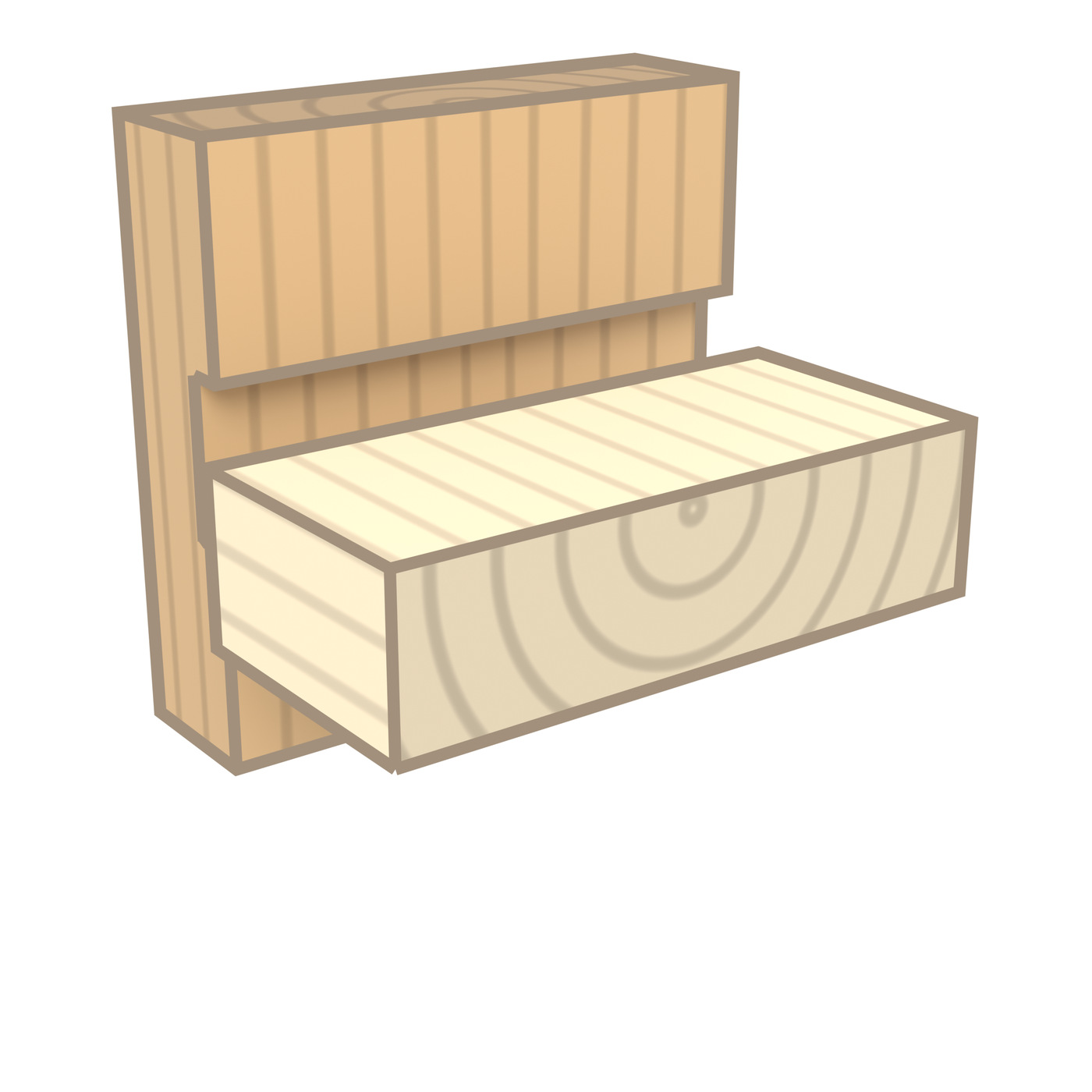}\\[0.02in]\includegraphics[width=0.35in]{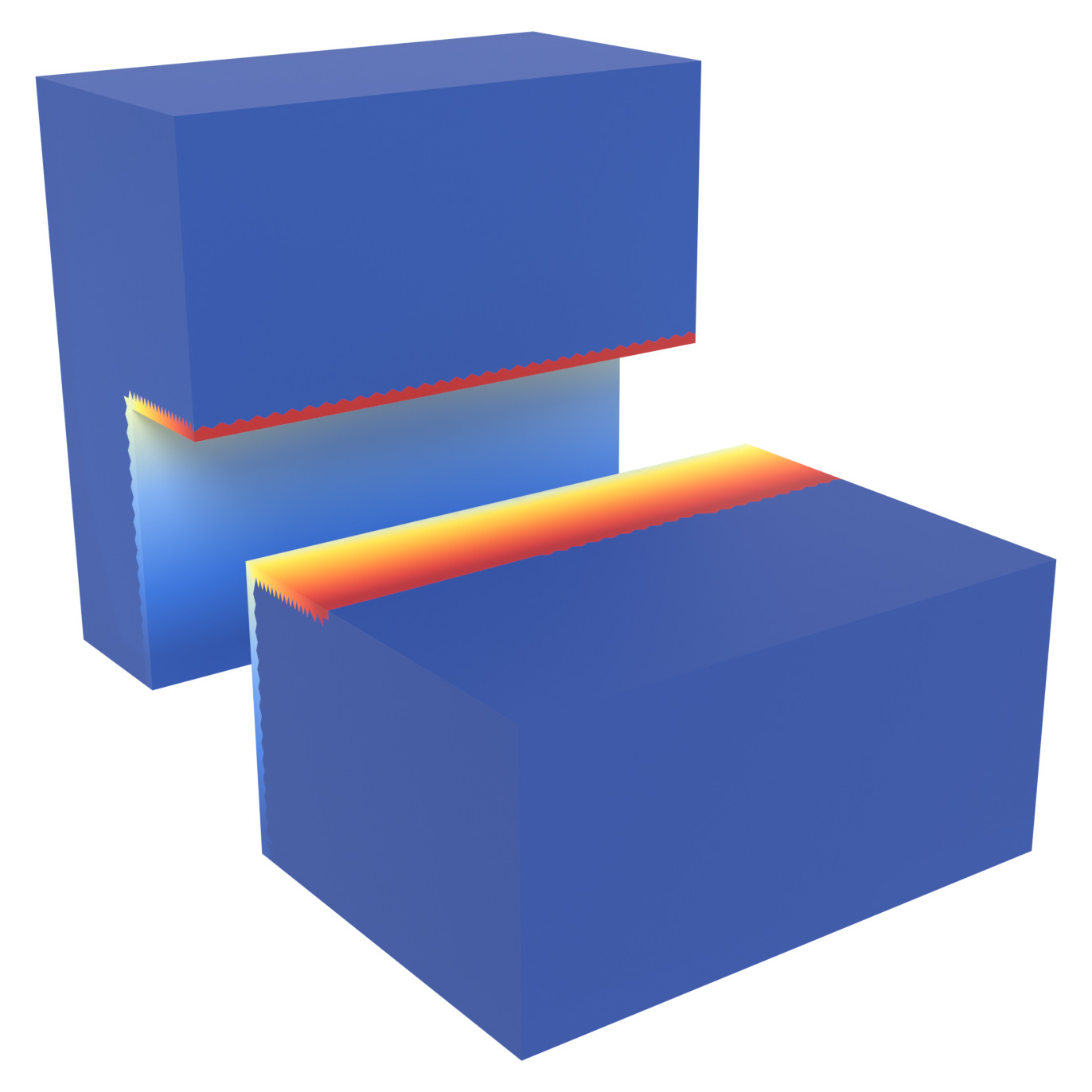}\end{tabular}\\\multicolumn{2}{@{}c@{}}{\tiny \textcolor{failred}{\textbf{FAIL}}\,$\cdot$\,glue \textcolor{failred}{1.23/1}\,$\cdot$\,9/15}\end{tabular} &
    \begin{tabular}{@{}c@{\hspace{1pt}}c@{}}\raisebox{0.166in}{\includegraphics[height=0.759in]{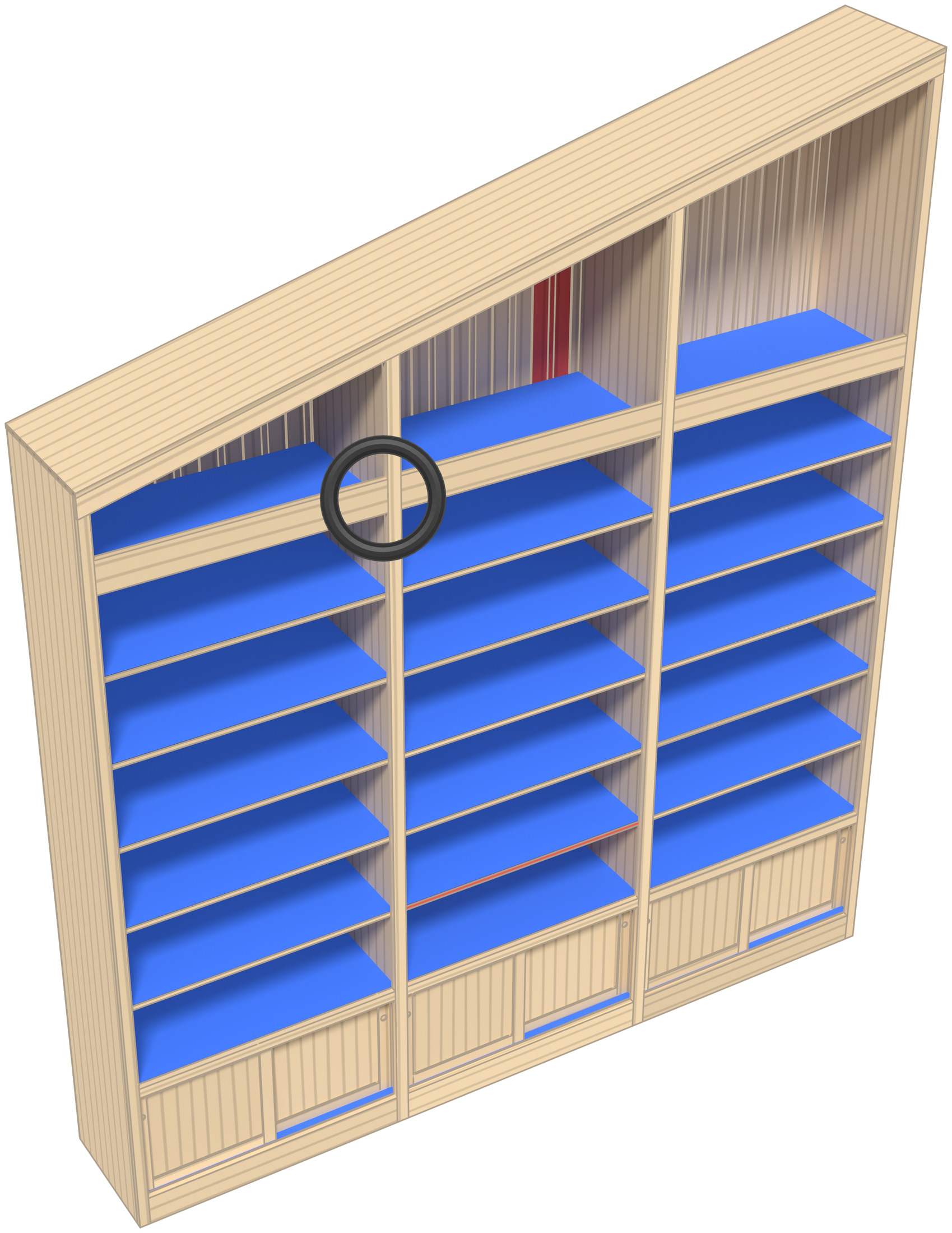}} & \begin{tabular}[b]{@{}c@{}}\includegraphics[width=0.35in]{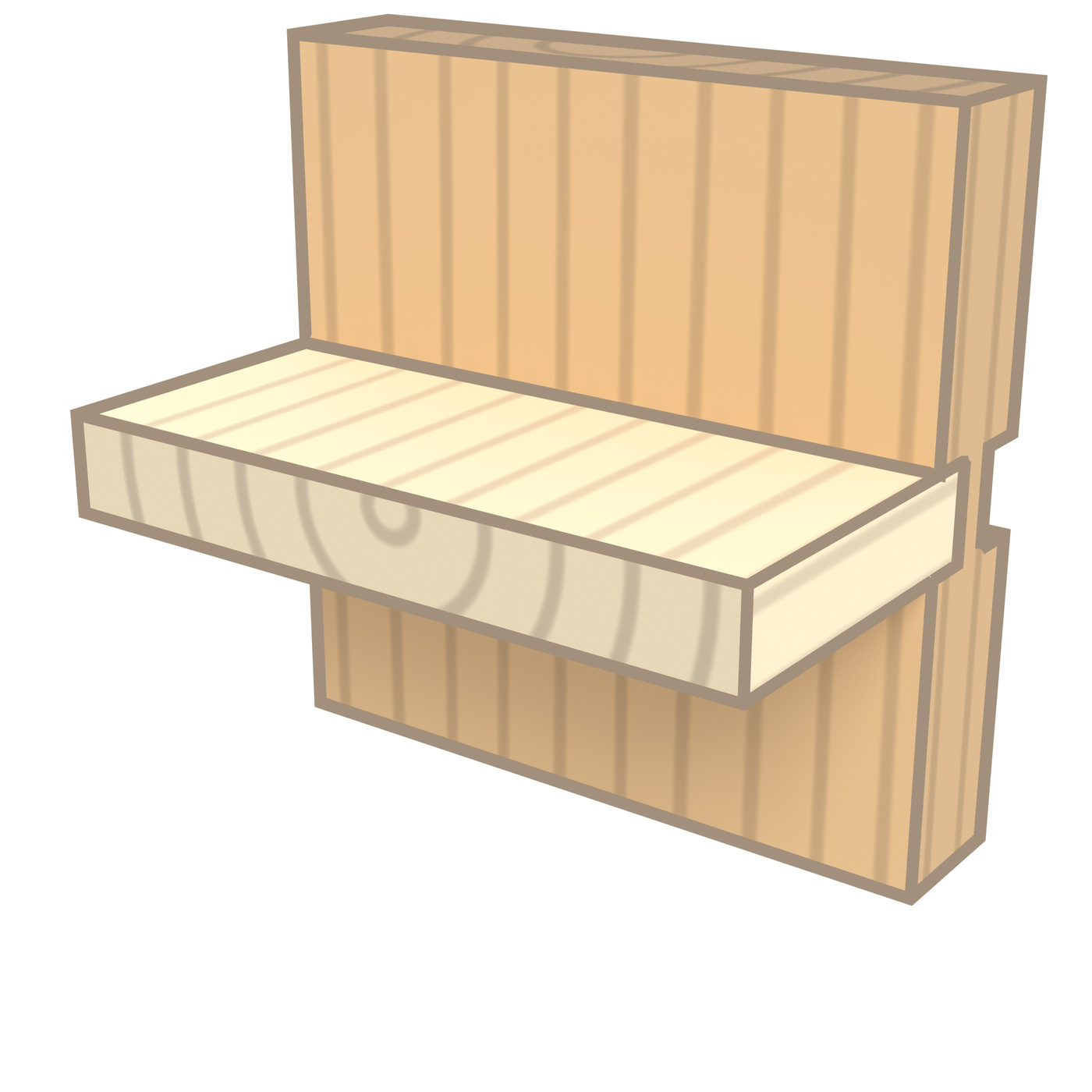}\\[0.02in]\includegraphics[width=0.35in]{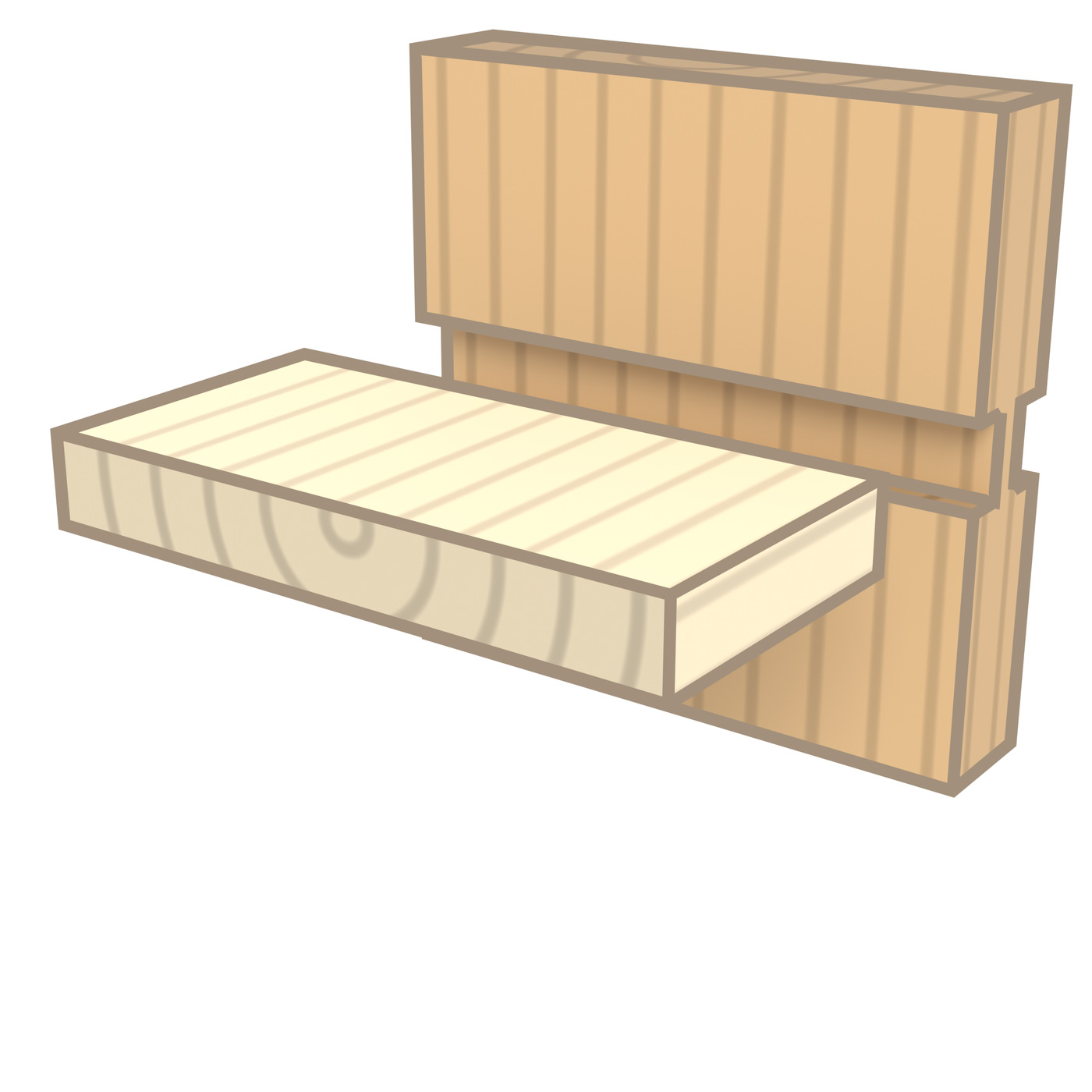}\\[0.02in]\includegraphics[width=0.35in]{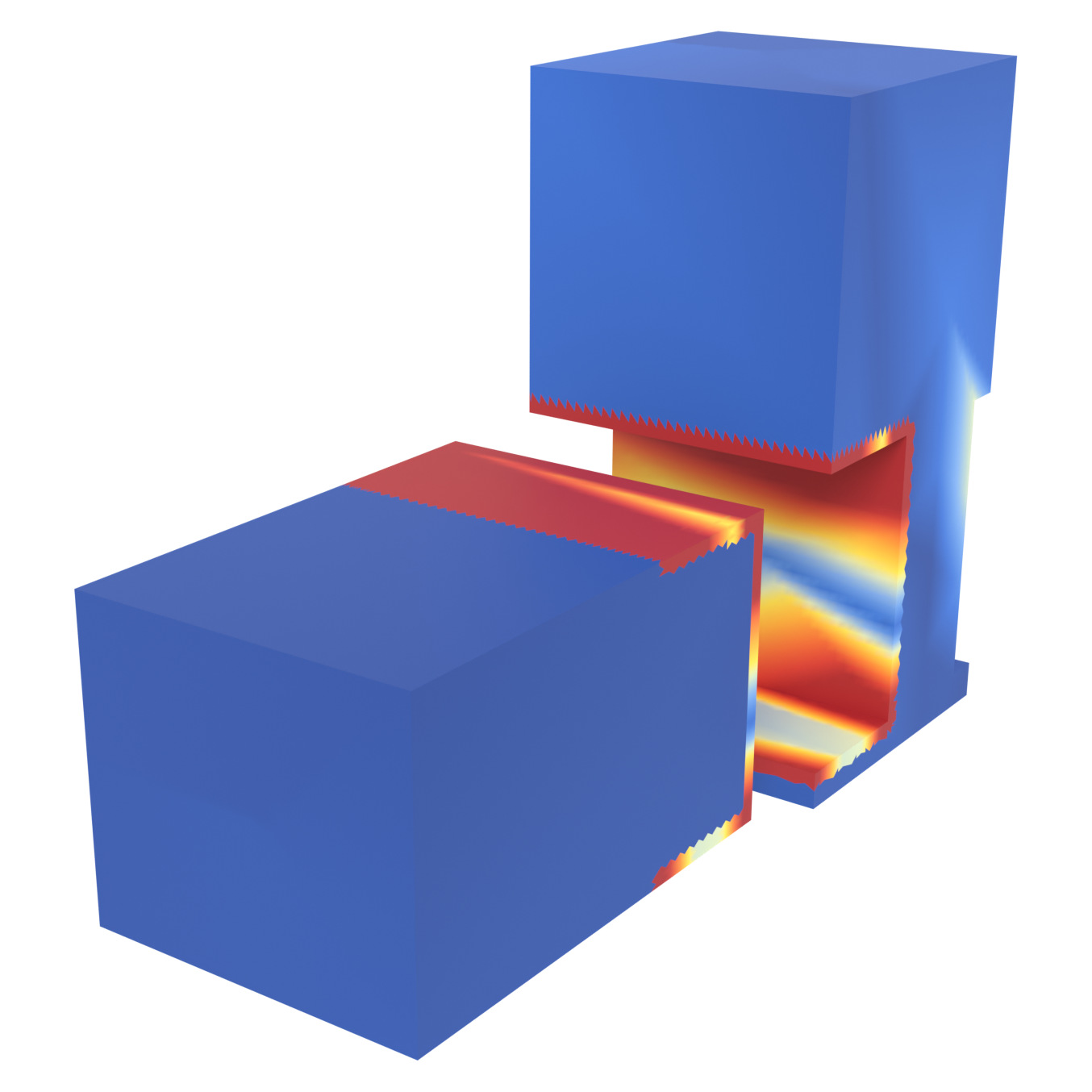}\end{tabular}\\\multicolumn{2}{@{}c@{}}{\tiny \textcolor{failred}{\textbf{FAIL}}\,$\cdot$\,glue \textcolor{failred}{8.40/1}\,$\cdot$\,0/15}\end{tabular} &
    \begin{tabular}{@{}c@{\hspace{1pt}}c@{}}\raisebox{0.166in}{\includegraphics[height=0.759in]{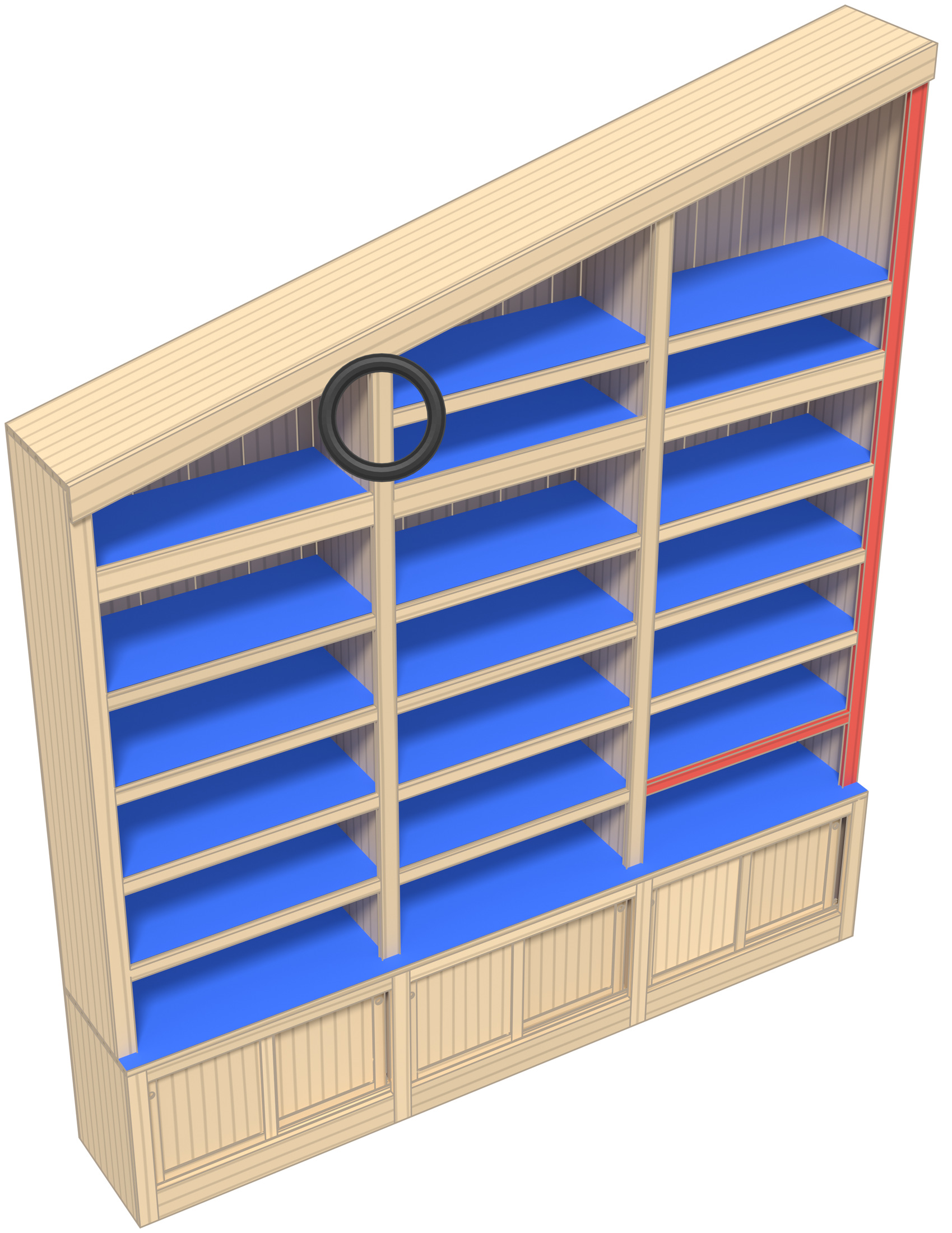}} & \begin{tabular}[b]{@{}c@{}}\includegraphics[width=0.35in]{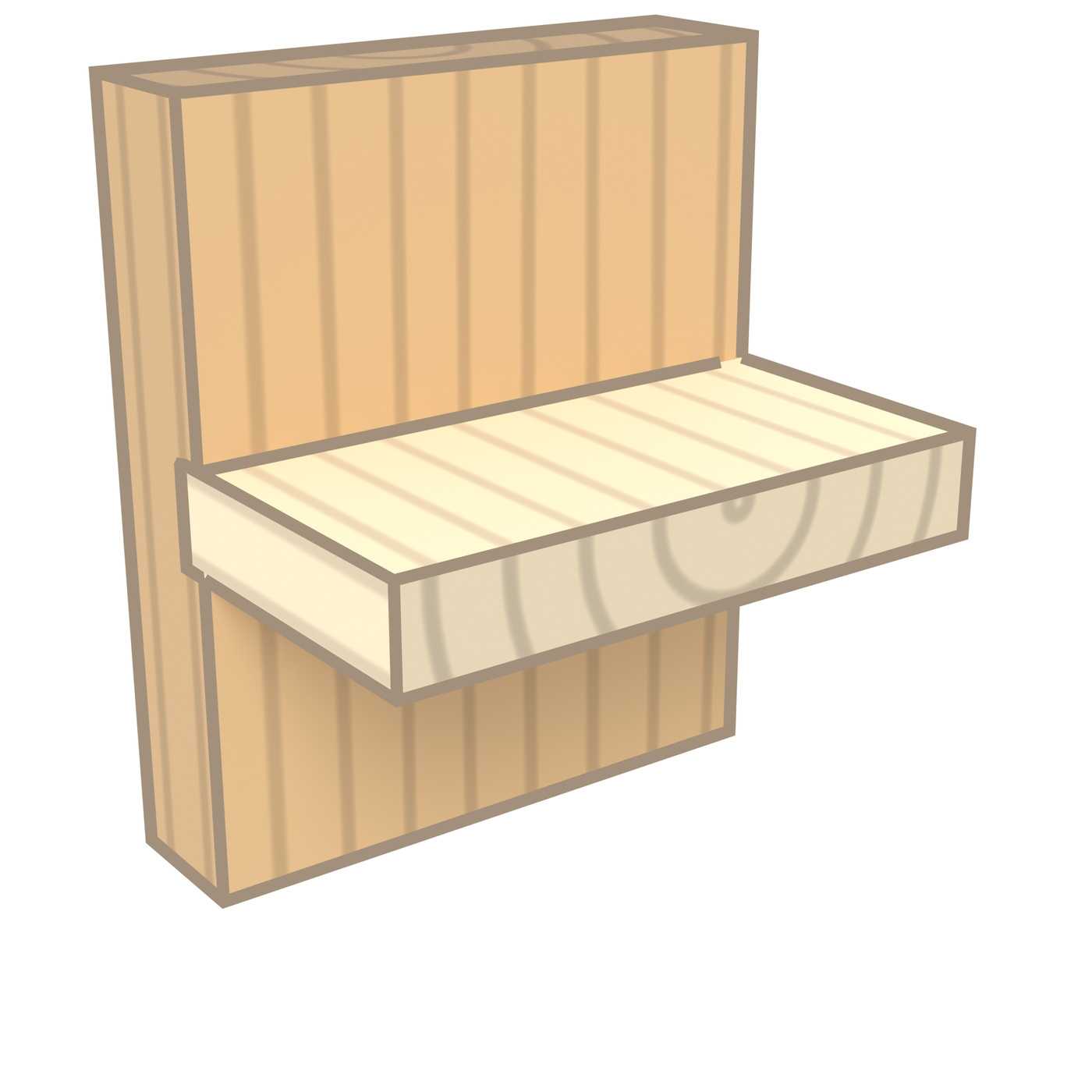}\\[0.02in]\includegraphics[width=0.35in]{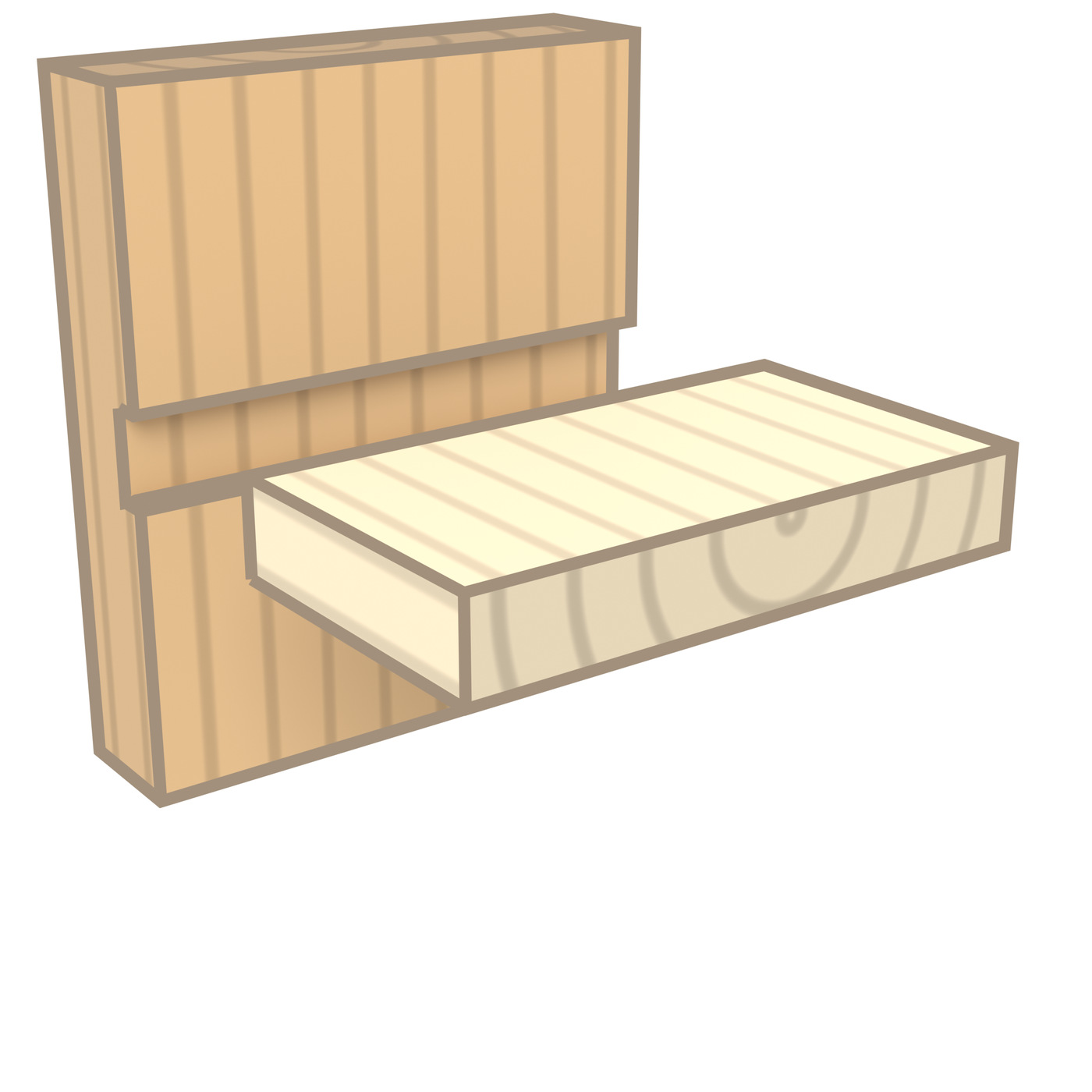}\\[0.02in]\includegraphics[width=0.35in]{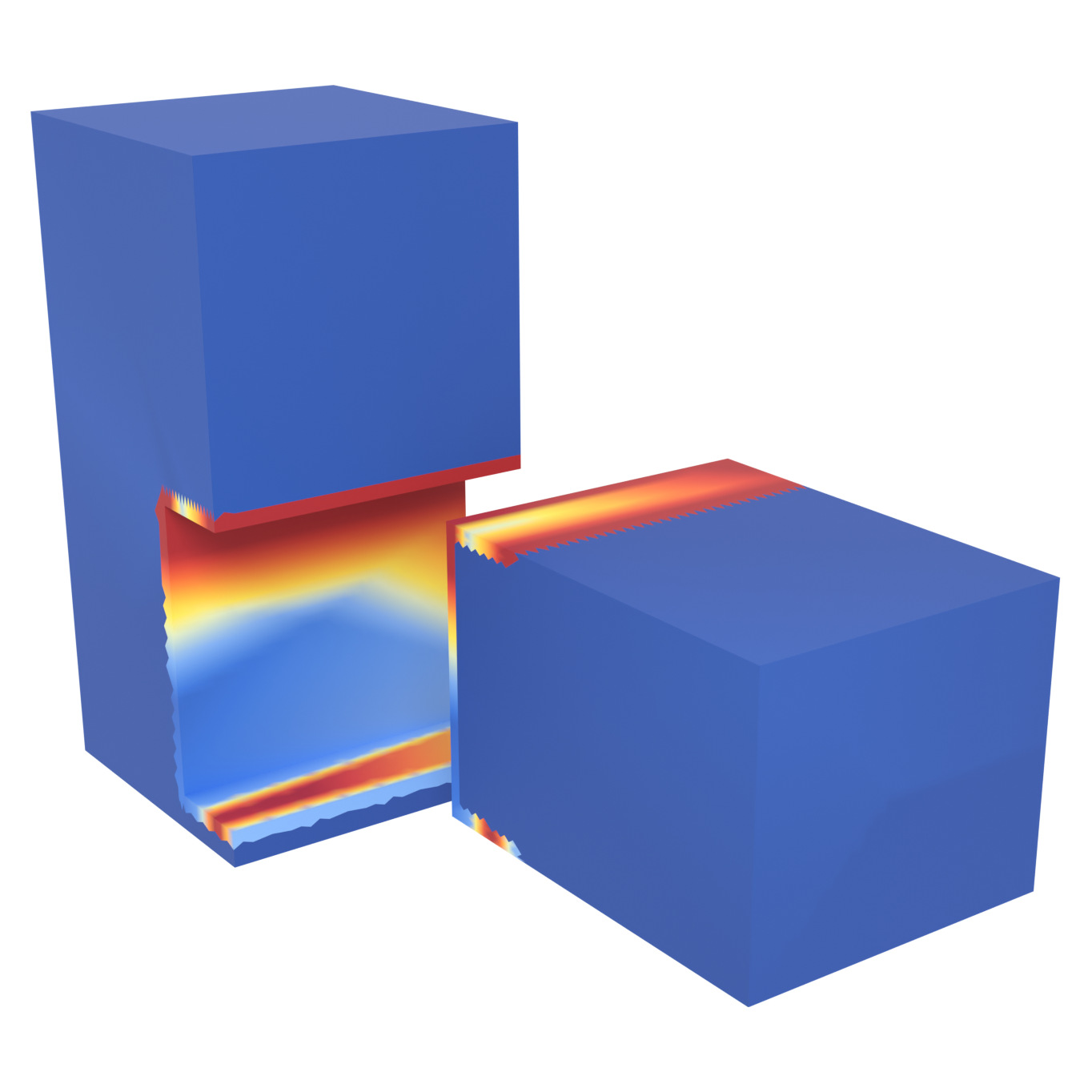}\end{tabular}\\\multicolumn{2}{@{}c@{}}{\tiny \textcolor{failred}{\textbf{FAIL}}\,$\cdot$\,glue \textcolor{failred}{2.50/1}\,$\cdot$\,4/15}\end{tabular} &
    \begin{tabular}{@{}c@{\hspace{1pt}}c@{}}\raisebox{0.166in}{\includegraphics[height=0.759in]{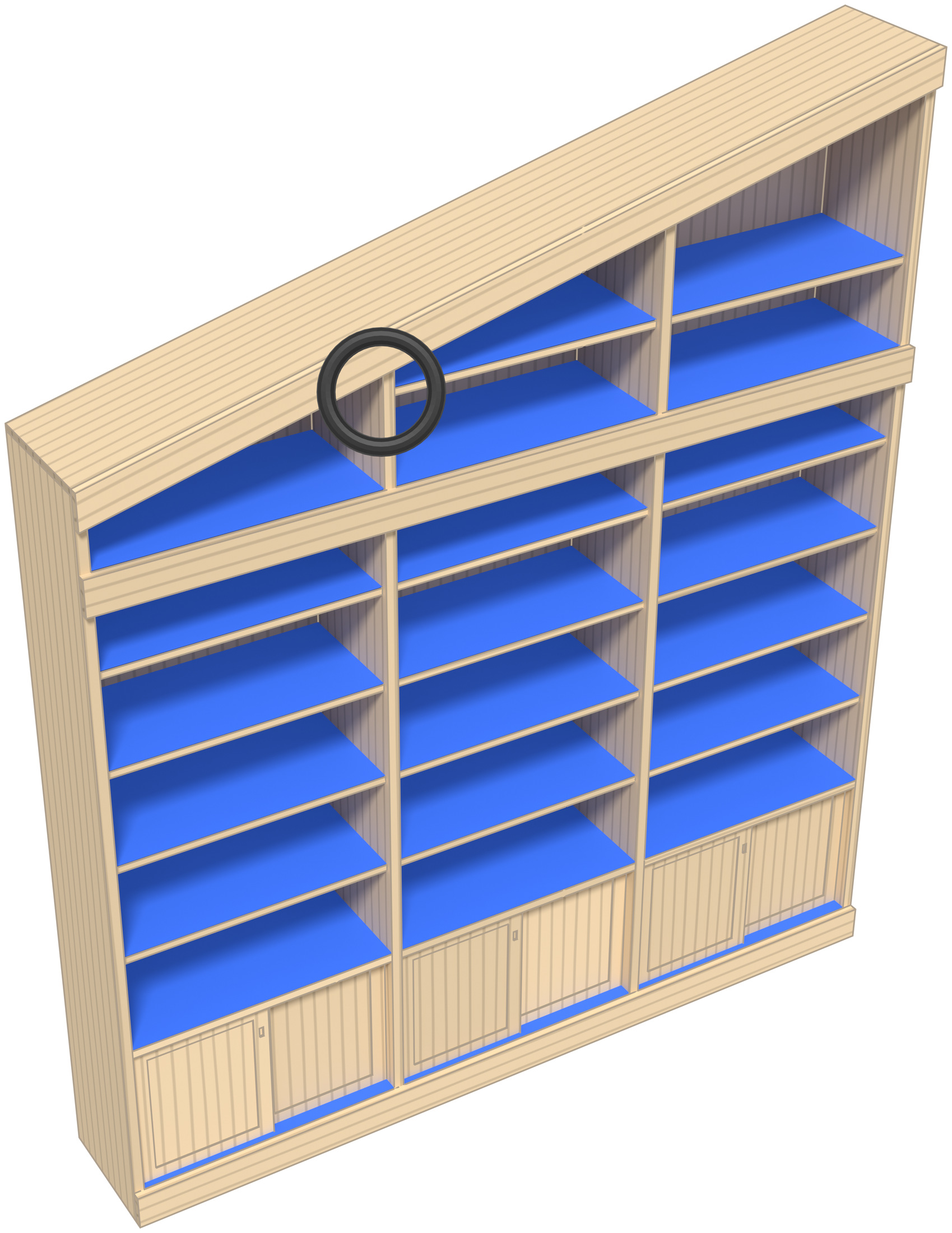}} & \begin{tabular}[b]{@{}c@{}}\includegraphics[width=0.35in]{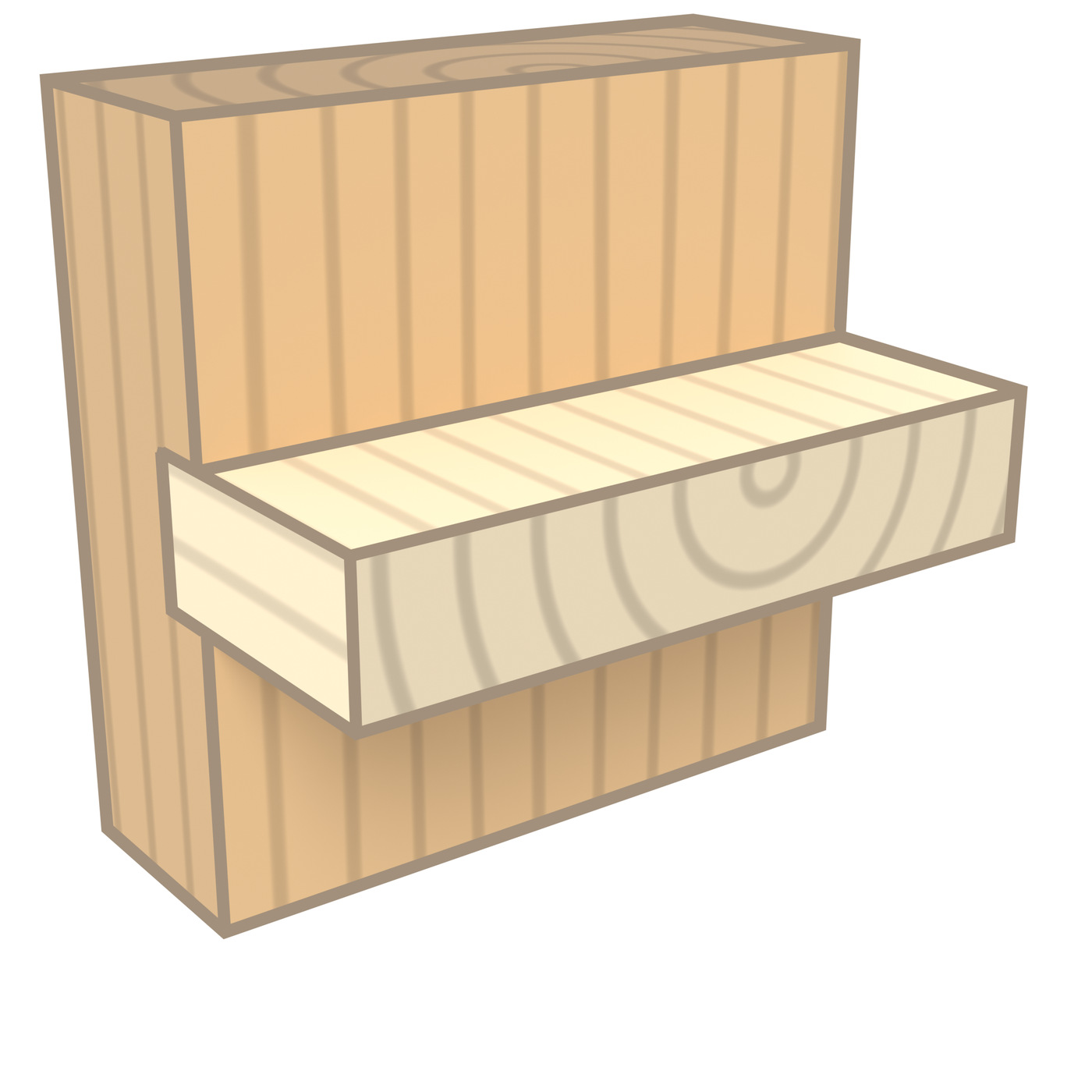}\\[0.02in]\includegraphics[width=0.35in]{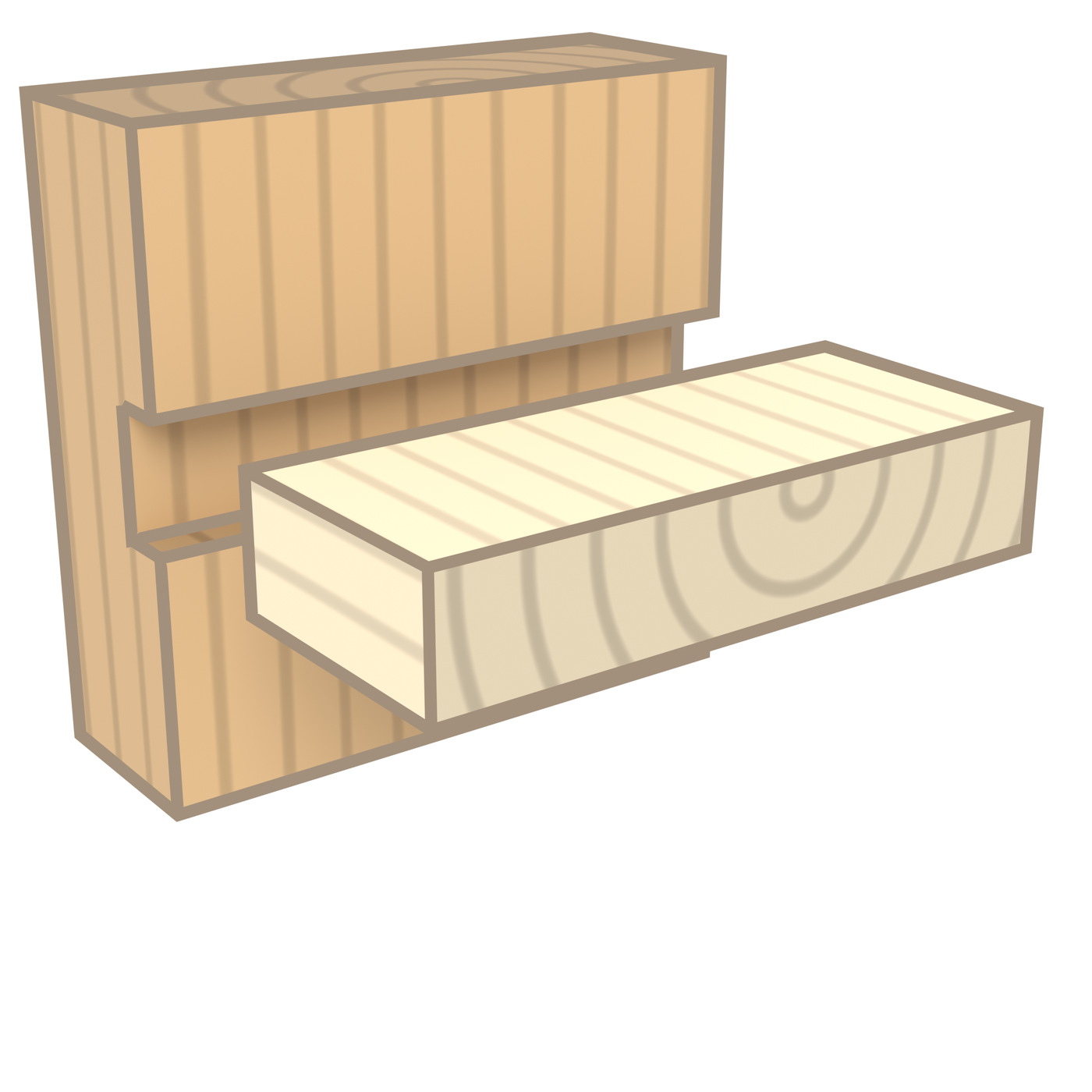}\\[0.02in]\includegraphics[width=0.35in]{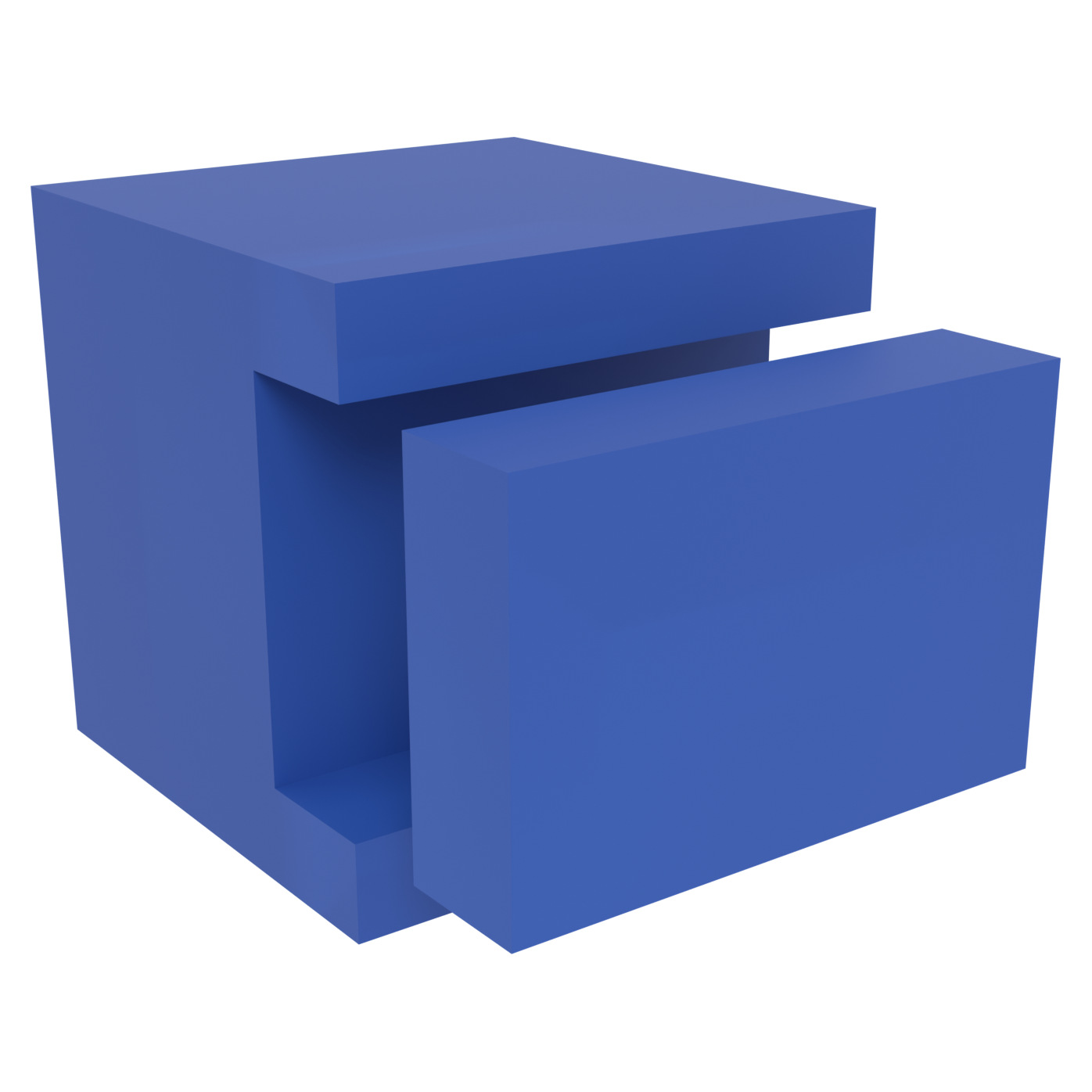}\end{tabular}\\\multicolumn{2}{@{}c@{}}{\tiny \textcolor{passgreen}{\textbf{PASS}}\,$\cdot$\,glue \textcolor{passgreen}{0.57/1}\,$\cdot$\,15/15}\end{tabular} \\[1pt]
    \hline\noalign{\vskip 2pt}
    \begin{tabular}{@{}c@{}}\tiny\textbf{Tilted frames}\\\tiny M01: 55\,kg on every bay\\[2pt]\includegraphics[width=0.6in]{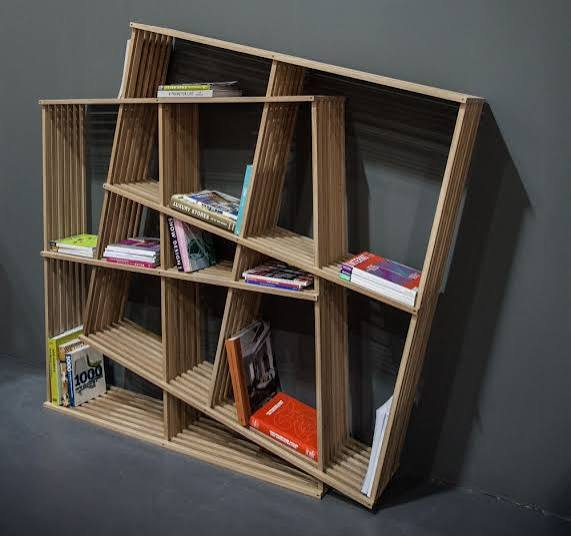}\end{tabular} &
    \begin{tabular}{@{}c@{\hspace{1pt}}c@{}}\raisebox{0.173in}{\includegraphics[height=0.744in]{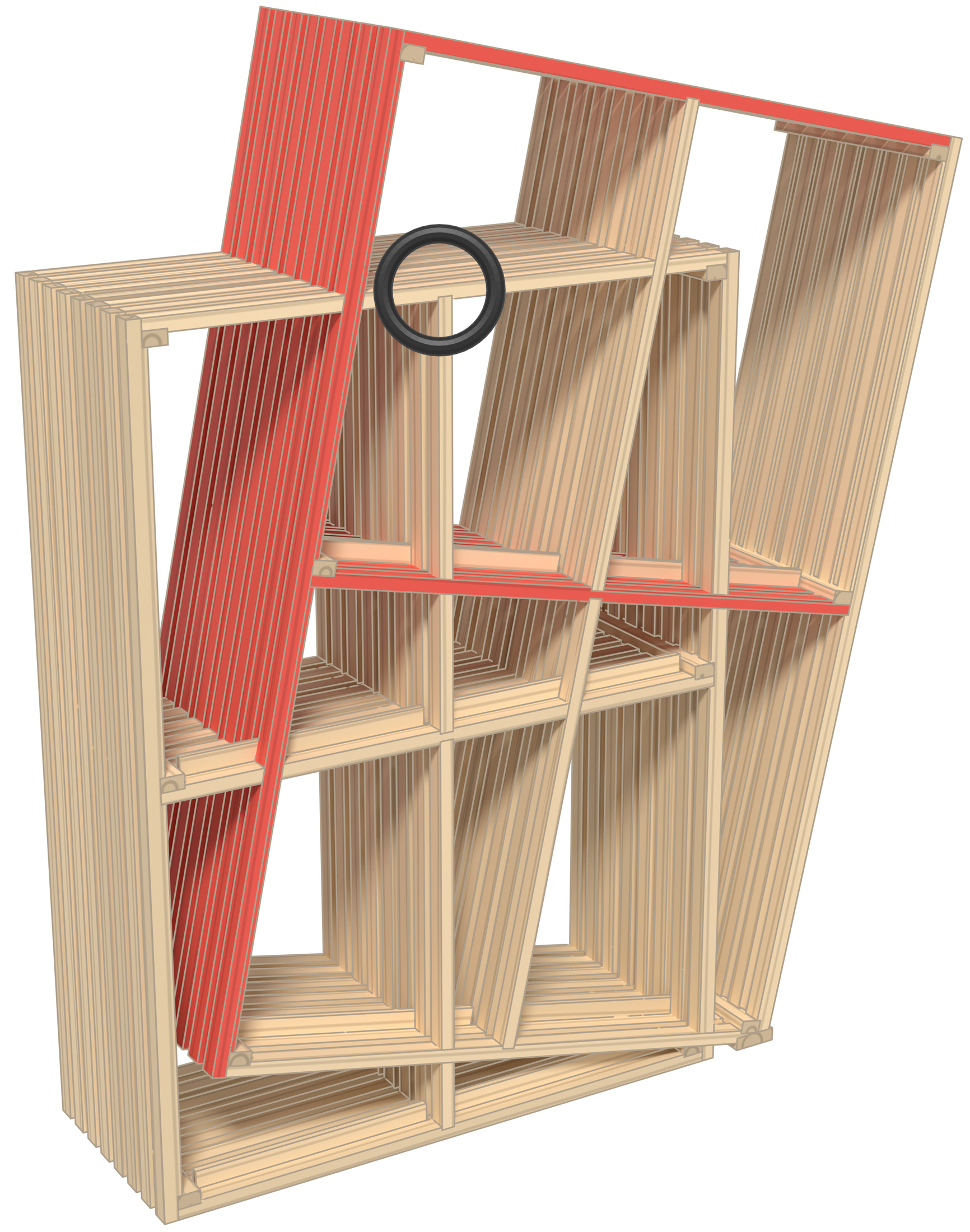}} & \begin{tabular}[b]{@{}c@{}}\includegraphics[width=0.35in]{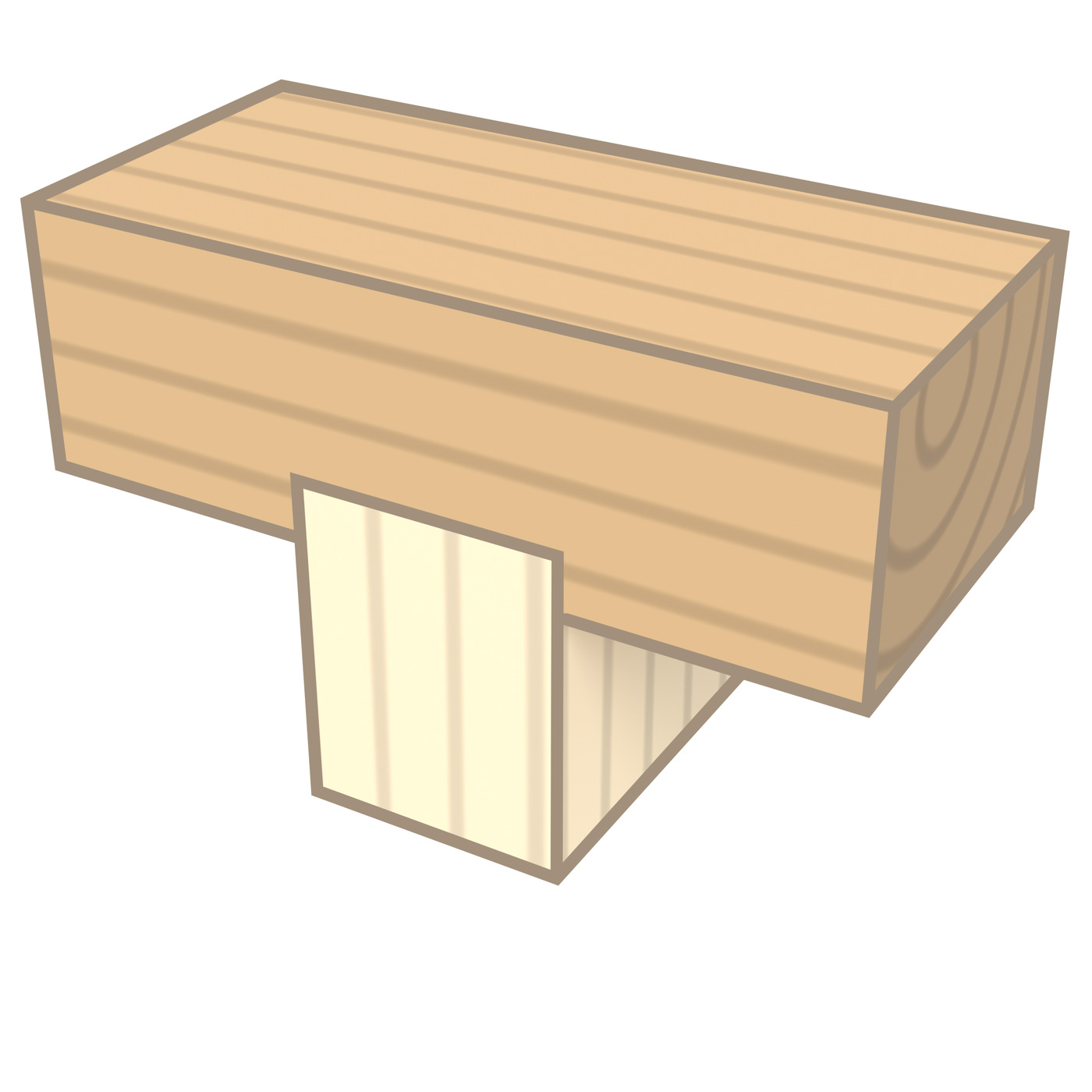}\\[0.02in]\includegraphics[width=0.35in]{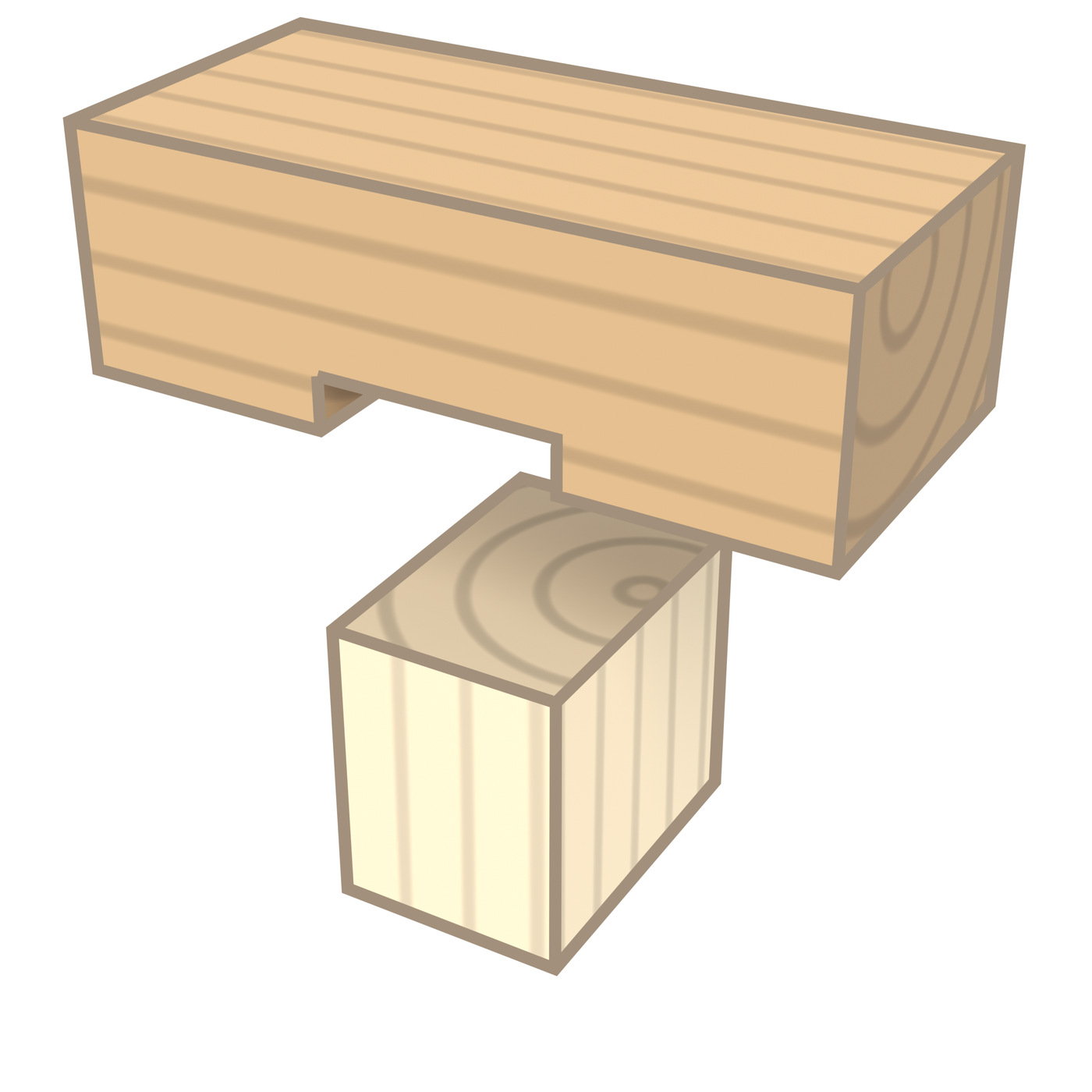}\\[0.02in]\parbox[b][0.35in][c]{0.35in}{\centering\tiny\textit{not solved:}\\\textit{no stress}\\\textit{field}}\end{tabular}\\\multicolumn{2}{@{}c@{}}{\tiny \textcolor{failred}{\textbf{N/E}}\,$\cdot$\,invalid geometry\,$\cdot$\,0/15}\end{tabular} &
    \begin{tabular}{@{}c@{\hspace{1pt}}c@{}}\raisebox{0.173in}{\includegraphics[height=0.744in]{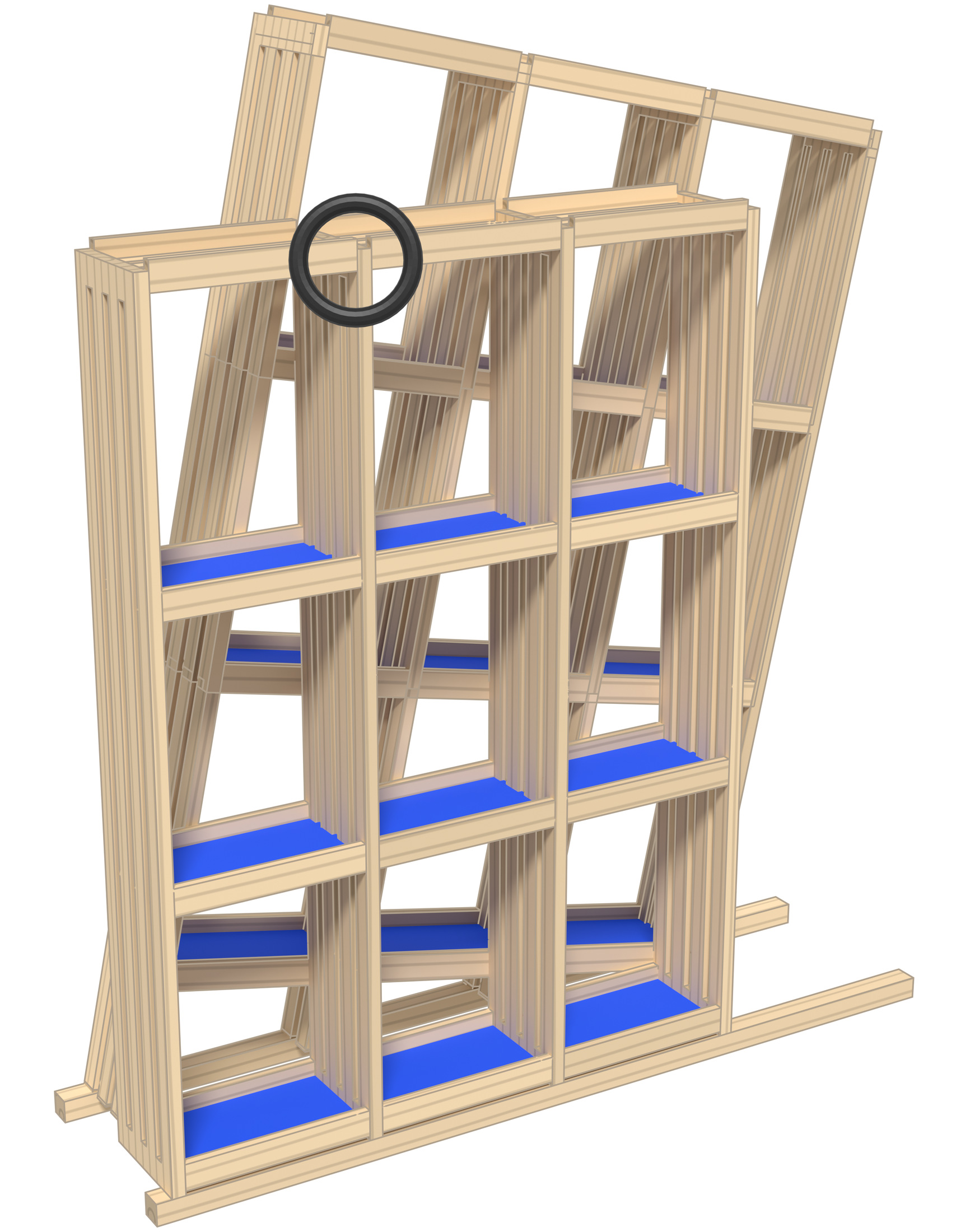}} & \begin{tabular}[b]{@{}c@{}}\includegraphics[width=0.35in]{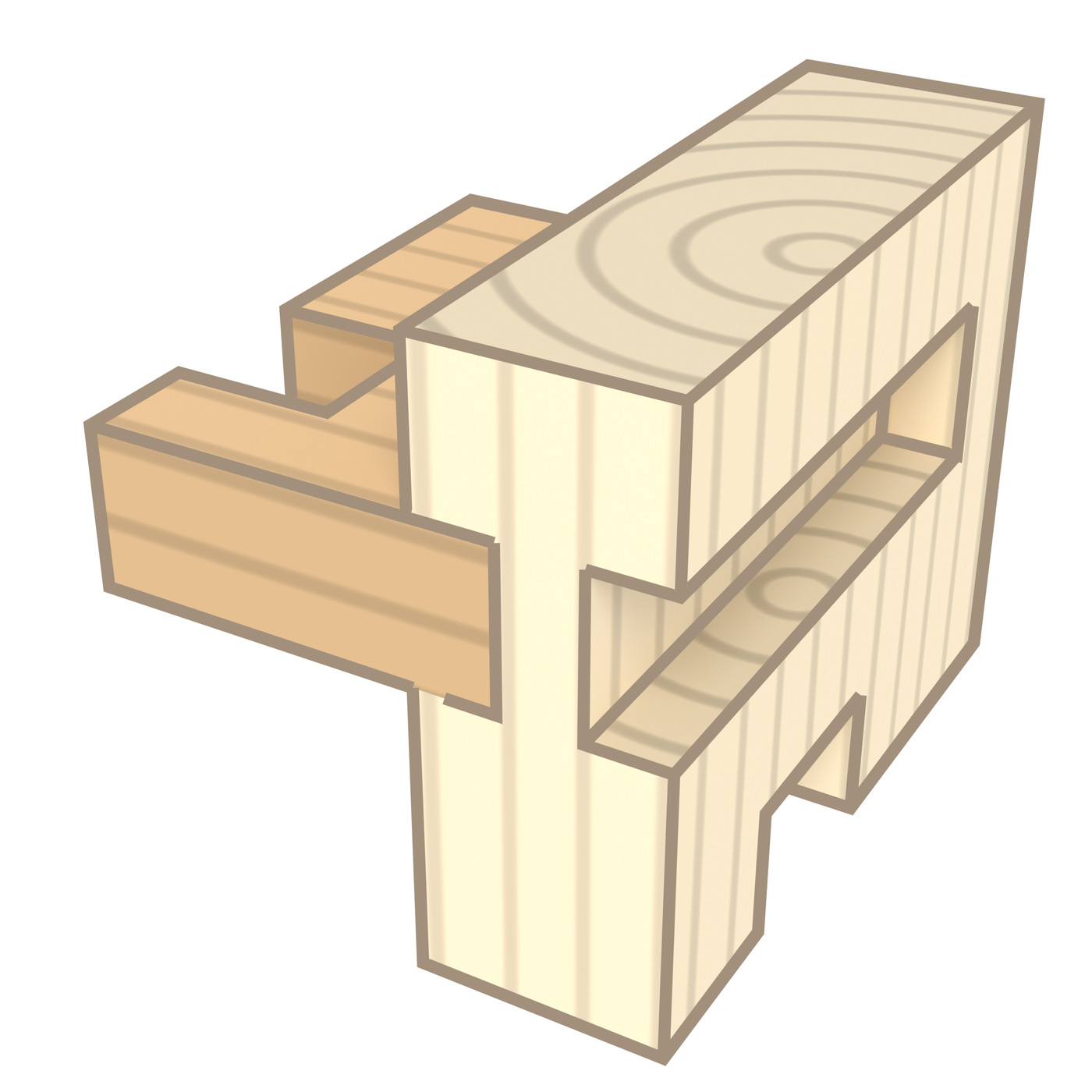}\\[0.02in]\includegraphics[width=0.35in]{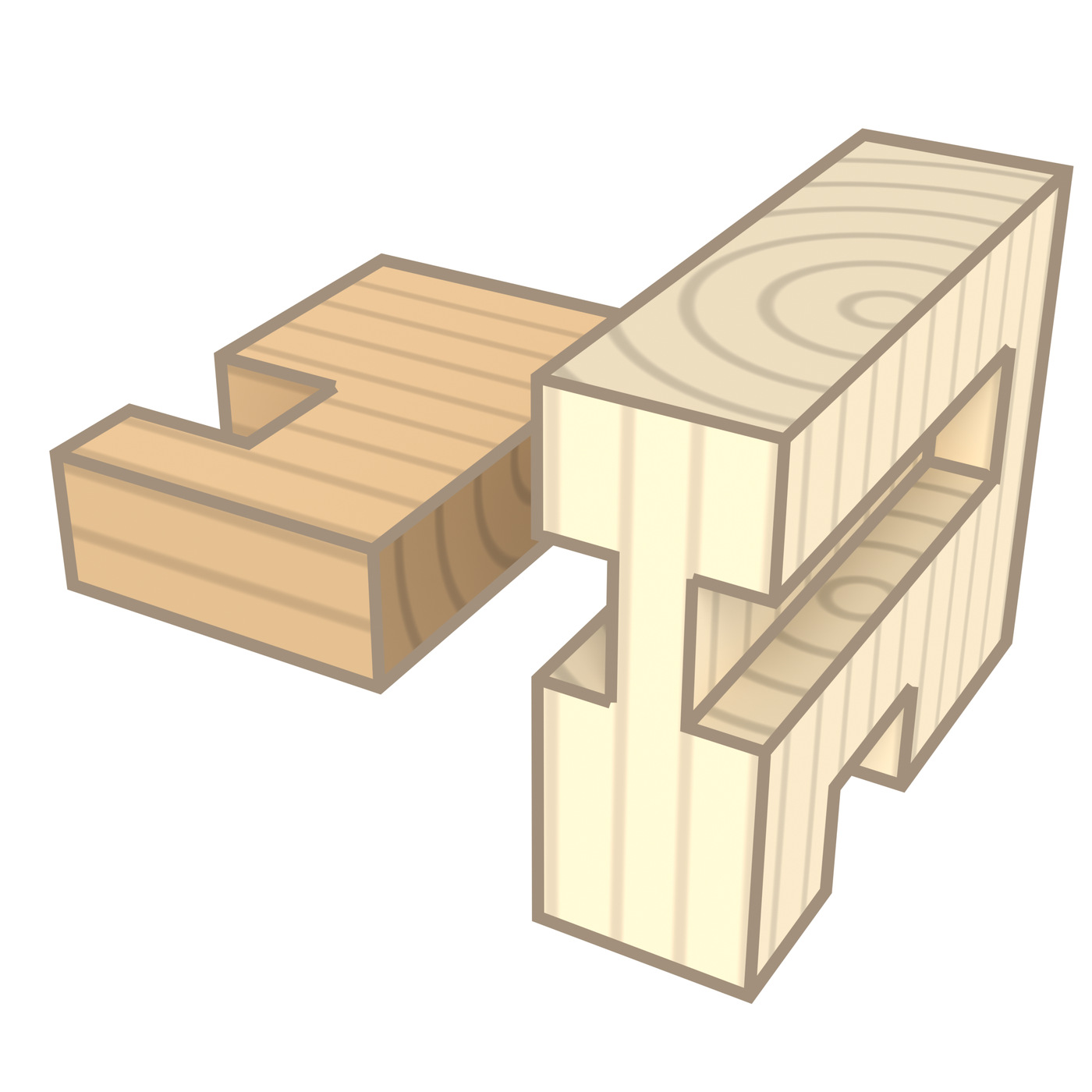}\\[0.02in]\parbox[b][0.35in][c]{0.35in}{\centering\tiny\textit{not solved:}\\\textit{no stress}\\\textit{field}}\end{tabular}\\\multicolumn{2}{@{}c@{}}{\tiny \textcolor{failred}{\textbf{N/E}}\,$\cdot$\,converted parts do not mesh\,$\cdot$\,0/15}\end{tabular} &
    \begin{tabular}{@{}c@{\hspace{1pt}}c@{}}\raisebox{0.173in}{\includegraphics[height=0.744in]{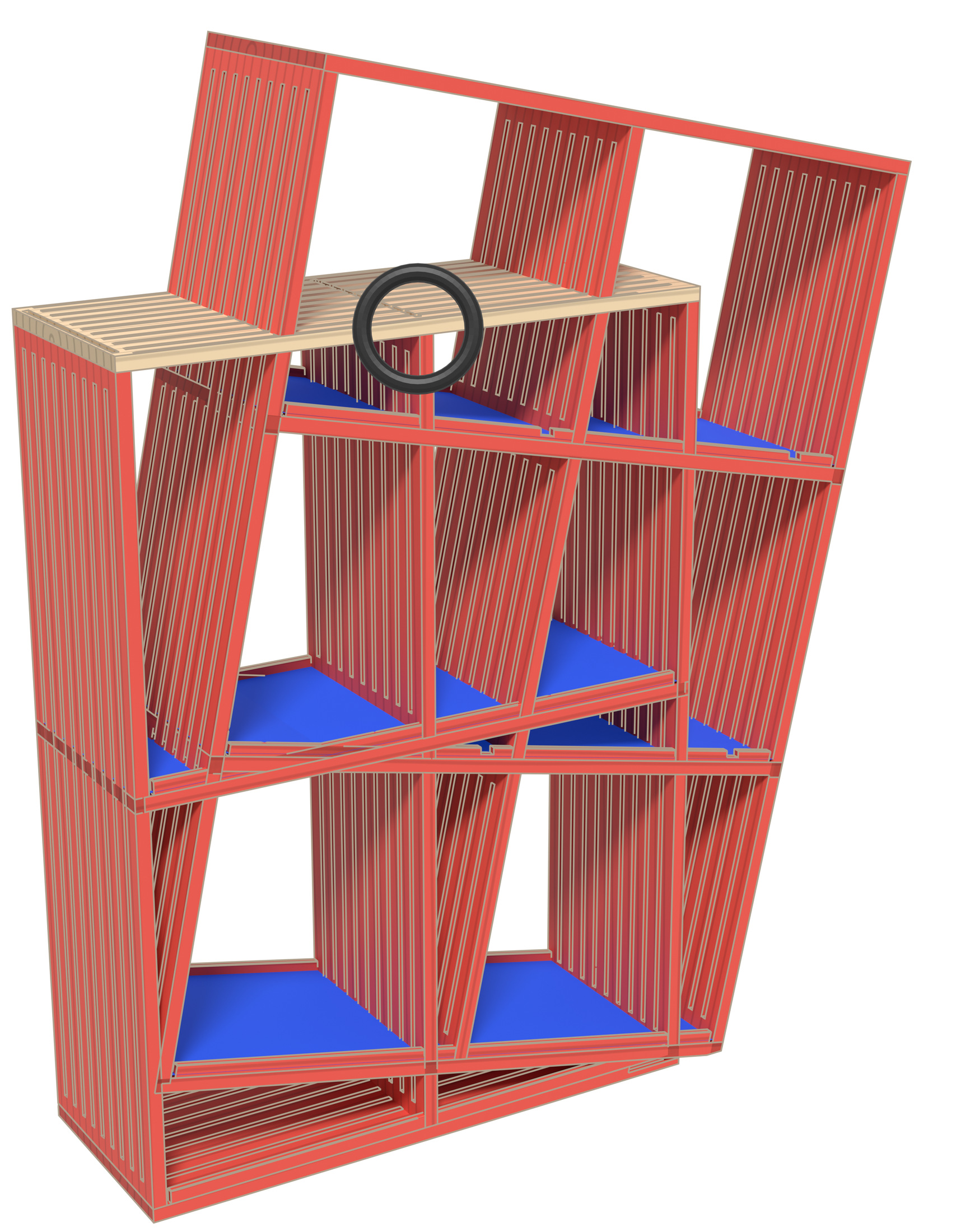}} & \begin{tabular}[b]{@{}c@{}}\includegraphics[width=0.35in]{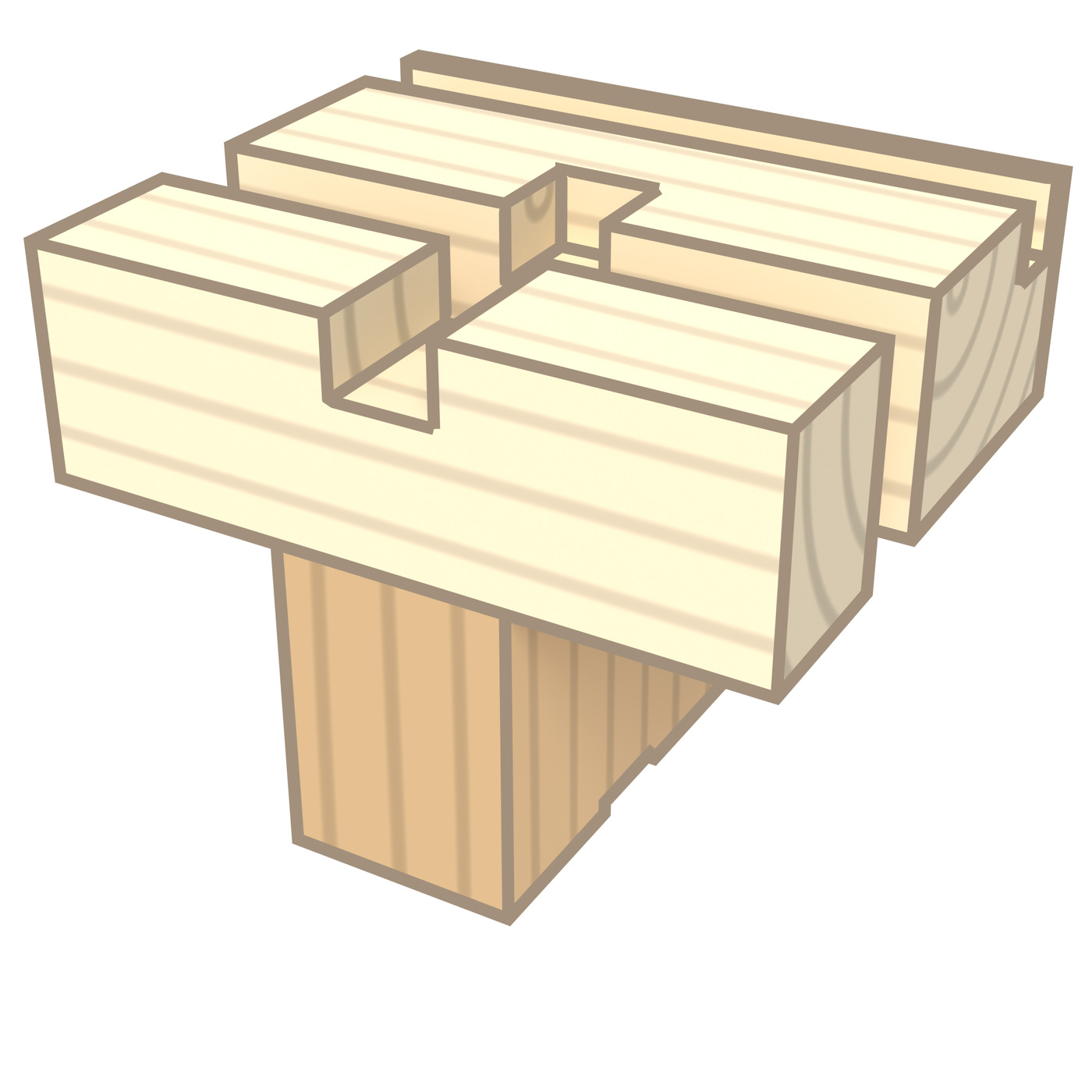}\\[0.02in]\includegraphics[width=0.35in]{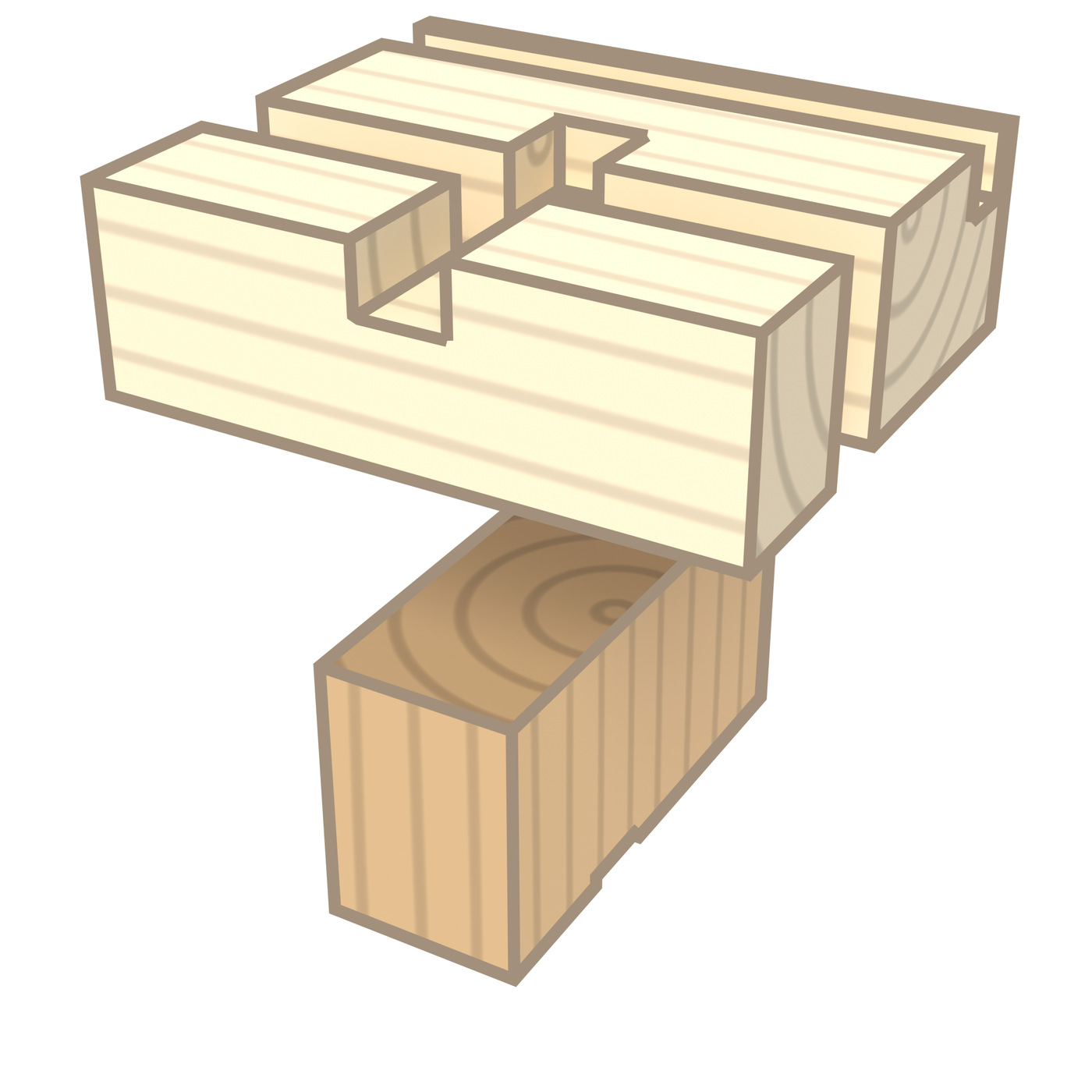}\\[0.02in]\parbox[b][0.35in][c]{0.35in}{\centering\tiny\textit{not solved:}\\\textit{no stress}\\\textit{field}}\end{tabular}\\\multicolumn{2}{@{}c@{}}{\tiny \textcolor{failred}{\textbf{N/E}}\,$\cdot$\,invalid geometry\,$\cdot$\,0/15}\end{tabular} &
    \begin{tabular}{@{}c@{\hspace{1pt}}c@{}}\raisebox{0.173in}{\includegraphics[height=0.744in]{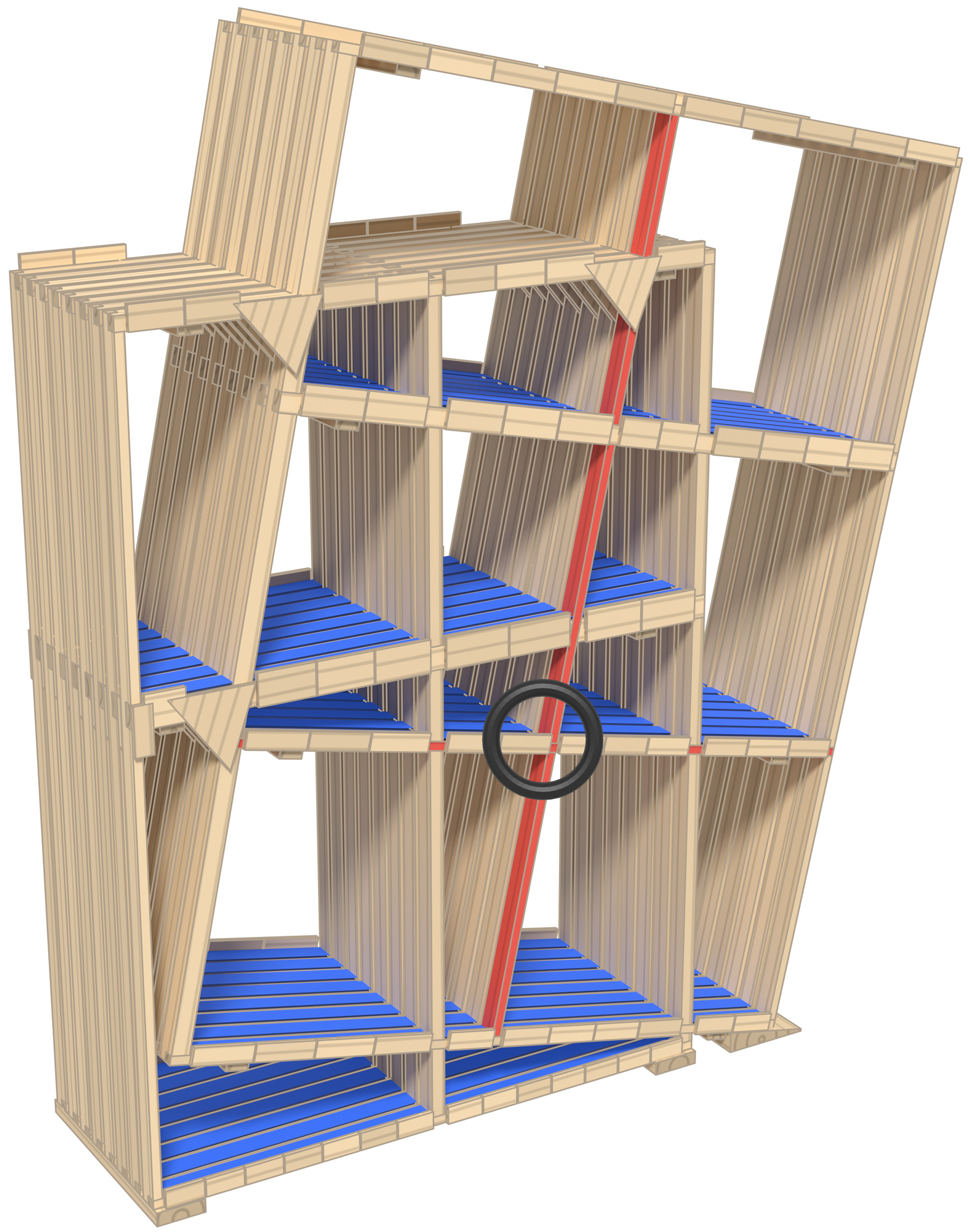}} & \begin{tabular}[b]{@{}c@{}}\includegraphics[width=0.35in]{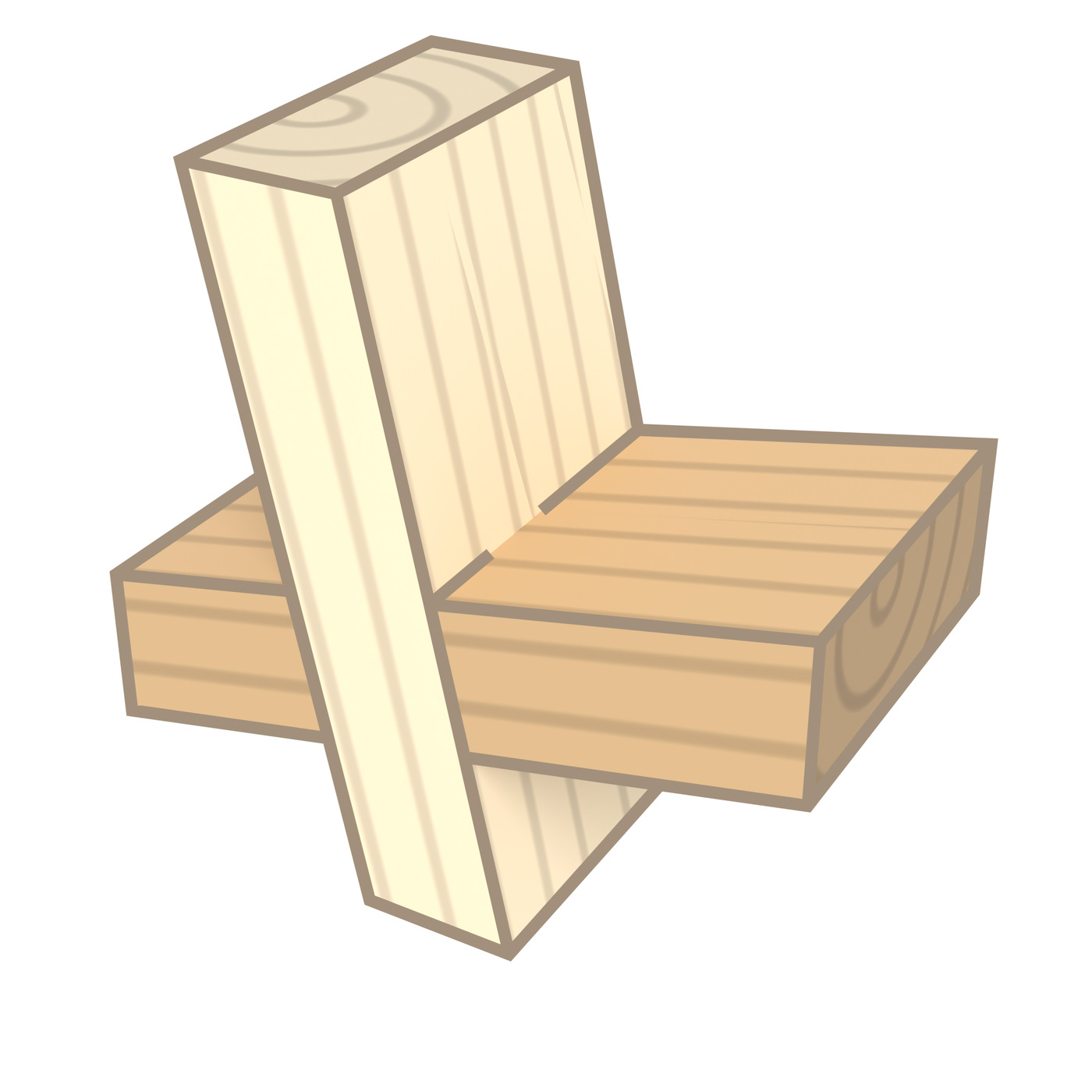}\\[0.02in]\includegraphics[width=0.35in]{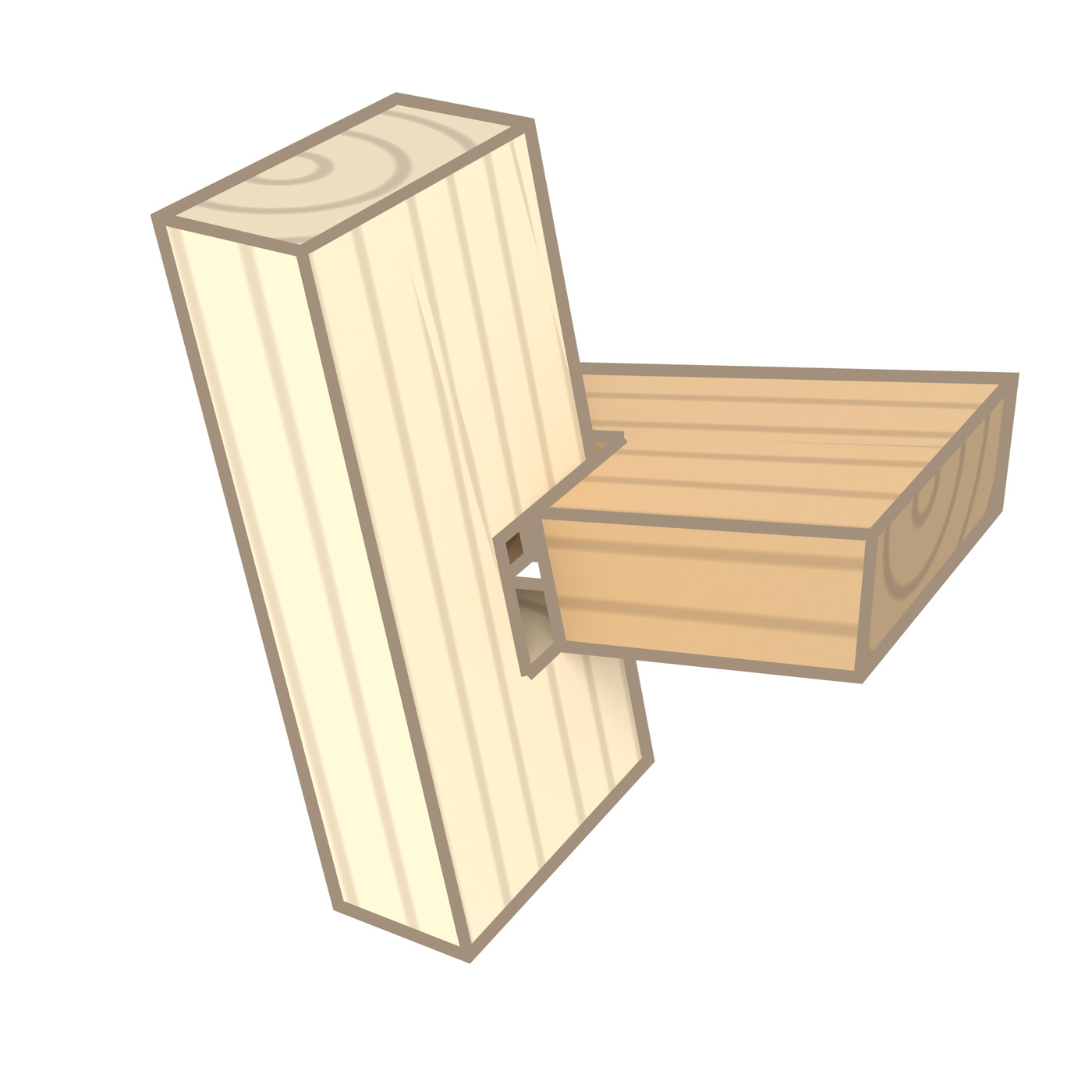}\\[0.02in]\includegraphics[width=0.35in]{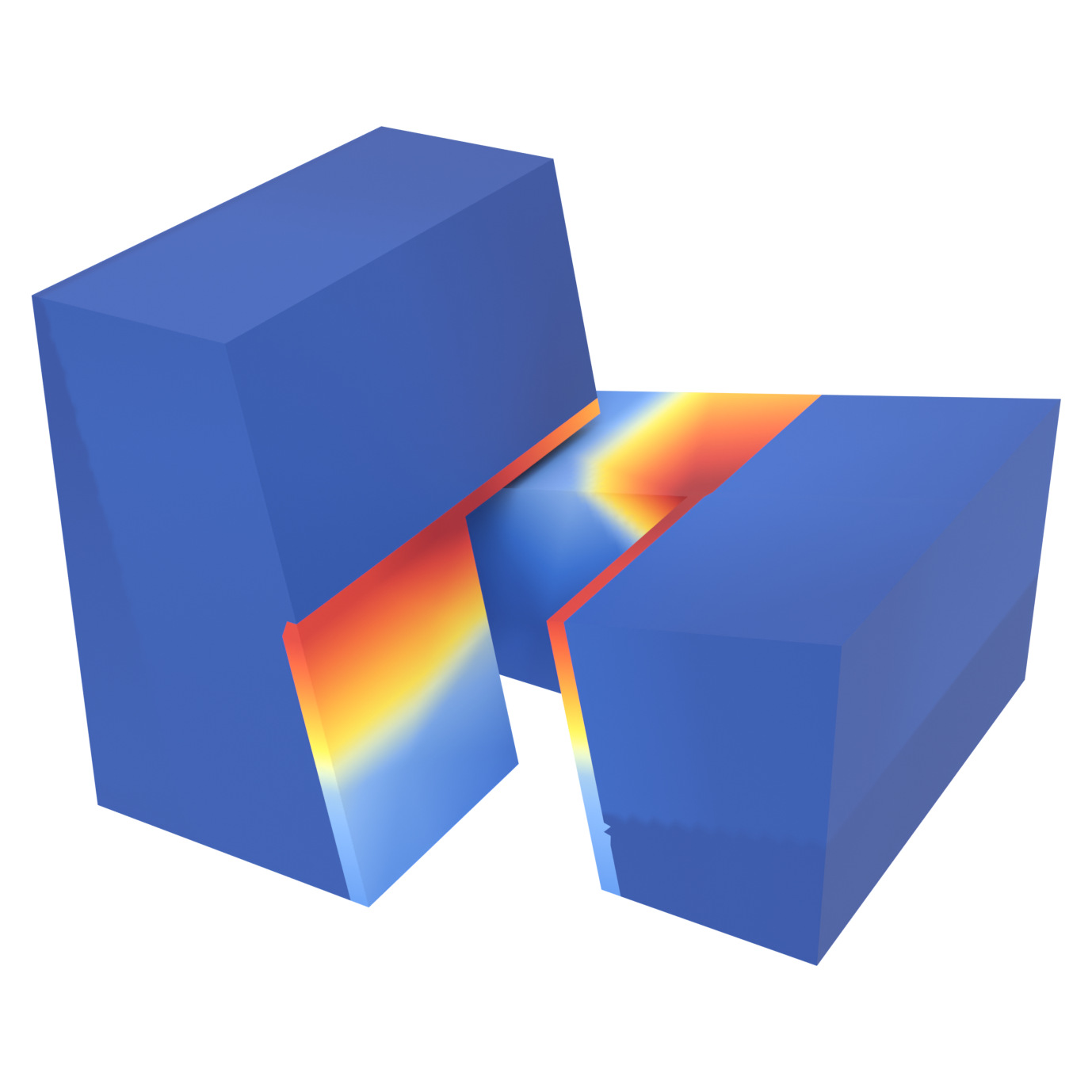}\end{tabular}\\\multicolumn{2}{@{}c@{}}{\tiny \textcolor{failred}{\textbf{FAIL}}\,$\cdot$\,glue \textcolor{failred}{1.04/1}\,$\cdot$\,6/15}\end{tabular} &
    \begin{tabular}{@{}c@{\hspace{1pt}}c@{}}\raisebox{0.173in}{\includegraphics[height=0.744in]{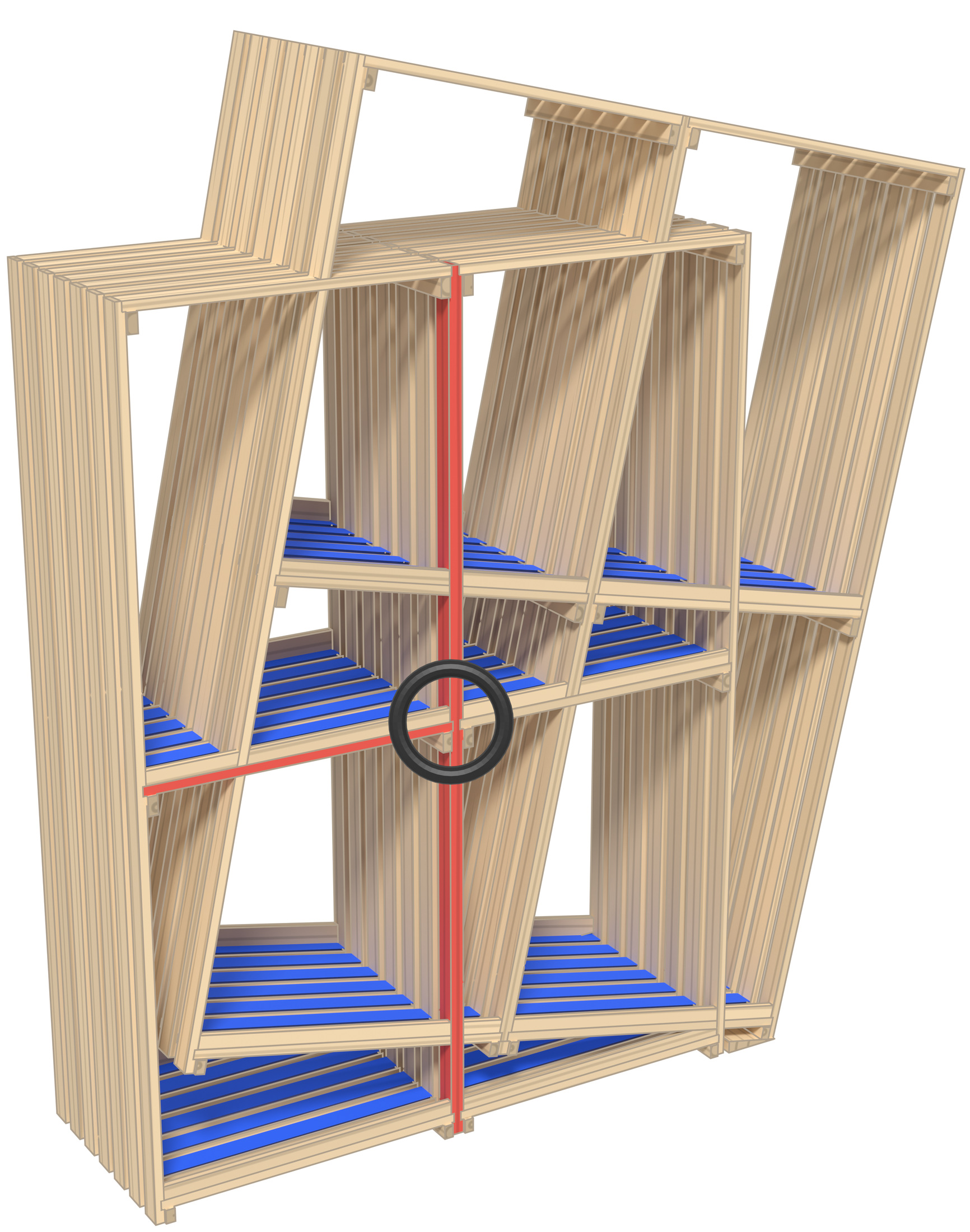}} & \begin{tabular}[b]{@{}c@{}}\includegraphics[width=0.35in]{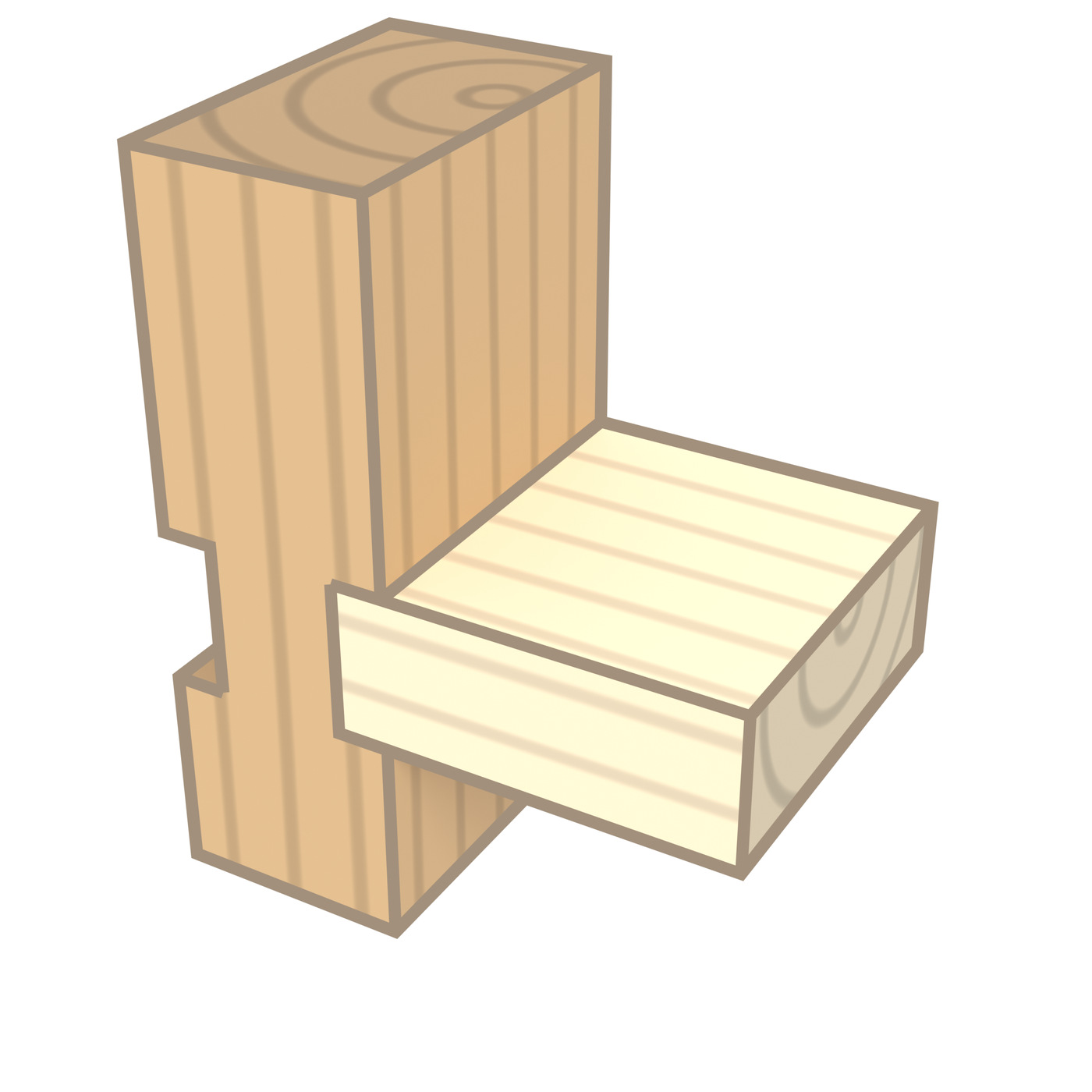}\\[0.02in]\includegraphics[width=0.35in]{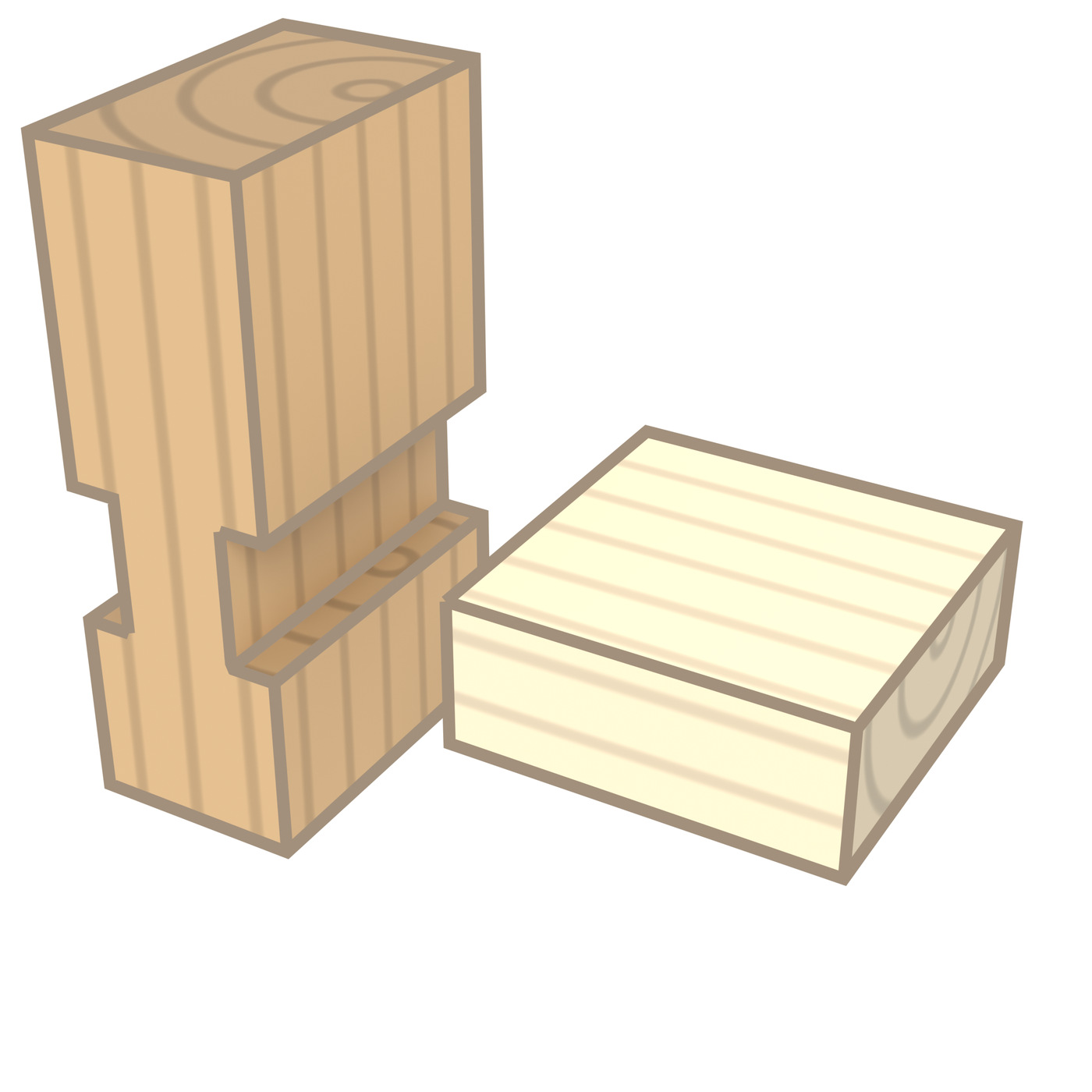}\\[0.02in]\includegraphics[width=0.35in]{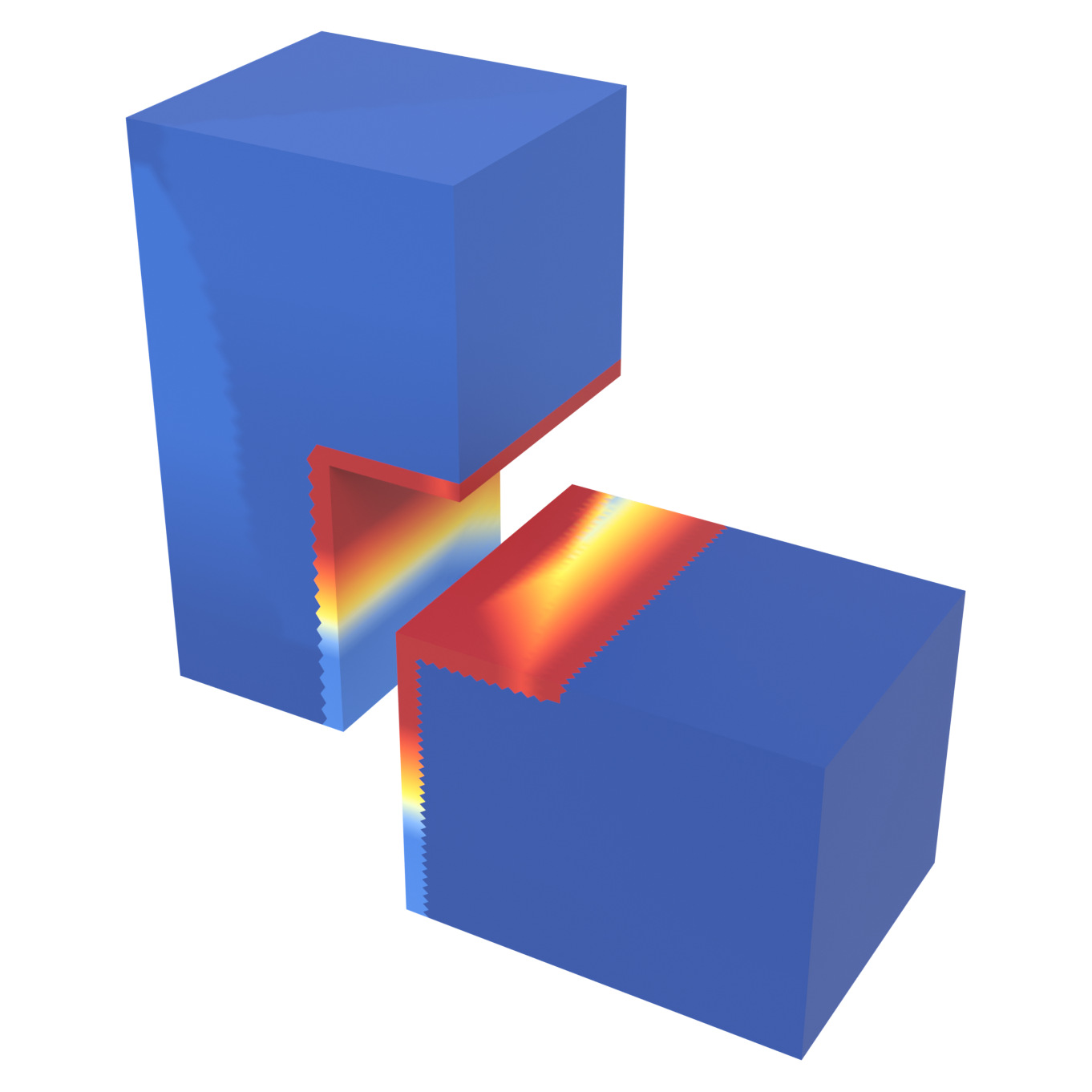}\end{tabular}\\\multicolumn{2}{@{}c@{}}{\tiny \textcolor{failred}{\textbf{FAIL}}\,$\cdot$\,glue \textcolor{failred}{1.69/1}\,$\cdot$\,5/15}\end{tabular} &
    \begin{tabular}{@{}c@{\hspace{1pt}}c@{}}\raisebox{0.173in}{\includegraphics[height=0.744in]{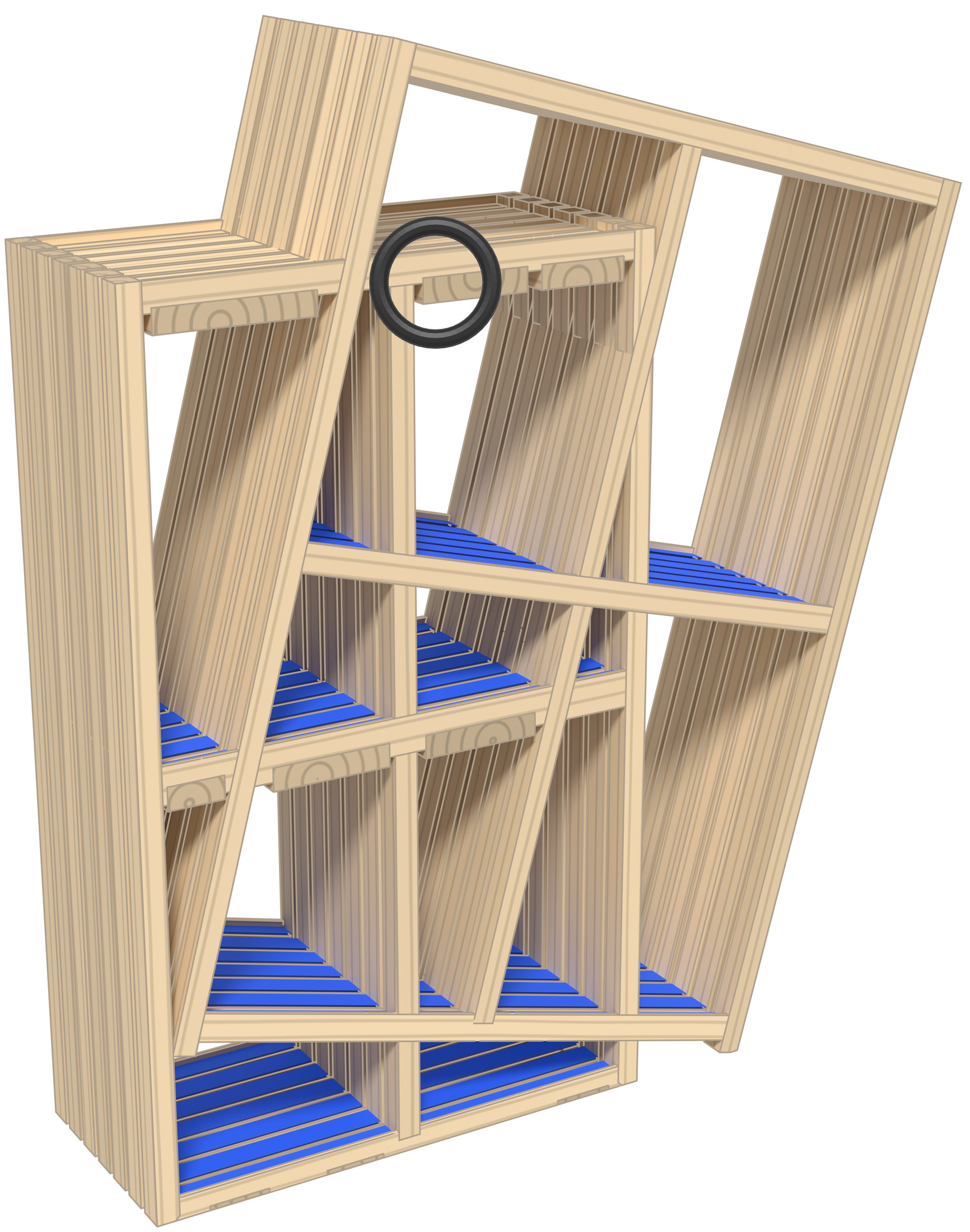}} & \begin{tabular}[b]{@{}c@{}}\includegraphics[width=0.35in]{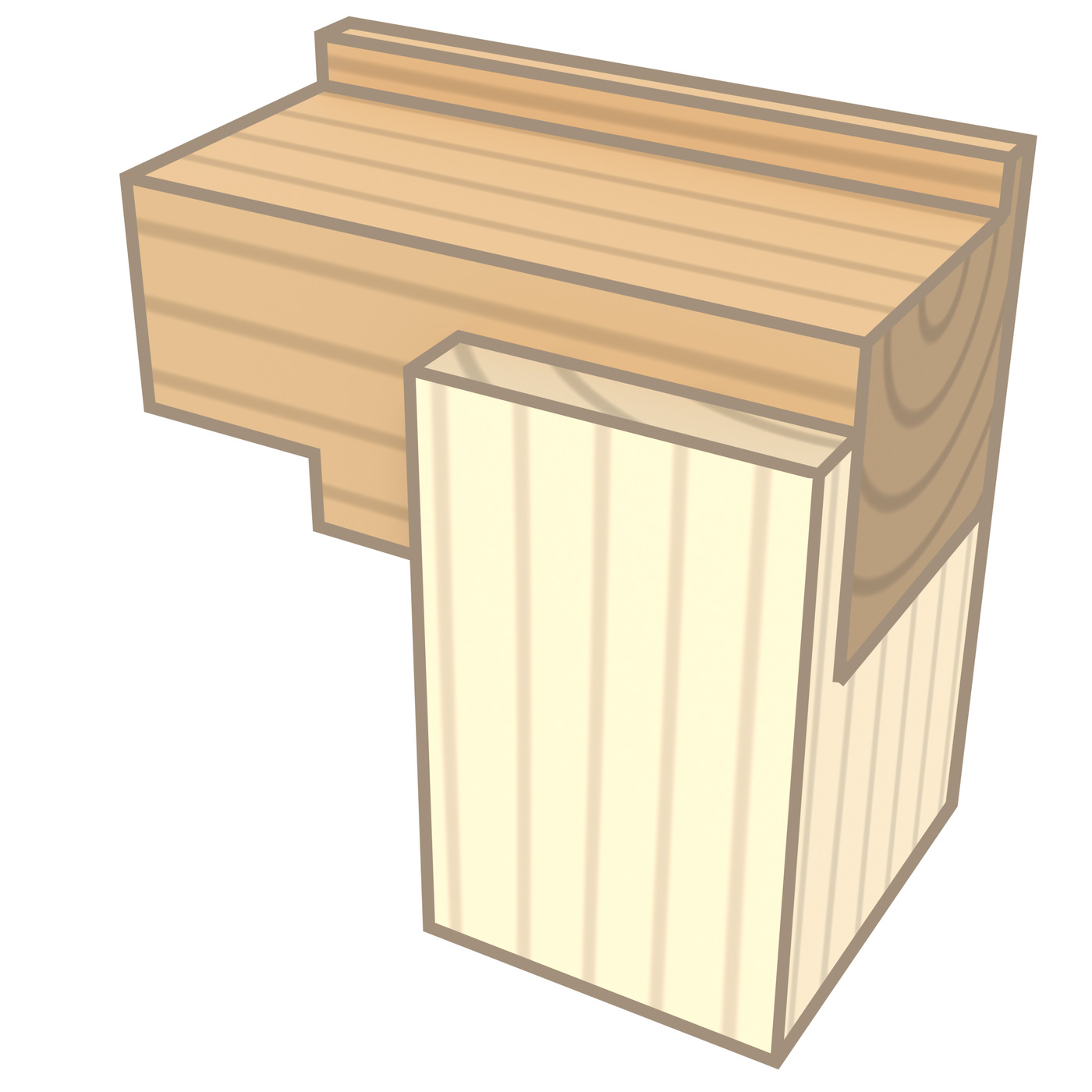}\\[0.02in]\includegraphics[width=0.35in]{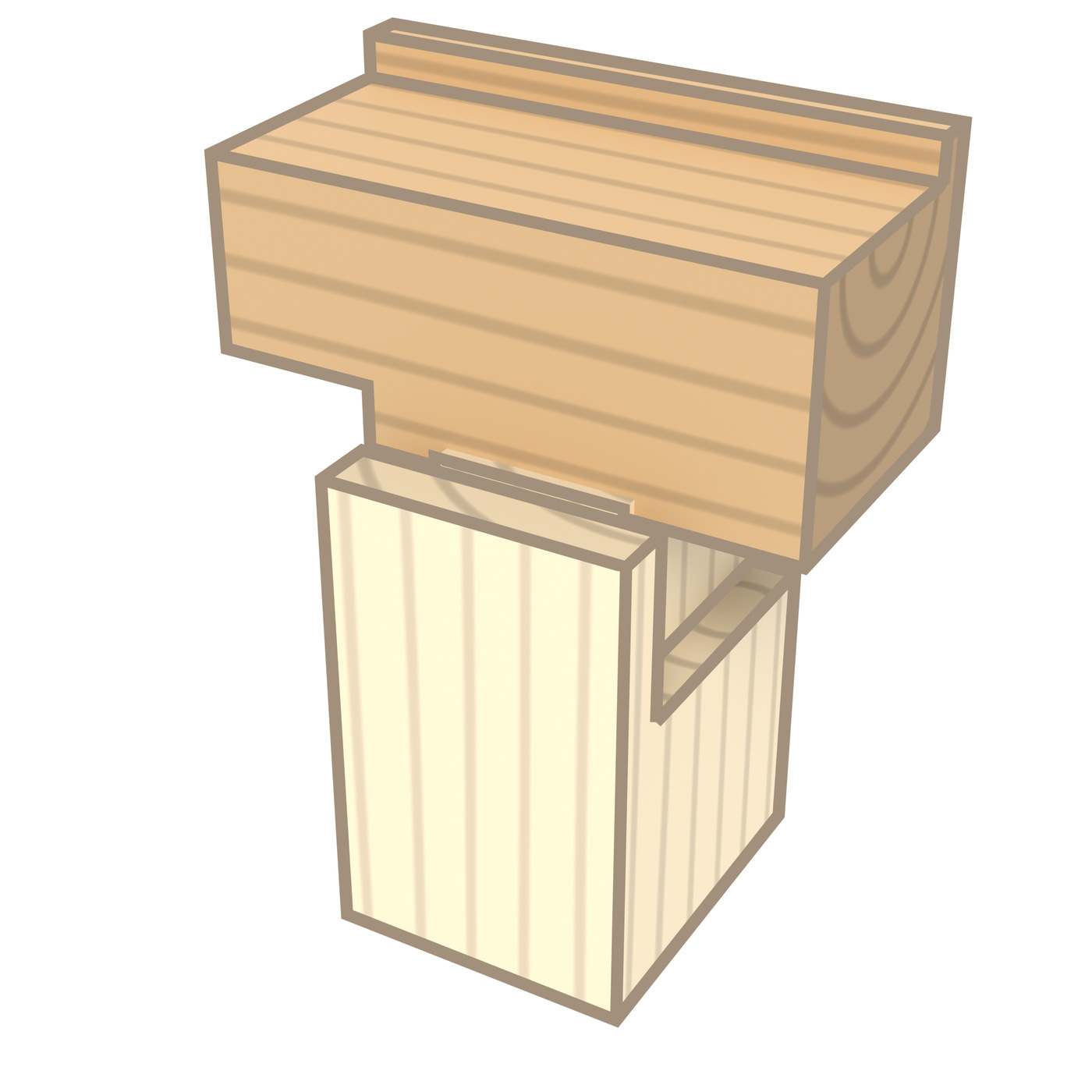}\\[0.02in]\includegraphics[width=0.35in]{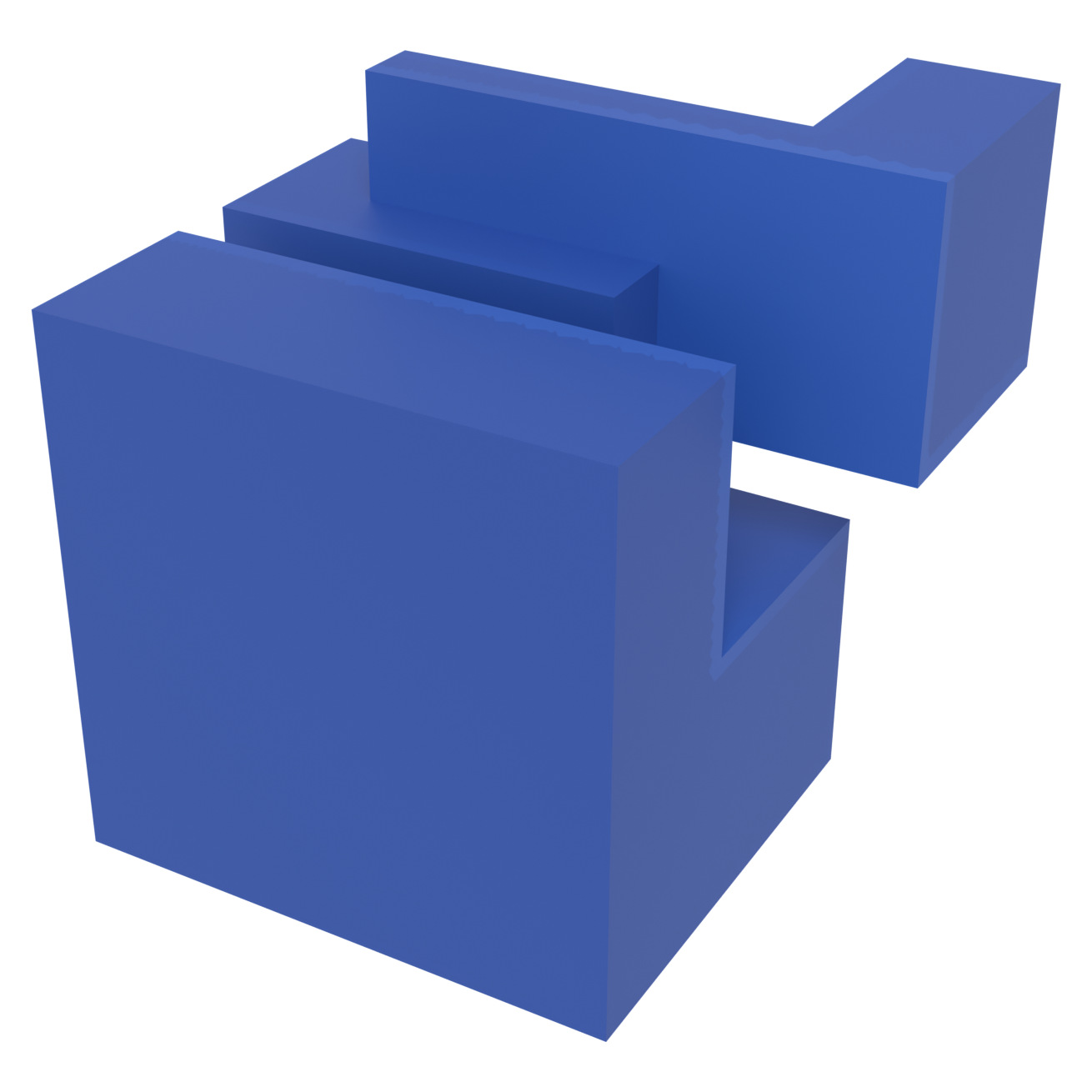}\end{tabular}\\\multicolumn{2}{@{}c@{}}{\tiny \textcolor{passgreen}{\textbf{PASS}}\,$\cdot$\,glue \textcolor{passgreen}{0.32/1}\,$\cdot$\,13/15}\end{tabular} \\[1pt]
    \hline\noalign{\vskip 2pt}
    \begin{tabular}{@{}c@{}}\tiny\textbf{Bookcase with boxes}\\\tiny M01: 55\,kg everywhere\\[2pt]\includegraphics[width=0.6in]{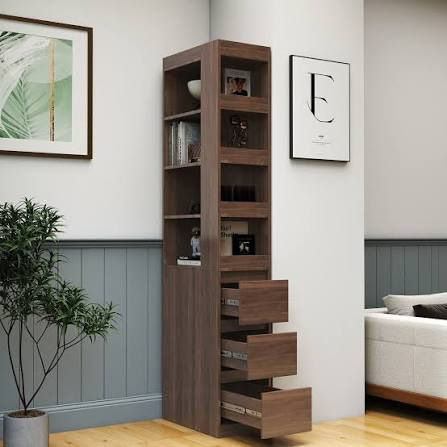}\end{tabular} &
    \begin{tabular}{@{}c@{\hspace{1pt}}c@{}}\raisebox{0.000in}{\includegraphics[height=1.09in]{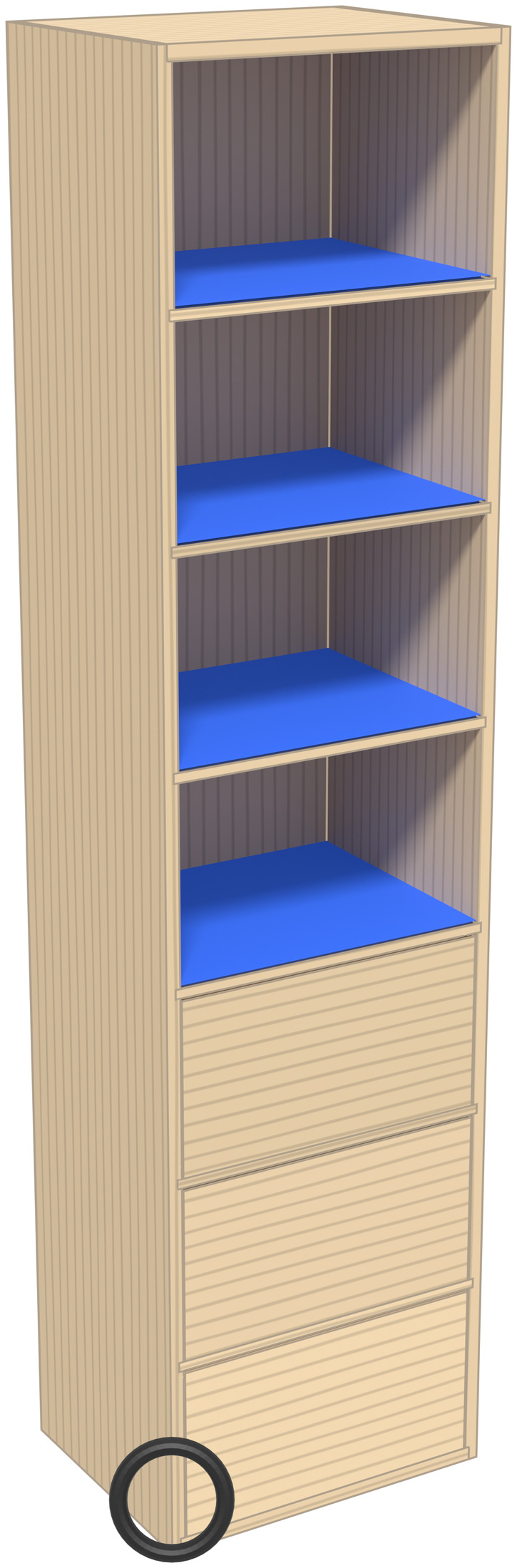}} & \begin{tabular}[b]{@{}c@{}}\includegraphics[width=0.35in]{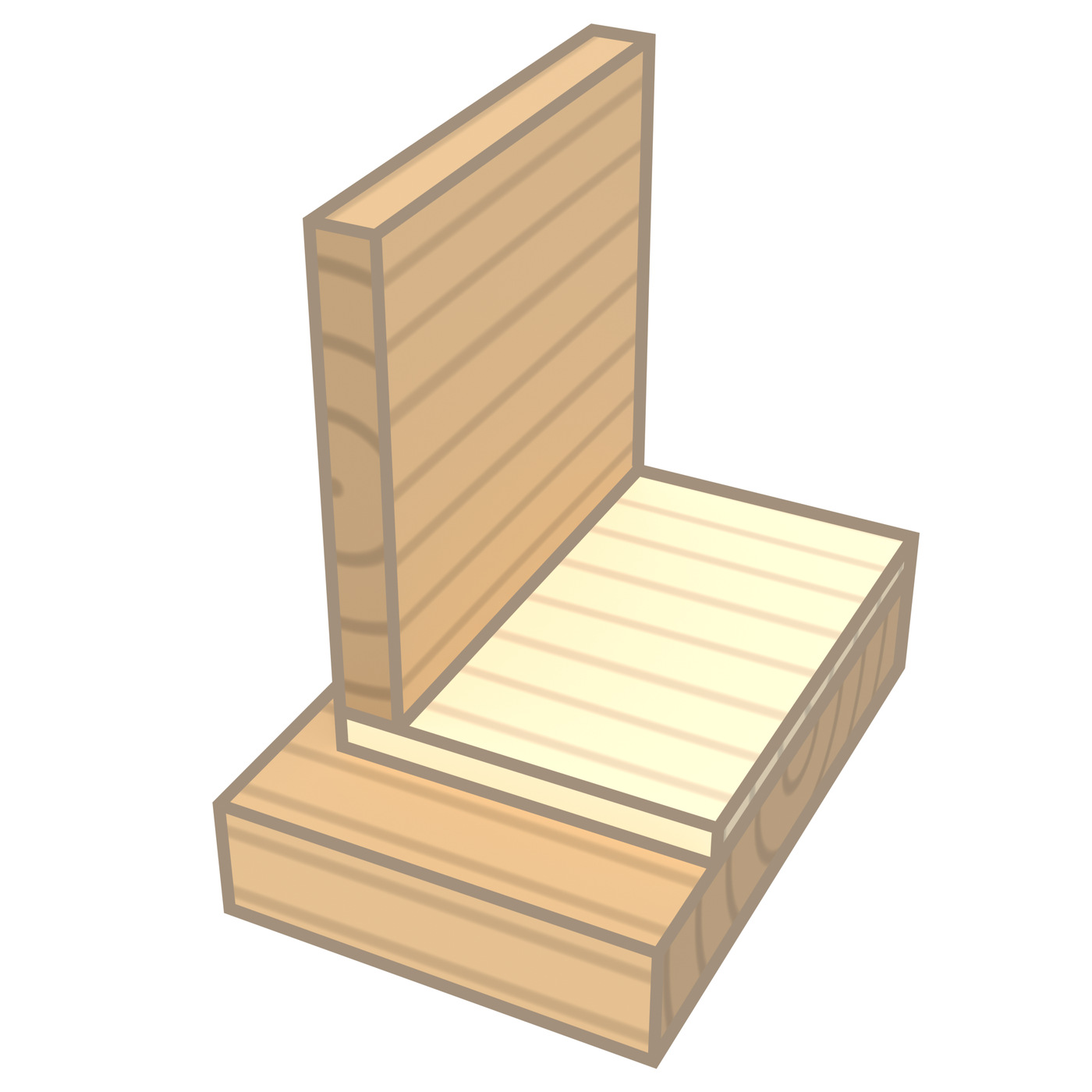}\\[0.02in]\includegraphics[width=0.35in]{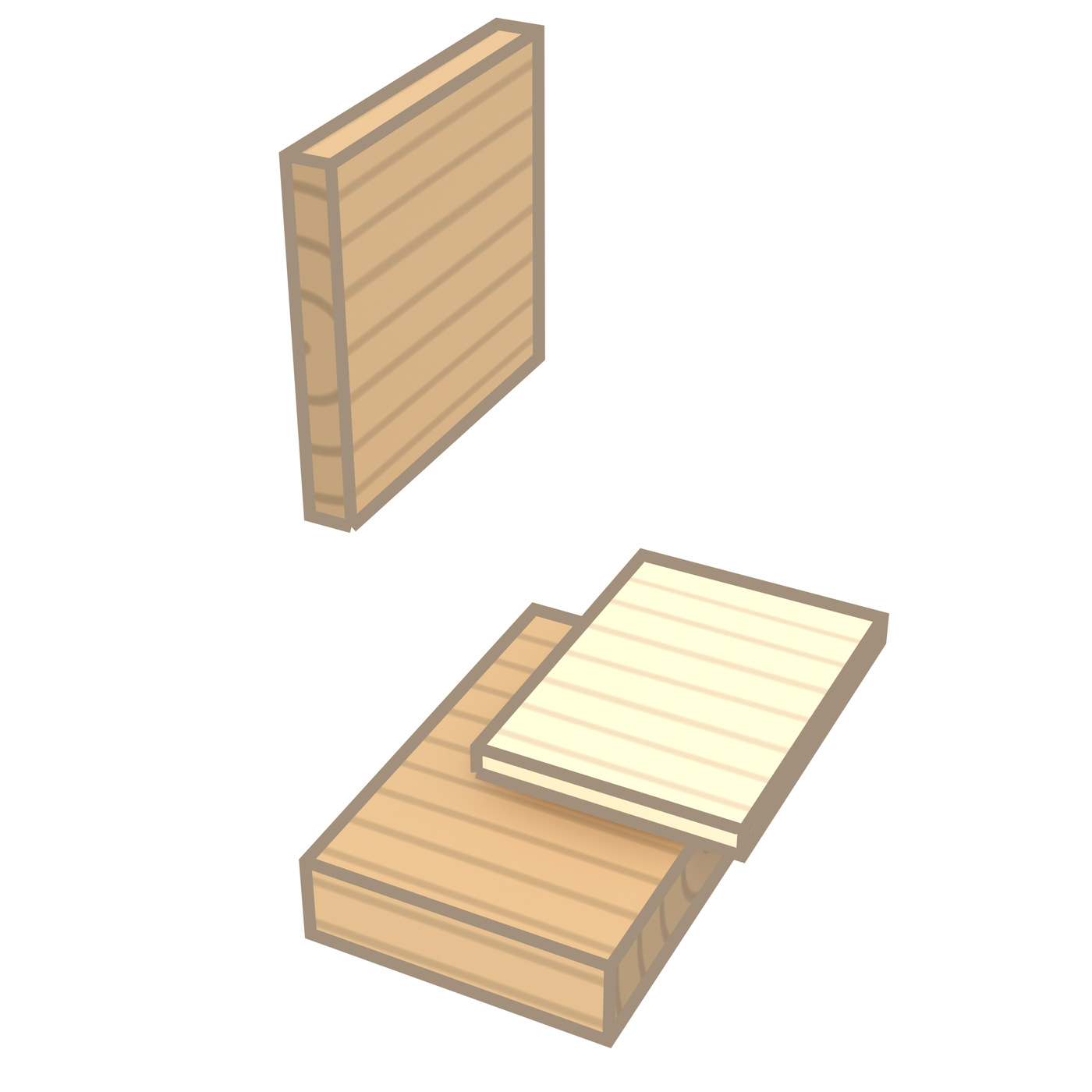}\\[0.02in]\includegraphics[width=0.35in]{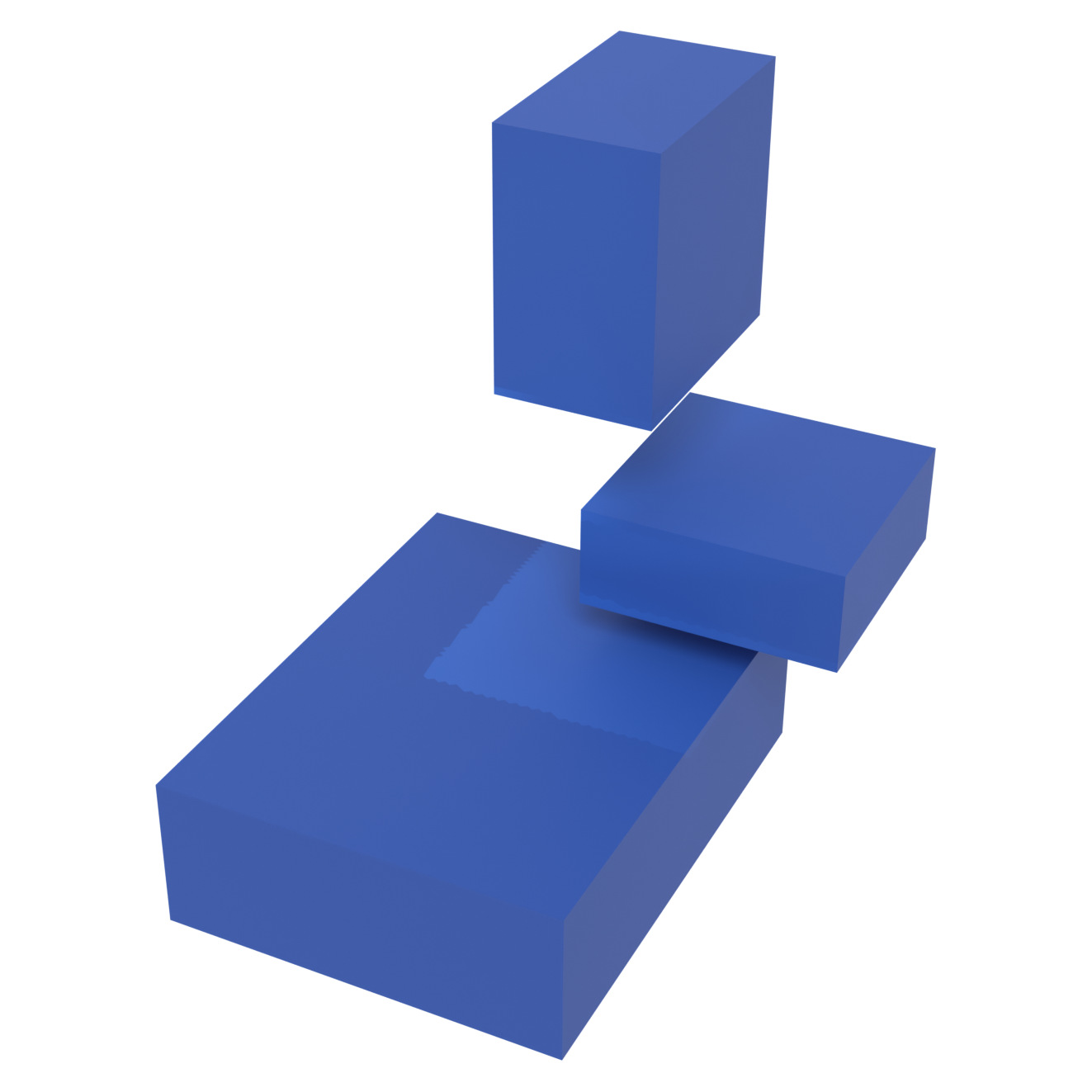}\end{tabular}\\\multicolumn{2}{@{}c@{}}{\tiny \textcolor{passgreen}{\textbf{PASS}}\,$\cdot$\,glue \textcolor{passgreen}{0.92/1}\,$\cdot$\,10/15}\end{tabular} &
    \begin{tabular}{@{}c@{\hspace{1pt}}c@{}}\raisebox{0.000in}{\includegraphics[height=1.09in]{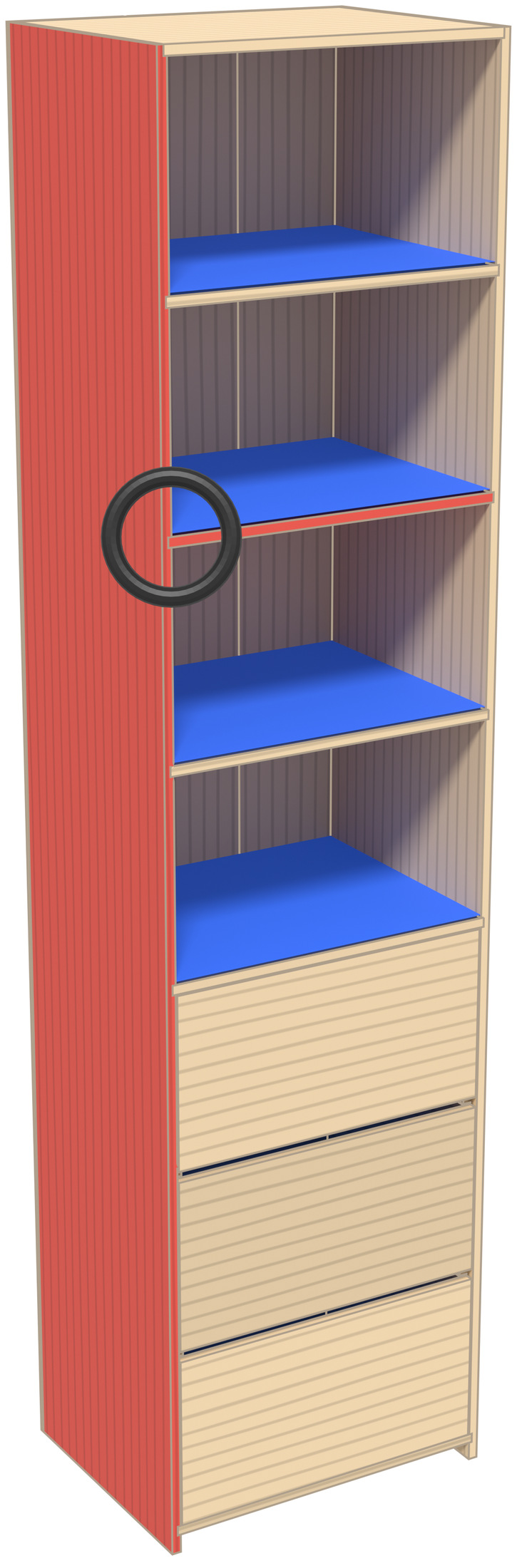}} & \begin{tabular}[b]{@{}c@{}}\includegraphics[width=0.35in]{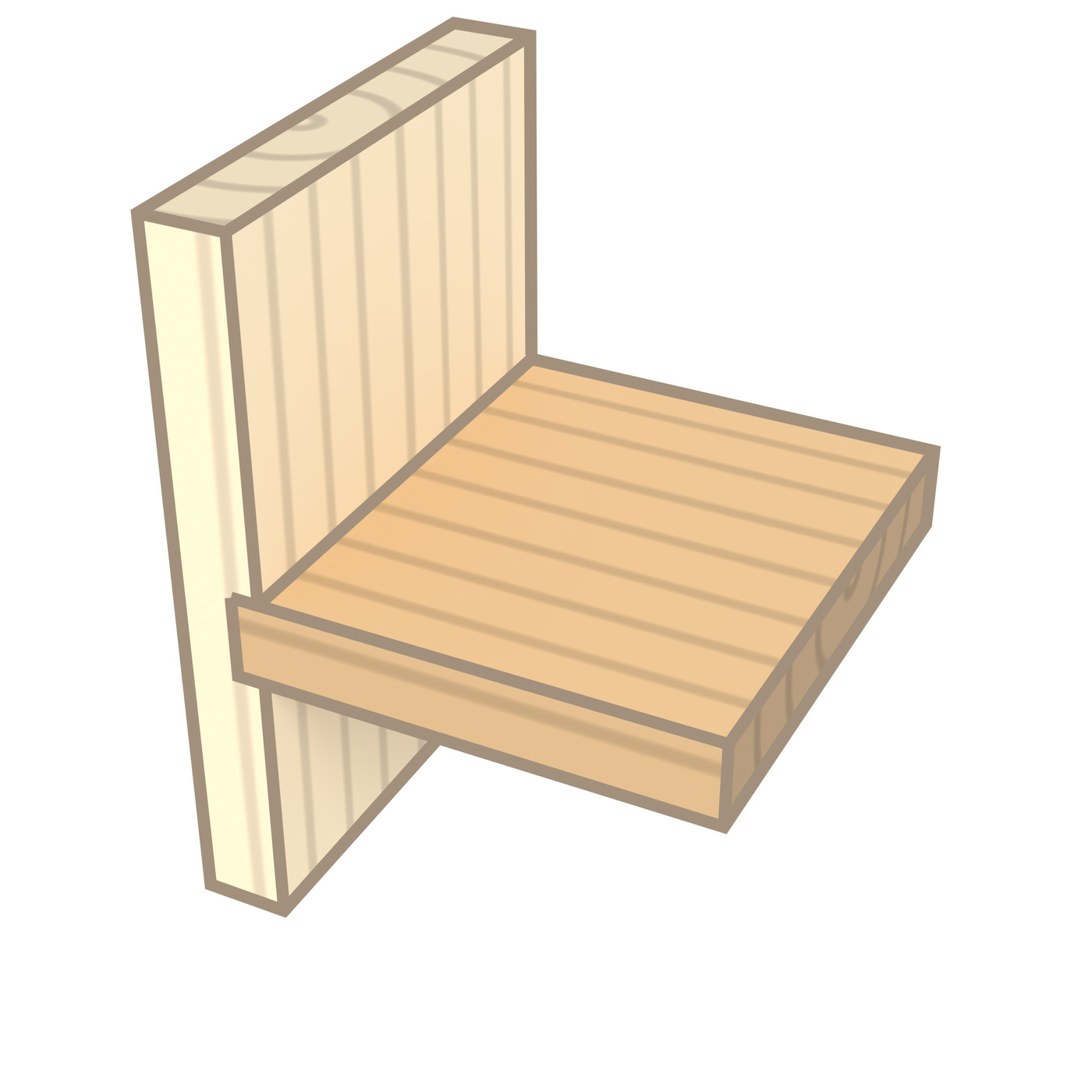}\\[0.02in]\includegraphics[width=0.35in]{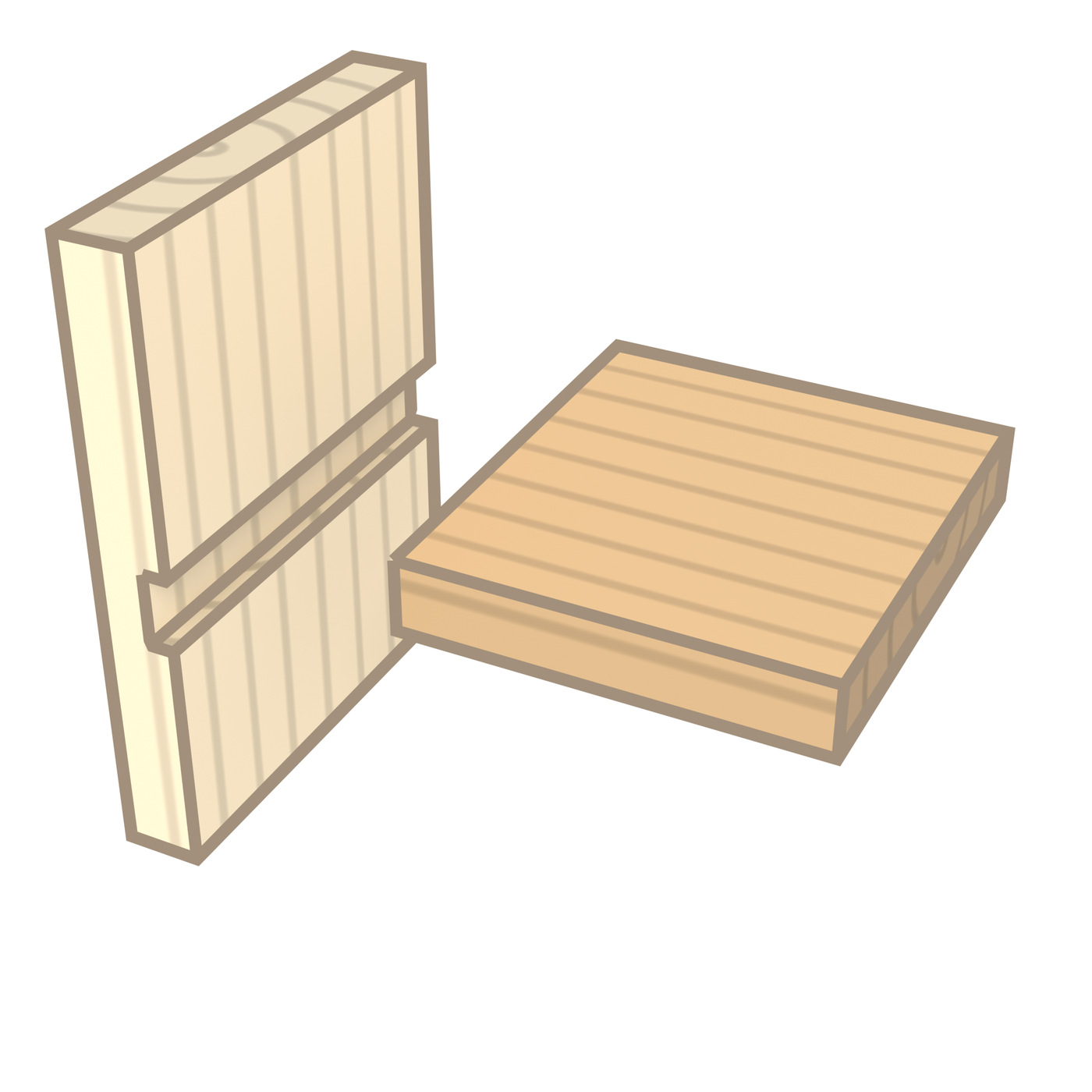}\\[0.02in]\includegraphics[width=0.35in]{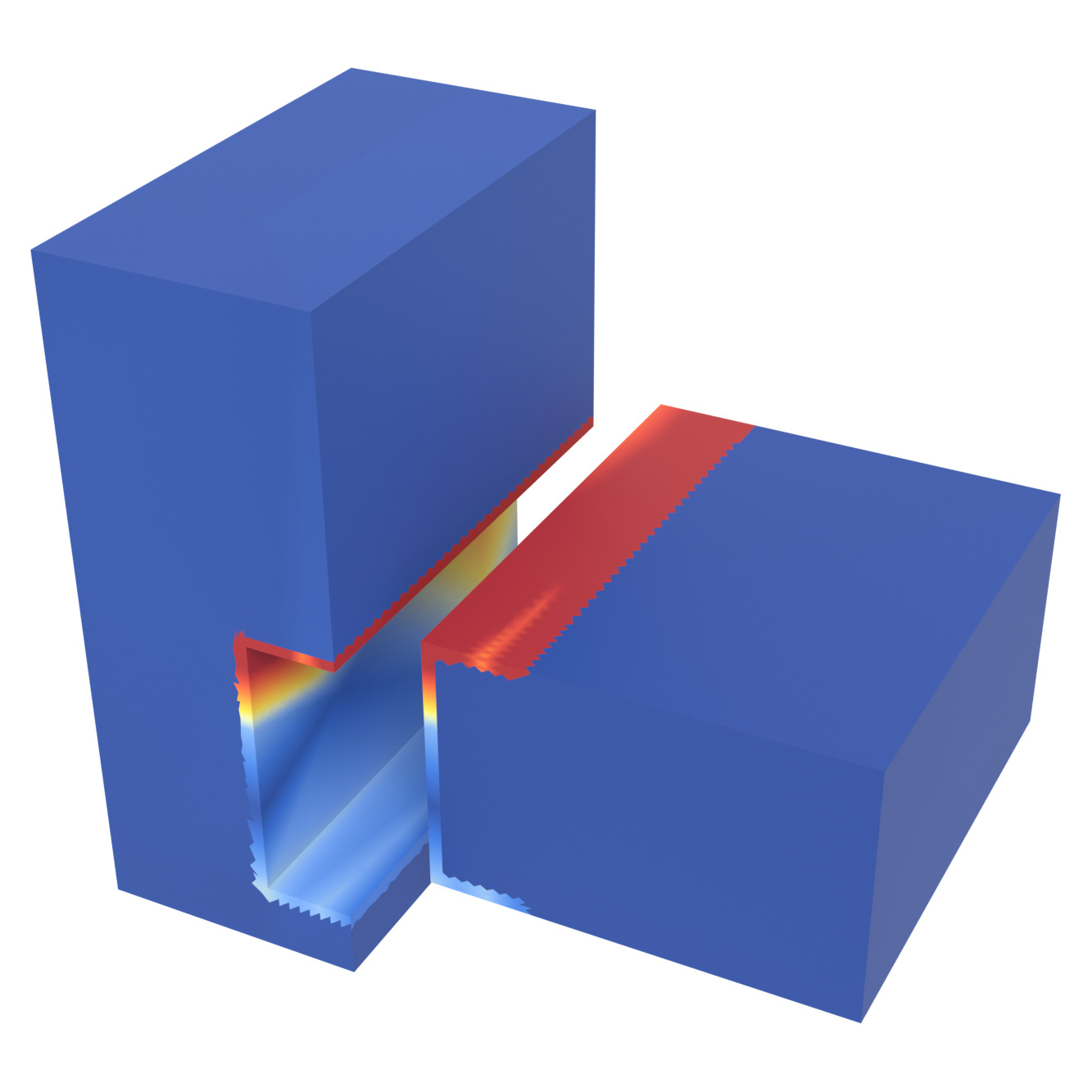}\end{tabular}\\\multicolumn{2}{@{}c@{}}{\tiny \textcolor{failred}{\textbf{FAIL}}\,$\cdot$\,glue \textcolor{failred}{1.31/1}\,$\cdot$\,7/15}\end{tabular} &
    \begin{tabular}{@{}c@{\hspace{1pt}}c@{}}\raisebox{0.000in}{\includegraphics[height=1.09in]{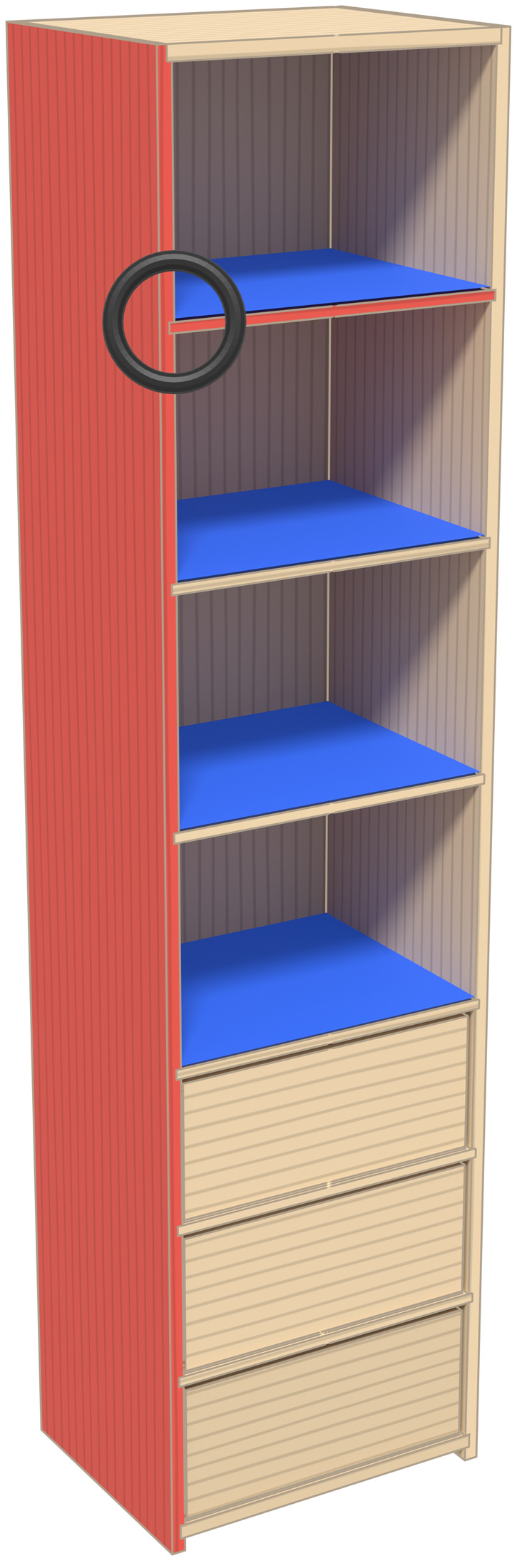}} & \begin{tabular}[b]{@{}c@{}}\includegraphics[width=0.35in]{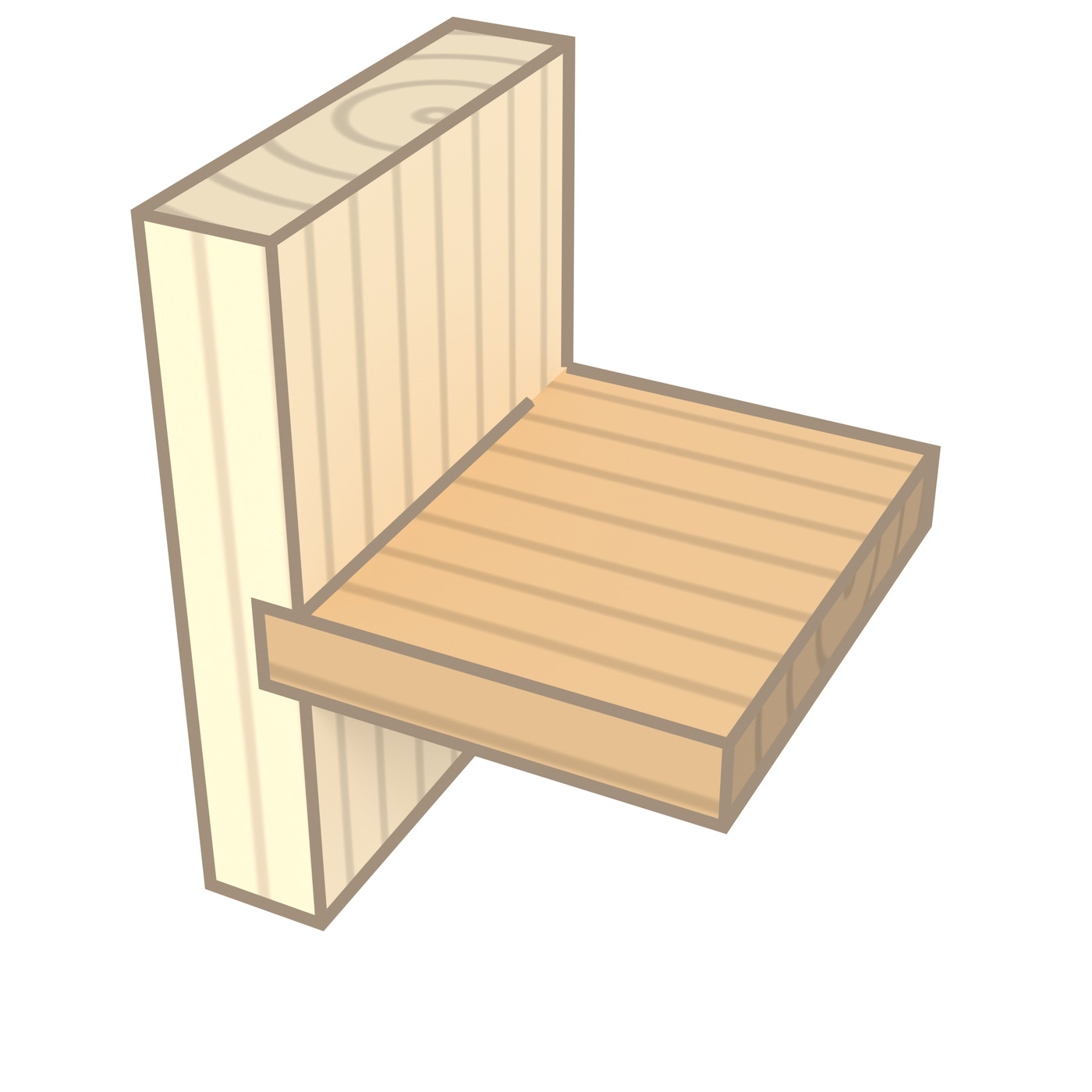}\\[0.02in]\includegraphics[width=0.35in]{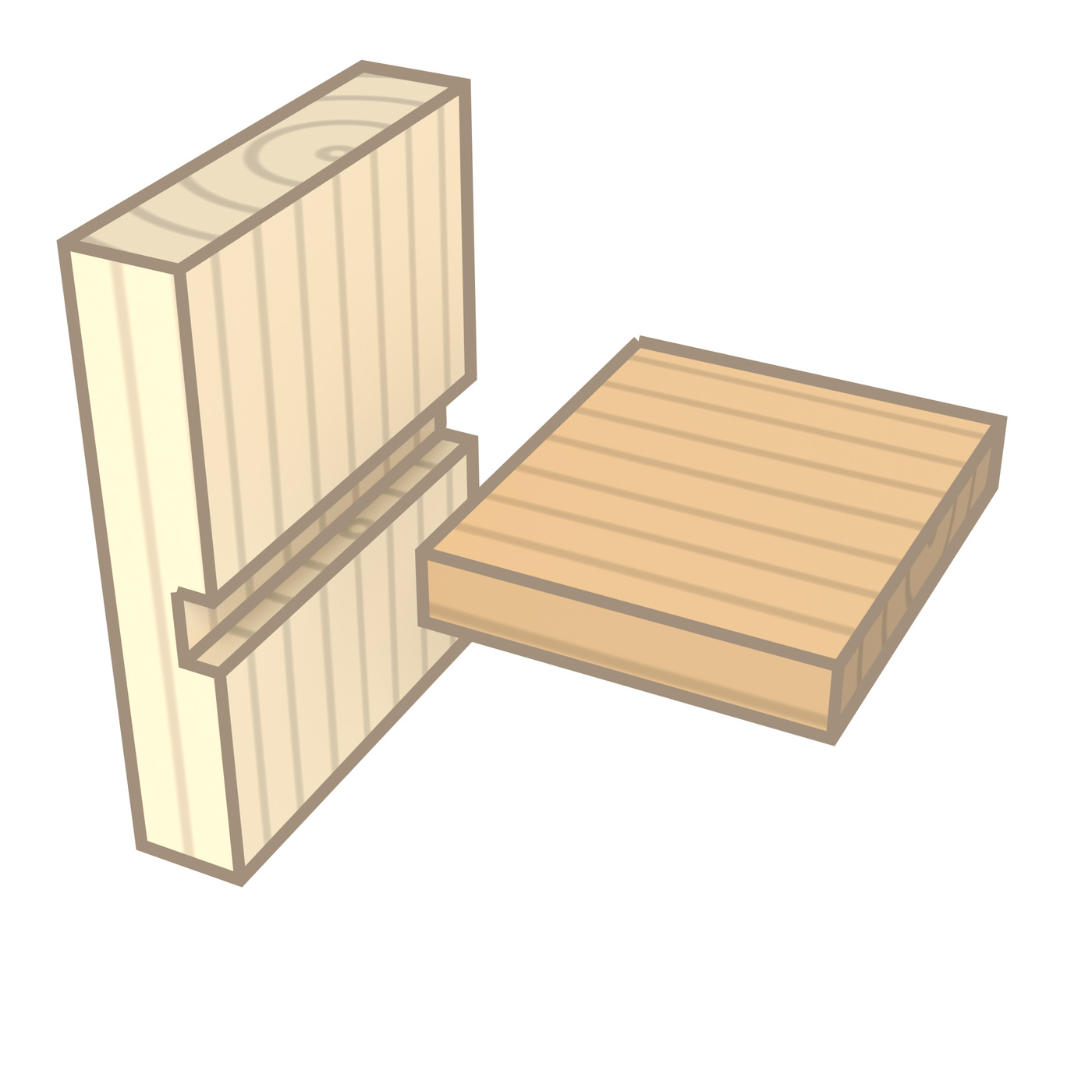}\\[0.02in]\includegraphics[width=0.35in]{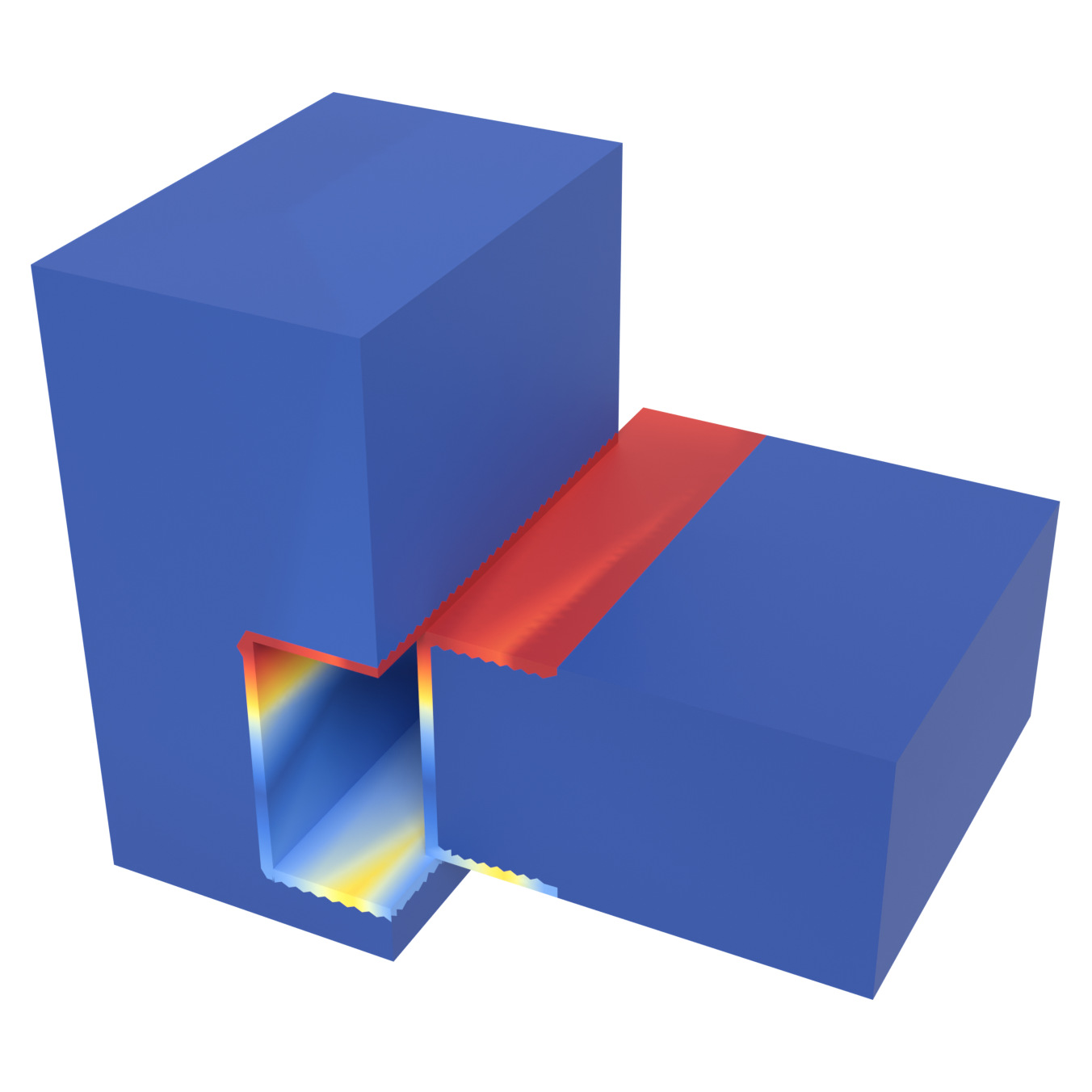}\end{tabular}\\\multicolumn{2}{@{}c@{}}{\tiny \textcolor{failred}{\textbf{FAIL}}\,$\cdot$\,glue \textcolor{failred}{1.36/1}\,$\cdot$\,6/15}\end{tabular} &
    \begin{tabular}{@{}c@{\hspace{1pt}}c@{}}\raisebox{0.000in}{\includegraphics[height=1.09in]{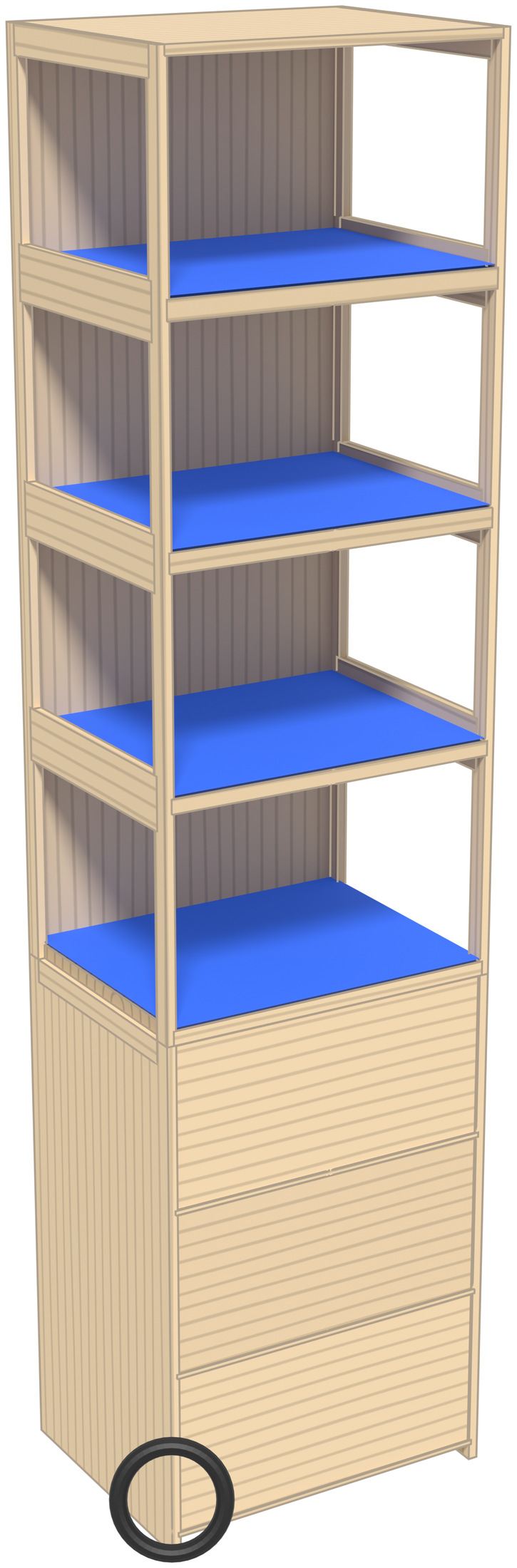}} & \begin{tabular}[b]{@{}c@{}}\includegraphics[width=0.35in]{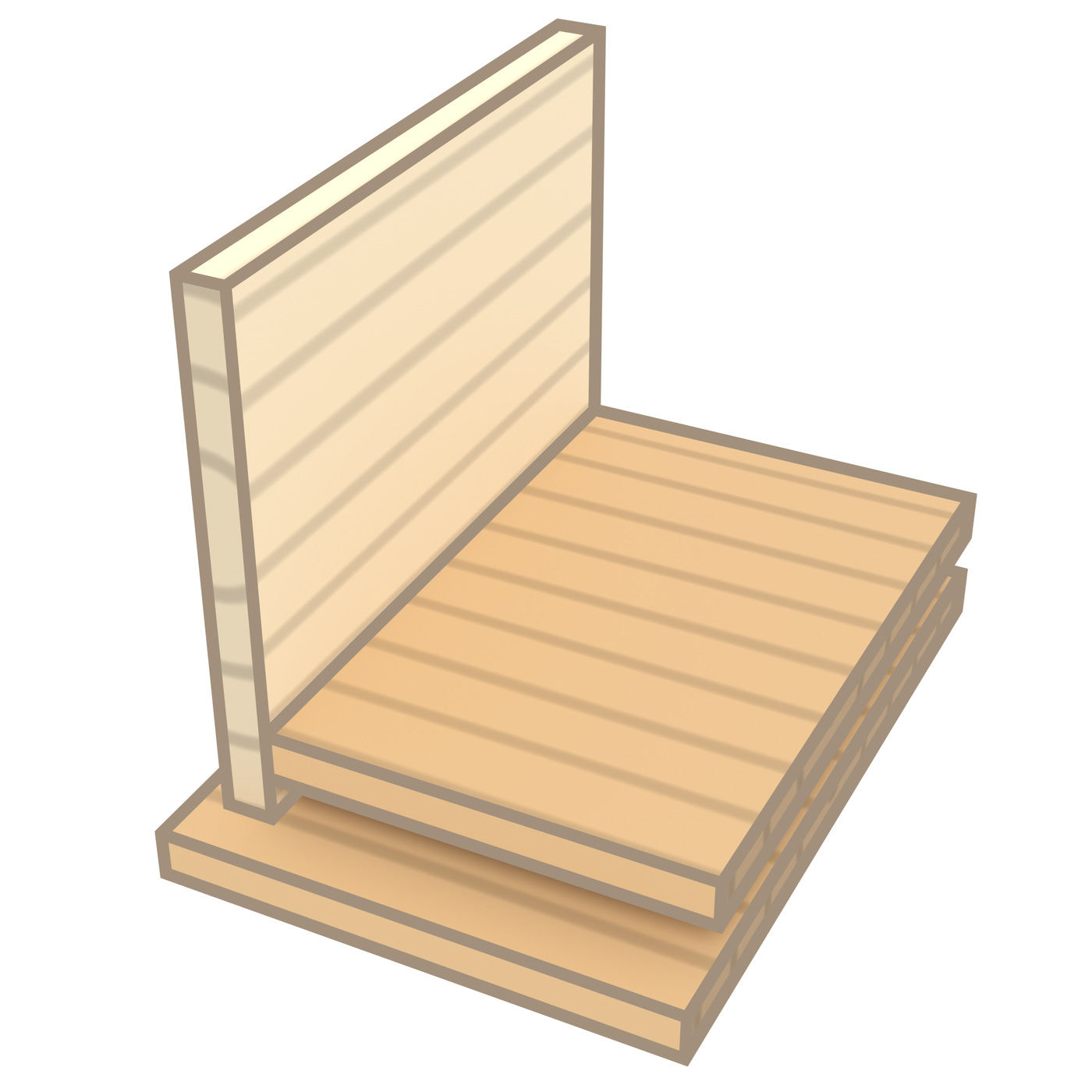}\\[0.02in]\includegraphics[width=0.35in]{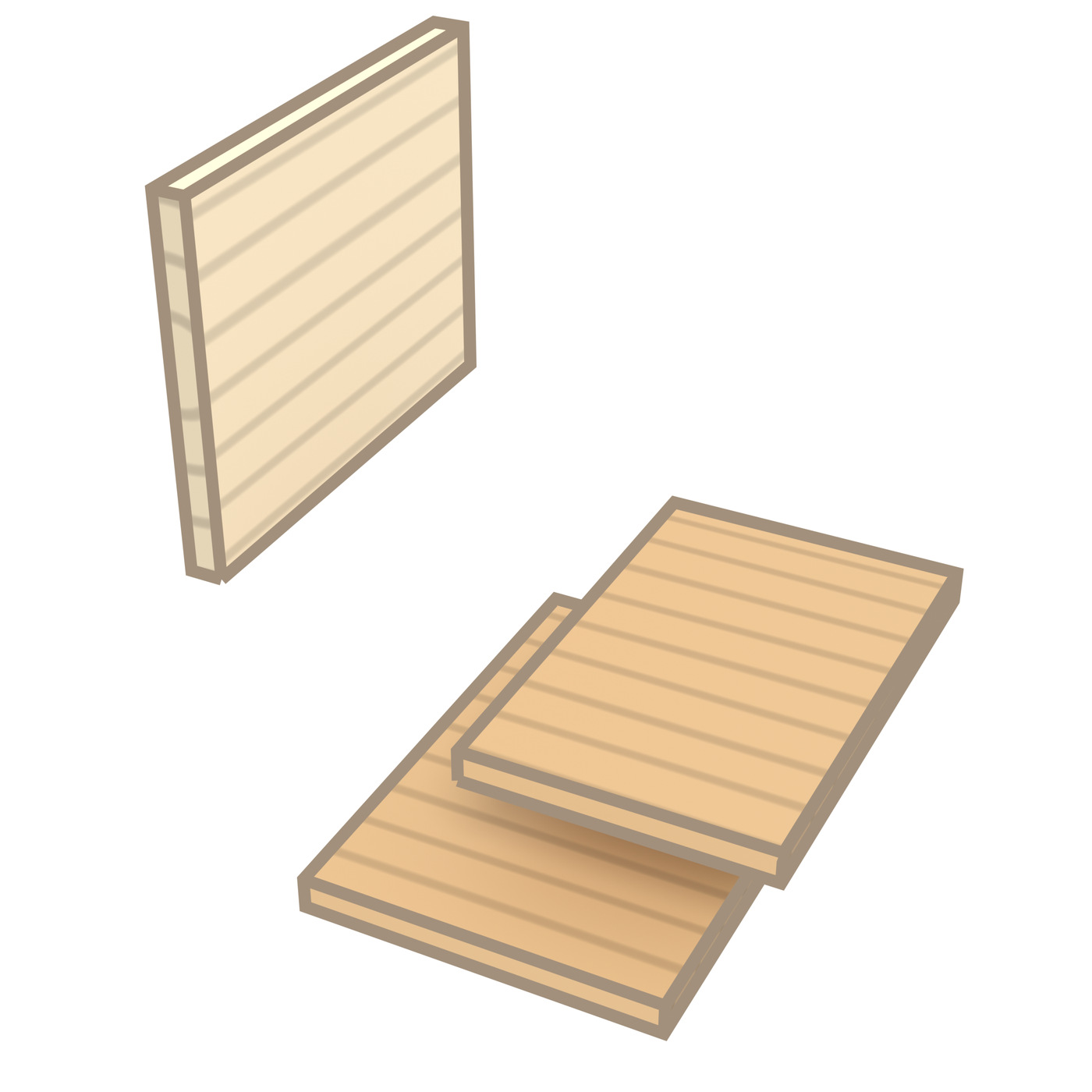}\\[0.02in]\includegraphics[width=0.35in]{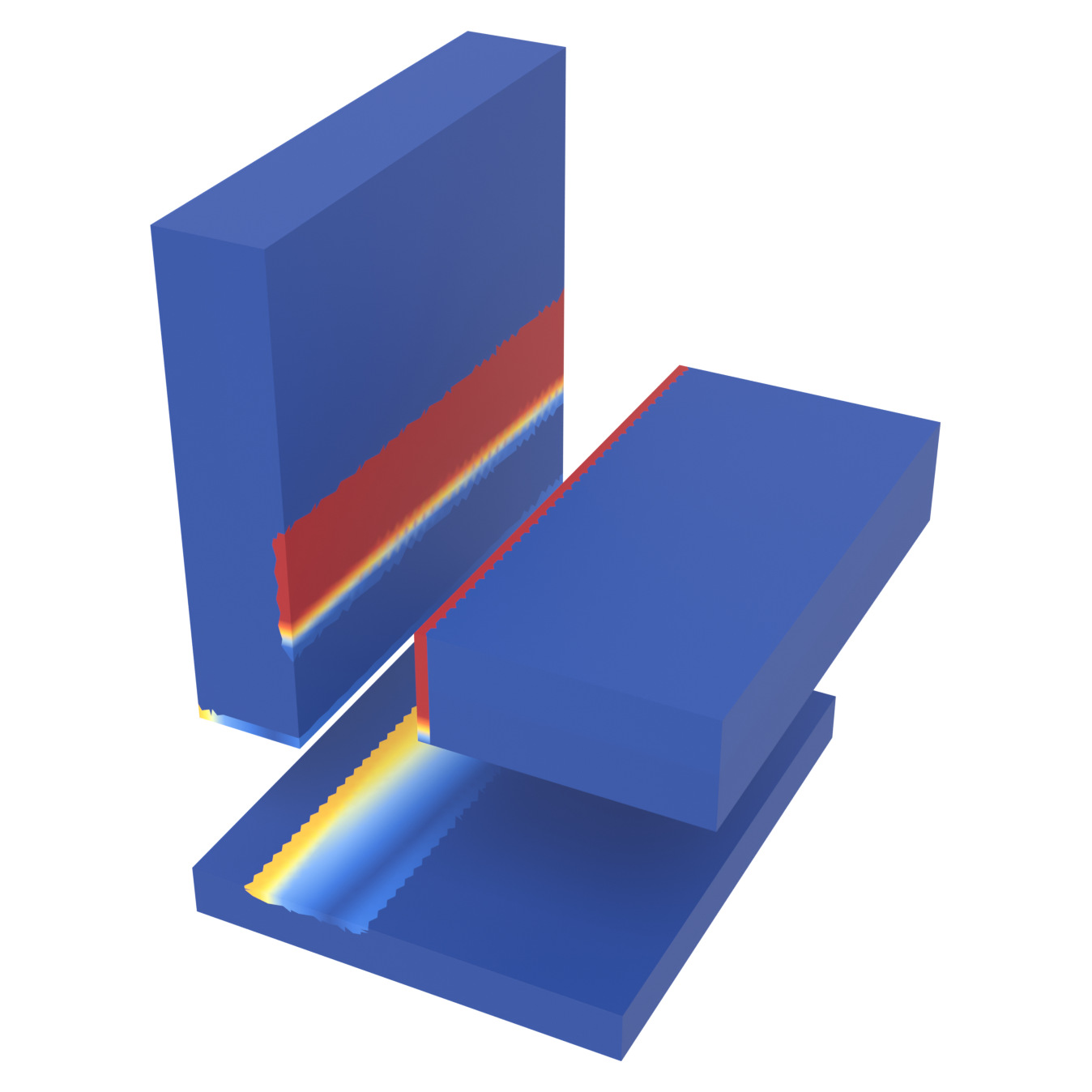}\end{tabular}\\\multicolumn{2}{@{}c@{}}{\tiny \textcolor{failred}{\textbf{FAIL}}\,$\cdot$\,glue \textcolor{failred}{3.74/1}\,$\cdot$\,3/15}\end{tabular} &
    \begin{tabular}{@{}c@{\hspace{1pt}}c@{}}\raisebox{0.000in}{\includegraphics[height=1.09in]{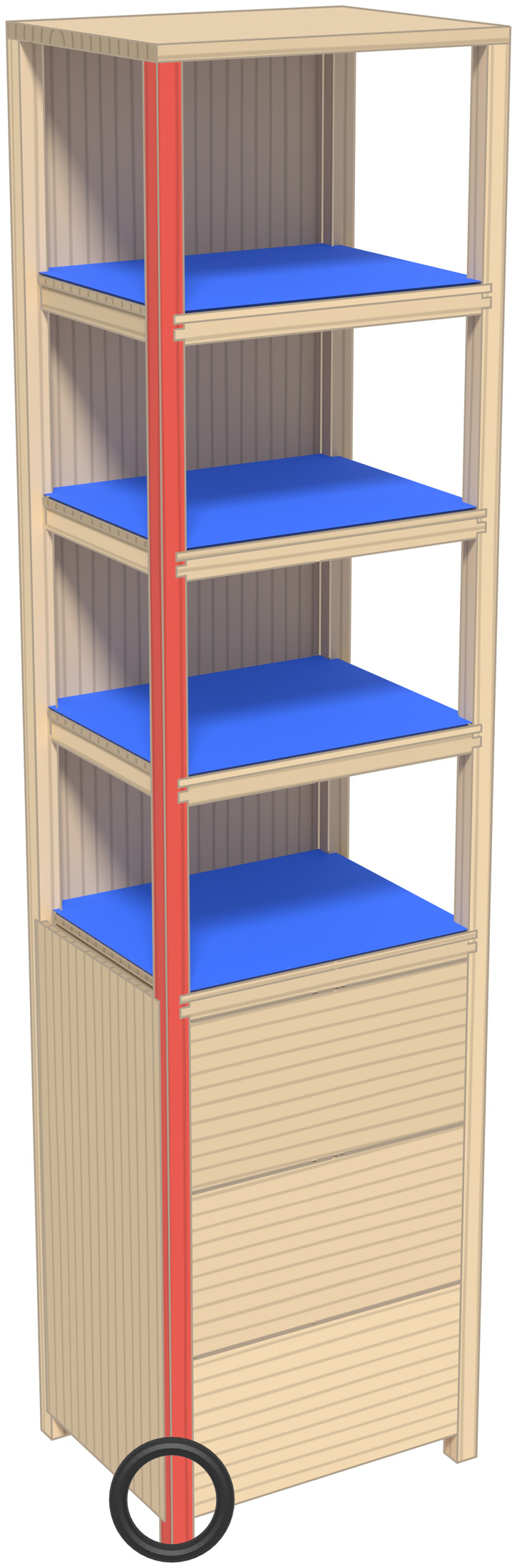}} & \begin{tabular}[b]{@{}c@{}}\includegraphics[width=0.35in]{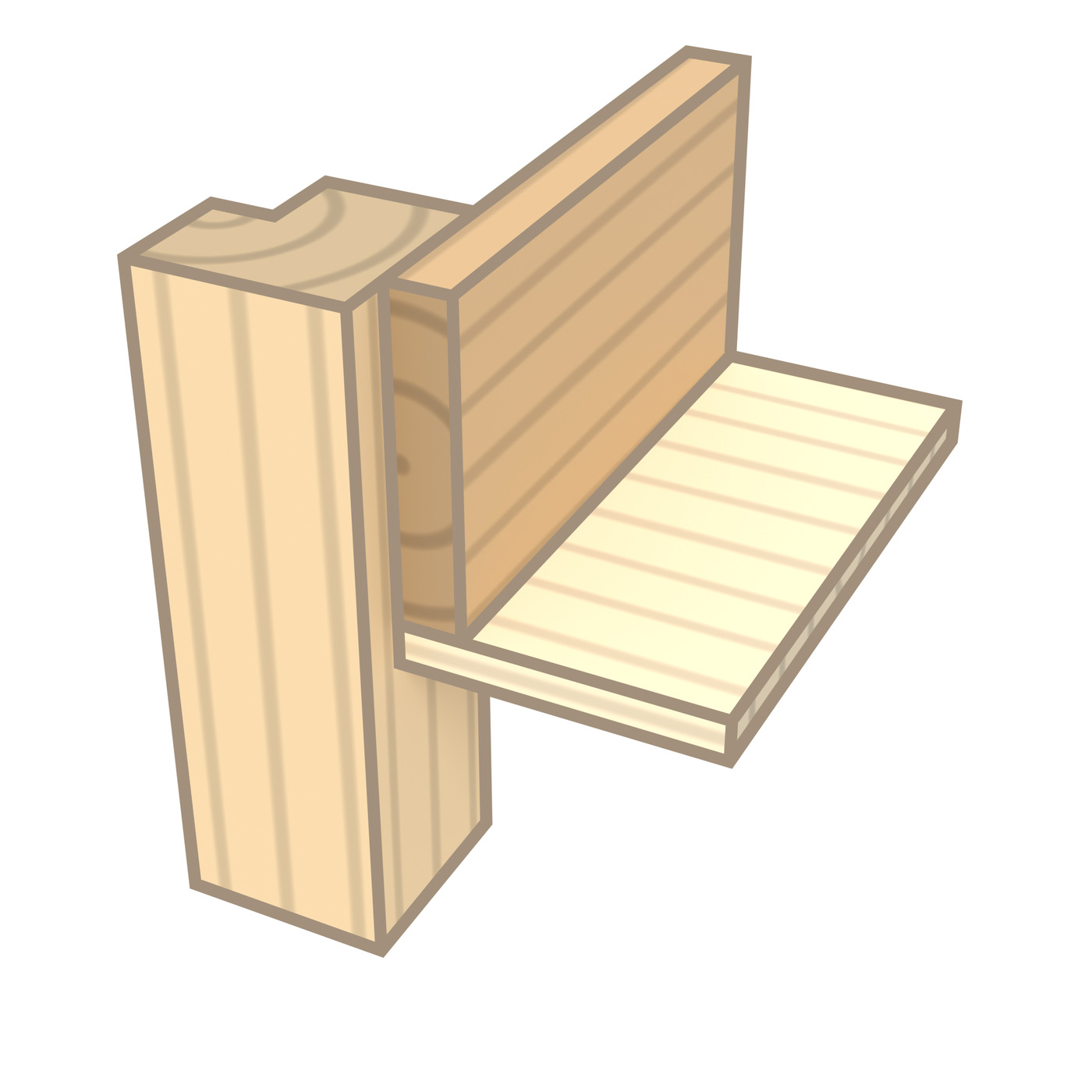}\\[0.02in]\includegraphics[width=0.35in]{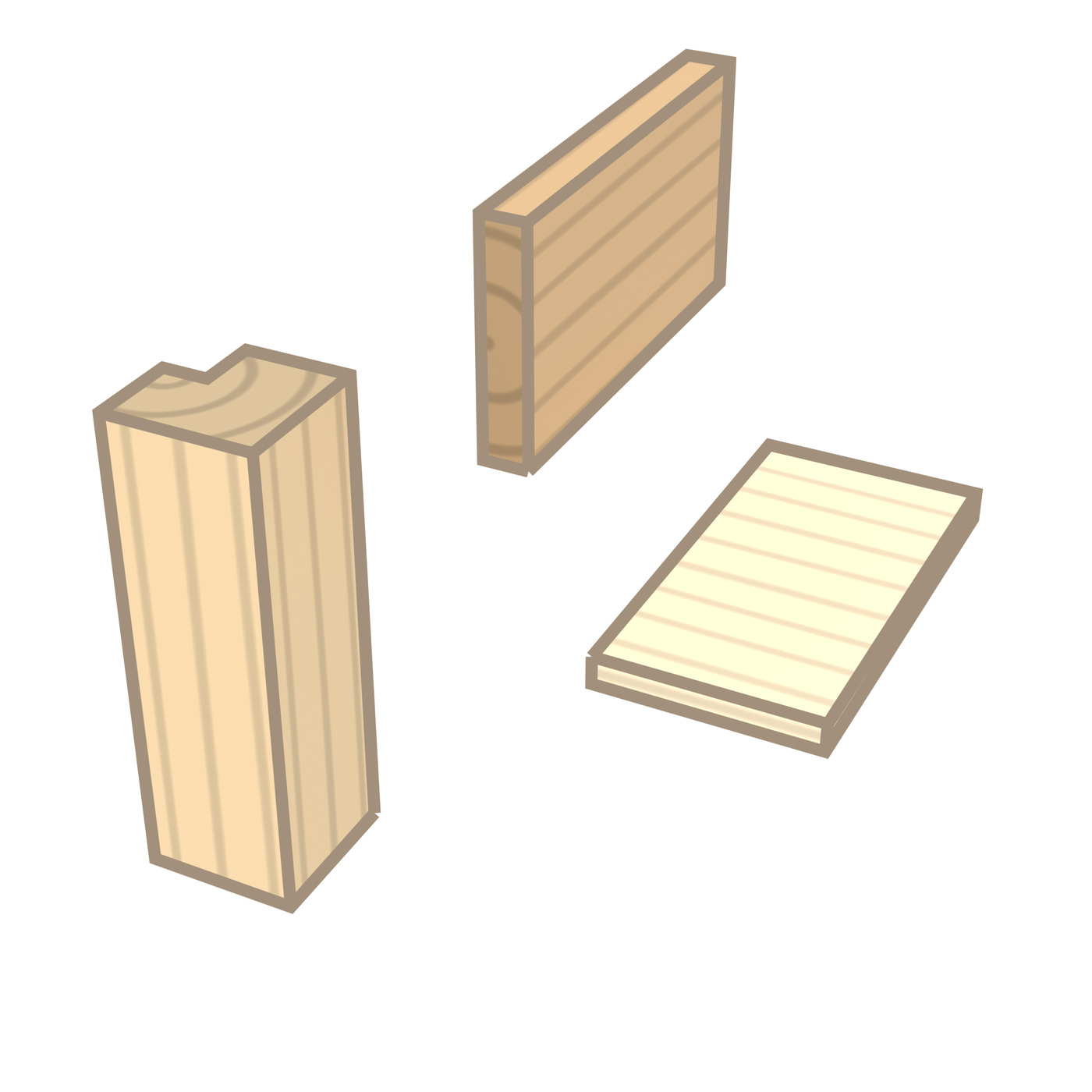}\\[0.02in]\includegraphics[width=0.35in]{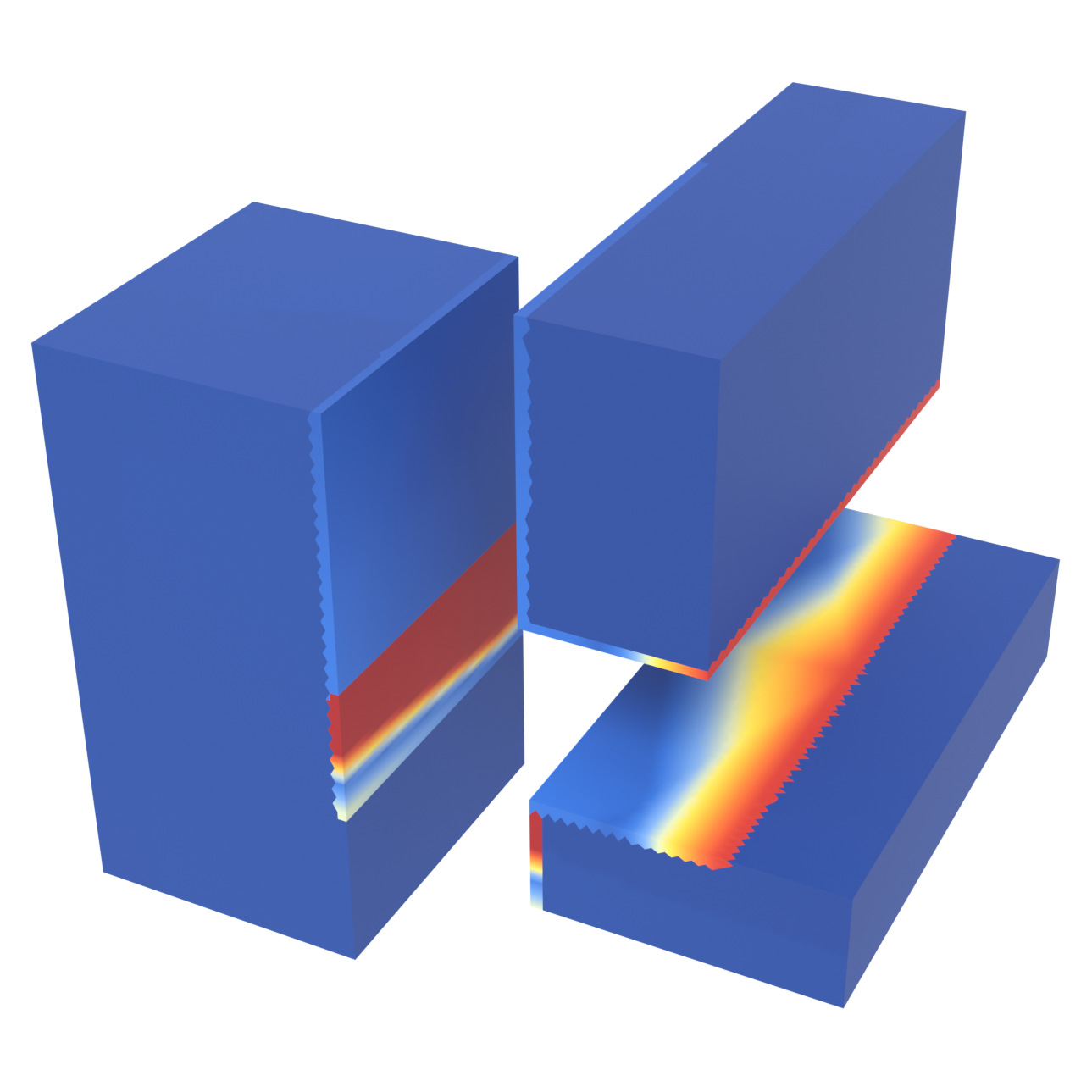}\end{tabular}\\\multicolumn{2}{@{}c@{}}{\tiny \textcolor{failred}{\textbf{FAIL}}\,$\cdot$\,glue \textcolor{failred}{4.33/1}\,$\cdot$\,3/15}\end{tabular} &
    \begin{tabular}{@{}c@{\hspace{1pt}}c@{}}\raisebox{0.000in}{\includegraphics[height=1.09in]{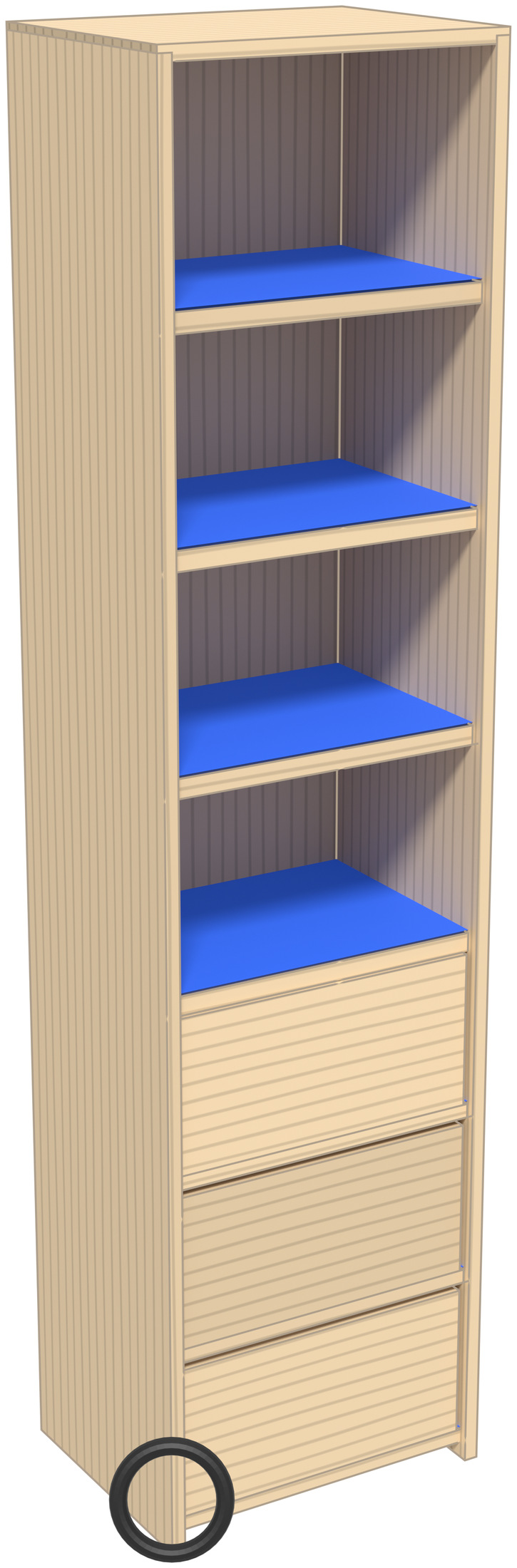}} & \begin{tabular}[b]{@{}c@{}}\includegraphics[width=0.35in]{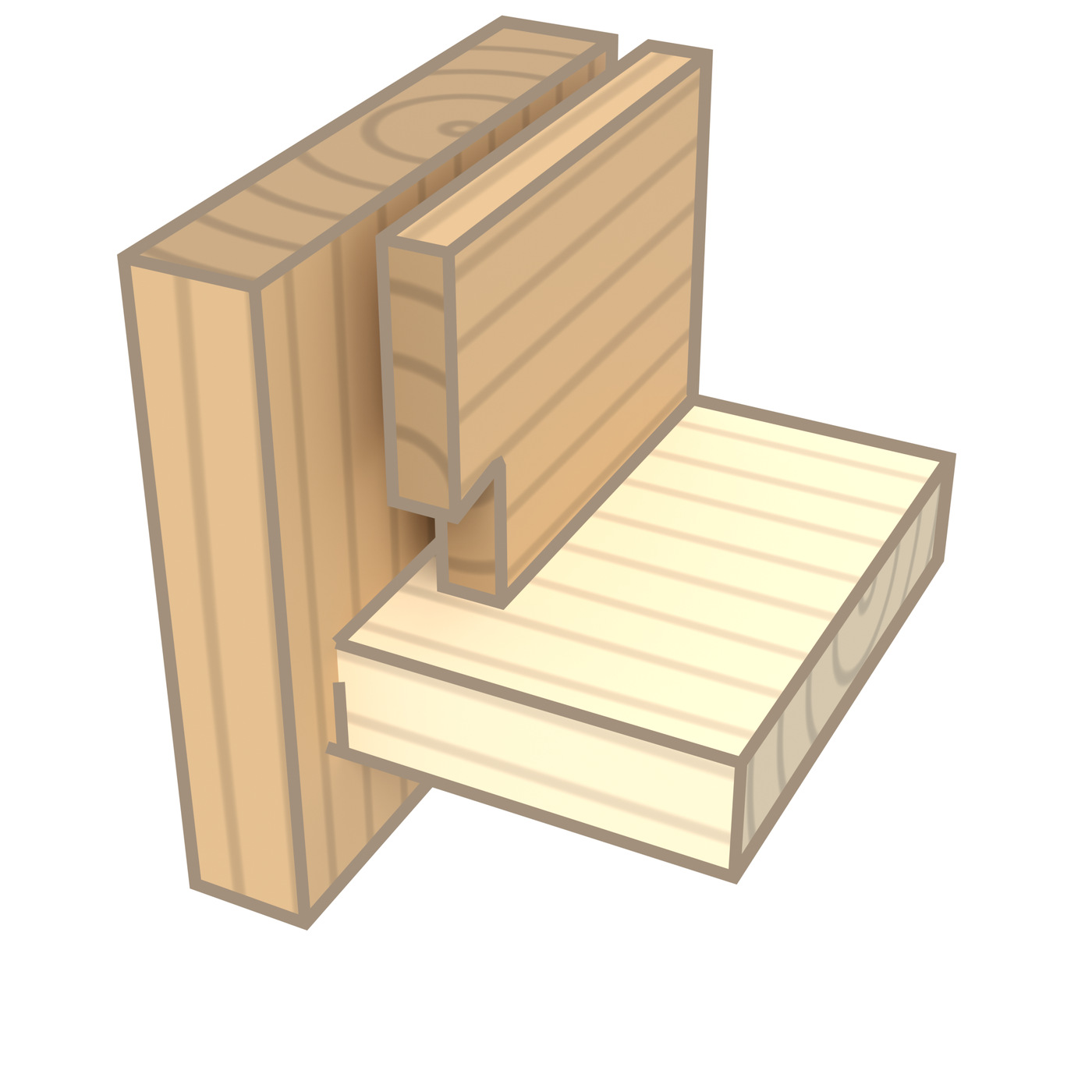}\\[0.02in]\includegraphics[width=0.35in]{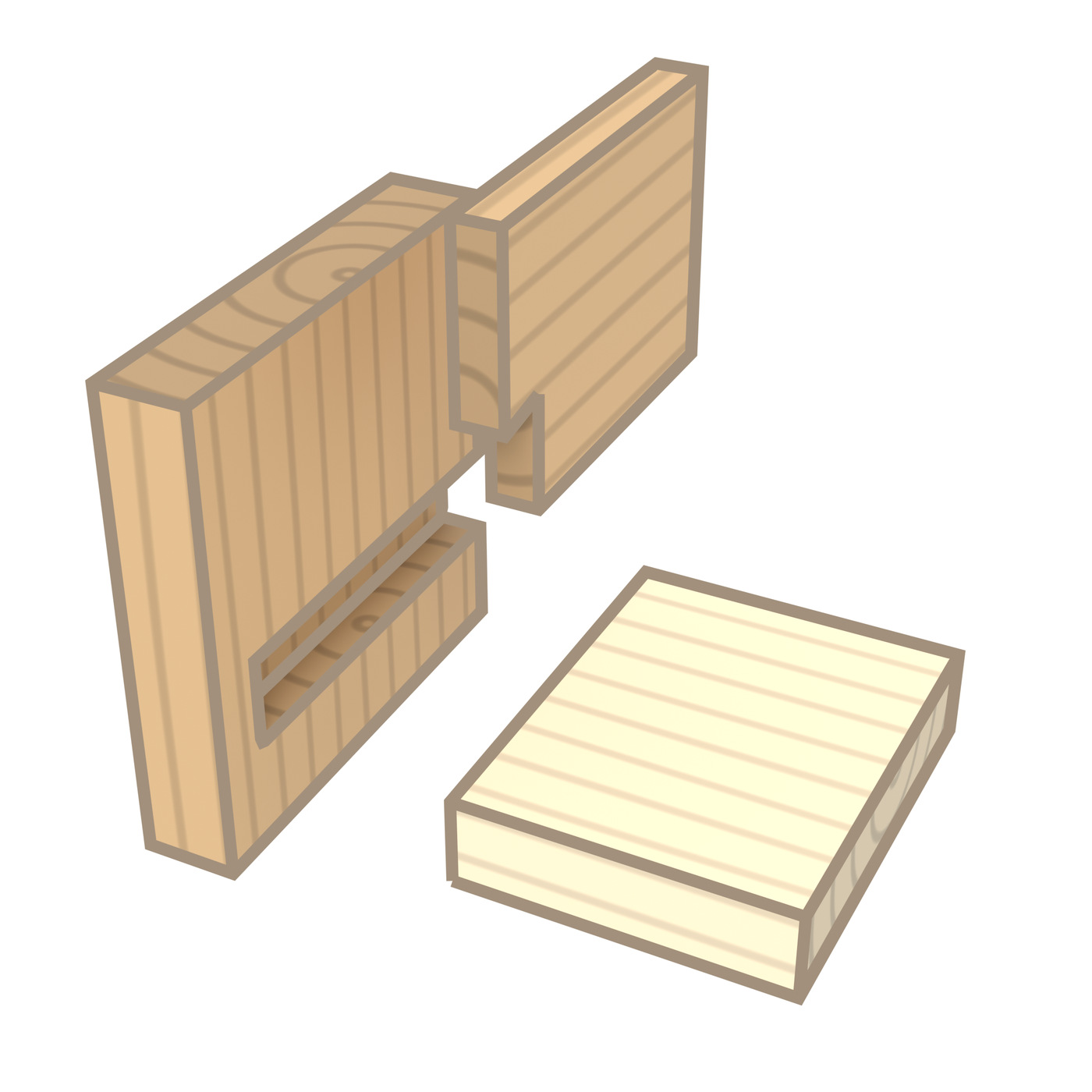}\\[0.02in]\includegraphics[width=0.35in]{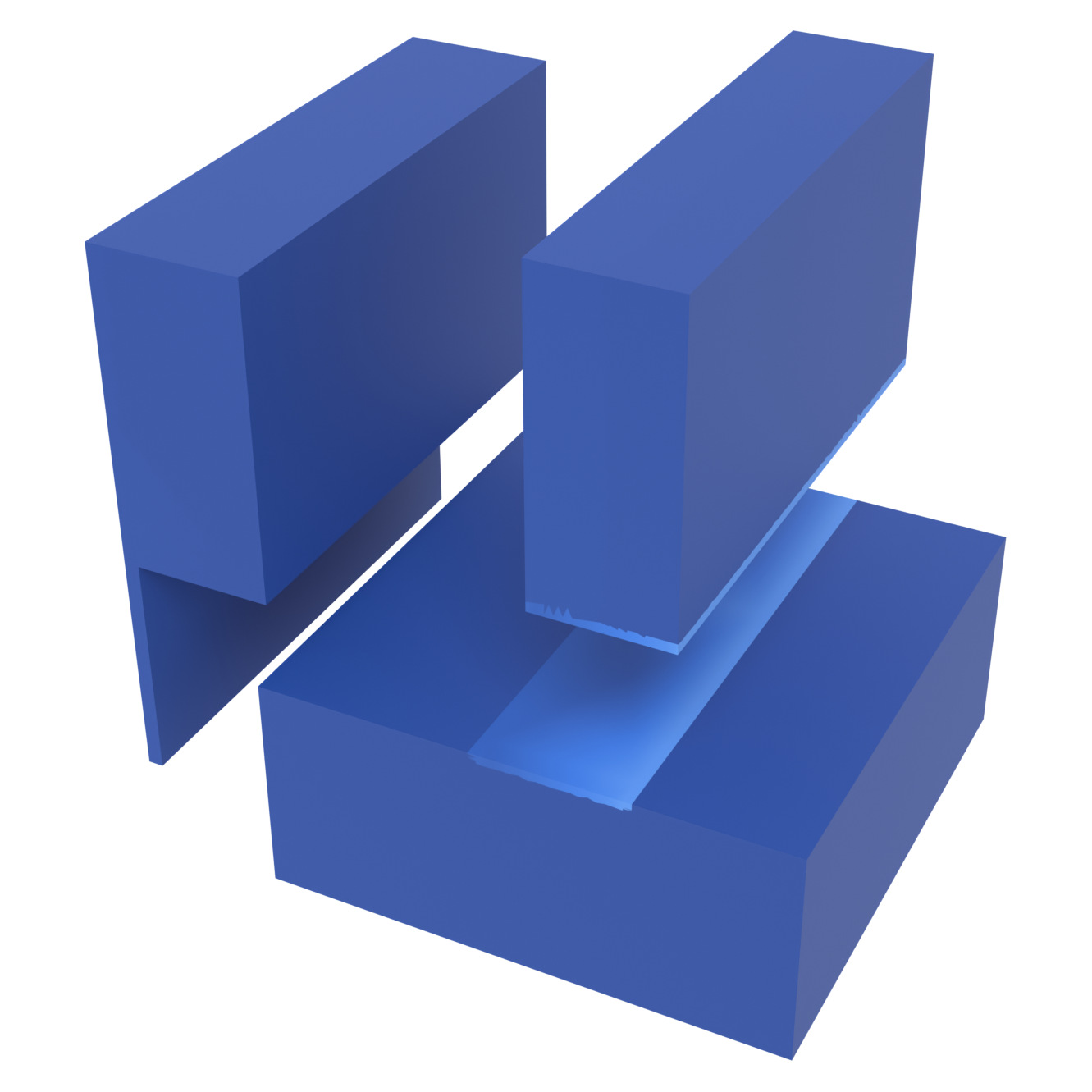}\end{tabular}\\\multicolumn{2}{@{}c@{}}{\tiny \textcolor{passgreen}{\textbf{PASS}}\,$\cdot$\,glue \textcolor{passgreen}{0.22/1}\,$\cdot$\,14/15}\end{tabular} \\[1pt]
  \end{tabular}}
  \caption{\textbf{Qualitative comparison under hidden loads.} Even freestanding baselines fail under load (red parts) when flat butt joints or shallow rebates load cross or end grain past capacity ($\ge 1$). With grain and joint checks (Sec.~\ref{sec:joint_model}), \method uses dry bearing (\emph{Built-in library}), side-grain mortises (\emph{Tilted frames}), and interlocked supports (\emph{Bookcase with boxes}). Insets: assembled, exploded, and peak utilization (grain lines; end-grain rings; blue payload); bottom: verdict $\cdot$ peak utilization $\cdot$ passes/15.
  }
  \label{fig:eval_comparison}
\end{figure*}

\noindent\textbf{Metrics.}
We report means over ten tasks across three separate tests (Tab.~\ref{tab:eval_costs}).
\emph{Geom.}\ requires closed, non-overlapping solids within bounds;
\emph{Rigid}\ requires self-weight stability under tied glue and frictional dry contact;
and \emph{Physics}\ gives the pass rate over the 15 hidden scenarios (converged, qualified FEA with no sliding or tipping, bounded deflection, and part and joint utilizations $\le 1$; Sec.~\ref{sec:physics_verification} and Supp.\ Sec.~\ref{sec:suppl_evaluator}).
\emph{Token cost} sums input (including cached) plus output tokens and API price (up to the evaluated revision for ours);
\emph{Constr.\ Cost} is wood volume (dm$^3$);
and \emph{Vis.}\ averages blind 1--10 similarity and aesthetics ratings from Claude Opus~5.5 and GPT-Sol~6.1 over front and three-quarter renders (3 repeats).

\begin{table}[b!]
  \centering
  \caption{\textbf{Quantitative results} on ten tasks (150 scenarios).
  Most baselines achieve high Geom.\ and Rigid validity, whereas only ours holds under load (Physics), more than doubling the token-matched baseline and the stronger GPT-Astra~6 base model.
  }
  \footnotesize
  \setlength{\tabcolsep}{1.5pt}
  \begin{tabular}{@{}lccccccc@{}}
    \toprule
    & \multicolumn{3}{c}{\textbf{Validity Rate (\%) $\uparrow$}} & \multicolumn{2}{c}{\textbf{Token Cost $\downarrow$}} & \textbf{Constr.} & \textbf{Vis.} \\
    \cmidrule(lr){2-4}\cmidrule(lr){5-6}
    \textbf{Method} & Geom. & Rigid & Physics & tokens & USD & \textbf{Cost $\downarrow$} & $\uparrow$ \\
    \midrule
    VIGA~\cite{yin2026viga} & 90.0 & 90.0 & 28.7 & 0.41M & 1.03 & 93.9 & 6.8 \\
    Articraft~\cite{zhou2026articraft} & 100.0 & 100.0 & 26.7 & 0.53M\rlap{$^\ast$} & 1.03\rlap{$^\ast$} & 88.1 & 6.5 \\
    Procedura~\cite{lin2026procedura} & 60.0 & 60.0 & 28.7 & 17.8M & 3.79 & 118.5 & 6.8 \\
    \midrule
    \multicolumn{8}{@{}l}{Design spec + LLM (GPT-Sol 6.1)} \\
    \quad + prompt & 80.0 & 70.0 & 26.7 & 0.75M & 0.39 & 95.4 & 7.0 \\
    \quad + sim.~\cite{qi2025feagpt} & 100.0 & 90.0 & 40.7 & \textbf{0.39M} & \textbf{0.22} & 150.1 & \textbf{7.4} \\
    \quad + prompt + sim. & 100.0 & 100.0 & 29.3 & 0.96M & 0.49 & 89.9 & 6.9 \\
    \qquad + token-matched & 100.0 & 100.0 & 38.0 & 37.0M & 8.96 & 93.7 & 6.5 \\
    \midrule
    GPT-Astra 6 & 100.0 & 100.0 & 38.0 & 5.4M & 10.23 & \textbf{86.9} & 6.8 \\   %
    \midrule
    \textbf{Ours} (GPT-Sol 6.1) & 100.0 & 100.0 & \textbf{86.7} & 28.0M & 10.11 & 129.3 & 6.8 \\
    \bottomrule
  \end{tabular}
  \label{tab:eval_costs}
\end{table}

\subsection{Comparisons}
\label{sec:eval_comparisons}

\noindent\textbf{Validity and efficiency costs (Tab.~\ref{tab:eval_costs}, Fig.~\ref{fig:teaser} right).}
While most baselines produce valid, freestanding shapes given the engineering rules and a solver, only our designs hold under realistic loads.
Our pipeline passes \textbf{86.7\%} of the 150 hidden scenarios, more than doubling the same model and solver at a matched token budget (\emph{GPT-Sol~6.1 +~prompt +~sim.~+~token-matched}, 38.0\%) and outperforming stronger, costlier models (GPT-Astra~6 at 38.0\% and Claude Opus~5.5 at 51.3\%; Supp.\ Tab.~\ref{tab:suppl_baselines}).
The gap is widest on the difficult scenarios (heavy payloads with pulls or climbing), where GPT-based simulator baselines pass at most 24.0\% while ours passes 68.0\%.
Our method also scales with test-time compute where baselines plateau (Fig.~\ref{fig:teaser}, right).
Over a large search space of parts, joints, and dimensions, an agent without a proper physics prior struggles to steer its iterations, so nearly $40\times$ more tokens raise the same model only from 29.3\% to 38.0\%.
Grounding every iteration in our proposed physics model, whose checks name the failing part or joint under frozen loads, turns iterations into larger gains (37.3\% at revision~1 to 86.7\%) without knowing the benchmark scenarios.
While these gains cost some material and visual fidelity, our visual score (6.8) sits within the baselines' range (6.5--7.4) below \emph{GPT-Sol~6.1 +~sim.}\ (7.4), which designs from the image without the engineering rules and passes only 40.7\% of scenarios.
Structural repairs such as braces and thicker boards depart from the reference, and the token-matched baseline shows the same trend, falling from 6.9 to 6.5 as it revises.

\noindent\textbf{Qualitative comparison (Fig.~\ref{fig:eval_comparison}).}
Fig.~\ref{fig:eval_comparison} plots interface utilizations (Eqs.~\eqref{eq:glued_utilization}--\eqref{eq:dry_utilization}) across realized joint surfaces and grain directions.
Without grain-resolved joint diagnostics, 3D modelers~\cite{yin2026viga,zhou2026articraft,lin2026procedura} leave open or overlapping solids (\emph{Tilted frames}), whereas simulator baselines use flat butt joints or shallow rebates where bending and racking overload cross-grain or end-grain glue ($>1$, red in insets) even when boards are lightly loaded.
Using grain-resolved joint diagnostics (Sec.~\ref{sec:physics_verification}), \method aligns board grain with principal stress and replaces overloaded cross-grain bonds with seated joinery, including housing joints that carry shelf loads in dry compression (\emph{Built-in library}, dry utilization 0.15), mortised posts whose side-grain cheeks resist racking (\emph{Tilted frames}, glue utilization 0.04), and interlocked supports that prevent peel under full storage loads (\emph{Bookcase with boxes}, glue utilization 0.22).
Fig.~\ref{fig:results_revisions} shows how this feedback drives repairs across revisions, such as widening spine feet in \emph{Tree}, thickening and dovetailing the cabinet in \emph{Tree on a cabinet}, and adding a knee brace in \emph{Grid}. The complete design and joint gallery is in Supp.\ Sec.~\ref{sec:suppl_gallery}.

\input{figures/checker_comparison}   %

\noindent\textbf{Self-checks comparison (Fig.~\ref{fig:checker_comparison}).}
Without mandatory physics rules, self-written checks miss the governing failure, as in 266 of 286 cases where a baseline fails a scenario we pass, boards use only a fifth of their strength (median) while glued joints carry $2.6\times$ their cross-grain limit.
On \emph{Grid}, (1)~GPT-Sol~6.1 lowers its self-chosen storage load after failures (rounds 2 and 14) until passing, then fails M01 (110\,kg, glue 1.26), whereas ours fixes loads and repairs the design,
and (2)~GPT-Astra~6 merges glued nodes and checks only wood, missing a rebate opening (1.56) that ours can detect and repair with a knee brace.

\begin{table}[b!]
  \centering
  \caption{\textbf{Physics model ablation} on the ten tasks of Tab.~\ref{tab:eval_costs}, comparing beam theory (one beam per part, spring joints), hand calculation (statics by support order), and solid FEA.}
  \footnotesize
  \setlength{\tabcolsep}{3pt}
  \begin{tabular}{@{}lcccccc@{}}
    \toprule
    & \multicolumn{3}{c}{\textbf{Validity Rate (\%) $\uparrow$}} & \multicolumn{2}{c}{\textbf{Token Cost $\downarrow$}} & \textbf{Constr.} \\
    \cmidrule(lr){2-4}\cmidrule(lr){5-6}
    \textbf{Physics model} & Geom. & Rigid & Physics & tokens & USD & \textbf{Cost $\downarrow$} \\
    \midrule
    Beam theory & 100.0 & 100.0 & 47.3 & 29.2M & 10.15 & 139.2 \\
    Hand calculation & 100.0 & 100.0 & 67.3 & 31.8M & 11.41 & 136.3 \\
    Solid FEA (Tab.~\ref{tab:eval_costs}) & 100.0 & 100.0 & \textbf{86.7} & \textbf{28.0M} & \textbf{10.11} & \textbf{129.3} \\
    \bottomrule
  \end{tabular}
  \label{tab:ablation_physics}
\end{table}

\noindent\textbf{Physics model (Tab.~\ref{tab:ablation_physics}).}
Even with our staged loop and frozen tests, physical model fidelity limits how well repairs hold on the 3D assembly.
Replacing 3D solid FEA with 1D beam theory or hand statics still beats free-form baselines (47.3\% and 67.3\% vs.\ $\le 40.7\%$) since every joint is checked, yet falls short of 3D solid FEA (86.7\%).
Because 1D and analytic models assume nominal cross-sections rather than 3D joint geometry (Supp.\ Sec.~\ref{sec:bg_approximations}; Fig.~\ref{fig:physics_levels}), they miss socket weakening and local peel or rolling-shear peaks, so the agent thickens whole boards while the joints still fail.

\noindent\textbf{User edits application (Supp.\ Sec.~\ref{sec:suppl_user_edits}).}
Given a text, sketch, or combined edit on our delivered designs, the router updates the earliest affected stage while freezing inherited scenarios, rebinding load queries, and adding tests for new uses (\eg, a plant ledge in Fig.~\ref{fig:teaser} or a child sitting in Fig.~\ref{fig:user_edits}); 19 of 21 edits pass all tests.

\input{figures/failure_cases}

\noindent\textbf{Failure cases (Fig.~\ref{fig:failure_cases}).}
(1)~\emph{Curved-joint meshing (\emph{Heart}, a,b):} approximating the curve with 32 slotted solid-wood segments (unlike bent plywood in Fig.~\ref{fig:teaser}) introduces $\mu$m-scale remesh interpenetrations and sliver elements, causing a spurious $4.5\times$ contact-stress spike. (2)~\emph{Unexplored load combinations (\emph{Tree}, c,d):} agent self-tests paired a $45$\,N push only with stabilizing full shelves, missing the hidden $80$\,N pull with front-only loads that tips it.

\section{Conclude and Future Work}
\label{sec:conclusion}

Our study on \benchmark shows why pairing a frontier MLLM with a finite element solver is not enough for functional design from incomplete briefs: \emph{simulation feedback cannot repair what the simulation does not model}.
When agents write their own checks, they merge glued nodes, soften failed loads, or overlook invalid geometry, producing freestanding shelves that fail at cross-grain glue lines in most cases that ours passes.
We address this by separating open-ended generation from mandatory verification: the MLLM plans parts and typed joints, writes construction programs, and proposes loads of increasing severity, while non-overridable geometric and 3D physical procedures verify seated joinery and check every part and interface under frozen test criteria (86.7\% pass rate vs.\ 38.0\% for a token-matched baseline).
Our current procedures model glue via tied tractions and target solid softwood joinery; extending this verification framework to adhesive compliance, mechanical fasteners, and non-floor supports is a natural next step.

\setlength{\parskip}{0pt plus 1pt}

{%
    \small
    \bibliographystyle{ieeenat_fullname}
    \bibliography{main}
}

\clearpage
\appendix
\makeatletter
\setlength{\@fptop}{0pt}
\setlength{\@dblfptop}{0pt}
\setlength{\@fpsep}{8pt}
\setlength{\@dblfpsep}{8pt}
\makeatother
\setcounter{table}{0}
\renewcommand{\thetable}{A\arabic{table}}
\renewcommand{\theHtable}{supplement.\arabic{table}}
\setcounter{figure}{0}
\renewcommand{\thefigure}{A\arabic{figure}}
\renewcommand{\theHfigure}{supplement.\arabic{figure}}

\maketitlesupplementary

\section{Physics Model and Eurocode 5 Details}
\label{sec:suppl_physics_model}

This section supplements the assembly-level physics formulation in Secs.~\ref{sec:physics_representation}--\ref{sec:physics_verification} of the main paper, detailing the joint-modeling fidelity hierarchy, C24 orthotropic timber constants and Eurocode~5 member checks, interface traction extraction and whole-patch equilibrium checks, solver qualification and deflection limits, and diagnostic scaling rules.

\subsection{Levels of Joint Modeling}
\label{sec:bg_approximations}
\label{sec:bg_selection}

We need a joint model that captures how loads pass through the actual cut parts and fasteners.
The physics-model ablation in Tab.~\ref{tab:ablation_physics} shows that the choice of model affects the resulting designs' physical validity.
Fig.~\ref{fig:physics_levels} compares five joint representations for a wooden dowel connection.
\emph{Level~1} bonds meeting board faces directly without explicit joint geometry, while \emph{Level~2} replaces connections with calibrated 1D beam or spring elements (as in the beam-theory and hand-calculation ablations in Tab.~\ref{tab:ablation_physics}).
Because Levels~1 and~2 operate on nominal board cross-sections rather than cut 3D joint features, they miss socket cross-sectional weakening and local peel or rolling-shear stress concentrations.
Our equilibrium model uses \emph{Level~3}: explicit 3D part and fastener solids with tied bonded interfaces and frictional dry contact ($\mu = 0.3$), retaining socket weakening and load transfer through fasteners.
Because tied interfaces cannot fail in the equilibrium solve, we assess their finite capacity separately from the recovered tractions, combining local checks with a whole-patch force-and-moment check (Sec.~\ref{sec:suppl_tractions}); dry interfaces are checked for bearing and shear capacity via Eq.~\eqref{eq:dry_utilization}.
\emph{Level~4} resolves adhesive compliance, while \emph{Level~5} represents loose-fastener clearance and edge bearing. Our capacity checks do not simulate adhesive deformation, progressive debonding, or clearance effects.

\input{figures/physics_levels}

\subsection{Timber Properties and Member Checks}
\label{sec:suppl_eurocode}

\paragraph{Material model.}
The material model tells the solver how wood deforms and carries load in different grain directions.
All parts and wooden fasteners use an orthotropic C24 softwood model, with the adopted elastic constants, density, and characteristic strengths listed in Tab.~\ref{tab:suppl_c24}~\cite{en338}.
Here $E$, $G$, and $\nu$ denote Young's moduli, shear moduli, and Poisson's ratios, respectively.
The grain frame $\mathbf{R}_i = [\mathbf{e}_L,\mathbf{e}_R,\mathbf{e}_T]_i$ uses the declared longitudinal grain axis $\mathbf{e}_L$, the board-thickness axis orthogonalized against it for $\mathbf{e}_R$, and $\mathbf{e}_T = \mathbf{e}_L \times \mathbf{e}_R$.
For non-flat parts, $\mathbf{e}_R$ is constructed from the principal axis most orthogonal to $\mathbf{e}_L$.

\begin{table}[t]
  \centering
  \caption{\textbf{Adopted C24 timber parameters and member checks.} Moduli and characteristic strengths $f_k$ are in MPa; design strengths $f_d$ follow the conversion in Sec.~\ref{sec:suppl_eurocode}.}
  \footnotesize
  \setlength{\tabcolsep}{3pt}
  \renewcommand{\arraystretch}{1.15}
  \begin{tabular}{@{}lcl@{}}
    \toprule
    \multicolumn{3}{@{}p{\columnwidth}@{}}{\raggedright\textbf{Elasticity:}\; $E_L = 11\,000$, $E_R = E_T = 370$;\\
    $G_{LR} = G_{LT} = 690$, $G_{RT} = 69$;\\
    $\nu_{LR} = 0.372$, $\nu_{LT} = 0.467$, $\nu_{RT} = 0.435$.\\
    \textbf{Density:}\; $\rho = 420$\,kg/m$^3$.} \\
    \midrule
    \textbf{Mode} & \textbf{$f_k$} & \textbf{Utilization} \\
    \midrule
    Tens./bend $L$ & $24.0$ & $\gamma_F \max(\sigma_L, 0) / f_{m,d}$ \\
    Comp.\ $L$ & $21.0$ & $\gamma_F \max(-\sigma_L, 0) / f_{c,0,d}$ \\
    Tens.\ $R,T$ & $0.4$ & $\gamma_F \max(\sigma_R, \sigma_T, 0) / f_{t,90,d}$ \\
    Comp.\ $R,T$ & $2.5$ & $\gamma_F \max(-\sigma_R, -\sigma_T, 0) / f_{c,90,d}$ \\
    Long.\ shear & $4.0$ & $\gamma_F \sqrt{\tau_{LR}^2 + \tau_{LT}^2} / f_{v,d}$ \\
    Rolling shear & $0.8$ & $\gamma_F |\tau_{RT}| / f_{r,d}$ \\
    \bottomrule
    \multicolumn{3}{@{}p{\columnwidth}@{}}{\raggedright Strength subscripts: $m$ bending; $t$ tension; $c$ compression; $v$ longitudinal shear; $r$ rolling shear. $0$ and $90$ denote parallel and perpendicular to grain.} \\
  \end{tabular}
  \label{tab:suppl_c24}
\end{table}

\paragraph{Strength limits.}
We need strength limits to decide how much stress the wood can carry under the assumed loading conditions.
For each failure mode, $f_k$ denotes the characteristic (reference) strength of the timber grade and $f_d$ the adjusted design limit used in the checks.
We use the Eurocode~5 Service Class~1 conversion~\cite{en1995}, assuming dry indoor conditions:
\[
    f_d = \frac{k_{\mathrm{mod}} f_k}{\gamma_M},
    \qquad
    f_{v,d} = \frac{k_{\mathrm{mod}} k_{\mathrm{cr}} f_{v,k}}{\gamma_M}.
\]
Here $\gamma_M = 1.3$ is the material safety factor, and $k_{\mathrm{cr}} = 0.67$ reduces longitudinal-shear capacity to account for cracking.
The load-duration factor $k_{\mathrm{mod}}$ is $0.60$, $0.70$, $0.80$, $0.90$, or $1.10$ for permanent, long-term, medium-term, short-term, or instantaneous loads, respectively; unspecified durations default to permanent.
We set rolling-shear strength $f_{r,k} = 2f_{t,90,k}$, where $f_{t,90,k}$ is the characteristic tensile strength perpendicular to grain.
The uniform stress safety factor $\gamma_F = 1.5$ multiplies all recovered stresses in the utilization checks, including those due to self-weight (gravitational acceleration $g = 9.81$\,m/s$^2$).
The along-grain tensile check uses bending strength $f_{m,d}$ instead of axial tensile strength $f_{t,0,d}$ ($f_{t,0,k} = 14.5$\,MPa), because the recovered stresses are not decomposed into axial and bending contributions.
Interface strengths and grain-dependent contact rules are specified in Sec.~\ref{sec:suppl_tractions}.

\paragraph{Member utilization.}
Utilization shows how close each wooden part is to its adopted strength limit.
Stresses are rotated into the parent part's grain frame, $\boldsymbol{\sigma}' = \mathbf{R}_i^\top \boldsymbol{\sigma}\mathbf{R}_i$, where $\boldsymbol{\sigma}$ is the stress tensor; its normal components $\sigma$ and shear components $\tau$ are indexed by grain-frame directions.
Each of the six ratios in Tab.~\ref{tab:suppl_c24} gives a utilization $\eta_c(a)$ at every solver vertex $a$ of the part, from the nodal stress written by CalculiX (the element stresses extrapolated to the vertices and averaged over the tetrahedra around each vertex).
To suppress isolated corner singularities, for each check separately we sort the part's vertices by decreasing $\eta_c(a)$ and accumulate their tributary volumes $V_a = \frac{1}{4}\sum_{E_e \ni a} V_e$ until reaching $V_{\min} = 2\,\mathrm{cm}^3$.
Here $V_e$ is the volume of incident tetrahedron $E_e$.
The cutoff value is the part's utilization for that check, $\eta_c(\Omega_i)$ (parts below $V_{\min}$ use the volume-weighted mean of $\eta_c(a)$), and the member utilization is the largest of the six, $\eta(\Omega_i) = \max_c \eta_c(\Omega_i)$.

\subsection{Interface Tractions and Joint Capacity}
\label{sec:suppl_tractions}

These checks test whether the connections can carry the forces passed between parts.
A joint consists of one or more contact patches $\Gamma_q$ between its parts.
We check the local forces transmitted across each patch and add a whole-patch capacity check for glued interfaces.

\paragraph{Local traction checks.}
These checks identify where forces between mating parts could separate, crush, or shear the joint.
Each slave vertex $a$ represents a tributary area $a_a$, equal to one third of the area of each incident patch triangle, summed over those triangles.
For glued interfaces, we recover the transmitted force $\mathbf{r}_a$ from the solver reaction by subtracting directly applied nodal loads and self-weight (one quarter of each incident tetrahedron's weight).
Vertices shared with floor or wall contacts are excluded to avoid mixing support and glue reactions.
The traction $\mathbf{t}_a = \mathbf{r}_a/a_a$ is the transmitted force per unit area.
Its tensile normal component $\sigma_t$ measures separation or peel; its in-plane components $\tau_\parallel$ and $\tau_\perp$ measure shear parallel and perpendicular to the projected grain direction.
For dry wood-to-wood interfaces, the solver supplies compressive pressure $p$ (clipped to nonnegative values) and frictional shear magnitude $\tau$; floor contacts are excluded from these capacity checks.

Equations~\eqref{eq:glued_utilization}--\eqref{eq:dry_utilization} convert these tractions to utilization using the strengths in Tab.~\ref{tab:suppl_interface_limits}.
A face is classified as end grain when its grain axis lies within $30^\circ$ of the surface normal in either direction; otherwise it is side grain.
On end-grain glued faces, all in-plane shear is assigned to rolling shear $\tau_\perp$.
Both glued and dry checks evaluate each mated part's grain orientation and retain the larger utilization.

\begin{table}[t]
  \centering
  \caption{\textbf{Interface strength limits.} Design strengths $f_d$ follow Sec.~\ref{sec:suppl_eurocode}. $S_t$ and $S_b$ are tensile and bearing limits; $S_\parallel$, $S_\perp$, and $S_s$ are longitudinal, rolling, and dry-contact shear limits.}
  \footnotesize
  \setlength{\tabcolsep}{4pt}
  \renewcommand{\arraystretch}{1.2}
  \begin{tabular}{@{}lll@{}}
    \toprule
    \textbf{Interface} & \textbf{Normal limit} & \textbf{Shear limits} \\
    \midrule
    Glued & $S_t = f_{t,90,d}$ & \begin{tabular}[c]{@{}l@{}}$S_\parallel = f_{v,d}$\\$S_\perp = f_{r,d}$\end{tabular} \\
    Dry, side grain & $S_b = f_{c,90,d}$ & $S_s = f_{v,d}$ \\
    Dry, end grain & $S_b = f_{c,0,d}$ & $S_s = f_{r,d}$ \\
    \bottomrule
  \end{tabular}
  \label{tab:suppl_interface_limits}
\end{table}

\paragraph{Area aggregation.}
This prevents a few numerical stress spikes from deciding whether an entire joint passes.
We sort vertices by decreasing utilization and accumulate their tributary areas up to $A_{\min}$ (Tab.~\ref{tab:suppl_physics_settings}).
The utilization at this cutoff defines the local patch value $\eta_q^{\mathrm{loc}}$.
Patches smaller than $A_{\min}$ use the area-weighted mean instead.

\paragraph{Whole-patch capacity check.}
This check retains the joint's total force and turning effect when local averaging hides edge-peel peaks.
We reconstruct a smooth traction field that carries the patch's total force $\mathbf{R}_q$ and moment $\mathbf{M}_q$ about its area centroid $\bar{\mathbf{x}}_q$ (Sec.~\ref{sec:physics_verification}).
This preserves the turning effect of opposing forces even when their net force is small.
The reconstruction is postprocessing of the Level~3 solution; it adds no adhesive deformation to the equilibrium solve.

At surface position $\mathbf{x}$ with unit normal $\mathbf{n}(\mathbf{x})$, the reconstructed traction is
\begin{equation}
  \begin{aligned}
    \mathbf{t}_q^{\mathrm{whole}}(\mathbf{x})
      &= \mathbf{K}(\mathbf{n}(\mathbf{x}))\big[\mathbf{b}_q + \mathbf{c}_q \times (\mathbf{x}-\bar{\mathbf{x}}_q)\big], \\
    \mathbf{K}(\mathbf{n}) &= \kappa\mathbf{I} + (1-\kappa)\mathbf{n}\mathbf{n}^\top,
  \end{aligned}
  \label{eq:whole_joint_traction}
\end{equation}
where $\mathbf{I}$ is the identity matrix and $\kappa = 0.4$ is the assumed shear-to-normal stiffness ratio.
The vectors $\mathbf{b}_q$ (Pa) and $\mathbf{c}_q$ (Pa/m) are six fitting coefficients for uniform and rotation-induced traction.
A $6\times6$ linear least-squares solve matches the integrated traction to $\mathbf{R}_q$ and its integrated moment to $\mathbf{M}_q$.
These integrals use the three edge midpoints of each patch triangle, each weighted by one third of its area, which is exact for the polynomial integrands on each planar triangle.
The maximum utilization from Eq.~\eqref{eq:glued_utilization} over all reconstructed slave-vertex tractions defines $\eta_q^{\mathrm{whole}}$.
For joint $J_m$, $\eta(J_m)$ is the largest local or whole-patch utilization across its patches; dry patches contribute only their local check.

\subsection{Stability, Solver Qualification, and Deflection}
\label{sec:suppl_qualification}

\paragraph{Rigid-body screen.}
This avoids a detailed stress solve for a design that would already slide, tip, or lift off.
Before FEA, we reject scenarios with no net downward force, insufficient floor friction, or a center of pressure outside the unblocked edges of the floor support convex hull.
The force balance includes self-weight; wall stops cancel blocked horizontal force components.
A linear program with a polygonal friction cone additionally checks whether floor reactions can resist a combined horizontal push and twisting moment.
Table~\ref{tab:suppl_physics_settings} lists its discretization and the contact settings.

\begin{table}[t]
  \centering
  \caption{\textbf{Contact and numerical settings.} The displacement sanity bound qualifies the solve; the scenario's deflection limit controls acceptable deformation.}
  \footnotesize
  \setlength{\tabcolsep}{4pt}
  \renewcommand{\arraystretch}{1.15}
  \begin{tabular}{@{}p{0.58\columnwidth}p{\dimexpr0.42\columnwidth-8pt\relax}@{}}
    \toprule
    \textbf{Parameter} & \textbf{Value} \\
    \midrule
    Friction coefficient $\mu$ & $0.3$ \\
    Normal contact penalty stiffness & $5\times10^{10}$\,Pa/m \\
    Tangential stick stiffness & $5\times10^8$\,Pa/m \\
    Glued-patch area cutoff $A_{\min}$ & $5$\,cm$^2$ \\
    Dry-patch area cutoff $A_{\min}$ & $2$\,cm$^2$ \\
    Displacement sanity bound $u_{\mathrm{san}}$ & $0.10$\,m \\
    Minimum raw contact pressure & $-2.0$\,kPa \\
    Friction-cone approximation & $24$ sides \\
    \bottomrule
  \end{tabular}
  \label{tab:suppl_physics_settings}
\end{table}

\paragraph{Qualification and deflection.}
We check both that the numerical solution is usable and that the design does not deform excessively.
A completed solve is qualified only if Newton iterations converge, the largest vertex displacement magnitude $u$ remains below $u_{\mathrm{san}}$, and raw contact pressures meet the numerical tension tolerance in Tab.~\ref{tab:suppl_physics_settings}.
The pressure qualification uses signed solver output before clipping to the nonnegative pressure used for bearing checks.
Acceptable deformation separately requires
\[
    u \le u_{\max} = \min(u_{\mathrm{abs}},\,L_{\mathrm{span}}/r_{\mathrm{span}}),
\]
where $u_{\mathrm{abs}}$ is the scenario's absolute deflection limit, $L_{\mathrm{span}}$ its declared span, and $r_{\mathrm{span}}$ its span ratio (e.g., $240$).
If no span is declared, we use the largest horizontal extent across loaded parts.

\subsection{Diagnostic Briefs and Repair Guidance}
\label{sec:suppl_diagnostic_briefs}

The brief turns simulation results into specific locations and changes for the repair agent to consider.
The diagnostic brief reports qualification and convergence status, sliding and tipping margins, and ranked parts and joints with utilization at least $0.8$ (failing above $1$).
Each entry identifies the governing failure mode, its 3D location, and a repair suggestion from Tab.~\ref{tab:suppl_repair_guidance}.
Stress rankings are withheld when the solve fails to converge or exceeds $u_{\mathrm{san}}$.
The scaling rules are first-order estimates under an unchanged load path; the span exponents assume unchanged distributed load per unit length.
The design loop re-evaluates repairs with the full physics checks.

\begin{table}[t]
  \centering
  \caption{\textbf{Repair guidance from physics diagnostics.} $\eta$ denotes the governing part or joint utilization; $t$ is board thickness, and $u/u_{\max}$ is the ratio of measured to permitted deflection. Factors multiply the current dimension.}
  \footnotesize
  \setlength{\tabcolsep}{4pt}
  \renewcommand{\arraystretch}{1.15}
  \begin{tabular}{@{}p{0.25\columnwidth}p{\dimexpr0.75\columnwidth-8pt\relax}@{}}
    \toprule
    \textbf{Failure} & \textbf{Suggested repair} \\
    \midrule
    \raggedright Bending & Increase $t$ by $\sqrt{\eta}$, shorten the unsupported span by $\eta^{-1/2}$, or add a support or brace. \\
    \addlinespace[2pt]
    \raggedright Cross-grain tension or rolling shear & Rotate grain toward the principal stress direction, deepen joint engagement, or increase $t$ by $\sqrt{\eta}$. \\
    \addlinespace[2pt]
    \raggedright Excessive deflection & Increase $t$ by $(u/u_{\max})^{1/3}$ or shorten the span by $(u/u_{\max})^{-1/4}$. If the deflecting part has no direct load, stiffen its supporting frame. \\
    \addlinespace[2pt]
    \raggedright Joint or glue-line overload & Use seated interlocks or dowels, or increase bonding area, engagement, fastener count, or dowel diameter to target $\eta$ times the current capacity. \\
    \bottomrule
  \end{tabular}
  \label{tab:suppl_repair_guidance}
\end{table}

\definecolor{exBg}{RGB}{248,249,251}
\definecolor{exHead}{RGB}{228,235,243}
\definecolor{exFrame}{RGB}{185,198,212}
\definecolor{exComment}{RGB}{95,110,125}
\newcommand{\suppExBox}[2]{%
  \begin{tcolorbox}[
    enhanced, breakable,
    colback=exBg, colframe=exFrame, colbacktitle=exHead,
    coltitle=black!85, boxrule=0.45pt, titlerule=0.4pt, arc=2pt,
    boxsep=0pt, left=4pt, right=4pt, top=3pt, bottom=3.5pt,
    toptitle=1.5pt, bottomtitle=1.5pt,
    before skip=6pt plus 2pt minus 2pt,
    after skip=3pt plus 1pt minus 1pt,
    fonttitle=\scriptsize\bfseries,
    fontupper=\fontsize{6}{7.2}\selectfont,
    title={#1}, title after break={#1 (continued)}
  ]
    #2%
  \end{tcolorbox}%
}

\section{Agentic Design Loop and Stage Implementation}
\label{sec:suppl_agentic_loop}
\label{sec:suppl_implementation}
\label{sec:method_overview}

This section details the four-stage agentic loop (\emph{Planning}, \emph{Geometry}, \emph{Joints}, and \emph{Physics}) and the domain skills summarized in Sec.~\ref{sec:method} and Figs.~\ref{fig:physics_stage}--\ref{fig:pipeline} of the main paper.
To make each stage concrete, we pair the algorithmic description with boxed input--execution--output traces following the freestanding \emph{Heart} bookshelf (Fig.~\ref{fig:pipeline} and Fig.~\ref{fig:suppl_case06}).

\input{figures/joint_types}

\subsection{Planning and Realization Contracts}
\label{sec:method_planning}
\label{sec:suppl_planning}

\paragraph{Input, visual inventory, and desired output.}
Planning establishes which parts are needed and how they connect before their detailed geometry is built.
The planning stage takes as \textbf{input} the user's text brief, optional reference images, and concise joint-behavior specifications summarizing the dry and glued load-carrying mechanisms of each wood joint family.
When a reference image is provided, a vision step first extracts a structured checklist of visible features (outer silhouette, primary structural members, repeated shelf tiers, base support, and camera viewpoint), and the planning agent sweeps the structure from bottom to top to count repeated units, separate structural boards from fasteners, and trace a continuous load path from every functional surface to the floor or wall support.
Its \textbf{output} is a dimensionless assembly graph specifying named board parts with their functional roles, qualitative 3D shapes, and grain directions, together with typed pairwise connections—intentionally omitting world coordinates and numerical dimensions so topological reasoning is decoupled from metric sizing.

\paragraph{Canonical wood joinery and derived contracts.}
These contracts ensure that planning, geometry, and physics use the same interpretation of each connection.
Figure~\ref{fig:suppl_joint_types} illustrates the available joint families.
Each connection pairs two declared host parts under a canonical wood joint family (\textit{dowel}, \textit{dado}, \textit{blind dado}, \textit{rabbet}, \textit{mortise-and-tenon}, \textit{half-lap}, \textit{dovetail}, \textit{tongue-and-groove}, or \textit{butt joint}) and a bonding flag (\textit{glued} or \textit{dry}).
A deterministic classifier translates each declared joint type into an authoritative \emph{joint realization contract} that governs downstream geometry, joinery, and physical modeling:
\begin{itemize}[leftmargin=*, nosep, topsep=2pt, itemsep=2pt]
    \item \textbf{Integral interlocking geometry} (\eg, dados, rabbets, mortise-and-tenons, half-laps, dovetails): this represents load transfer through the shaped wood surfaces. The joint is formed directly by complementary male/female cuts in the two host boards, inheriting the host timber properties and transferring load across the carved cheeks and housing floor.
    \item \textbf{Explicit fastener solids} (\eg, dowel joints): this lets the solver account for the fastener's own deformation and strength. The connection requires a separate 3D wooden fastener solid seated in matching cylindrical sockets in both hosts and volume-meshed with its own shaft-aligned grain axis.
    \item \textbf{Flush bonded contact} (\eg, glued butt joints): this represents load transfer through glue between otherwise uncut faces. The two hosts meet flush on a shared boundary plane and transfer load through a tied adhesive interface without carved interlocks or separate fastener solids.
\end{itemize}

\suppExBox{Example B.1 — Planning Stage (\textit{Heart} Bookshelf)}{%
\textbf{Input} (Design Brief \& Visual Feature Inventory):\\
{\ttfamily
Brief: Freestanding heart shelf within 900 x 350 x 1200 mm;\\
\hspace*{1.2em}solid C24 softwood (6--30 mm); wood joints (glued/dry).\\
Inventory: curved L/R heart rims, 3 shelves, dividers, back.%
}\\[3pt]
\textbf{Output} (Assembly Graph Excerpt \& Realization Contracts):\\
{\ttfamily
parts: [\\
\hspace*{0.6em}\{name: "left\_heart\_rim", role: "rim",~~grain: "length"\},\\
\hspace*{0.6em}\{name: "shelf\_lower",~~~~role: "deck", grain: "length"\},\\
\hspace*{0.6em}\{name: "back\_panel",~~~~~role: "back", grain: "length"\}\\
]\\
connections: [\\
\hspace*{0.6em}\{parts: ["left\_heart\_rim", "back\_panel"],\\
\hspace*{1.2em}joint: "rabbet",~~~~~glued: true\},\\
\hspace*{0.6em}\{parts: ["shelf\_lower", "left\_heart\_rim"],\\
\hspace*{1.2em}joint: "blind\_dado", glued: true\},\\
\hspace*{0.6em}\{parts: ["shelf\_lower", "back\_panel"],\\
\hspace*{1.2em}joint: "butt\_joint", glued: true\}\\
]\\
{\color{exComment}\# Derived realization contracts:}\\
{\color{exComment}\#~~rabbet, blind\_dado -> integral interlock (overlap \& carve)}\\
{\color{exComment}\#~~dowel\_joint~~~~~~~~-> explicit fastener~~(seated bridge)}\\
{\color{exComment}\#~~butt\_joint~~~~~~~~~-> flush contact~~~~~~(tied interface)}%
}%
}

\subsection{Geometry Harness and Verification Gates}
\label{sec:method_geometry}
\label{sec:suppl_geometry}

\paragraph{Input, interactive modeling harness, and desired output.}
This stage turns the plan into solid parts with the intended shape, size, and grain direction.
The geometry stage takes as \textbf{input} the validated assembly graph, the derived realization contract, and the user's dimensional bounds.
Operating in an isolated modeling environment, the agent writes a parametric Blender construction program and interacts with headless Blender through three brokered operations:
\begin{itemize}[leftmargin=*, nosep, topsep=2pt, itemsep=2pt]
    \item \emph{Scene execution}: this checks what the construction program actually builds. It runs the parametric construction program from a clean scene, exports each named part as a triangulated surface mesh alongside its material metadata, and returns world-space bounding boxes and any runtime errors.
    \item \emph{Geometric inspection}: this gives the agent measurements it needs to correct the geometry. It executes agent-written measurement queries on a copy of the scene to inspect exact face-to-face distances, curve tangents, or overlap volumes prior to modifying the program.
    \item \emph{Deterministic verification}: this catches invalid geometry before joint construction. It evaluates geometric and visual gates and returns structured diagnostic reports.
\end{itemize}
The blanks must meet in the right way for the planned joint to be cut.
Pairs requiring an integral interlock are positioned so the insert blank overlaps the receiver blank by the intended housing depth (\eg, $7$~mm), whereas dowel-joined and butt-joined pairs are placed in exact flush contact ($0.0$~mm clearance).
The desired \textbf{output} is a committed pristine base scene in which every part is a single watertight solid with assigned grain that passes all geometric and visual checks.

\paragraph{Grain resolution and verification gates.}
Wood responds differently along and across its fibers, so its grain direction must be defined consistently.
Each wooden part $\Omega_i$ specifies its grain direction as a principal-axis keyword (\textit{length} or \textit{width}) or a 3D unit vector.
From each part's volume-weighted central inertia tensor, the verifier resolves the local orthotropic grain frame $\mathbf{R}_i = [\mathbf{e}_L, \mathbf{e}_R, \mathbf{e}_T]_i$ and applies five checks:
\begin{itemize}[leftmargin=*, nosep, topsep=2pt, itemsep=2pt]
    \item \emph{Grain alignment}: this rejects a grain direction that cuts through the thickness of a flat board. On flat boards (shortest principal extent $\le \tfrac{1}{3}$ of the middle extent), a longitudinal grain axis $\mathbf{e}_L$ tilting more than $10^\circ$ out of the board plane fails the check.
    \item \emph{Manifold validity}: this ensures that each part defines a solid suitable for cutting and meshing. Each part must be a single connected solid with positive signed volume and no non-manifold edges, self-intersections, or sliver triangles thinner than $10\,\mu$m.
    \item \emph{Part attachment}: this catches gaps between parts that the plan says should connect. Every connected pair must touch within $1$~mm surface-to-surface distance.
    \item \emph{Collision-free placement}: this catches unintended overlap between parts. Interior penetration must be $\le 0.1$~mm outside planned interlock overlaps.
    \item \emph{Resemblance review}: this checks that the modeled assembly retains the intended appearance. It compares orthographic clay renders and a camera-matched view against the reference checklist.
\end{itemize}

\suppExBox{Example B.2 — Geometry Stage (\textit{Heart} Bookshelf)}{%
\textbf{Input:} Assembly graph + realization contract ($7$~mm stock overlap at blind dados).\\[2pt]
\textbf{Parametric Construction Program} (Excerpt):\\
{\ttfamily
{\color{exComment}\# Extrude 18 mm curved heart rim along Y (depth = 280 mm)}\\
rim\_pts = sample\_heart(side="L", w=0.90, h=1.20, t=0.018)\\
rim = extrude("left\_heart\_rim", rim\_pts, y=(-0.14, 0.14))\\
rim.grain = "length"\\[1pt]
{\color{exComment}\# Lower deck at z = 0.38 m; ends extend 7 mm into rims}\\
shelf = make\_board("shelf\_lower", x=(-0.367, 0.367),\\
\hspace*{11.4em}y=(-0.130, 0.140), z=(0.380, 0.398))\\
shelf.grain = "length"~~{\color{exComment}\# -> e\_L=(1,0,0), e\_R=(0,0,1)}%
}\\[3pt]
\textbf{Verification Output}:\\
{\ttfamily
Part "shelf\_lower":\\
\hspace*{0.6em}bounds: [-0.367, 0.367] x [-0.130, 0.140] x [0.380, 0.398] m\\
\hspace*{0.6em}manifold\_validity: PASS | grain\_alignment: PASS (0.0 deg)\\
\hspace*{0.6em}part\_attachment:~~~PASS (gap 0.0 mm) | collision: PASS%
}%
}

\subsection{Joint Creation, Domain Skills, and Meshing}
\label{sec:method_joints}
\label{sec:suppl_joints}

\paragraph{Input, pristine-scene replay, and desired output.}
Rebuilding joints from untouched blanks prevents old cuts from corrupting later revisions.
The joint stage takes as \textbf{input} the pristine part blanks, the realization contract, and a library of domain joinery skills.
Every execution of the joint construction program replays from a fresh copy of the pristine geometry scene so Boolean cuts never accumulate across edits, while a transform guard verifies that no host part's world transform or outer bounding box drifted.
Its \textbf{output} is the realized post-joinery assembly $\{\Omega_i\}_{i=1}^P$ in which every carved socket is refilled by its mating part, every solid is volume-meshable by Gmsh, and all mating faces are classified into glued or dry contact patches $\{\Gamma_q^{\mathrm{glue}}, \Gamma_q^{\mathrm{dry}}\}_{q=1}^Q$.

\paragraph{Summary of joint creation and clean-cut skills.}
These skills help the agent build joints that fit and can transmit the intended loads.
The joint stage uses modular procedural skills and analytical mechanical evaluators for curved or oblique members:
\begin{itemize}[leftmargin=*, nosep, topsep=2pt, itemsep=2pt]
    \item \textbf{Per-joint domain skills}: these connect each joint's shape to its fit and estimated load capacity. The skills cover dado, rabbet, mortise-and-tenon, half-lap, dovetail, and dowel families (Fig.~\ref{fig:suppl_joint_types}); each skill provides (i)~verified Boolean construction rules enforcing four geometric invariants—\emph{blanks overlap prior to cutting}, \emph{zero clearance on mating faces}, \emph{a single cutter geometry shared by both parts} (\eg, subtracting the receiver housing using an exact copy of the finished insert), and \emph{cutter overshoot ($1\,\mu$m--$0.1$~mm) restricted to open outer faces}; (ii)~analytical C24 timber design rules; and (iii)~a read-only geometric and mechanical evaluator that measures the realized cheek area, housing floor, engagement depth, remaining back-wall thickness, and relative grain angle on the cut meshes, and estimates dry and glued capacities across six local load components (\emph{push-in}, \emph{pull-out}, \emph{cheek bearing}, \emph{in-plane slide}, \emph{out-of-plane tilt}, and \emph{twist}).
    \item \textbf{Seated dowel construction}: this makes the dowel and its holes match so their contact can transfer load. For dowel connections, a procedural builder detects the shared contact patch (or principal-axis overlap up to $60^\circ$ for oblique meets), places 16-segment polygonal dowel cylinders with a shared angular phase ($0.1234$~rad) and aligned orientation frame, and subtracts matching bores with a $1\,\mu$m cap overshoot so dowel and socket facets match vertex-for-vertex with zero clearance.
    \item \textbf{Surface-quality and seating verification skills}: these catch damaged surfaces and joints whose mating parts do not fully seat. Because chained Booleans on rotated or flush boards often leave degenerate triangles or slivers that cause tetrahedralization to fail, a surface auditor screens meshes in seconds for zero-area faces ($<10^{-3}$~mm$^2$), slivers (altitude $<10\,\mu$m), shallow dihedral folds ($0.5^\circ$--$10^\circ$), and shallow dry-joint angles ($<20^\circ$). Simultaneously, a signed-distance voxel seating check (Fig.~\ref{fig:joint_verifier}) verifies that every volume carved from a pristine host blank is refilled by its mating part, preventing empty slots or unseated tenons.
\end{itemize}

\paragraph{Summary of meshing skills and pre-physics mesh gates.}
The physics solver needs a valid volume mesh to compute stresses inside each part.
The joint verification gate therefore executes a guarded surface cleanup followed by an automated tetrahedralization pipeline:
\begin{itemize}[leftmargin=*, nosep, topsep=2pt, itemsep=2pt]
    \item \textbf{Guarded surface cleanup}: this removes tiny mesh defects while preserving the designed shape. On any part containing sliver or zero-area triangles, the cleanup pass merges duplicate vertices within $1\,\mu$m, dissolves degenerate edges, and collapses short sliver edges only when vertex motion stays $\le 5\,\mu$m, double-precision surface Hausdorff deviation stays $\le 20\,\mu$m, and no adjacent face normal flips.
    \item \textbf{Independent tetrahedralization and 42-attempt fallback ladder}: these retries handle meshing difficulties before asking the agent to change the geometry. Each solid $\Omega_i$ is volume-meshed independently in Gmsh into linear four-node tetrahedra $\{E_e\}_{e=1}^{N_e}$ over $N_v$ vertices $\{\mathbf{x}_a\}_{a=1}^{N_v}$ and $N_t$ boundary triangles $\{T_k\}_{k=1}^{N_t}$ at a nominal $h = 20$~mm target size ($2$~mm in joint regions with a $12$~mm transition under local refinement). If a part fails initial meshing, the mesher automatically steps through feature-classification angles ($20^\circ \to 10^\circ$; prioritizing $10^\circ$ on dry-jointed designs so shallow folds are not merged asymmetrically), seven rigid coordinate offsets ($0$ and $\pm 0.5\,h$ along each axis), and three 2D/3D meshing algorithm pairs (up to 42 attempts per part), verifying positive element volumes $V_e > 0$ and a $2\times 10^6$-vertex assembly limit. If all attempts fail, the mesher reports the exact 3D coordinates of the offending $<10^\circ$ dihedral fold or $<0.1^\circ$ sliver triangle back to the joint agent.
\end{itemize}

\suppExBox{Example B.3 — Joints, Domain Skills, \& Pre-Physics Meshing}{%
\textbf{Input:} Pristine part solids, realization contract, and dado domain skill.\\[2pt]
\textbf{Joint Program \& Analytical Skill Evaluation}:\\
{\ttfamily
{\color{exComment}\# Cut blind housing in rim using exact copy of shelf\_lower}\\
subtract(target=left\_heart\_rim, cutter=copy(shelf\_lower))\\[2pt]
Seating check (pristine vs. realized solids):\\
\hspace*{0.6em}PASS: all carved volumes refilled (0 gaps, 0 overlaps)\\[2pt]
Dado capacity evaluation (shelf\_lower in left\_heart\_rim):\\
\hspace*{0.6em}geometry: 18 mm insert, 7 mm deep, 260 mm long\\
\hspace*{0.6em}back wall: 11.0 mm (>= 6 mm OK) | bonded area: 12,480 mm\^{}2\\
\hspace*{0.6em}glued: push 5.1 kN | pull 1.08 kN | bear 0.81 kN | tilt 3.5 Nm\\
\hspace*{0.6em}dry:~~~push 5.4 kN | pull 0.00 kN | bear 1.80 kN | tilt 2.6 Nm%
}\\[3pt]
\textbf{Pre-Physics Verification Output}:\\
{\ttfamily
joint\_seating: PASS (100\% refilled) | solid\_validity: PASS\\
volume\_mesh:~~~PASS (Gmsh 20 mm tetrahedra, min V\_e > 0)%
}%
}

\subsection{Physical Specification, Supports, and Query Grounding}
\label{sec:method_physics}
\label{sec:suppl_physics}

\paragraph{Input, mesh abstraction, and Pass 1 scenario planning.}
Separating test design from surface selection keeps the intended loading clear before it is mapped onto the mesh.
The Physics stage takes as \textbf{input} the tetrahedralized assembly mesh and decouples usage-scenario formulation (Pass~1) from boundary-condition grounding (Pass~2; Fig.~\ref{fig:physics_stage}).
From the volume mesh, the pipeline constructs two compact text abstractions so the language model never processes raw vertex or element arrays (\eg, $188{,}738$ boundary triangles $\{T_k\}$ on a 9-part shelf compress to $\sim 16$~KB of structured text):
\begin{enumerate}[leftmargin=*, nosep, topsep=2pt, itemsep=2pt]
    \item \textbf{Part Table}: this gives the agent a compact view of the assembly for planning tests. It lists each part's size, world bounding box, and touching mates.
    \item \textbf{Surface Patch Inventory}: this gives the agent named surfaces on which to place loads and supports. It partitions exposed structural-host boundary triangles $\{T_k\}$—while preserving each triangle's parent tetrahedron $E_e$ and solver face index—in two steps: (i)~triangles with at least two of four midpoint-subdivided area-quadrature samples within the $2$~mm contact tolerance of a mate are grouped into named inter-part contact patches ($\langle$\textit{part}$\rangle$\textit{.contact\_}$\langle$\textit{mate}$\rangle$); and (ii)~remaining exposed triangles are segmented across $<35^\circ$ dihedral edges and fitted to geometric primitives labeled \textit{top}, \textit{bottom}, \textit{left}, \textit{right}, \textit{front}, \textit{back} (with numeric suffixes for coplanar splits), cylindrical \textit{bore}, or general \textit{face}.
\end{enumerate}
Scenario planning turns intended use into concrete loading tests.
In \textbf{Pass~1}, the scenario agent reads the brief, Part Table, and a \textbf{design-load basis skill} encoding furniture standards (ISO~7170 storage loads of $0.65$~kg/dm$^2$ for strength and $0.325$~kg/dm$^2$ for stability, EN~16121/16122 shelf loads of $1.5$--$2.0$~kg/dm$^2$, book line loads of $22$--$45$~kg/m, and ASTM~F2057 tip-over pulls) and proposes 6--12 scenarios.
Each scenario describes its loads and supports in words, without patch names, and sets a load-duration class, which selects $k_{\mathrm{mod}}$ (Sec.~\ref{sec:suppl_eurocode}), and its deflection limits $u_{\mathrm{abs}}$ and $r_{\mathrm{span}}$ (Sec.~\ref{sec:suppl_qualification}).
After Pass~2 has resolved the loads and before the scenarios are frozen, a feasibility screen rejects any scenario whose lateral push or overturning moment would slide or tip even a design that fills half of the task's allowed space with wood; the scenario agent then revises the rejected scenario.

\paragraph{Pass 2 declarative surface queries and physics support skills.}
This step applies each test to the intended physical surfaces and checks that the selection is correct.
In \textbf{Pass~2}, an isolated pass receives a single scenario's physical description and the Surface Patch Inventory (without the design plan or construction code) and emits declarative region selectors evaluated through the filter chain
\textit{parts/patches}~$\to$ \textit{contact}~$\to$ \textit{normal}~$\to$ \textit{side}~$\to$ \textit{where}~$\to$ \textit{footprint}~$\to$ \textit{components},
validated against an \textit{expect} assertion block (connected-component count, outward normal alignment, and surface area range).
A selector that fails its assertions is returned to the agent with a measurement of what it did select and which filter emptied it.
Each load is a mass (weight $9.81$~N/kg along $-z$) or a force with a given direction.
Selected triangles $\mathcal{T}_\ell \subset \{T_k\}$ (with total area $A_\ell = \sum_{T_k \in \mathcal{T}_\ell} A_k$) distribute each scenario load $\mathbf{F}_\ell$ to solver vertices by tributary area $w_a$ into nodal forces $\mathbf{f}_a = (w_a / A_\ell)\mathbf{F}_\ell$ (Eq.~\eqref{eq:load_transfer_main}, quantized into 16 area-quantile vertex sets and rescaled so that $\sum_a \mathbf{f}_a = \mathbf{F}_\ell$ exactly) and record a spatial \emph{load anchor} (target parts, bounding box, centroid, area, and normal) to enforce test continuity across revisions.

\paragraph{Summary of physical support and interface modeling.}
These models determine where the assembly can receive support and how forces pass between its parts.
We distinguish room supports from connections within the furniture:
\begin{itemize}[leftmargin=*, nosep, topsep=2pt, itemsep=2pt]
    \item \textbf{Unilateral floor and wall supports:} this lets the simulation test sliding, lifting, and tipping against the stated supports. When the brief states that the floor (and any wall) can only push back, as all ten benchmark briefs do, the supplied room surfaces are modeled as rigid fixed slabs in unilateral contact (normal penalty $5\times 10^{10}$~Pa/m) with part faces within $5$~mm; the floor has friction $\mu = 0.3$, and walls are frictionless, as the two wall tasks state. Pass~2's support selectors then only mark the faces that rest on the floor, and nothing is clamped (without such a statement, they would be fixed in all three directions). Weak stabilization springs ($1$~N/m in total per part and axis, split over its extreme vertices) prevent pre-contact rigid-body singularity, and the solver applies self-weight in Step~1 to seat all contacts before ramping scenario loads $\{\mathbf{F}_\ell\}$ in Step~2.
    \item \textbf{Plane-split glued ties and facing-split dry contacts:} splitting contacts by face keeps forces on the intended mating surfaces around corners. Touching part pairs on a declared glued joint $J_m$ with $\ge 100$~mm$^2$ of exact polygon overlap (within $0.25$~mm) form glued patches $\Gamma_q^{\mathrm{glue}}$ coupled by tied constraints ($\mathbf{u}_a^{\mathrm{slave}} = \mathbf{u}^{\mathrm{master}}(\mathbf{x}_a)$) without node adjustment, partitioned into one tie per coplanar master plane so master-surface projection never wraps around housing corners. All remaining touching pairs (declared dry joints, overlaps $<100$~mm$^2$, or incidental contacts) form dry patches $\Gamma_q^{\mathrm{dry}}$ modeled as wood-on-wood frictional contacts ($\mu = 0.3$, with the same normal penalty), partitioned by facing normal within $20^\circ$ with initial gap closing restricted to slave vertices within the $0.25$~mm fit tolerance so corner elements never invert across opposing tenon or dovetail flanks.
\end{itemize}

\suppExBox{Example B.4 — Physics Pass 1 (Scenarios) \& Pass 2 (Surface Queries)}{%
\textbf{Input} (Surface Patch Inventory Excerpt):\\
{\ttfamily
shelf\_lower.top~~~~~~~~~~~~~~~~~~~~n=(0,0,+1) A=0.194 m\^{}2\\
shelf\_lower.contact\_left\_heart\_rim n=(-1,0,0) A=0.012 m\^{}2\\
base\_plinth.bottom~~~~~~~~~~~~~~~~~n=(0,0,-1) A=0.084 m\^{}2%
}\\[3pt]
\textbf{Pass 1 Output} (Usage Scenario — physical intent only, no patch IDs):\\
{\ttfamily
\{name: "lower\_shelf\_payload", load\_duration: "long\_term",\\
~description: "18 kg books on 0.50x0.24 m center patch\\
\hspace*{1.2em}of shelf\_lower; freestanding on the floor.",\\
~acceptance: \{deflection: \{max\_deflection\_m: 0.005,\\
\hspace*{8.4em}max\_span\_ratio: 240\}\}\}%
}\\[3pt]
\textbf{Pass 2 Output} (Declarative Surface Query $\to$ Resolved FEA Load):\\
{\ttfamily
loads: [\{\\
\hspace*{0.6em}name: "books\_center", type: "mass", mass\_kg: 18.0,\\
\hspace*{0.6em}region: \{\\
\hspace*{1.2em}patches: ["shelf\_lower.top"], contact: "exclude",\\
\hspace*{1.2em}footprint: \{shape: "rect", size\_m: [0.50, 0.24],\\
\hspace*{8.4em}center\_frac: [0.5, 0.5]\},\\
\hspace*{1.2em}expect: \{components: 1, normal: \{axis: "+z"\}\}\\
\hspace*{0.6em}\}\\
\}],\\
fixed\_regions: [\{parts: ["base\_plinth"],\\
\hspace*{0.6em}normal: \{axis: "-z"\}, side: \{axis: "z", extreme: "min"\}\}]\\
{\color{exComment}\# Resolved T\_l: 312 tris (A\_l=0.12 m\^{}2, F\_l=(0,0,-176.6) N)}\\
{\color{exComment}\# Support: base\_plinth.bottom rests on the floor (mu=0.3)}%
}%
}

\subsection{Physics Checks, Reinforcement Skills, and Feedback Routing}
\label{sec:method_refinement}
\label{sec:suppl_refinement}

\paragraph{Summary of physics verification checks.}
These checks test stability, the strength of parts and joints, and acceptable deformation.
Each scenario undergoes a four-stage verification cascade:
\begin{enumerate}[leftmargin=*, nosep, topsep=2pt, itemsep=2pt]
    \item \textbf{Pre-solve rigid-body equilibrium screen:} this catches loss of overall balance before the more expensive stress analysis. With push-only supports, a static equilibrium screen runs before the finite element solve and checks net uplift, horizontal sliding ($F_h > \mu F_v$ with $\mu = 0.3$, accounting for wall stops), overturning of the center of pressure outside the floor support convex hull, and, on a bare floor without walls, coupled push-twist floor spinning via a linear program over admissible compressive floor pressures. A failing scenario is not solved; it is recorded as a failed stability check, and the inspector chooses the repair stage (below).
    \item \textbf{Solver qualification and automatic recovery:} this guards against treating a numerical failure as a trustworthy strength prediction. A completed finite element solve is qualified only if Newton iterations converged, vertex displacements $\|\mathbf{u}_a\|$ remained below the $0.1$~m sanity bound, and no contact pressure fell below $-2$~kPa (artificial tension, corresponding to a $40$~nm numerical gap). A contact solve that does not converge is a physical result (the assembly slides or tips, or a dry joint opens) and fails the scenario without a retry. Numerical failures are retried: nonpositive-Jacobian element errors retry once without initial contact adjustment; forces that turn NaN, after which CalculiX usually crashes, retry with load increments $0.07$ and $0.033$; a solver preset whose increments do not converge is retried with the input deck's own increments; a failure traced to tied interfaces held by fewer than three nodes or over a tied span under $1$~mm (``hinge ties'') triggers a one-time $10$~mm uniform remesh when the mesh is coarser; and thin-tetrahedron glue-moment artifacts (where a single-connection part's glue moment exceeds $3\times$ its static lever bound) trigger a $15$~mm remesh.
    \item \textbf{Member and deflection checks:} these test whether the wood is overloaded or the assembly bends too much. Nodal stress tensors $\{\boldsymbol{\sigma}_a\}$ ($a \in \Omega_i$) are rotated into each part's grain frame $\mathbf{R}_i = [\mathbf{e}_L, \mathbf{e}_R, \mathbf{e}_T]_i$ to evaluate the six Eurocode~5 utilization ratios in Tab.~\ref{tab:suppl_c24}, each over the worst $V_{\min} = 2\,\text{cm}^3$ stressed volume of the part; the largest of the six must satisfy $\eta(\Omega_i) \le 1$ (Sec.~\ref{sec:suppl_eurocode}), alongside global deformation ($\max_a \|\mathbf{u}_a\| \le u_{\max} = \min(u_{\mathrm{abs}}, L_{\mathrm{span}}/r_{\mathrm{span}})$, Sec.~\ref{sec:suppl_qualification}).
    \item \textbf{Glued and dry joint capacity checks:} these test whether connections can transfer their forces and moments within the adopted strength limits. Dry patches $\Gamma_q^{\mathrm{dry}}$ check compressive pressure $p(a)$ and shear $\tau(a)$ against $(S_b, S_s)$ over the worst $A_{\min} = 2\,\text{cm}^2$ compressed patch (Eq.~\eqref{eq:dry_utilization}). Glued patches $\Gamma_q^{\mathrm{glue}}$ check $(\sigma_t(a), \tau_\parallel(a), \tau_\perp(a))$ against $(S_t, S_\parallel, S_\perp)$ (side-grain vs.\ $30^\circ$ end-grain rule, Eq.~\eqref{eq:glued_utilization}) using the larger of: (i)~the local patch utilization $\eta_q^{\mathrm{loc}}$ over the worst $A_{\min} = 5\,\text{cm}^2$ area, and (ii)~the \emph{whole-patch utilization} $\eta_q^{\mathrm{whole}}$, reconstructed from the net reaction $\mathbf{R}_q = \sum_{a \in \Gamma_q^{\mathrm{glue}}}\mathbf{r}_a$ and moment $\mathbf{M}_q = \sum_{a \in \Gamma_q^{\mathrm{glue}}}(\mathbf{x}_a - \bar{\mathbf{x}}_q)\times\mathbf{r}_a$ about patch centroid $\bar{\mathbf{x}}_q$ (Eq.~\eqref{eq:whole_joint_traction} in Sec.~\ref{sec:suppl_tractions}), requiring $\eta(J_m) = \max_{\Gamma_q \subset J_m}\max(\eta_q^{\mathrm{loc}}, \eta_q^{\mathrm{whole}}) \le 1$.
\end{enumerate}

\definecolor{suppGlue}{rgb}{0.902,0.624,0.0}\definecolor{suppDry}{rgb}{0.0,0.447,0.698}\definecolor{suppEdit}{HTML}{B9DBB9}\definecolor{suppEditLine}{HTML}{5C9A64}
\begin{figure*}[p]
  \centering
  \noindent\parbox[b]{1.369in}{\centering\scriptsize Input: pen drawing\\[0.5pt]\includegraphics[width=1.369in,height=1.104in]{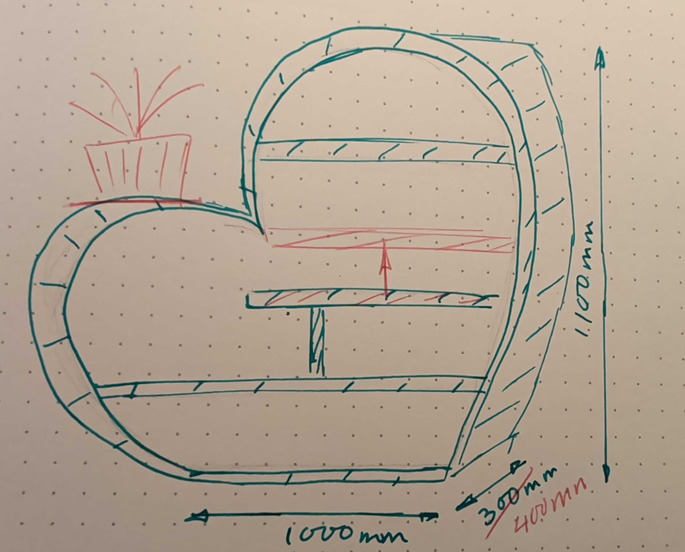}}\hspace*{0.059in}\parbox[b]{0.970in}{\centering\scriptsize Before the edit\\[0.5pt]\includegraphics[width=0.970in,height=1.104in]{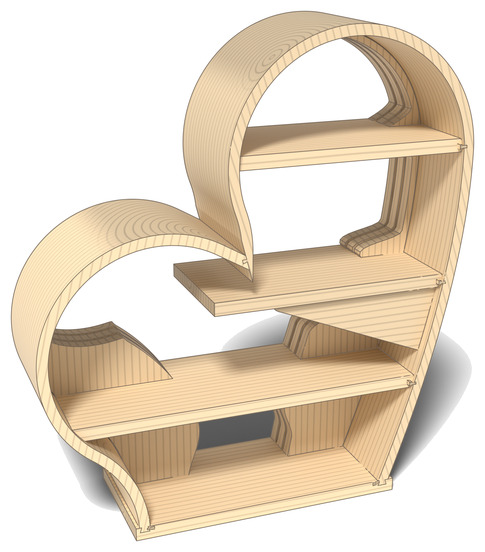}}\hspace*{0.059in}\parbox[b]{0.979in}{\centering\scriptsize Delivered design\\[0.5pt]\includegraphics[width=0.979in,height=1.104in]{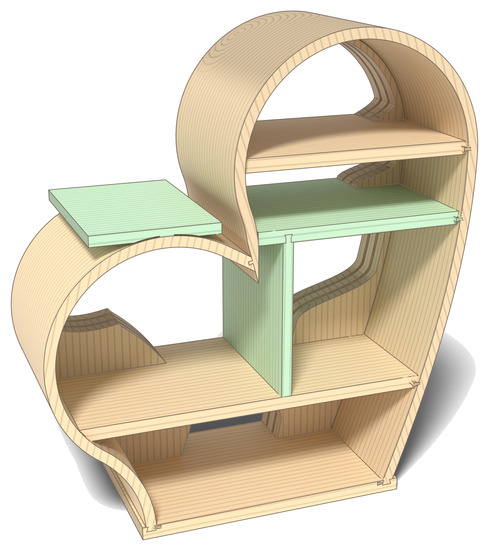}}\hspace*{0.059in}\parbox[b]{1.059in}{\centering\scriptsize Back view\\[0.5pt]\includegraphics[width=1.059in,height=1.104in]{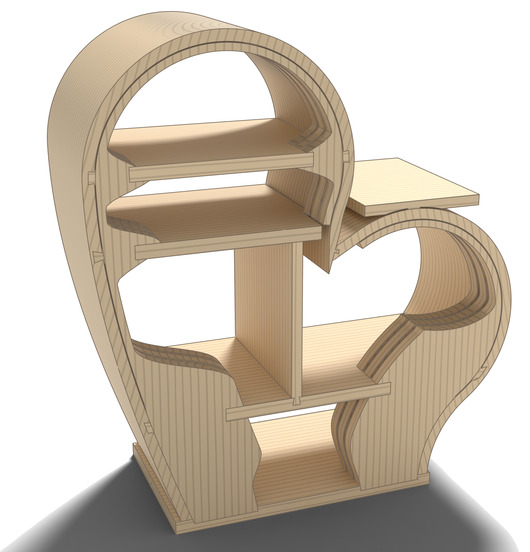}}\hspace*{0.059in}\parbox[b]{1.131in}{\centering\scriptsize Joint map (see-through)\\[0.5pt]\includegraphics[width=0.978in,height=1.104in]{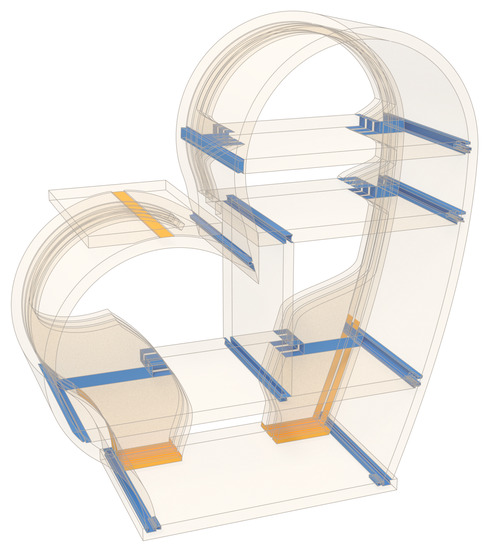}}\hspace*{0.059in}\parbox[b]{1.072in}{\centering\scriptsize Exploded view\\[0.5pt]\includegraphics[width=1.072in,height=1.104in]{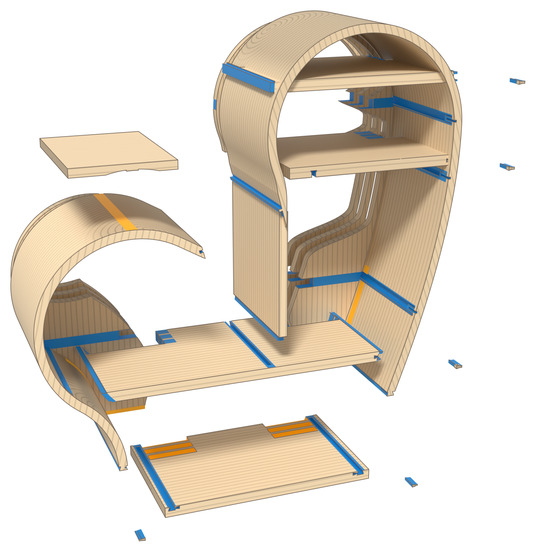}}\\[3pt]
  \parbox{6.875in}{\scriptsize \textbf{Input:} our design for the hand drawing (Fig.~\ref{fig:teaser}(c); revision 5, 21 parts, 16/16 own tests), a photo of the user's pen drawing. Red ink: a plant pot on a ledge on top of the low lobe, the middle shelf moved up, and the depth changed from 300 to 400\,mm; the drawing also adds a post under the middle shelf (teal), which the design before the edit does not have. No loads given.\quad \textbf{Design:} revision 8 (the third after the edit), 19 parts, 78.0\,dm$^3$ of wood (39.9\,kg, plywood shells at 680\,kg/m$^3$), space 1000\,$\times$\,1100\,$\times$\,400\,mm; own tests 19/19 (the 16 inherited tests, two new tests for a watered plant on the ledge, and one test added in revision 7;).}\\[2pt]
  \parbox{6.875in}{\scriptsize \textbf{Joints:} 42 part pairs (11 glued, 31 dry): \textcolor{suppGlue}{\rule{3.2pt}{3.2pt}}\,Blind dado, glued 6; \textcolor{suppDry}{\rule{3.2pt}{3.2pt}}\,Blind dado, dry 12; \textcolor{suppGlue}{\rule{3.2pt}{3.2pt}}\,Dado, glued 1; \textcolor{suppDry}{\rule{3.2pt}{3.2pt}}\,Dovetail, dry 14; \textcolor{suppGlue}{\rule{3.2pt}{3.2pt}}\,Butt joint, glued 4; \textcolor{suppDry}{\rule{3.2pt}{3.2pt}}\,Mortise and tenon, dry 5. Close-ups below: all 21 groups ({\setlength{\fboxsep}{0pt}\setlength{\fboxrule}{0.4pt}\fcolorbox{suppEditLine}{suppEdit}{\rule{0pt}{3.2pt}\hspace{3.2pt}}}\,a part changed by the edit).}\\[3pt]
  \noindent\begin{minipage}[t]{1.104in}\includegraphics[width=1.104in,height=0.905in]{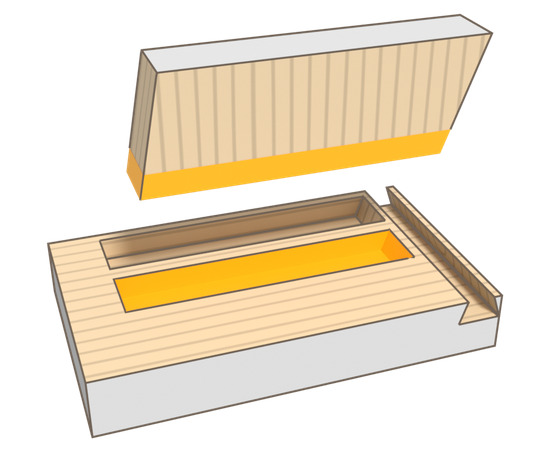}\\[1pt]{\setlength{\fboxsep}{0pt}\fcolorbox{black!35}{white}{\includegraphics[width=0.326in,height=0.360in]{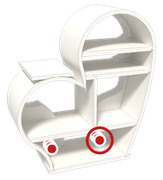}}}\hfill\raisebox{0.180in}{\parbox[c]{0.708in}{\centering\tiny \textcolor{suppGlue}{\rule{3.2pt}{3.2pt}}\,\textbf{Blind dado}, glued, $\times$6\\\textcolor{black!60}{bottom board / lobe rib}}}\end{minipage}\hspace*{0.050in}\begin{minipage}[t]{1.104in}\includegraphics[width=1.104in,height=0.905in]{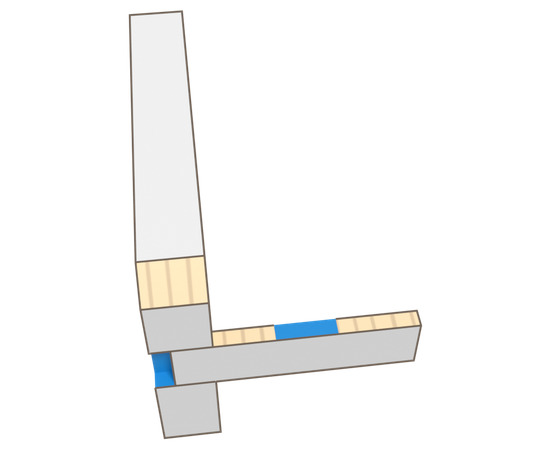}\\[1pt]{\setlength{\fboxsep}{0pt}\fcolorbox{black!35}{white}{\includegraphics[width=0.326in,height=0.360in]{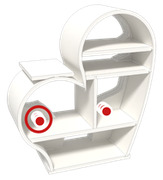}}}\hfill\raisebox{0.180in}{\parbox[c]{0.708in}{\centering\tiny \textcolor{suppDry}{\rule{3.2pt}{3.2pt}}\,\textbf{Blind dado}, dry, $\times$6\\\textcolor{black!60}{lobe rib / lower shelf}}}\end{minipage}\hspace*{0.050in}\begin{minipage}[t]{1.104in}\includegraphics[width=1.104in,height=0.905in]{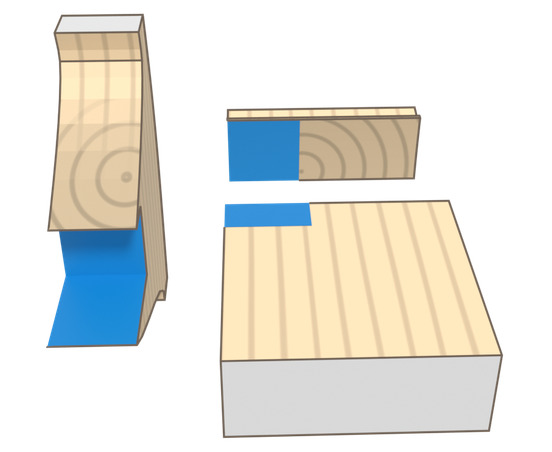}\\[1pt]{\setlength{\fboxsep}{0pt}\fcolorbox{black!35}{white}{\includegraphics[width=0.326in,height=0.360in]{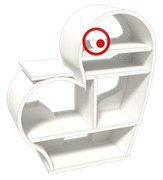}}}\hfill\raisebox{0.180in}{\parbox[c]{0.708in}{\centering\tiny \textcolor{suppDry}{\rule{3.2pt}{3.2pt}}\,\textbf{Blind dado}, dry, $\times$3\\\textcolor{black!60}{lobe rib / upper shelf}}}\end{minipage}\hspace*{0.050in}\begin{minipage}[t]{1.104in}\includegraphics[width=1.104in,height=0.905in]{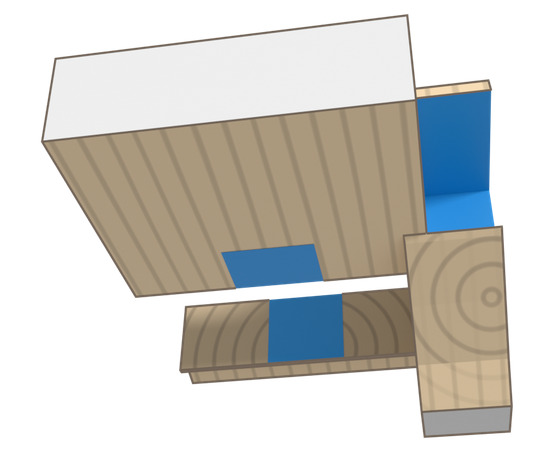}\\[1pt]{\setlength{\fboxsep}{0pt}\fcolorbox{black!35}{white}{\includegraphics[width=0.326in,height=0.360in]{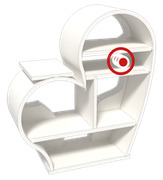}}}\hfill\raisebox{0.180in}{\parbox[c]{0.708in}{\centering\tiny \textcolor{suppDry}{\rule{3.2pt}{3.2pt}}\,\textbf{Blind dado}, dry, $\times$3\\{\setlength{\fboxsep}{0pt}\setlength{\fboxrule}{0.4pt}\fcolorbox{suppEditLine}{suppEdit}{\rule{0pt}{3.2pt}\hspace{3.2pt}}}\,\textcolor{black!60}{lobe rib / middle shelf}}}\end{minipage}\hspace*{0.050in}\begin{minipage}[t]{1.104in}\includegraphics[width=1.104in,height=0.905in]{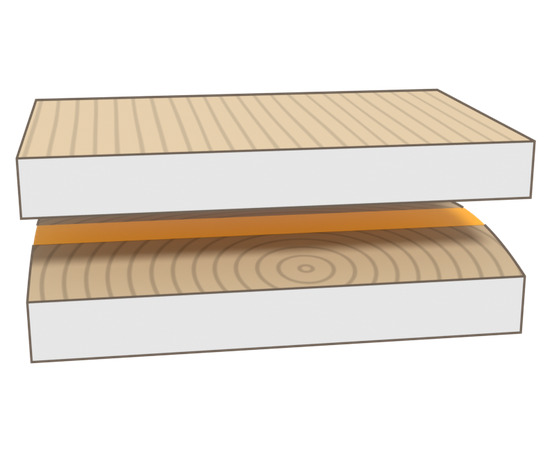}\\[1pt]{\setlength{\fboxsep}{0pt}\fcolorbox{black!35}{white}{\includegraphics[width=0.326in,height=0.360in]{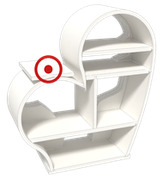}}}\hfill\raisebox{0.180in}{\parbox[c]{0.708in}{\centering\tiny \textcolor{suppGlue}{\rule{3.2pt}{3.2pt}}\,\textbf{Dado}, glued, $\times$1\\{\setlength{\fboxsep}{0pt}\setlength{\fboxrule}{0.4pt}\fcolorbox{suppEditLine}{suppEdit}{\rule{0pt}{3.2pt}\hspace{3.2pt}}}\,\textcolor{black!60}{lobe shell / plant platform}}}\end{minipage}\hspace*{0.050in}\begin{minipage}[t]{1.104in}\includegraphics[width=1.104in,height=0.905in]{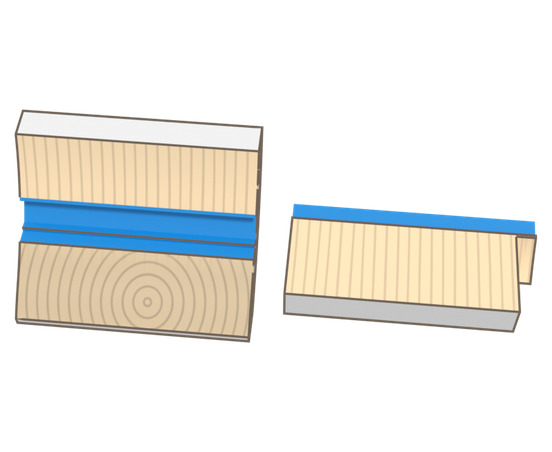}\\[1pt]{\setlength{\fboxsep}{0pt}\fcolorbox{black!35}{white}{\includegraphics[width=0.326in,height=0.360in]{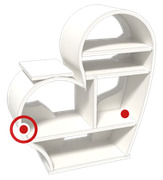}}}\hfill\raisebox{0.180in}{\parbox[c]{0.708in}{\centering\tiny \textcolor{suppDry}{\rule{3.2pt}{3.2pt}}\,\textbf{Dovetail}, dry, $\times$2\\\textcolor{black!60}{lobe shell / lower shelf}}}\end{minipage}\\[4pt]
  \noindent\begin{minipage}[t]{1.104in}\includegraphics[width=1.104in,height=0.905in]{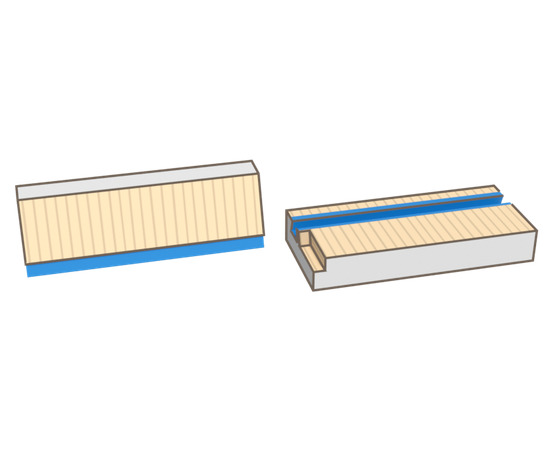}\\[1pt]{\setlength{\fboxsep}{0pt}\fcolorbox{black!35}{white}{\includegraphics[width=0.326in,height=0.360in]{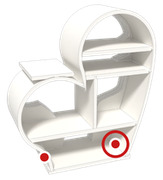}}}\hfill\raisebox{0.180in}{\parbox[c]{0.708in}{\centering\tiny \textcolor{suppDry}{\rule{3.2pt}{3.2pt}}\,\textbf{Dovetail}, dry, $\times$2\\\textcolor{black!60}{bottom board / lobe shell}}}\end{minipage}\hspace*{0.050in}\begin{minipage}[t]{1.104in}\includegraphics[width=1.104in,height=0.905in]{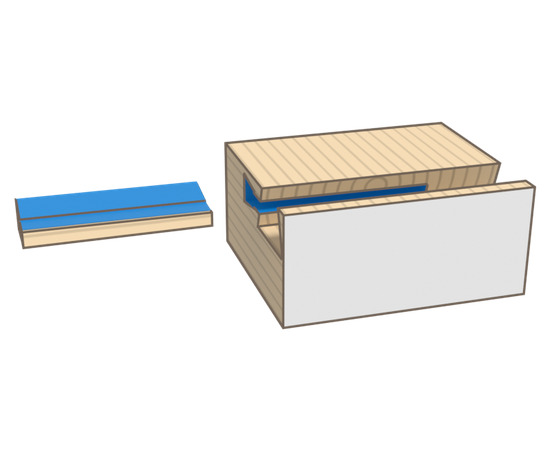}\\[1pt]{\setlength{\fboxsep}{0pt}\fcolorbox{black!35}{white}{\includegraphics[width=0.326in,height=0.360in]{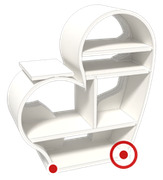}}}\hfill\raisebox{0.180in}{\parbox[c]{0.708in}{\centering\tiny \textcolor{suppDry}{\rule{3.2pt}{3.2pt}}\,\textbf{Dovetail}, dry, $\times$2\\\textcolor{black!60}{bottom board / foot stop key}}}\end{minipage}\hspace*{0.050in}\begin{minipage}[t]{1.104in}\includegraphics[width=1.104in,height=0.905in]{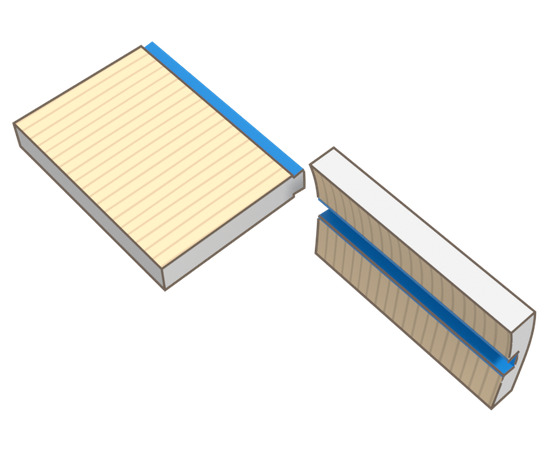}\\[1pt]{\setlength{\fboxsep}{0pt}\fcolorbox{black!35}{white}{\includegraphics[width=0.326in,height=0.360in]{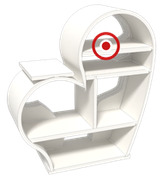}}}\hfill\raisebox{0.180in}{\parbox[c]{0.708in}{\centering\tiny \textcolor{suppDry}{\rule{3.2pt}{3.2pt}}\,\textbf{Dovetail}, dry, $\times$1\\\textcolor{black!60}{lobe shell / upper shelf}}}\end{minipage}\hspace*{0.050in}\begin{minipage}[t]{1.104in}\includegraphics[width=1.104in,height=0.905in]{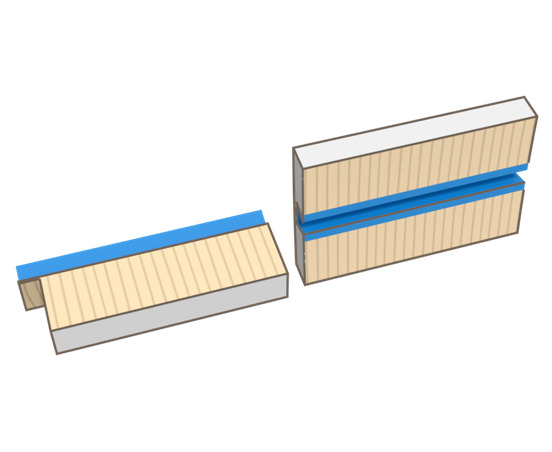}\\[1pt]{\setlength{\fboxsep}{0pt}\fcolorbox{black!35}{white}{\includegraphics[width=0.326in,height=0.360in]{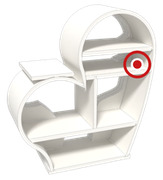}}}\hfill\raisebox{0.180in}{\parbox[c]{0.708in}{\centering\tiny \textcolor{suppDry}{\rule{3.2pt}{3.2pt}}\,\textbf{Dovetail}, dry, $\times$1\\{\setlength{\fboxsep}{0pt}\setlength{\fboxrule}{0.4pt}\fcolorbox{suppEditLine}{suppEdit}{\rule{0pt}{3.2pt}\hspace{3.2pt}}}\,\textcolor{black!60}{lobe shell / middle shelf}}}\end{minipage}\hspace*{0.050in}\begin{minipage}[t]{1.104in}\includegraphics[width=1.104in,height=0.905in]{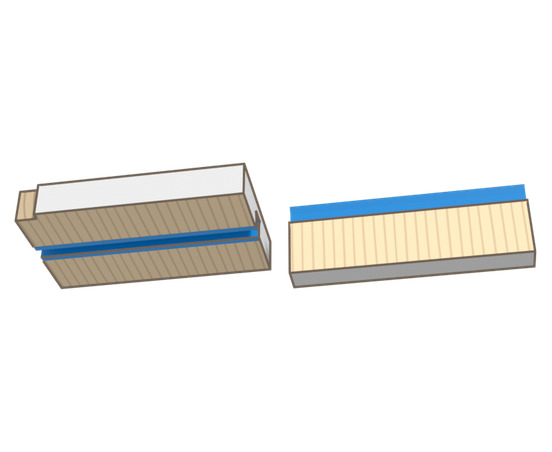}\\[1pt]{\setlength{\fboxsep}{0pt}\fcolorbox{black!35}{white}{\includegraphics[width=0.326in,height=0.360in]{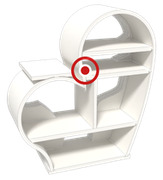}}}\hfill\raisebox{0.180in}{\parbox[c]{0.708in}{\centering\tiny \textcolor{suppDry}{\rule{3.2pt}{3.2pt}}\,\textbf{Dovetail}, dry, $\times$1\\{\setlength{\fboxsep}{0pt}\setlength{\fboxrule}{0.4pt}\fcolorbox{suppEditLine}{suppEdit}{\rule{0pt}{3.2pt}\hspace{3.2pt}}}\,\textcolor{black!60}{middle shelf / middle shelf support divider}}}\end{minipage}\hspace*{0.050in}\begin{minipage}[t]{1.104in}\includegraphics[width=1.104in,height=0.905in]{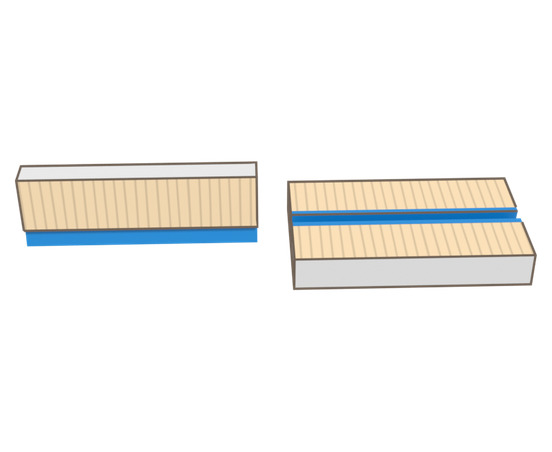}\\[1pt]{\setlength{\fboxsep}{0pt}\fcolorbox{black!35}{white}{\includegraphics[width=0.326in,height=0.360in]{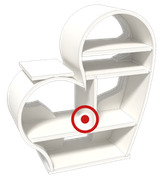}}}\hfill\raisebox{0.180in}{\parbox[c]{0.708in}{\centering\tiny \textcolor{suppDry}{\rule{3.2pt}{3.2pt}}\,\textbf{Dovetail}, dry, $\times$1\\{\setlength{\fboxsep}{0pt}\setlength{\fboxrule}{0.4pt}\fcolorbox{suppEditLine}{suppEdit}{\rule{0pt}{3.2pt}\hspace{3.2pt}}}\,\textcolor{black!60}{lower shelf / middle shelf support divider}}}\end{minipage}\\[4pt]
  \noindent\begin{minipage}[t]{1.104in}\includegraphics[width=1.104in,height=0.905in]{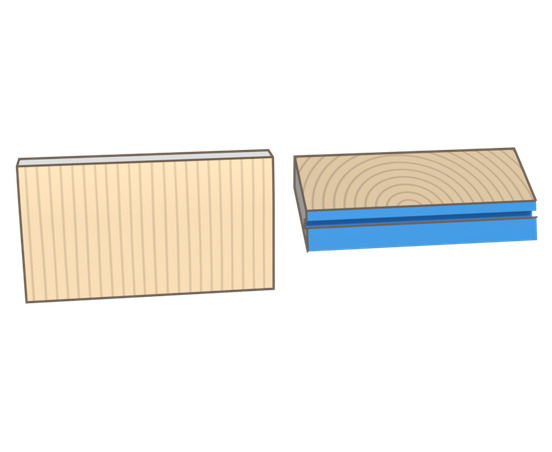}\\[1pt]{\setlength{\fboxsep}{0pt}\fcolorbox{black!35}{white}{\includegraphics[width=0.326in,height=0.360in]{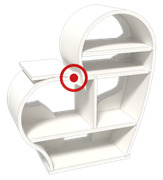}}}\hfill\raisebox{0.180in}{\parbox[c]{0.708in}{\centering\tiny \textcolor{suppDry}{\rule{3.2pt}{3.2pt}}\,\textbf{Dovetail}, dry, $\times$1\\\textcolor{black!60}{lobe shell / lobe shell}}}\end{minipage}\hspace*{0.050in}\begin{minipage}[t]{1.104in}\includegraphics[width=1.104in,height=0.905in]{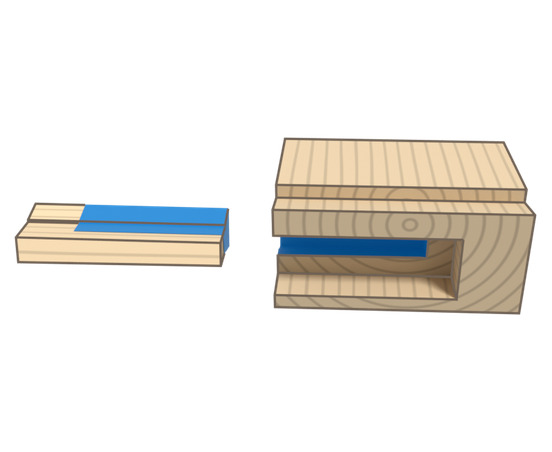}\\[1pt]{\setlength{\fboxsep}{0pt}\fcolorbox{black!35}{white}{\includegraphics[width=0.326in,height=0.360in]{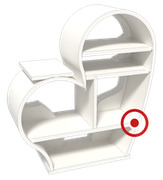}}}\hfill\raisebox{0.180in}{\parbox[c]{0.708in}{\centering\tiny \textcolor{suppDry}{\rule{3.2pt}{3.2pt}}\,\textbf{Dovetail}, dry, $\times$1\\\textcolor{black!60}{lower shelf / lower shelf stop key}}}\end{minipage}\hspace*{0.050in}\begin{minipage}[t]{1.104in}\includegraphics[width=1.104in,height=0.905in]{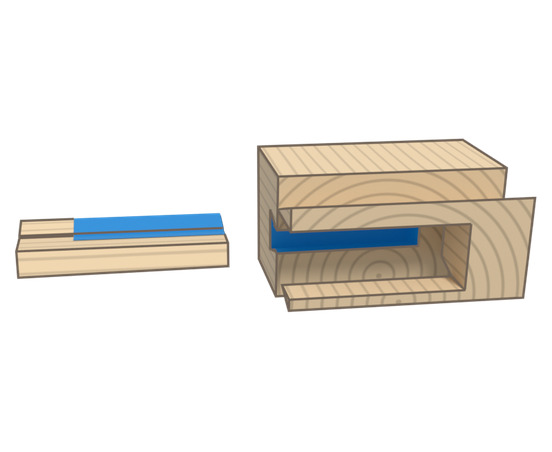}\\[1pt]{\setlength{\fboxsep}{0pt}\fcolorbox{black!35}{white}{\includegraphics[width=0.326in,height=0.360in]{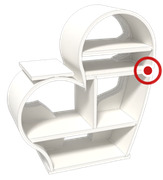}}}\hfill\raisebox{0.180in}{\parbox[c]{0.708in}{\centering\tiny \textcolor{suppDry}{\rule{3.2pt}{3.2pt}}\,\textbf{Dovetail}, dry, $\times$1\\{\setlength{\fboxsep}{0pt}\setlength{\fboxrule}{0.4pt}\fcolorbox{suppEditLine}{suppEdit}{\rule{0pt}{3.2pt}\hspace{3.2pt}}}\,\textcolor{black!60}{middle shelf / middle shelf stop key}}}\end{minipage}\hspace*{0.050in}\begin{minipage}[t]{1.104in}\includegraphics[width=1.104in,height=0.905in]{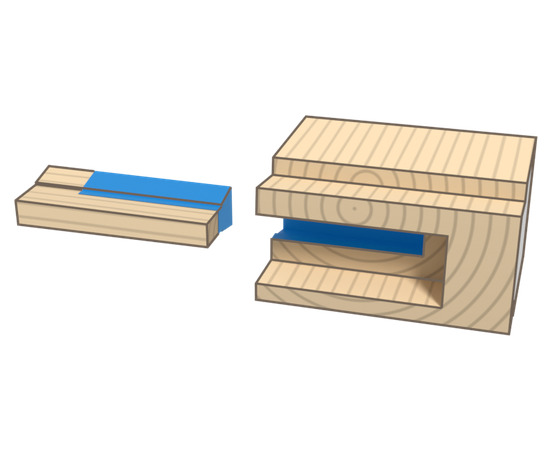}\\[1pt]{\setlength{\fboxsep}{0pt}\fcolorbox{black!35}{white}{\includegraphics[width=0.326in,height=0.360in]{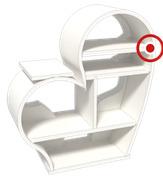}}}\hfill\raisebox{0.180in}{\parbox[c]{0.708in}{\centering\tiny \textcolor{suppDry}{\rule{3.2pt}{3.2pt}}\,\textbf{Dovetail}, dry, $\times$1\\\textcolor{black!60}{upper shelf / upper shelf stop key}}}\end{minipage}\hspace*{0.050in}\begin{minipage}[t]{1.104in}\includegraphics[width=1.104in,height=0.905in]{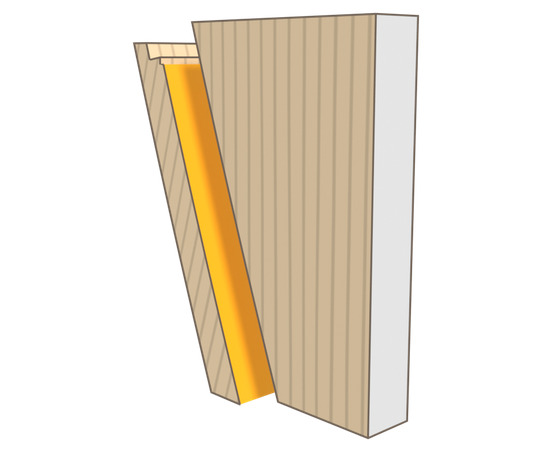}\\[1pt]{\setlength{\fboxsep}{0pt}\fcolorbox{black!35}{white}{\includegraphics[width=0.326in,height=0.360in]{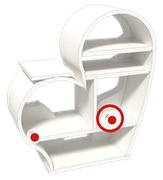}}}\hfill\raisebox{0.180in}{\parbox[c]{0.708in}{\centering\tiny \textcolor{suppGlue}{\rule{3.2pt}{3.2pt}}\,\textbf{Butt joint}, glued, $\times$4\\\textcolor{black!60}{lobe rib / lobe shell}}}\end{minipage}\hspace*{0.050in}\begin{minipage}[t]{1.104in}\includegraphics[width=1.104in,height=0.905in]{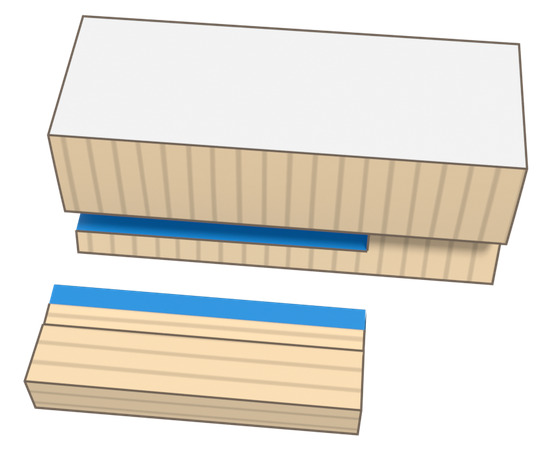}\\[1pt]{\setlength{\fboxsep}{0pt}\fcolorbox{black!35}{white}{\includegraphics[width=0.326in,height=0.360in]{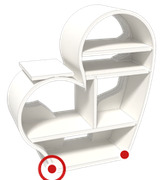}}}\hfill\raisebox{0.180in}{\parbox[c]{0.708in}{\centering\tiny \textcolor{suppDry}{\rule{3.2pt}{3.2pt}}\,\textbf{Mortise and tenon}, dry, $\times$2\\\textcolor{black!60}{foot stop key / lobe shell}}}\end{minipage}\\[4pt]
  \noindent\begin{minipage}[t]{1.104in}\includegraphics[width=1.104in,height=0.905in]{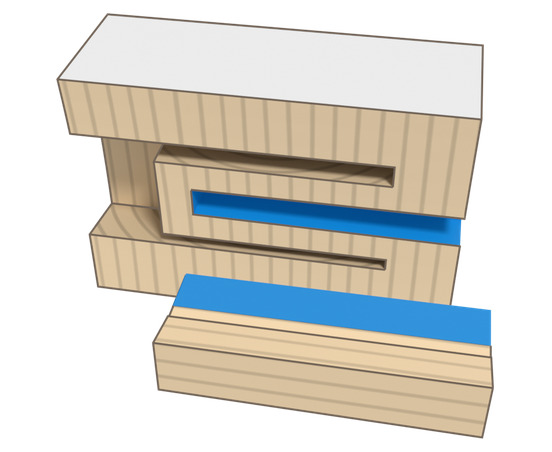}\\[1pt]{\setlength{\fboxsep}{0pt}\fcolorbox{black!35}{white}{\includegraphics[width=0.326in,height=0.360in]{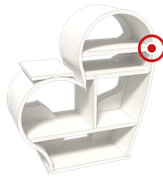}}}\hfill\raisebox{0.180in}{\parbox[c]{0.708in}{\centering\tiny \textcolor{suppDry}{\rule{3.2pt}{3.2pt}}\,\textbf{Mortise and tenon}, dry, $\times$1\\\textcolor{black!60}{lobe shell / upper shelf stop key}}}\end{minipage}\hspace*{0.050in}\begin{minipage}[t]{1.104in}\includegraphics[width=1.104in,height=0.905in]{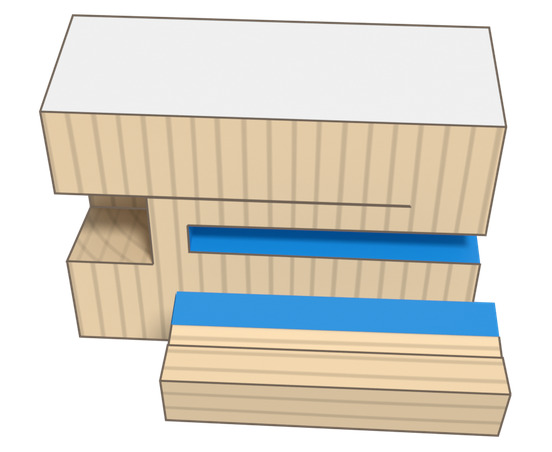}\\[1pt]{\setlength{\fboxsep}{0pt}\fcolorbox{black!35}{white}{\includegraphics[width=0.326in,height=0.360in]{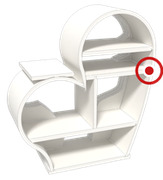}}}\hfill\raisebox{0.180in}{\parbox[c]{0.708in}{\centering\tiny \textcolor{suppDry}{\rule{3.2pt}{3.2pt}}\,\textbf{Mortise and tenon}, dry, $\times$1\\{\setlength{\fboxsep}{0pt}\setlength{\fboxrule}{0.4pt}\fcolorbox{suppEditLine}{suppEdit}{\rule{0pt}{3.2pt}\hspace{3.2pt}}}\,\textcolor{black!60}{lobe shell / middle shelf stop key}}}\end{minipage}\hspace*{0.050in}\begin{minipage}[t]{1.104in}\includegraphics[width=1.104in,height=0.905in]{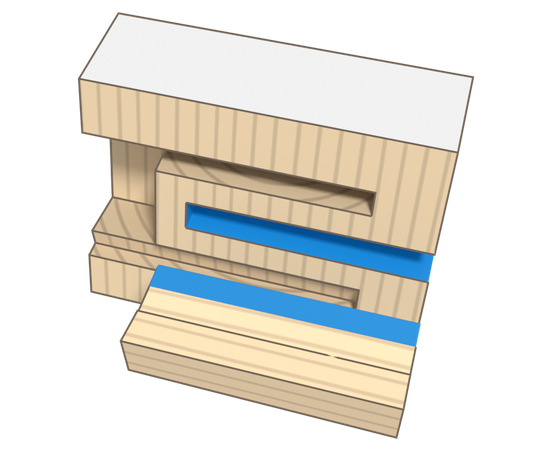}\\[1pt]{\setlength{\fboxsep}{0pt}\fcolorbox{black!35}{white}{\includegraphics[width=0.326in,height=0.360in]{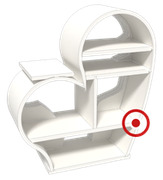}}}\hfill\raisebox{0.180in}{\parbox[c]{0.708in}{\centering\tiny \textcolor{suppDry}{\rule{3.2pt}{3.2pt}}\,\textbf{Mortise and tenon}, dry, $\times$1\\\textcolor{black!60}{lobe shell / lower shelf stop key}}}\end{minipage}\hspace*{0.050in}\hspace*{1.104in}\hspace*{0.050in}\hspace*{1.104in}\hspace*{0.050in}\hspace*{1.104in}\\[4pt]
  \caption{\textbf{Edit of the hand-drawing design} (Fig.~\ref{fig:teaser}(d)): input, the delivered revision, and all of its joints (GPT-Sol~6.1 at high reasoning effort). The edit raises the middle shelf by 150\,mm and carries it on a new upright with a dry sliding dovetail at each end (replacing the four webs under the old shelf), and glues a new plant ledge to the crown of the low lobe through a fitted underside; the shells, the bottom board, and the shelves are 100\,mm deeper. {\setlength{\fboxsep}{0pt}\setlength{\fboxrule}{0.4pt}\fcolorbox{suppEditLine}{suppEdit}{\rule{0pt}{3.2pt}\hspace{3.2pt}}}\,parts added or moved by the edit.}
  \label{fig:suppl_teaser_edit}
\end{figure*}

\input{figures/user_edits}

\paragraph{Diagnostic distillation, inspector loop, and structural reinforcement skill.}
The brief helps the repair agent locate the cause of failure and choose a targeted change.
Because raw solver outputs span $1$--$5$~MB per revision while only $\sim 1\%$ of part and joint checks approach failure, the diagnostic distiller condenses the results into a short diagnostic brief (parts and joints with utilization at least $0.8$, at most 20 rows per list) and a cross-revision history ledger.
For up to four failing glue lines at joints that a joint skill covers, it decomposes the joint load into six joint-frame components (push, bear, and slide forces; tilt, swing, and twist moments).
The brief distinguishes true \emph{whole-joint overloads} ($\eta_q^{\mathrm{whole}} > 1$, which require deeper moment levers or additional supports) from \emph{local-only $5\,\text{cm}^2$ peaks} ($\eta_q^{\mathrm{loc}} > 1 \ge \eta_q^{\mathrm{whole}}$, typically caused by a stiff divider glued onto a flexing deck, best resolved by leaving that non-structural interface dry or stiffening the deck).
A diagnostic inspector agent (an LLM agent session that reads the brief, the ledger, and the result files), equipped with a \textbf{structural reinforcement skill}, analyzes the governing failure mode and consults the skill's look-preserving reinforcement hierarchy, which is advice rather than a gate:
\begin{enumerate}[leftmargin=*, nosep, topsep=2pt, itemsep=2pt]
    \item Leave moment-attracting non-structural glue lines dry to avoid unnecessary moment transfer.
    \item Deepen existing joint housings to increase engagement between the parts.
    \item Add short $80$~mm hidden support knees under thick glued decks to brace their connections.
    \item Add mid-depth rear shear webs behind the front silhouette to resist sideways distortion.
    \item Widen limb roots or add front/rear edge stiffeners to reduce bending of a flexible trunk.
    \item As a last resort, add exposed vertical posts to shorten unsupported spans.
\end{enumerate}
A helper of the skill measures the front and side silhouette area each option adds.

\paragraph{Earliest-owner routing and write-once semantic context.}
Routing sends each repair to the stage that can make it while preserving the test conditions across revisions.
The inspector outputs a structured repair proposal: a diagnosis, an outcome (fix, infeasible test, model problem, or pipeline defect), and one or more repair options.
Each option names the stages it changes along \textit{Planning}~$\to$ \textit{Geometry}~$\to$ \textit{Joints}~$\to$ \textit{Physics} and quantitative geometric targets (minimum contact area between two parts in mm$^2$, minimum wall thickness inside a box in mm, part extent along an axis in mm, and mass in kg).
Code, not the agent, starts the next revision at the earliest stage of the recommended option, and the joint verification gate of that revision measures the targets on the final parts (with a $2\%$ tolerance).
An infeasible test, a pipeline defect, or a second physics-only restart with unchanged solve inputs stops the run; if the inspector itself fails, an LLM router chooses the stage instead.
A stage whose inputs conflict with its own measurements may push the change back to an earlier stage or to the inspector, with the measurement.
If a joint repair requires blanks that the current geometry does not provide, such as thicker stock, the joint stage asks \emph{Geometry} once per revision to change them and continues from its working file; a second request in the same revision becomes a push-back.
Every completed revision is archived in a write-once semantic snapshot that strips raw mesh and solver arrays and renders while preserving the plan, construction programs, and frozen scenario contract—so subsequent revisions apply the same loads (magnitude, direction, and anchor), with their surface selectors re-bound to the updated geometry through the anchors.

\paragraph{Stop rule and delivery.}
A fixed stopping rule limits computation and defines which completed design is delivered.
A run ends when a revision passes all of its own tests or after 10 automatic revisions.
It delivers the best finished revision, ranked by the share of its own tests passed, then by the smallest worst over-limit ratio, then by resemblance to the reference, and then by mass.

\suppExBox{Example B.5 — Physics Checks, Diagnostic Brief, \& Repair Routing}{%
\textbf{Distilled Diagnostic Brief} (Revision~2):\\
{\ttfamily
Scenario "lower\_shelf\_payload": qualified=TRUE | stability=PASS\\
Members (EC5, V\_min=2 cm\^{}3):\\
\hspace*{0.6em}shelf\_lower:~~~~eta(Omega\_i)=0.31 PASS\\
\hspace*{0.6em}left\_heart\_rim: eta(Omega\_i)=0.42 PASS\\
Joints~~(EC5, A\_min=5 cm\^{}2):\\
\hspace*{0.6em}FAIL: shelf\_lower <-> left\_heart\_rim (eta(J\_m) = 3.38)\\
\hspace*{3.6em}eta\_q\^{}loc = 3.38 (5 cm\^{}2) | eta\_q\^{}whole = 2.28\\
\hspace*{0.6em}joint loads: push -125 N | bear 101 N | tilt 6.70 N m\\
\hspace*{0.6em}diagnosis: tilt governs (1.91 alone): tied glue acts as\\
\hspace*{1.8em}fixed end (wL\^{}2/12 > 3.5 Nm); dry pulls out (125>30N)%
}\\[3pt]
\textbf{Repair Proposal} (next revision starts at \textit{Planning}, the earliest listed stage):\\
{\ttfamily
\{schema: "viga.physics\_repair\_proposal.v1",\\
\hspace*{0.6em}diagnosis: [\{cause: "0.73 m span on shelf\_lower overloads\\
\hspace*{6.6em}the dado glue in tilt.",\\
\hspace*{6.0em}scenarios: ["lower\_shelf\_payload"]\}],\\
\hspace*{0.6em}outcome: "fix",\\
\hspace*{0.6em}options: [\{id: "A",\\
\hspace*{1.2em}change: "Add mid-span support and deepen housing.",\\
\hspace*{1.2em}stages: ["plan", "geometry", "joints"],\\
\hspace*{1.2em}targets: [\\
\hspace*{1.8em}\{id: "T1", measure: "contact\_area", min: 4500,\\
\hspace*{2.4em}parts: ["shelf\_lower", "support\_low"]\},\\
\hspace*{1.8em}\{id: "T2", measure: "contact\_area", min: 14500,\\
\hspace*{2.4em}parts: ["shelf\_lower", "left\_heart\_rim"]\}]\}],\\
\hspace*{0.6em}recommended: "A"\}%
}%
}

\section{Additional Evaluation}
\label{sec:suppl_evaluation}

This section supplements Sec.~\ref{sec:evaluation} of the main paper with the full benchmark evaluator protocol, additional frontier-model baselines, and user-directed design edit results.

\subsection{Benchmark Evaluator Protocol}
\label{sec:suppl_evaluator}

A shared evaluator makes the reported validity rates comparable across methods.
The evaluator scores only the delivered solids of each method, with the same scenarios, load maps, and settings for every method.
It uses the physics model of Sec.~\ref{sec:physics_model} and Supp.\ Sec.~\ref{sec:suppl_physics_model}; where its rules differ from the checks our pipeline runs during design, this is stated below.

\paragraph{Geometry and self-weight checks.}
A design must have valid solids and stand under its own weight before loaded tests are meaningful.
\emph{Geom.}\ requires every physical part to be a closed manifold solid, used without repair, that lies inside the task's bounds (1\,$\mu$m tolerance) and overlaps no other part by more than 0.1\,mm.
A declared glue pair is valid when both parts name each other and touch over at least 100\,mm$^2$ within 0.25\,mm; rejected declarations and all undeclared contacts are dry.
\emph{Rigid}\ simulates the unloaded assembly under self-weight in MuJoCo for 3\,s at time steps of 0.5 and 0.25\,ms (and 0.125\,ms when these two runs disagree), with each glued group as one rigid body, friction 0.3 between parts and on the rigid floor, and rigid, frictionless, push-only walls.
It passes when no part moves more than 5\,mm in either run and the contact numerics qualify.
A design that collapses under its own weight fails all 15 scenarios.

\paragraph{Scenarios and load maps.}
Shared scenarios test all methods under the same intended uses, with loads mapped to corresponding surfaces.
Each task has a reference payload $W$: the ISO~7170 strength load ($0.65$\,kg/dm$^2$) on the storage area of a typical design of the reference, rounded to 5\,kg, or 40\,kg for \emph{Tree} and \emph{Heart}.
The 15 scenarios combine self-weight with $0.1$--$1.5\,W$ on named shelf groups and with person loads: the ASTM~F2057 pull of 44.5\,N at the highest handhold up to 1.42\,m and a 27.2\,kg child (270\,N), plus our own choices of a 100\,N hand press, a 30\,N ornament, and leaning loads of 200--300\,N.
Self-weight alone is a permanent load ($k_{\mathrm{mod}} = 0.6$), payload is long-term ($0.7$), and any horizontal or local load is short-term ($0.9$).
The evaluator proposes each design's load map automatically (load surfaces, anchor rays at fractions of the design's bounding box, and free spans); the map is reviewed against the scenario descriptions and frozen before any solve.
Payload is spread over the selected surfaces by area, conserving force and first moment (area within 2\%, centroid within 0.1\,mm).

\paragraph{Solve and acceptance.}
These acceptance rules turn each loading test into a reproducible pass, fail, or not-evaluable result.
Each scenario is solved with the model of Sec.~\ref{sec:suppl_physics}: linear tetrahedra on one uniform 20\,mm mesh, C24 timber along each part's declared grain, glue ties per master plane, frictional dry contacts ($\mu = 0.3$), the rigid push-only floor ($\mu = 0.3$) and frictionless walls, and self-weight before the scenario loads.
A scenario passes when rigid statics, before the solve, shows no sliding (horizontal resultant at most 0.3 times the vertical resultant) and no overturning (center of pressure inside the floor footprint; twisting is left to the solve), and the qualified solve stays within these limits:
\begin{itemize}[leftmargin=*, nosep, topsep=2pt, itemsep=2pt]
    \item \textbf{Strength.} This checks whether the wood or its connections are overloaded. Wood utilization must be at most 1 over the worst 2\,cm$^3$ of each part in each of the six checks, glue lines at most 1 as the larger of the worst 5\,cm$^2$ and the whole-joint value, and dry contacts at most 1 over the worst 2\,cm$^2$ (Secs.~\ref{sec:suppl_eurocode}--\ref{sec:suppl_tractions});
    \item \textbf{Deformation.} This limits sagging and sideways movement under load. Vertical deflection, relative to the actual support motion, must be at most $\min(L/200, 3\,\mathrm{mm})$ for the reviewed free span $L$, and horizontal drift at most $H/200$ of the design height $H$;
    \item \textbf{Numerical qualification.} This checks that the computed result meets the numerical accuracy requirements. Qualification requires convergence to the full load, force and moment residuals at most 1\%, no contact pressure below $-2$\,kPa, contact penetration at most 20\,$\mu$m beyond the delivered start overlap, and every meshed part within 2\% of its source volume.
\end{itemize}
Each scenario is PASS, FAIL (a limit is exceeded), or NOT EVALUABLE (NE: invalid geometry or load map, incomplete loading, or a solve that cannot be qualified); a design that fails \emph{Geom.}\ is NE in all 15 scenarios.
The Physics rate counts only PASS: of the 1,350 scenarios in Tab.~\ref{tab:eval_costs}, 191 are NE (Procedura 61, \emph{+~prompt} 38, \emph{token-matched} 31, VIGA 30, Articraft 16, \emph{+~sim.}\ 14, GPT-Astra~6 1, and none for \emph{+~prompt~+~sim.}\ and ours).

\paragraph{Differences from our pipeline's checks.}
The evaluator's checks and loading procedures are invisible to the agent and are fixed and standardized, unlike different pipelines where the agent can choose scenarios, load durations, and load maps. This ensures that all methods are evaluated under the same conditions, providing a fair comparison.

\paragraph{Solver and meshing fallbacks.}
These fallbacks address numerical difficulties so that the evaluator can assess the delivered design.
Scenarios are solved with CalculiX at 50\% load increments on the GPU (cuDSS), or on the CPU (MKL PARDISO) for a design with any part meshed along its surface facets; an analysis that does not converge is repeated with the smaller increments of the input deck.
Each part is meshed on its own before any load.
A part that the standard meshing cannot handle, a pair of parts whose meshes overlap by more than 10\,$\mu$m where their source solids do not, and a part whose meshed volume or load surface differs from its source by more than 2\% are re-meshed along their surface facets (up to three rounds).
Scenario S01 is solved first; while it stays unqualified on contact penetration, the parts of every dry contact whose nodes overclose by more than 20\,$\mu$m are re-meshed the same way (up to two rounds).
An analysis that reaches the full load but exceeds the allowed contact penetration or tension is repeated once with four times stiffer contact and a settling step.
Gaps of up to 0.25\,mm at dry joints are closed before loading, by moving nodes when CalculiX rejects its own closing.
Where the delivered parts of a dry joint overlap, which the geometry check accepts up to 0.1\,mm, the overlap counts as touching: the joint carries contact pressure, and its penetration is counted, only beyond that overlap.

\paragraph{Scene conversion and solver rounding.}
These details document how output conversion and numerical rounding affect the reported scores.
A delivered scene is changed only where a part cannot be meshed, by the same rule for every method, or where the conversion of a method's output requires it; 20 scored scenes are such repaired copies.
When converting Articraft outputs, touching pieces of one link are glued, since a link is one rigid body; for Procedura on three tasks, glue is read from its own part descriptions.
The contact solution can depend on rounding: on 31 designs solved on both the GPU and the CPU, 5 of 465 scenario verdicts differ (two designs); we report the result of the solver the protocol assigns.

\subsection{Additional Baselines}
\label{sec:suppl_baselines}

These comparisons test how much performance depends on the choice of underlying language model.
Tab.~\ref{tab:suppl_baselines} evaluates GPT-Astra~6 at max reasoning effort and Claude Opus~5.5 in the same setting as the GPT-Sol~6.1 (\emph{+~prompt~+~sim.}) agent in Tab.~\ref{tab:eval_costs}, on the same ten tasks and metrics. 
GPT-Astra~6 at ultra reasoning effort is the GPT-Astra~6 row of Tab.~\ref{tab:eval_costs}\footnote{We tried Claude Fable~5.2 with the same setting as well but it can easily cost 500\$ for a single shape in an incomplete run, so we did not include it in the main comparison.}.
Even with Claude Opus~5.5 (48.7\% on first delivery and 51.3\% when token-matched), free-form simulation agents remain more than 35 percentage points below our pipeline (86.7\%).

\begin{table}[t]
  \centering
  \caption{\textbf{Additional baselines}, with ours (GPT-Sol~6.1) from Tab.~\ref{tab:eval_costs} as a reference; all methods use the same ten tasks and metrics. Claude Opus~5.5 cost is Claude Code's reported cost at list API prices. Token-matched: no token count (rounds stopped by the time limit have no usage record) and no visual score.}
  \footnotesize
  \setlength{\tabcolsep}{1.5pt}
  \begin{tabular}{@{}lccccccc@{}}
    \toprule
    & \multicolumn{3}{c}{\textbf{Validity Rate (\%) $\uparrow$}} & \multicolumn{2}{c}{\textbf{Token Cost $\downarrow$}} & \textbf{Constr.} & \textbf{Vis.} \\
    \cmidrule(lr){2-4}\cmidrule(lr){5-6}
    \textbf{Method} & Geom. & Rigid & Physics & tokens & USD & \textbf{Cost $\downarrow$} & $\uparrow$ \\
    \midrule
    \multicolumn{8}{@{}l}{GPT-Astra 6 (spec + LLM + prompt + sim.\ tool)} \\
    \quad max & 100.0 & 100.0 & 29.3 & 2.7M & 6.43 & 90.0 & 6.9 \\
    \multicolumn{8}{@{}l}{Claude Opus 5.5 (spec + LLM + prompt + sim.\ tool)} \\
    \quad first delivery & 100.0 & 100.0 & 48.7 & 2.7M & 2.70 & 97.1 & 6.9 \\
    \quad token-matched & 100.0 & 100.0 & 51.3 & -- & 15.80 & 98.5 & -- \\
    \midrule
    \textbf{Ours} & 100.0 & 100.0 & \textbf{86.7} & 28.0M & 10.11 & 129.3 & 6.8 \\
    \bottomrule
  \end{tabular}
  \label{tab:suppl_baselines}
\end{table}

\subsection{User-Directed Design Edits}
\label{sec:suppl_user_edits}

\method also supports user-directed revision of an existing assembly (Fig.~\ref{fig:user_edits}).
Here we apply the workflow of Sec.~\ref{sec:suppl_agentic_loop} to revise geometry, joints, and the associated usage tests together.

\paragraph{Input and interaction.}
The request must identify both what should change and how the revised object will be used.
Each edit starts from a saved design revision, including its named parts, construction programs, joints, and physics plan.
The user supplies a text instruction, an annotated image, or both; the browser interface additionally supports selecting parts or surface regions.
In our sketch protocol, red marks indicate geometric changes, while blue marks indicate people, objects, or applied forces.
The router interprets these marks against the reference image and current assembly, retaining stated dimensions and loads and recording assumptions for missing values.

\paragraph{Routing and reconstruction.}
Routing sends the request to the earliest stage that can implement the change, which is similar to the agentic loop's stage selection in Sec.~\ref{sec:suppl_agentic_loop}.
Changes to part identities or connections restart \emph{Planning}; changes to dimensions, shape, or placement restart \emph{Geometry}; changes to joint construction restart \emph{Joints}; and changes confined to loading or support conditions restart \emph{Physics}.
The selected stage updates its output, and all downstream stages are re-executed with the geometric and physical checks of Sec.~\ref{sec:suppl_agentic_loop}.
A user-requested size change can also update the original spatial bounds on the affected axes.

\paragraph{Updating usage tests.}
New functionality changes what the furniture must withstand.
The Physics stage adds scenarios for uses stated or drawn in the request, such as sitting on a new bench or pulling on a shelf edge, using supplied loads or explicitly stated assumptions.
Inherited tests retain their physical intent and limits when they still apply.
If the edit moves a loaded surface, its test is re-bound to the corresponding revised surface; tests whose load or support surfaces cannot be transferred are retired with recorded reasons.
Once the edited design's test set is committed, subsequent automatic repairs preserve its prescribed loads and acceptance limits (Sec.~\ref{sec:suppl_refinement}).

\paragraph{Example: converting storage into a desk.}
The \emph{Built-in library} text-only request shows how a geometric edit also changes the tests.
The user asks for a desktop at 740\,mm with knee space and shelves retained above it.
The revision removes the middle cabinet's bottom and doors, uses its deck as the desktop, and raises the central shelves.
Seven inherited tests are re-bound to moved surfaces, two cabinet-specific tests are retired, and two new tests cover desk equipment and a forearm lean.
The delivered revision passes all 14 resulting tests.

\paragraph{Example: editing the hand-drawing design.}
Fig.~\ref{fig:suppl_teaser_edit} shows the edit of Fig.~\ref{fig:teaser}(d), with a close-up of every joint group.
The input is a photo of a pen drawing of our design with the changes in red: a plant pot on a ledge on top of the low lobe, a higher middle shelf, and a depth of 400 instead of 300\,mm.
The drawing also has a post under the middle shelf, and the text only asks to match the drawing.
The router restarts \emph{Planning} and extends the design bounds to 400\,mm in depth; the 16 inherited tests are kept, and two new tests place a watered plant on the ledge.
The first revision after the edit passes 6 of 18 tests: the glue lines at both ends of the new upright and the middle shelf's dry bearing on the tall lobe's shell are overloaded.
The second makes both ends of the upright dry sliding dovetails and passes 13 of 19 tests (one test for handling the loaded middle shelf was added); the six failures left are the shelf's bearing on the shell.
The third trims the shelf's free end clear of the shell and passes all 19 tests.

\paragraph{Experimental protocol.}
We use controlled edit requests to demonstrate the application on delivered designs.
Each benchmark task has three requests: A as text, B as a sketch on the reference image, and C as both.
We ran them on ten tasks, each starting independently from our delivered design in Tab.~\ref{tab:eval_costs}, using GPT-Sol~6.1 at high reasoning effort.
Figure~\ref{fig:user_edits} shows all 21 inputs and delivered revisions, grouped by modality, with changed parts highlighted and per-run test counts.
These are the editing runs' own physics tests, whose counts depend on the request; they are separate from the 15 fixed hidden scenarios used by the benchmark evaluator (Sec.~\ref{sec:suppl_evaluator}).

\paragraph{Delivery and limitations.}
The output pairs the revised assembly and construction programs with their verification results.
In 19 of the 21 requests, the delivered revision passes all retained inherited tests and newly added tests.
The other two runs stop and return their best completed post-edit revision with the unresolved test reported: \emph{Face out} B requires lifting supports at the handholds that the floor-only model cannot represent, while \emph{Corner} C encounters a pipeline defect when matching an inherited load surface after a shelf is thickened.
Requested moving mechanisms, such as drawers or hinged doors, are represented as fixed construction; their motion is not verified by this work.

\definecolor{suppGlue}{rgb}{0.902,0.624,0.0}\definecolor{suppDry}{rgb}{0.0,0.447,0.698}
\section{Per-Task Delivered Designs and Joint Gallery}
\label{sec:suppl_gallery}

The gallery lets readers inspect how each delivered design realizes its planned joints.
Figs.~\ref{fig:suppl_case01}--\ref{fig:suppl_case11} present the input brief and reference image, the design delivered by our pipeline (the revision evaluated in Tab.~\ref{tab:eval_costs}), and a complete breakdown of its realized joints for each of the ten benchmark tasks.

All views render the evaluator's meshes of the delivered scene, its grain directions, and its classified glued and dry contact pairs.
Because host boards hide most joints in the assembled view, each figure visualizes connections at three levels:
(i)~the \emph{joint map} shows where parts exchange load, using semi-transparent parts and colored touching faces (\textcolor{suppGlue}{\rule{4pt}{4pt}}\,glued, \textcolor{suppDry}{\rule{4pt}{4pt}}\,dry).
(ii)~The \emph{exploded view} reveals how the parts fit together by separating them along their assembly axes.
(iii)~The \emph{close-up tiles} expose the mating geometry of individual joint groups.
Each close-up keeps only the two joined parts, clips them to a local bounding box around the joint, and pulls one part out along a valid separation direction, selecting the camera (out of 400 candidate directions) from which ray casting reveals the largest visible share of both mating faces.
Joints are grouped by planned joint type, bonding state (glued or dry), and the functional roles of the two mated parts (\eg, deck and spine).
Each close-up tile shows one group with a locator inset marking all instances of that group on the assembly, while the summary line above the tiles counts the part pairs of each joint type.

\definecolor{suppGlue}{rgb}{0.902,0.624,0.0}\definecolor{suppDry}{rgb}{0.0,0.447,0.698}

\definecolor{suppPass}{rgb}{0.30,0.66,0.36}\definecolor{suppFail}{rgb}{0.85,0.25,0.22}\definecolor{suppNE}{rgb}{0.72,0.72,0.72}

\begin{figure*}[p]
  \centering
  \noindent\parbox[b]{1.404in}{\centering\scriptsize Input: reference image\\[0.5pt]\includegraphics[width=1.404in,height=1.404in]{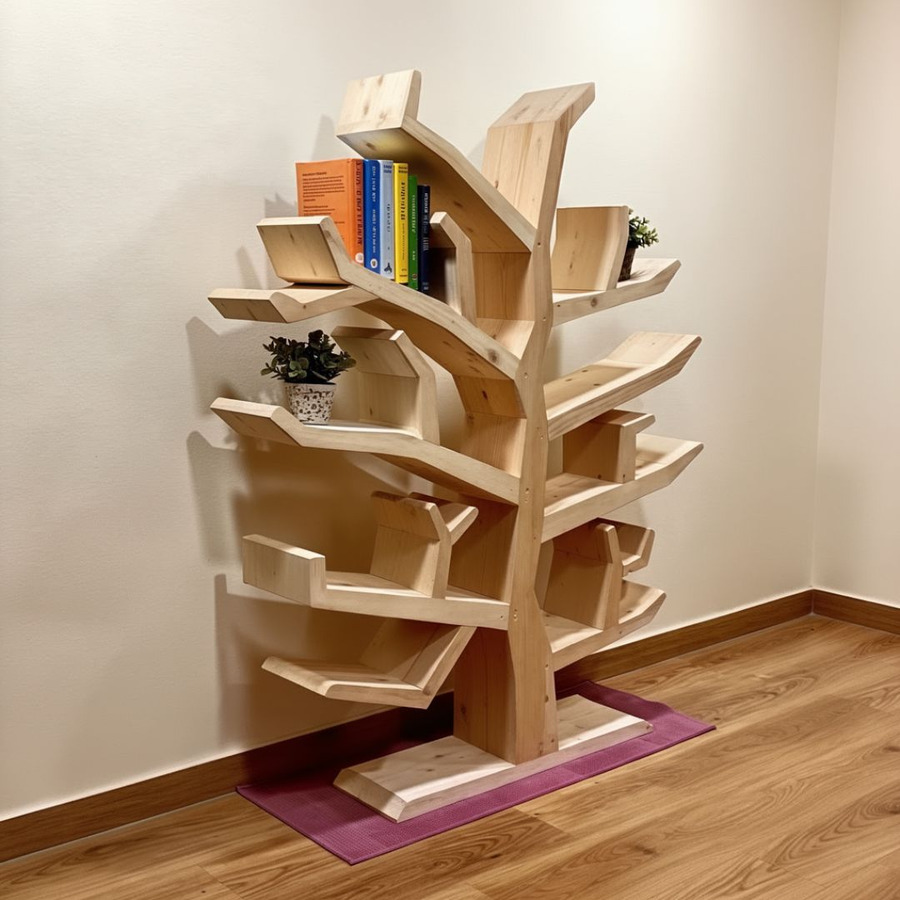}}\hspace*{0.514in}\parbox[b]{0.749in}{\centering\scriptsize Delivered design\\[0.5pt]\includegraphics[width=0.749in,height=1.404in]{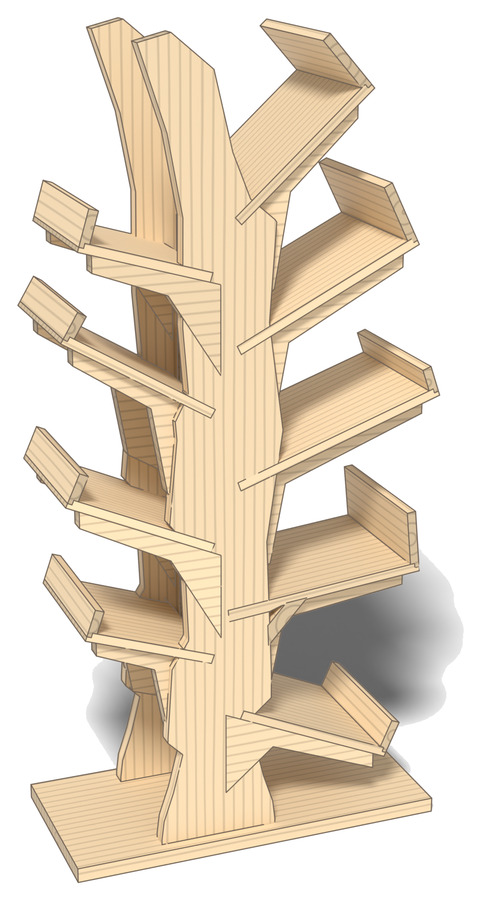}}\hspace*{0.514in}\parbox[b]{0.754in}{\centering\scriptsize Back view\\[0.5pt]\includegraphics[width=0.754in,height=1.404in]{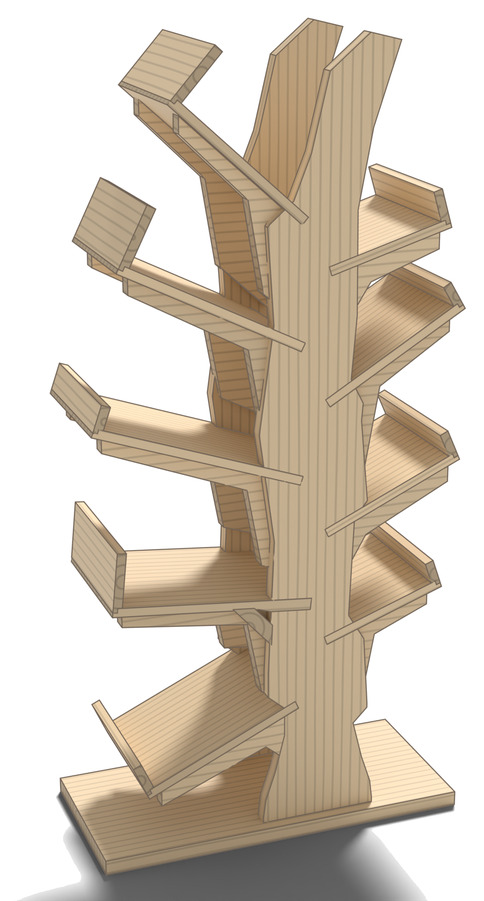}}\hspace*{0.514in}\parbox[b]{1.131in}{\centering\scriptsize Joint map (see-through)\\[0.5pt]\includegraphics[width=0.712in,height=1.404in]{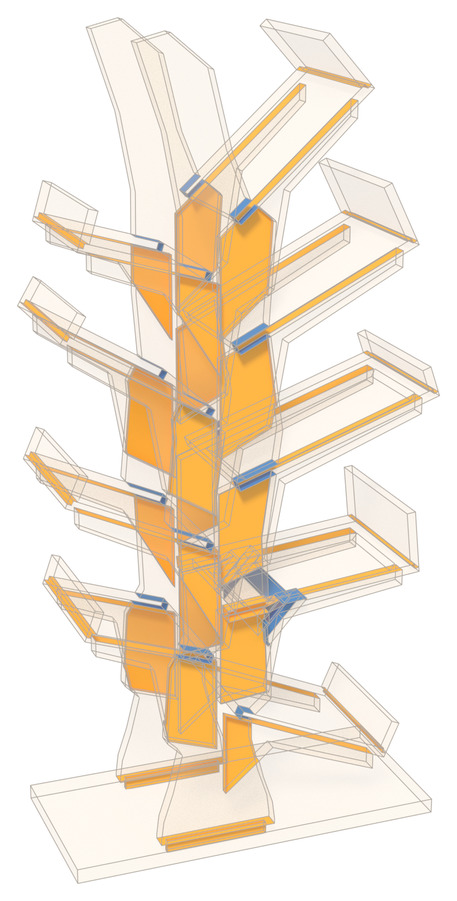}}\hspace*{0.514in}\parbox[b]{0.781in}{\centering\scriptsize Exploded view\\[0.5pt]\includegraphics[width=0.781in,height=1.404in]{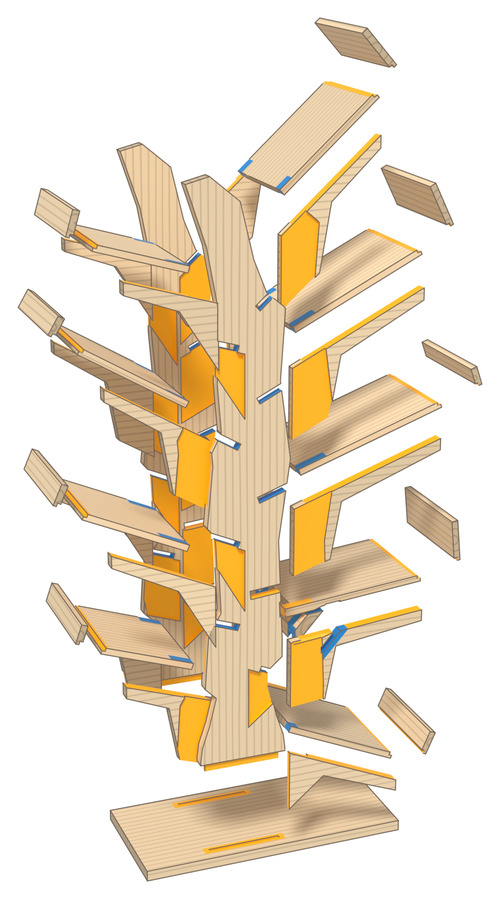}}\\[2pt]
  \parbox{6.875in}{\scriptsize \textbf{Input:} reference image and brief; space 800\,$\times$\,1600\,$\times$\,350\,mm (W\,$\times$\,H\,$\times$\,D); floor only; no loads given (hidden reference payload $P=40$\,kg).\quad \textbf{Design:} revision 5, 40 parts, 55.0\,dm$^3$ of wood (23.1\,kg); own tests 13/13; benchmark 11/15 \tikz[baseline=0pt]{\fill[suppPass] (0.0pt,0) rectangle +(3.8pt,3.8pt);\fill[suppPass] (4.6pt,0) rectangle +(3.8pt,3.8pt);\fill[suppPass] (9.2pt,0) rectangle +(3.8pt,3.8pt);\fill[suppPass] (13.8pt,0) rectangle +(3.8pt,3.8pt);\fill[suppPass] (18.4pt,0) rectangle +(3.8pt,3.8pt);\fill[suppPass] (25.4pt,0) rectangle +(3.8pt,3.8pt);\fill[suppPass] (30.0pt,0) rectangle +(3.8pt,3.8pt);\fill[suppPass] (34.6pt,0) rectangle +(3.8pt,3.8pt);\fill[suppPass] (39.2pt,0) rectangle +(3.8pt,3.8pt);\fill[suppPass] (43.8pt,0) rectangle +(3.8pt,3.8pt);\fill[suppPass] (50.8pt,0) rectangle +(3.8pt,3.8pt);\fill[suppFail] (55.4pt,0) rectangle +(3.8pt,3.8pt);\fill[suppFail] (60.0pt,0) rectangle +(3.8pt,3.8pt);\fill[suppFail] (64.6pt,0) rectangle +(3.8pt,3.8pt);\fill[suppFail] (69.2pt,0) rectangle +(3.8pt,3.8pt);}}\\[2pt]
  \parbox{6.875in}{\scriptsize \textbf{Joints:} 70 part pairs (49 glued, 21 dry): \textcolor{suppDry}{\rule{3.2pt}{3.2pt}}\,Cross-halving, dry 2; \textcolor{suppGlue}{\rule{3.2pt}{3.2pt}}\,Dado, glued 2; \textcolor{suppDry}{\rule{3.2pt}{3.2pt}}\,Dado, dry 19; \textcolor{suppGlue}{\rule{3.2pt}{3.2pt}}\,Butt joint, glued 18; \textcolor{suppGlue}{\rule{3.2pt}{3.2pt}}\,Half-lap, glued 18; \textcolor{suppGlue}{\rule{3.2pt}{3.2pt}}\,Mortise and tenon, glued 2; \textcolor{suppGlue}{\rule{3.2pt}{3.2pt}}\,Rabbet, glued 9. Close-ups below: 9 groups of 9.}\\[2pt]
  \noindent\begin{minipage}[t]{2.258in}\includegraphics[width=2.258in,height=0.960in]{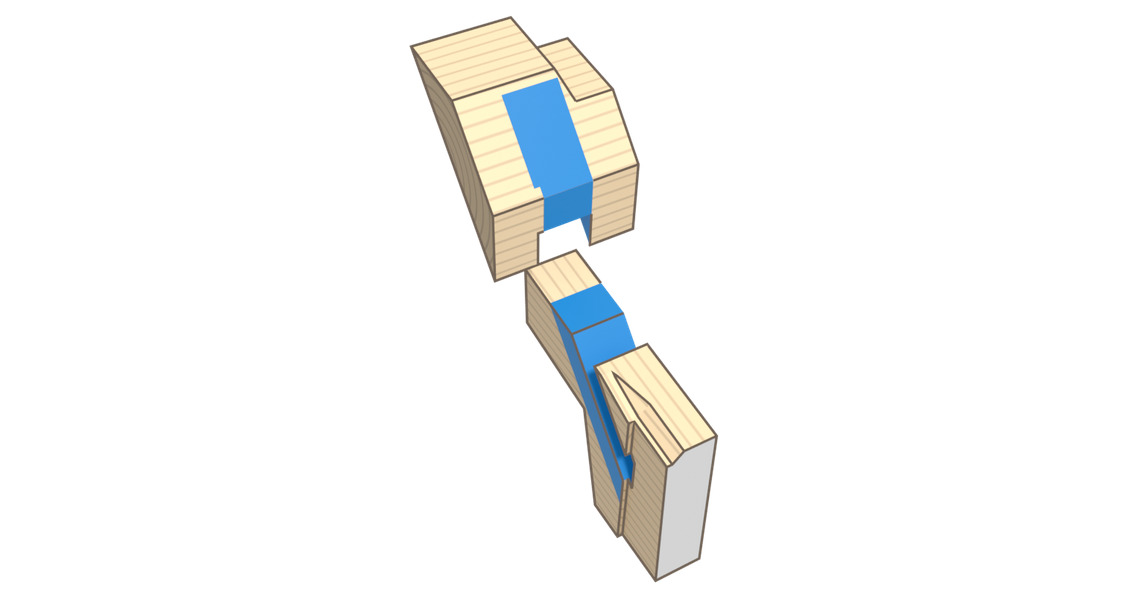}\\[1pt]{\setlength{\fboxsep}{0pt}\fcolorbox{black!35}{white}{\includegraphics[width=0.192in,height=0.360in]{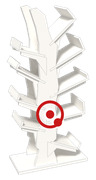}}}\hfill\raisebox{0.180in}{\parbox[c]{1.996in}{\centering\scriptsize \textcolor{suppDry}{\rule{3.2pt}{3.2pt}}\,\textbf{Cross-halving}, dry, $\times$2\\\textcolor{black!60}{knee / rail}}}\end{minipage}\hspace*{0.050in}\begin{minipage}[t]{2.258in}\includegraphics[width=2.258in,height=0.960in]{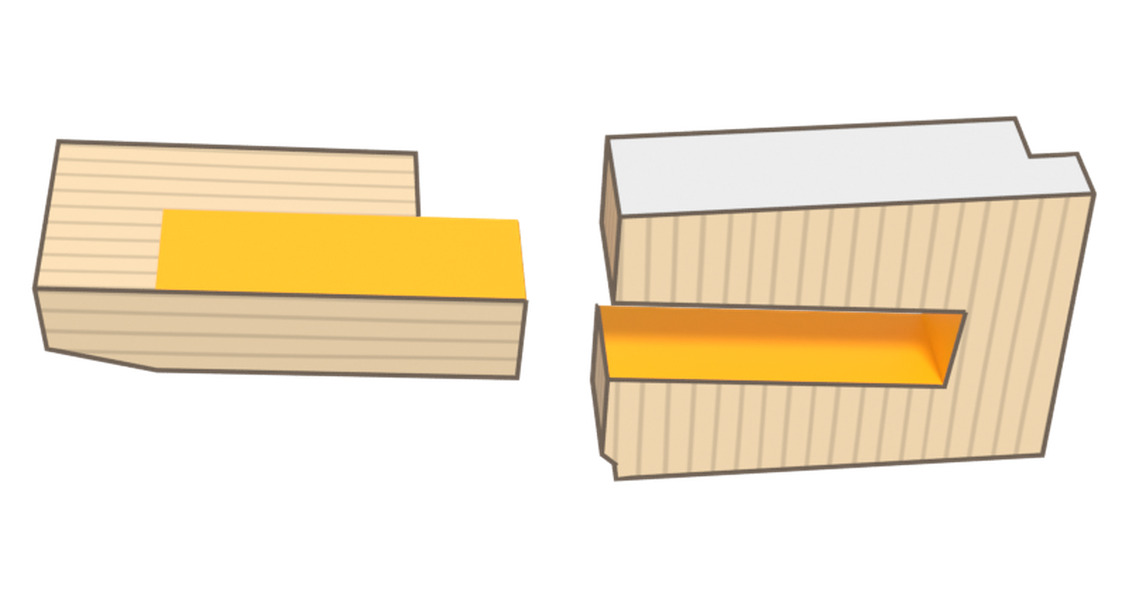}\\[1pt]{\setlength{\fboxsep}{0pt}\fcolorbox{black!35}{white}{\includegraphics[width=0.192in,height=0.360in]{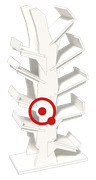}}}\hfill\raisebox{0.180in}{\parbox[c]{1.996in}{\centering\scriptsize \textcolor{suppGlue}{\rule{3.2pt}{3.2pt}}\,\textbf{Dado}, glued, $\times$2\\\textcolor{black!60}{deck / spine}}}\end{minipage}\hspace*{0.050in}\begin{minipage}[t]{2.258in}\includegraphics[width=2.258in,height=0.960in]{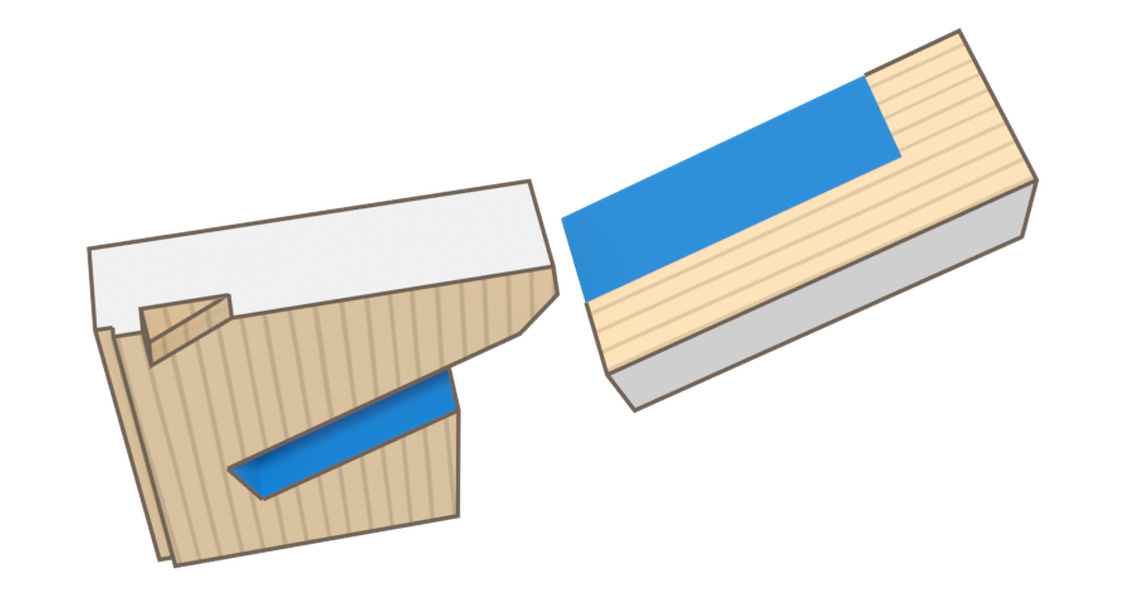}\\[1pt]{\setlength{\fboxsep}{0pt}\fcolorbox{black!35}{white}{\includegraphics[width=0.192in,height=0.360in]{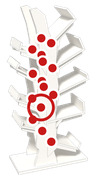}}}\hfill\raisebox{0.180in}{\parbox[c]{1.996in}{\centering\scriptsize \textcolor{suppDry}{\rule{3.2pt}{3.2pt}}\,\textbf{Dado}, dry, $\times$16\\\textcolor{black!60}{deck / spine}}}\end{minipage}\\[2pt]
  \noindent\begin{minipage}[t]{2.258in}\includegraphics[width=2.258in,height=0.960in]{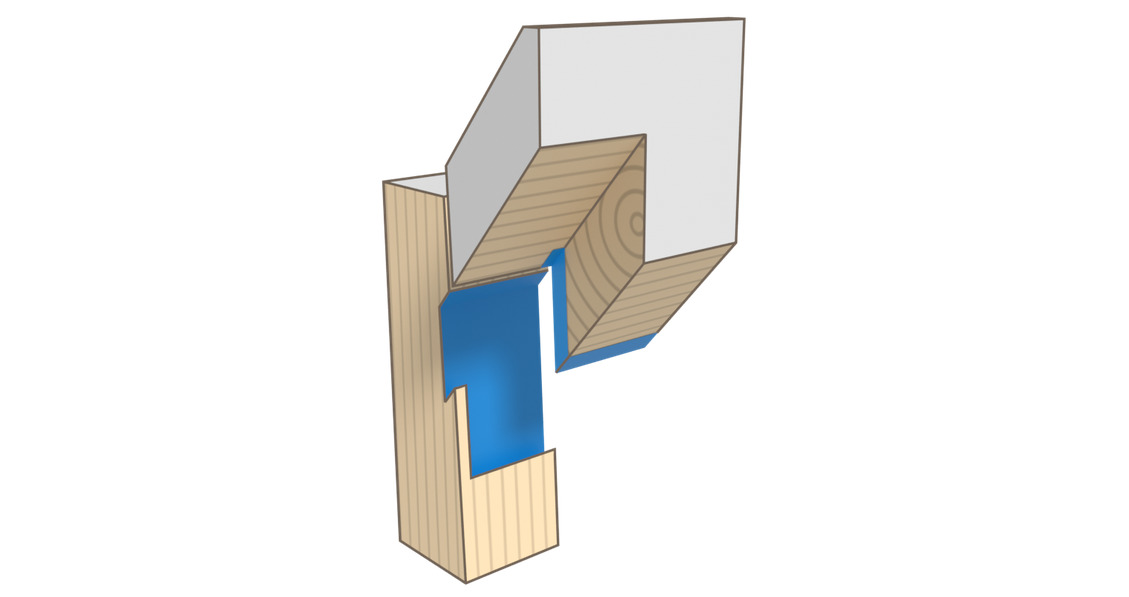}\\[1pt]{\setlength{\fboxsep}{0pt}\fcolorbox{black!35}{white}{\includegraphics[width=0.192in,height=0.360in]{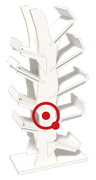}}}\hfill\raisebox{0.180in}{\parbox[c]{1.996in}{\centering\scriptsize \textcolor{suppDry}{\rule{3.2pt}{3.2pt}}\,\textbf{Dado}, dry, $\times$2\\\textcolor{black!60}{knee / spine}}}\end{minipage}\hspace*{0.050in}\begin{minipage}[t]{2.258in}\includegraphics[width=2.258in,height=0.960in]{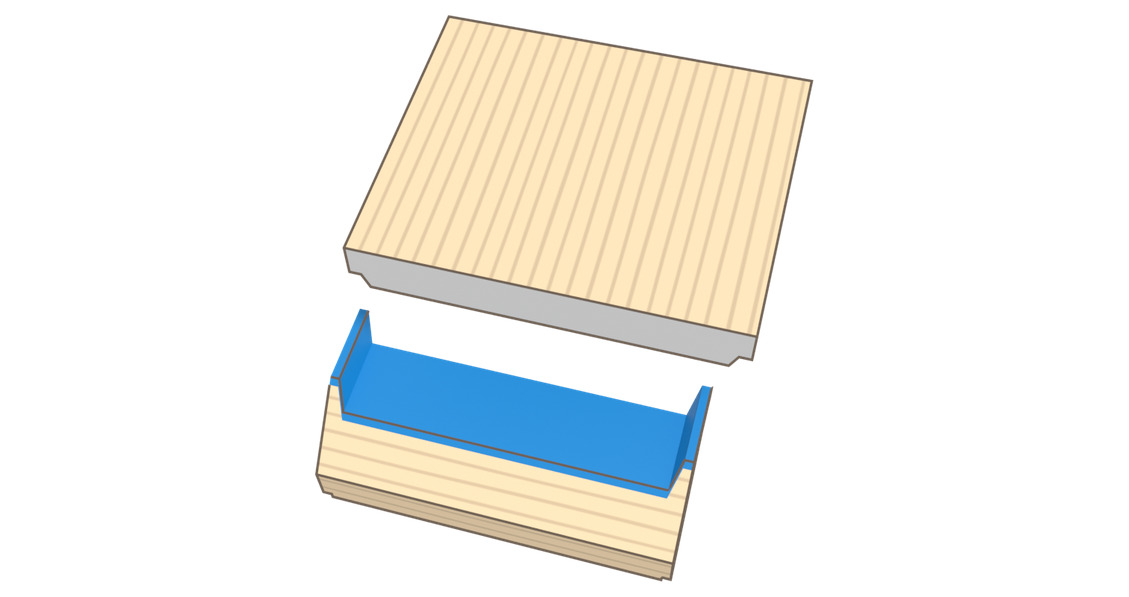}\\[1pt]{\setlength{\fboxsep}{0pt}\fcolorbox{black!35}{white}{\includegraphics[width=0.192in,height=0.360in]{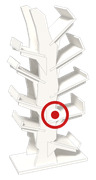}}}\hfill\raisebox{0.180in}{\parbox[c]{1.996in}{\centering\scriptsize \textcolor{suppDry}{\rule{3.2pt}{3.2pt}}\,\textbf{Dado}, dry, $\times$1\\\textcolor{black!60}{deck / knee}}}\end{minipage}\hspace*{0.050in}\begin{minipage}[t]{2.258in}\includegraphics[width=2.258in,height=0.960in]{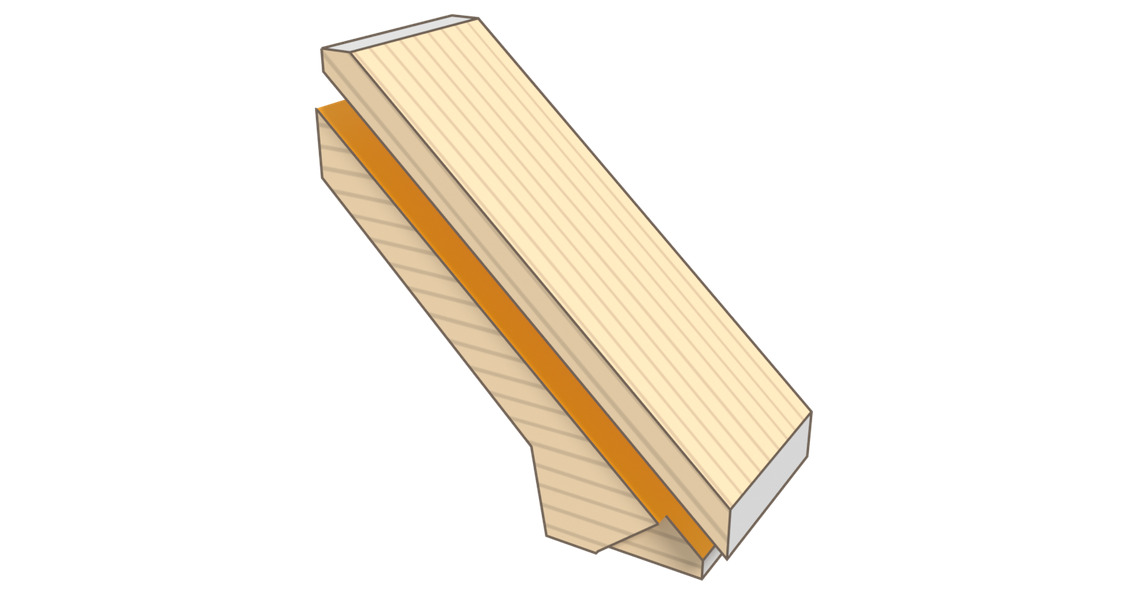}\\[1pt]{\setlength{\fboxsep}{0pt}\fcolorbox{black!35}{white}{\includegraphics[width=0.192in,height=0.360in]{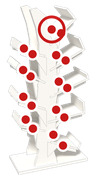}}}\hfill\raisebox{0.180in}{\parbox[c]{1.996in}{\centering\scriptsize \textcolor{suppGlue}{\rule{3.2pt}{3.2pt}}\,\textbf{Butt joint}, glued, $\times$18\\\textcolor{black!60}{deck / rail}}}\end{minipage}\\[2pt]
  \noindent\begin{minipage}[t]{2.258in}\includegraphics[width=2.258in,height=0.960in]{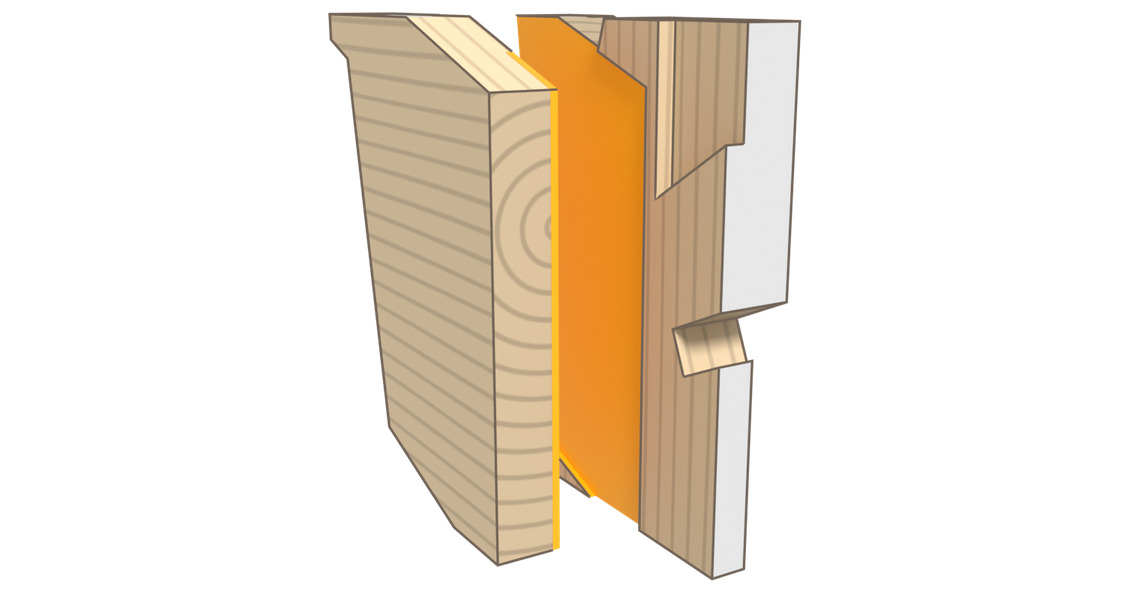}\\[1pt]{\setlength{\fboxsep}{0pt}\fcolorbox{black!35}{white}{\includegraphics[width=0.192in,height=0.360in]{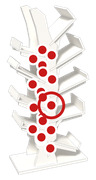}}}\hfill\raisebox{0.180in}{\parbox[c]{1.996in}{\centering\scriptsize \textcolor{suppGlue}{\rule{3.2pt}{3.2pt}}\,\textbf{Half-lap}, glued, $\times$18\\\textcolor{black!60}{rail / spine}}}\end{minipage}\hspace*{0.050in}\begin{minipage}[t]{2.258in}\includegraphics[width=2.258in,height=0.960in]{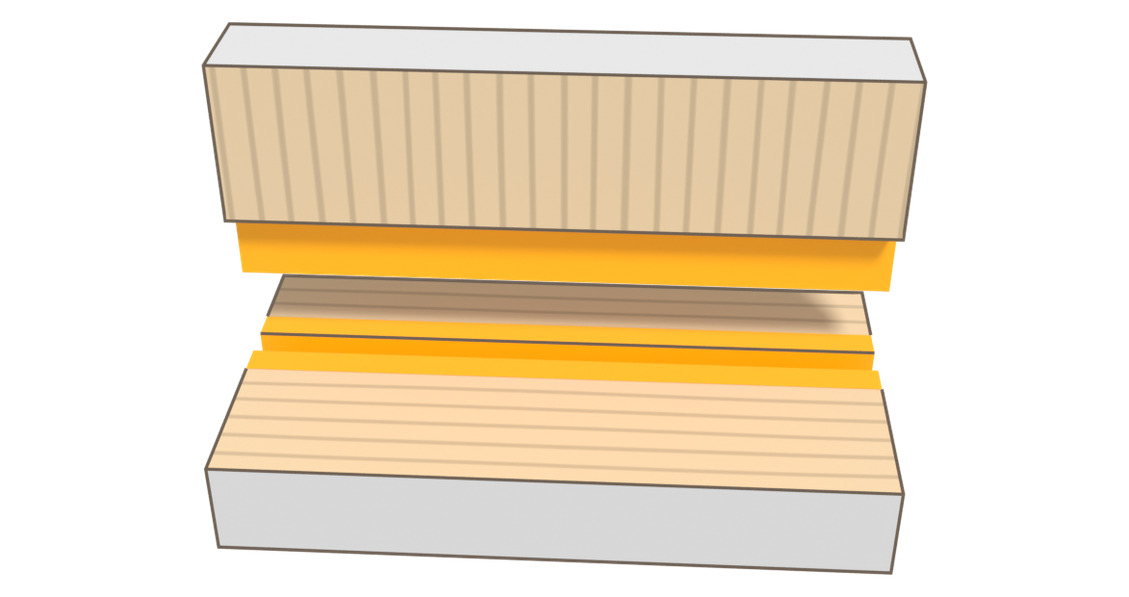}\\[1pt]{\setlength{\fboxsep}{0pt}\fcolorbox{black!35}{white}{\includegraphics[width=0.192in,height=0.360in]{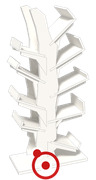}}}\hfill\raisebox{0.180in}{\parbox[c]{1.996in}{\centering\scriptsize \textcolor{suppGlue}{\rule{3.2pt}{3.2pt}}\,\textbf{Mortise and tenon}, glued, $\times$2\\\textcolor{black!60}{footprint base / spine}}}\end{minipage}\hspace*{0.050in}\begin{minipage}[t]{2.258in}\includegraphics[width=2.258in,height=0.960in]{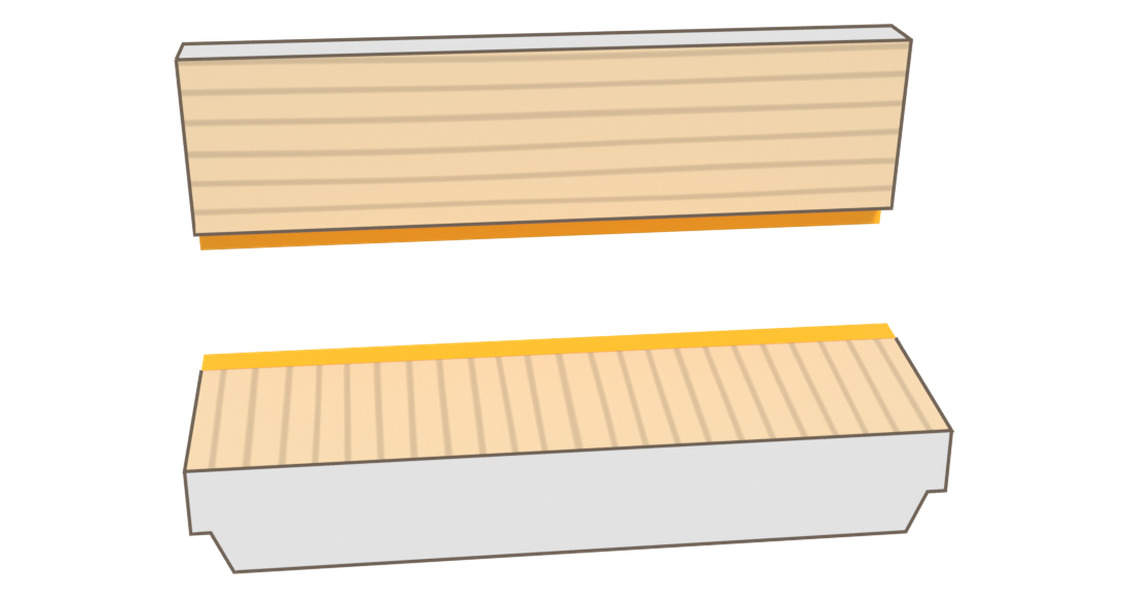}\\[1pt]{\setlength{\fboxsep}{0pt}\fcolorbox{black!35}{white}{\includegraphics[width=0.192in,height=0.360in]{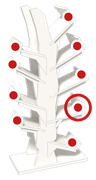}}}\hfill\raisebox{0.180in}{\parbox[c]{1.996in}{\centering\scriptsize \textcolor{suppGlue}{\rule{3.2pt}{3.2pt}}\,\textbf{Rabbet}, glued, $\times$9\\\textcolor{black!60}{deck / retainer}}}\end{minipage}\\[2pt]
  \caption{\textbf{Tree}: input, our delivered design and its joints. Joint map: parts drawn see-through, so every touching face shows (\textcolor{suppGlue}{\rule{4pt}{4pt}}\,glued, \textcolor{suppDry}{\rule{4pt}{4pt}}\,dry). Close-ups: one joint per group, only its two parts, clipped to a box around the joint (grey faces: cut by the box) and pulled apart along the direction in which they separate. $\times n$: part pairs joined this way, inset: where they are (ringed: the one shown). Squares: hidden scenarios S1--S5, M1--M5, D1--D5 (\textcolor{suppPass}{\rule{4pt}{4pt}}\,pass, \textcolor{suppFail}{\rule{4pt}{4pt}}\,fail, \textcolor{suppNE}{\rule{4pt}{4pt}}\,not evaluable). Wood lines: grain direction.}
  \label{fig:suppl_case01}
\end{figure*}

\begin{figure*}[p]
  \centering
  \noindent\parbox[b]{1.377in}{\centering\scriptsize Input: reference image\\[0.5pt]\includegraphics[width=1.377in,height=1.380in]{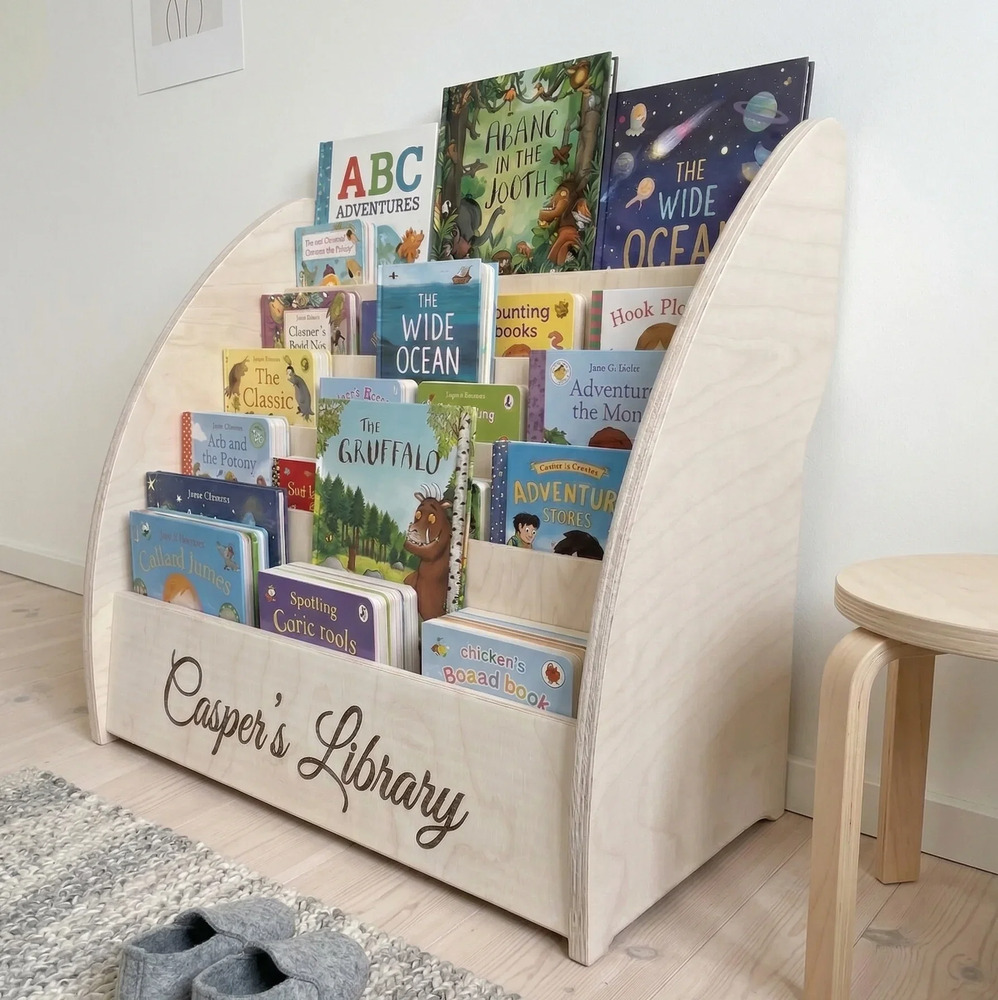}}\hspace*{0.069in}\parbox[b]{1.232in}{\centering\scriptsize Delivered design\\[0.5pt]\includegraphics[width=1.232in,height=1.380in]{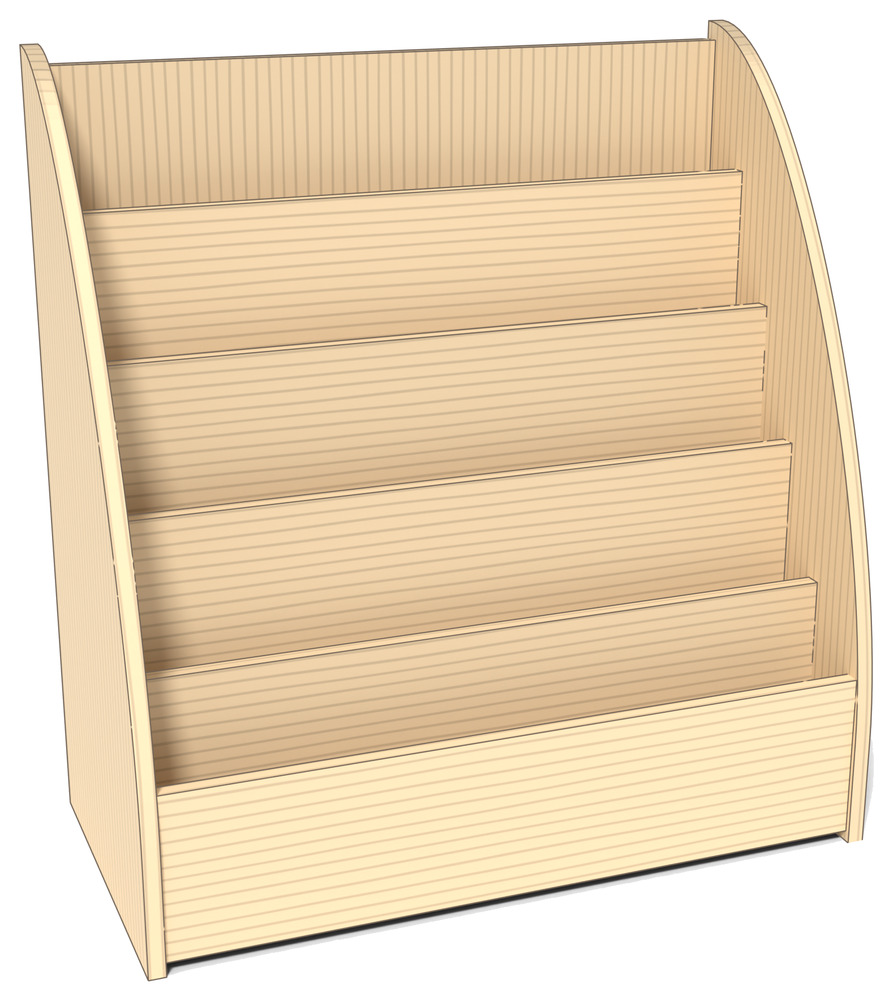}}\hspace*{0.069in}\parbox[b]{1.324in}{\centering\scriptsize Back view\\[0.5pt]\includegraphics[width=1.324in,height=1.380in]{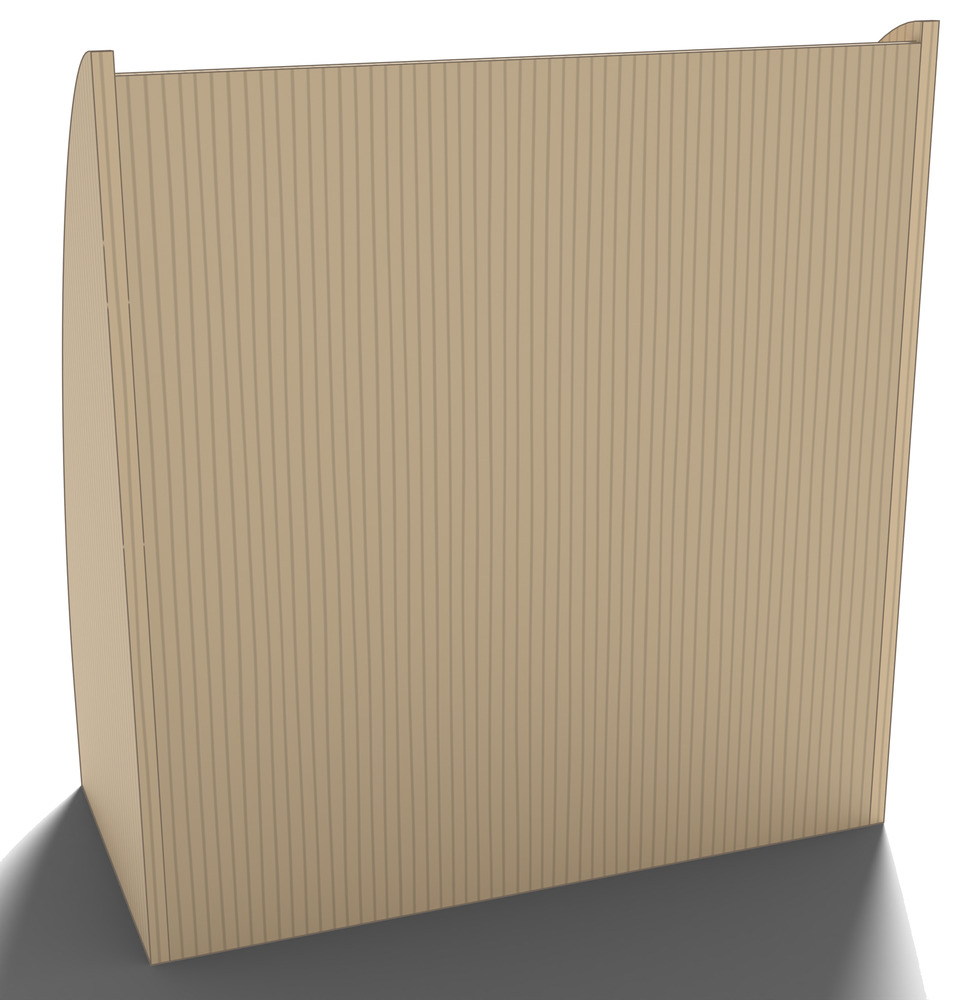}}\hspace*{0.069in}\parbox[b]{1.231in}{\centering\scriptsize Joint map (see-through)\\[0.5pt]\includegraphics[width=1.231in,height=1.380in]{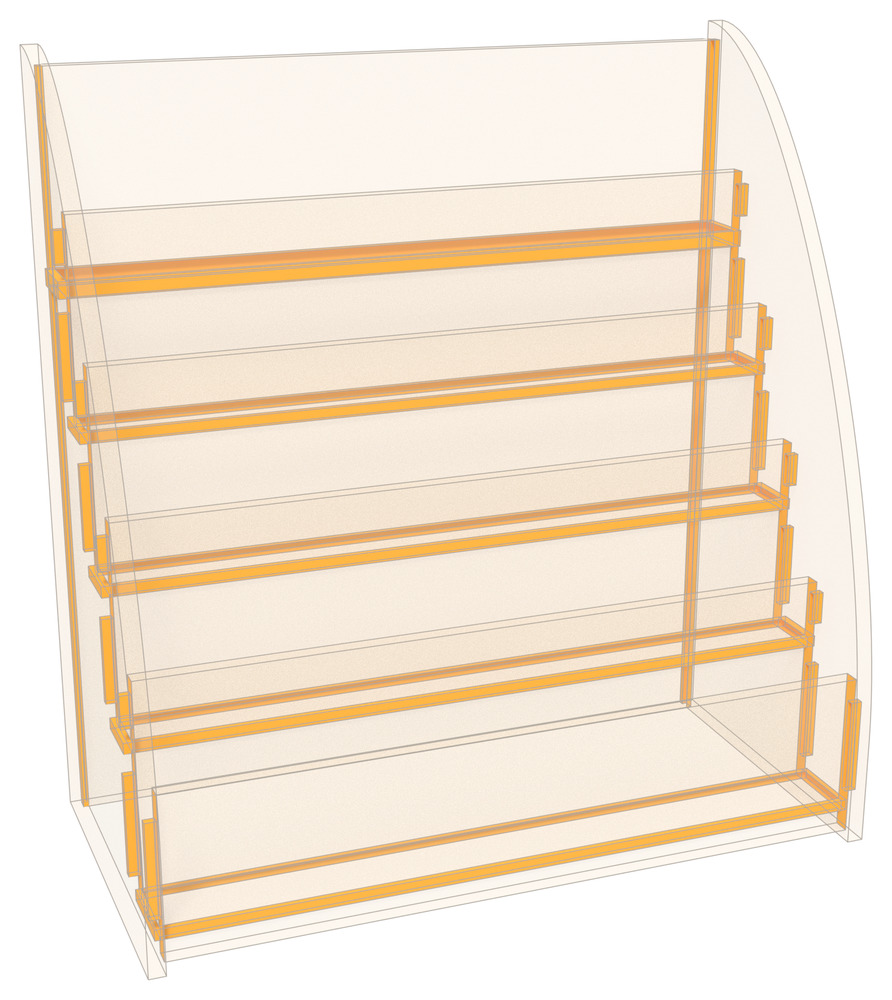}}\hspace*{0.069in}\parbox[b]{1.435in}{\centering\scriptsize Exploded view\\[0.5pt]\includegraphics[width=1.435in,height=1.380in]{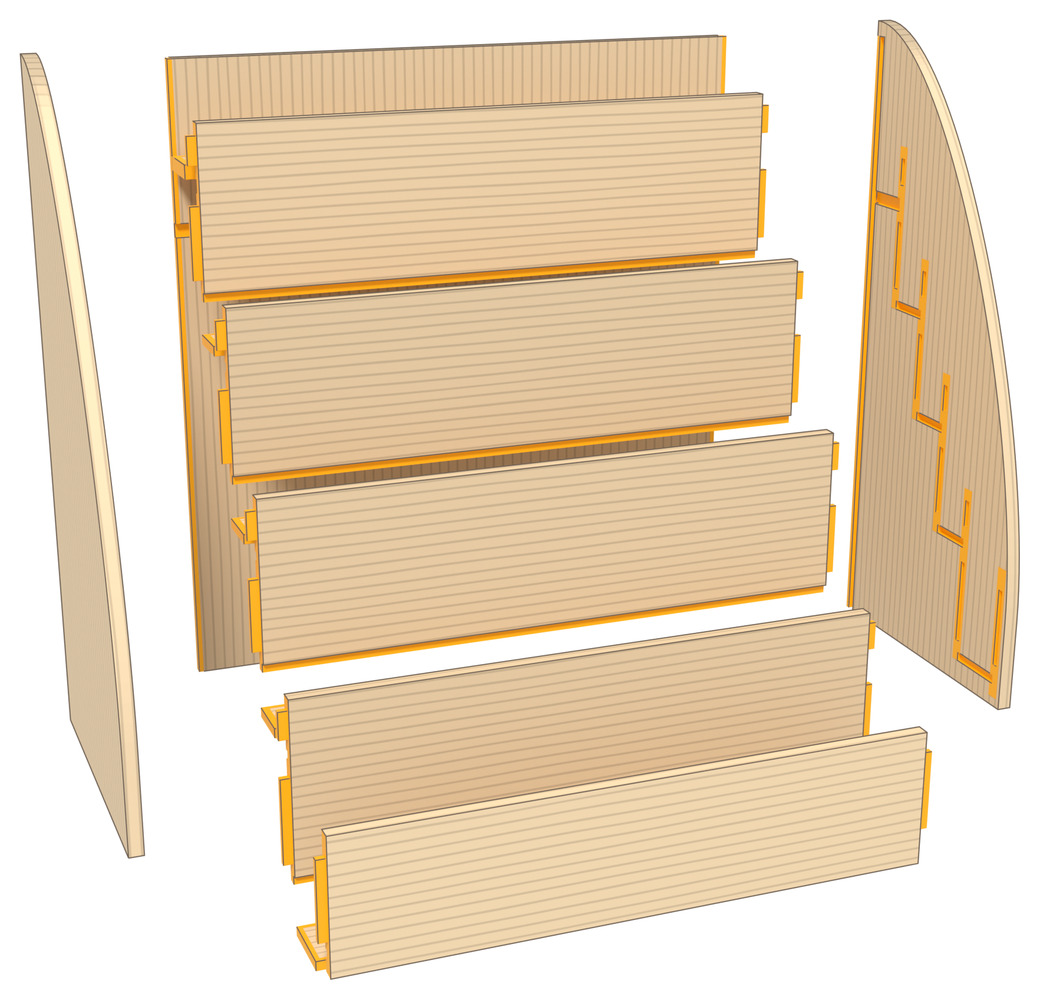}}\\[2pt]
  \parbox{6.875in}{\scriptsize \textbf{Input:} reference image and brief; space 800\,$\times$\,850\,$\times$\,400\,mm (W\,$\times$\,H\,$\times$\,D); floor only; no loads given (hidden reference payload $P=25$\,kg).\quad \textbf{Design:} revision 2, 13 parts, 38.6\,dm$^3$ of wood (16.2\,kg); own tests 12/12; benchmark 15/15 \tikz[baseline=0pt]{\fill[suppPass] (0.0pt,0) rectangle +(3.8pt,3.8pt);\fill[suppPass] (4.6pt,0) rectangle +(3.8pt,3.8pt);\fill[suppPass] (9.2pt,0) rectangle +(3.8pt,3.8pt);\fill[suppPass] (13.8pt,0) rectangle +(3.8pt,3.8pt);\fill[suppPass] (18.4pt,0) rectangle +(3.8pt,3.8pt);\fill[suppPass] (25.4pt,0) rectangle +(3.8pt,3.8pt);\fill[suppPass] (30.0pt,0) rectangle +(3.8pt,3.8pt);\fill[suppPass] (34.6pt,0) rectangle +(3.8pt,3.8pt);\fill[suppPass] (39.2pt,0) rectangle +(3.8pt,3.8pt);\fill[suppPass] (43.8pt,0) rectangle +(3.8pt,3.8pt);\fill[suppPass] (50.8pt,0) rectangle +(3.8pt,3.8pt);\fill[suppPass] (55.4pt,0) rectangle +(3.8pt,3.8pt);\fill[suppPass] (60.0pt,0) rectangle +(3.8pt,3.8pt);\fill[suppPass] (64.6pt,0) rectangle +(3.8pt,3.8pt);\fill[suppPass] (69.2pt,0) rectangle +(3.8pt,3.8pt);}}\\[2pt]
  \parbox{6.875in}{\scriptsize \textbf{Joints:} 32 part pairs (32 glued, 0 dry): \textcolor{suppGlue}{\rule{3.2pt}{3.2pt}}\,Dado, glued 18; \textcolor{suppGlue}{\rule{3.2pt}{3.2pt}}\,Mortise and tenon, glued 10; \textcolor{suppGlue}{\rule{3.2pt}{3.2pt}}\,Rabbet, glued 4. Close-ups below: 10 groups of 10.}\\[2pt]
  \noindent\begin{minipage}[t]{1.335in}\includegraphics[width=1.335in,height=0.980in]{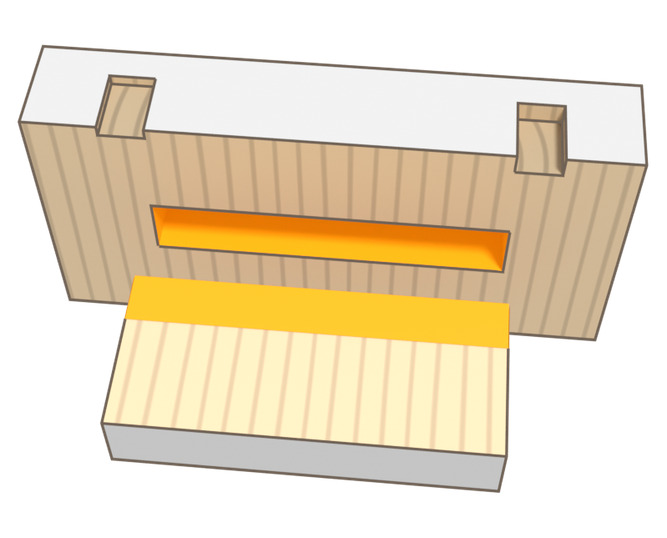}\\[1pt]{\setlength{\fboxsep}{0pt}\fcolorbox{black!35}{white}{\includegraphics[width=0.328in,height=0.360in]{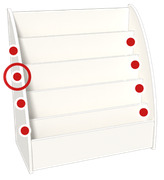}}}\hfill\raisebox{0.180in}{\parbox[c]{0.937in}{\centering\scriptsize \textcolor{suppGlue}{\rule{3.2pt}{3.2pt}}\,\textbf{Dado}, glued, $\times$8\\\textcolor{black!60}{row floor / side panel}}}\end{minipage}\hspace*{0.050in}\begin{minipage}[t]{1.335in}\includegraphics[width=1.335in,height=0.980in]{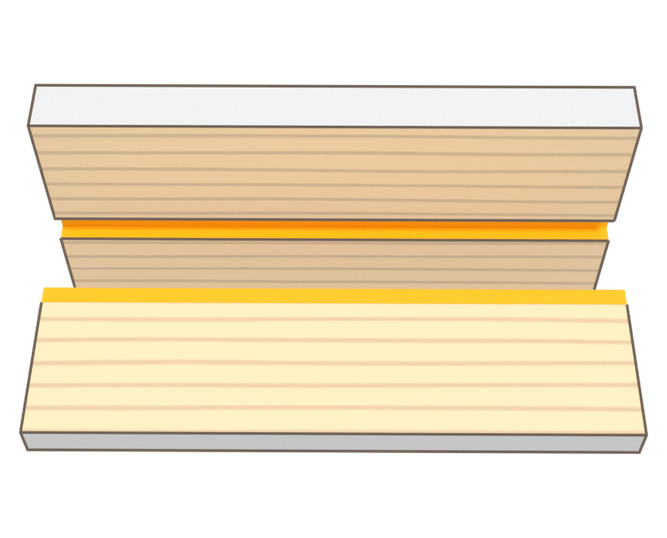}\\[1pt]{\setlength{\fboxsep}{0pt}\fcolorbox{black!35}{white}{\includegraphics[width=0.328in,height=0.360in]{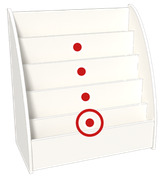}}}\hfill\raisebox{0.180in}{\parbox[c]{0.937in}{\centering\scriptsize \textcolor{suppGlue}{\rule{3.2pt}{3.2pt}}\,\textbf{Dado}, glued, $\times$4\\\textcolor{black!60}{row floor / row retaining panel}}}\end{minipage}\hspace*{0.050in}\begin{minipage}[t]{1.335in}\includegraphics[width=1.335in,height=0.980in]{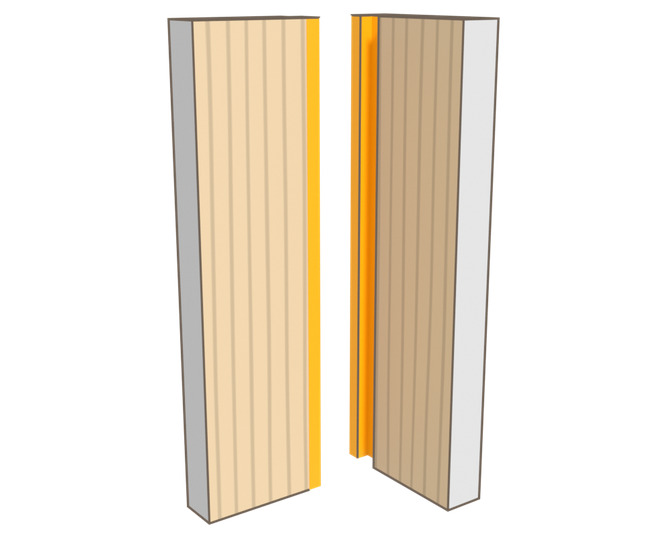}\\[1pt]{\setlength{\fboxsep}{0pt}\fcolorbox{black!35}{white}{\includegraphics[width=0.328in,height=0.360in]{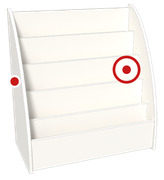}}}\hfill\raisebox{0.180in}{\parbox[c]{0.937in}{\centering\scriptsize \textcolor{suppGlue}{\rule{3.2pt}{3.2pt}}\,\textbf{Dado}, glued, $\times$2\\\textcolor{black!60}{panel / side panel}}}\end{minipage}\hspace*{0.050in}\begin{minipage}[t]{1.335in}\includegraphics[width=1.335in,height=0.980in]{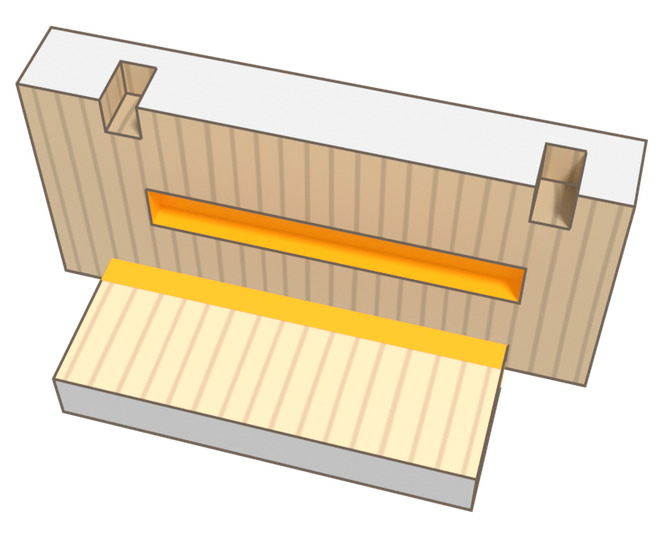}\\[1pt]{\setlength{\fboxsep}{0pt}\fcolorbox{black!35}{white}{\includegraphics[width=0.328in,height=0.360in]{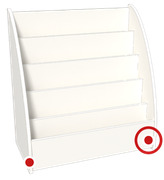}}}\hfill\raisebox{0.180in}{\parbox[c]{0.937in}{\centering\scriptsize \textcolor{suppGlue}{\rule{3.2pt}{3.2pt}}\,\textbf{Dado}, glued, $\times$2\\\textcolor{black!60}{bin floor / side panel}}}\end{minipage}\hspace*{0.050in}\begin{minipage}[t]{1.335in}\includegraphics[width=1.335in,height=0.980in]{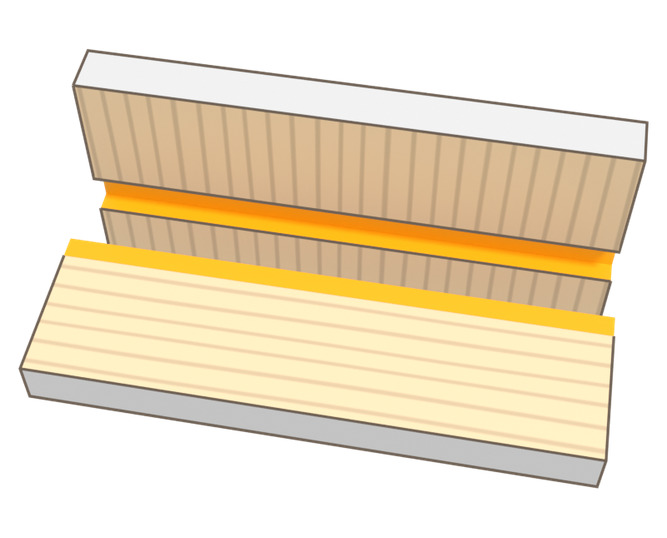}\\[1pt]{\setlength{\fboxsep}{0pt}\fcolorbox{black!35}{white}{\includegraphics[width=0.328in,height=0.360in]{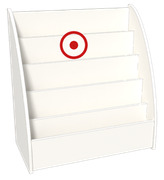}}}\hfill\raisebox{0.180in}{\parbox[c]{0.937in}{\centering\scriptsize \textcolor{suppGlue}{\rule{3.2pt}{3.2pt}}\,\textbf{Dado}, glued, $\times$1\\\textcolor{black!60}{panel / row floor}}}\end{minipage}\\[2pt]
  \noindent\begin{minipage}[t]{1.335in}\includegraphics[width=1.335in,height=0.980in]{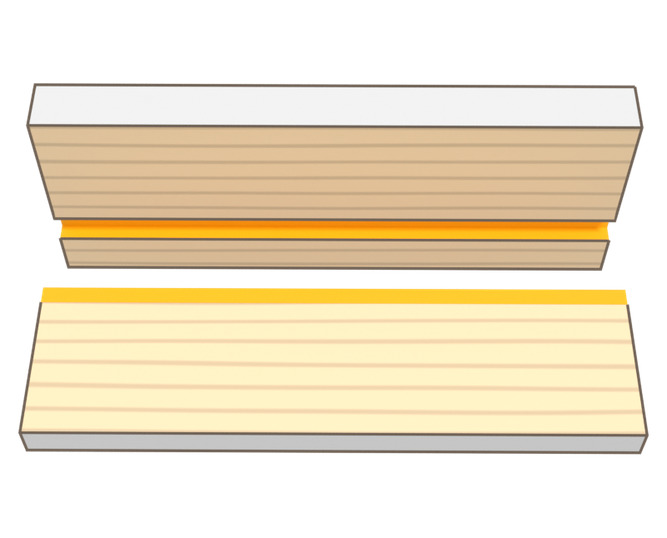}\\[1pt]{\setlength{\fboxsep}{0pt}\fcolorbox{black!35}{white}{\includegraphics[width=0.328in,height=0.360in]{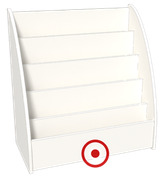}}}\hfill\raisebox{0.180in}{\parbox[c]{0.937in}{\centering\scriptsize \textcolor{suppGlue}{\rule{3.2pt}{3.2pt}}\,\textbf{Dado}, glued, $\times$1\\\textcolor{black!60}{bin floor / bin panel}}}\end{minipage}\hspace*{0.050in}\begin{minipage}[t]{1.335in}\includegraphics[width=1.335in,height=0.980in]{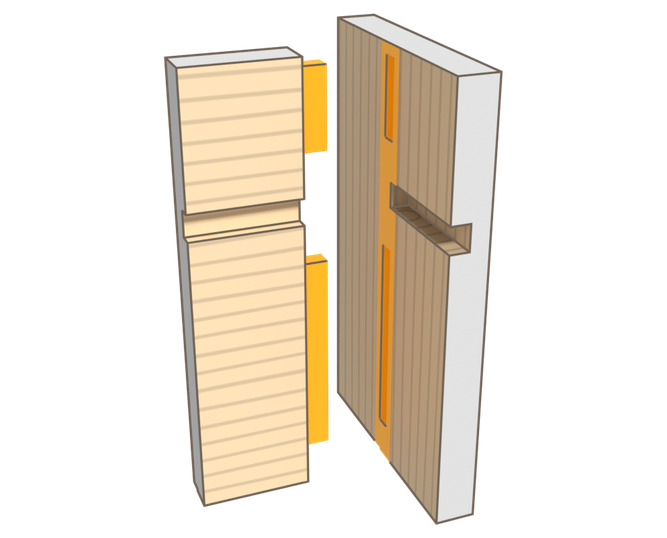}\\[1pt]{\setlength{\fboxsep}{0pt}\fcolorbox{black!35}{white}{\includegraphics[width=0.328in,height=0.360in]{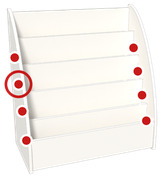}}}\hfill\raisebox{0.180in}{\parbox[c]{0.937in}{\centering\scriptsize \textcolor{suppGlue}{\rule{3.2pt}{3.2pt}}\,\textbf{Mortise and tenon}, glued, $\times$8\\\textcolor{black!60}{row retaining panel / side panel}}}\end{minipage}\hspace*{0.050in}\begin{minipage}[t]{1.335in}\includegraphics[width=1.335in,height=0.980in]{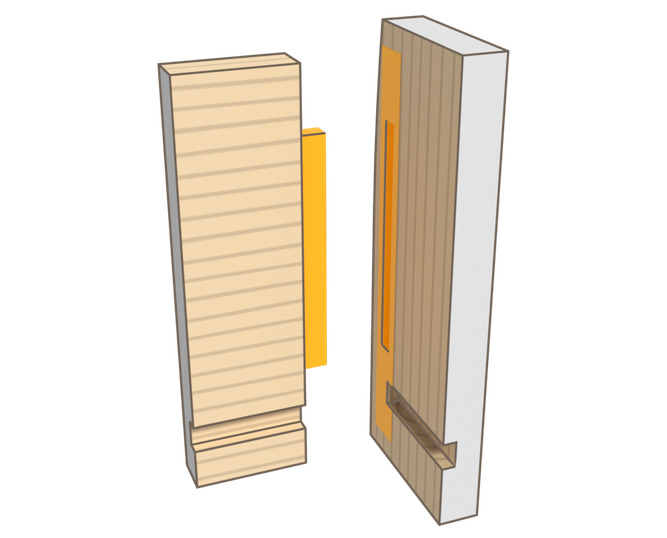}\\[1pt]{\setlength{\fboxsep}{0pt}\fcolorbox{black!35}{white}{\includegraphics[width=0.328in,height=0.360in]{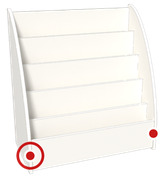}}}\hfill\raisebox{0.180in}{\parbox[c]{0.937in}{\centering\scriptsize \textcolor{suppGlue}{\rule{3.2pt}{3.2pt}}\,\textbf{Mortise and tenon}, glued, $\times$2\\\textcolor{black!60}{bin panel / side panel}}}\end{minipage}\hspace*{0.050in}\begin{minipage}[t]{1.335in}\includegraphics[width=1.335in,height=0.980in]{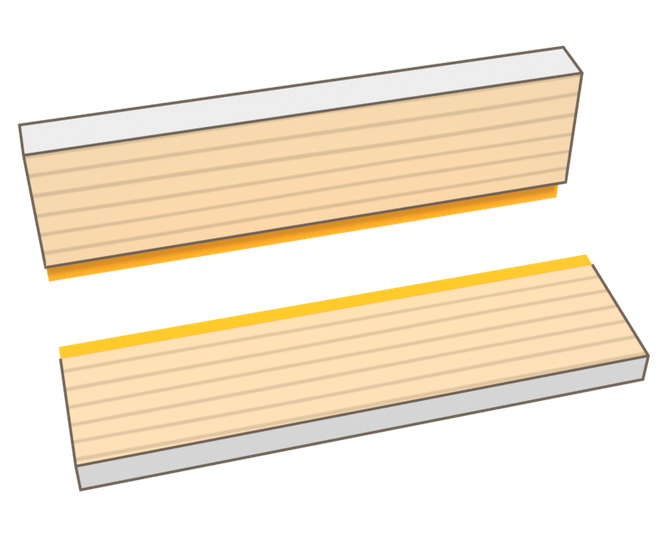}\\[1pt]{\setlength{\fboxsep}{0pt}\fcolorbox{black!35}{white}{\includegraphics[width=0.328in,height=0.360in]{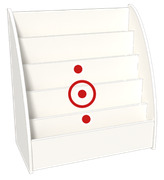}}}\hfill\raisebox{0.180in}{\parbox[c]{0.937in}{\centering\scriptsize \textcolor{suppGlue}{\rule{3.2pt}{3.2pt}}\,\textbf{Rabbet}, glued, $\times$3\\\textcolor{black!60}{row floor / row retaining panel}}}\end{minipage}\hspace*{0.050in}\begin{minipage}[t]{1.335in}\includegraphics[width=1.335in,height=0.980in]{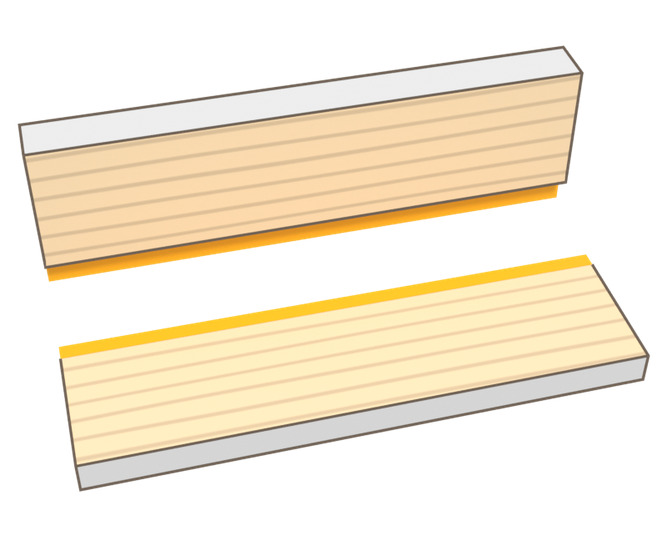}\\[1pt]{\setlength{\fboxsep}{0pt}\fcolorbox{black!35}{white}{\includegraphics[width=0.328in,height=0.360in]{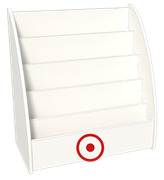}}}\hfill\raisebox{0.180in}{\parbox[c]{0.937in}{\centering\scriptsize \textcolor{suppGlue}{\rule{3.2pt}{3.2pt}}\,\textbf{Rabbet}, glued, $\times$1\\\textcolor{black!60}{bin floor / row retaining panel}}}\end{minipage}\\[2pt]
  \caption{\textbf{Face out}: input, our delivered design and its joints. Panels, colours and close-ups as in Fig.~\ref{fig:suppl_case01}.}
  \label{fig:suppl_case02}
\end{figure*}

\begin{figure*}[p]
  \centering
  \noindent\parbox[b]{1.375in}{\centering\scriptsize Input: reference image\\[0.5pt]\includegraphics[width=1.375in,height=1.232in]{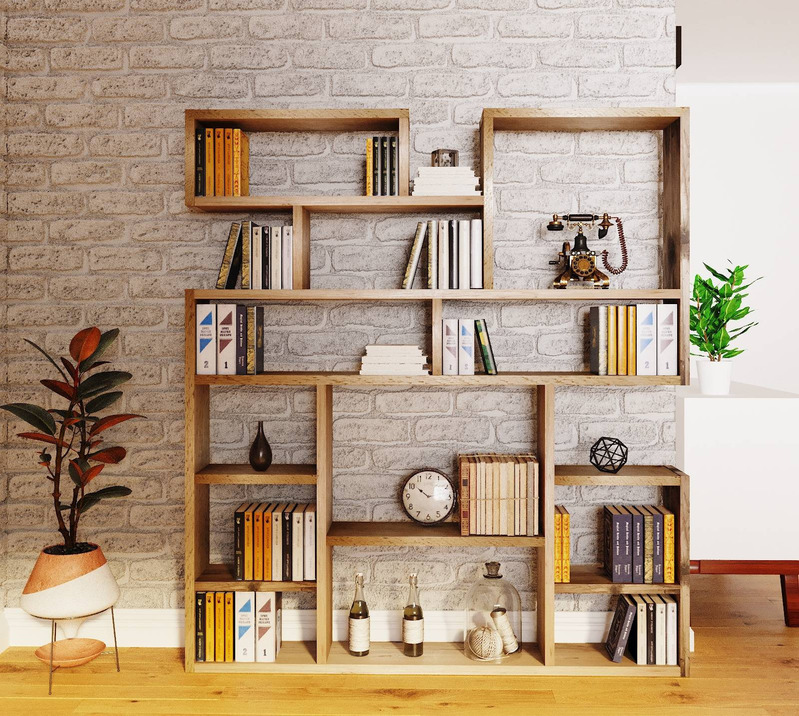}}\hspace*{0.283in}\parbox[b]{1.072in}{\centering\scriptsize Delivered design\\[0.5pt]\includegraphics[width=1.072in,height=1.232in]{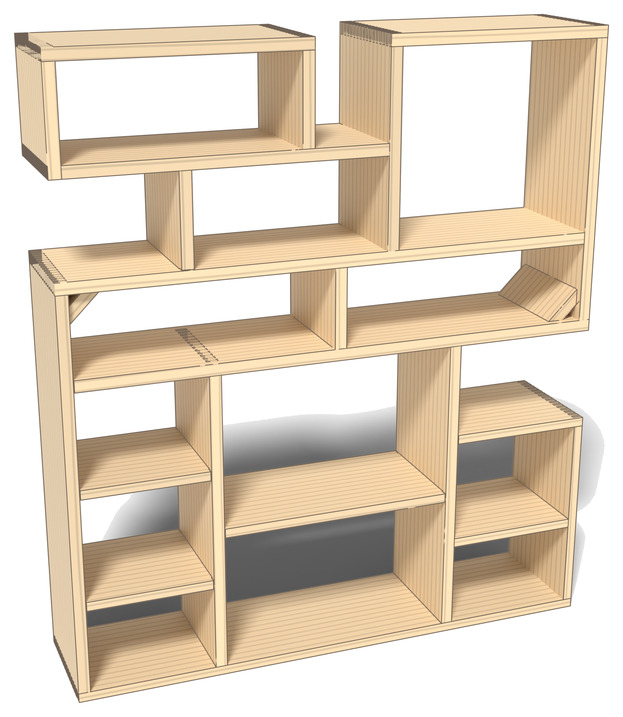}}\hspace*{0.283in}\parbox[b]{1.120in}{\centering\scriptsize Back view\\[0.5pt]\includegraphics[width=1.120in,height=1.232in]{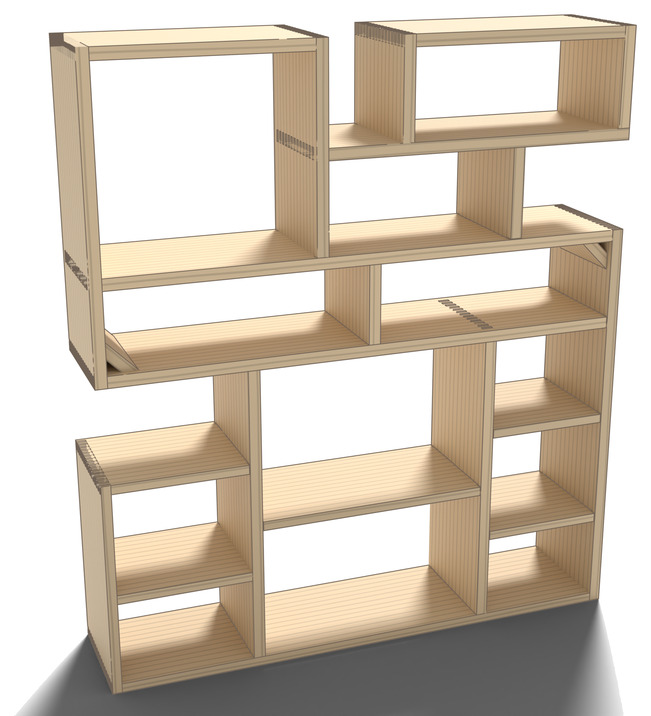}}\hspace*{0.283in}\parbox[b]{1.072in}{\centering\scriptsize Joint map (see-through)\\[0.5pt]\includegraphics[width=1.072in,height=1.232in]{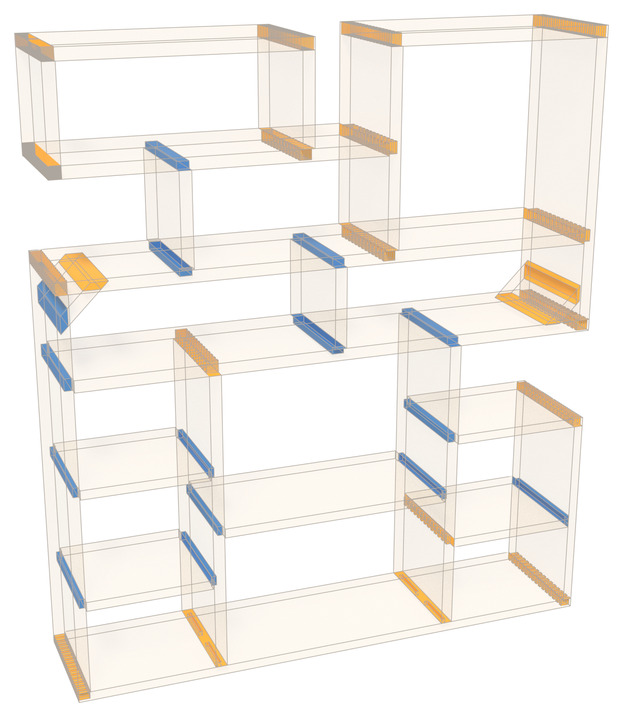}}\hspace*{0.283in}\parbox[b]{1.103in}{\centering\scriptsize Exploded view\\[0.5pt]\includegraphics[width=1.103in,height=1.232in]{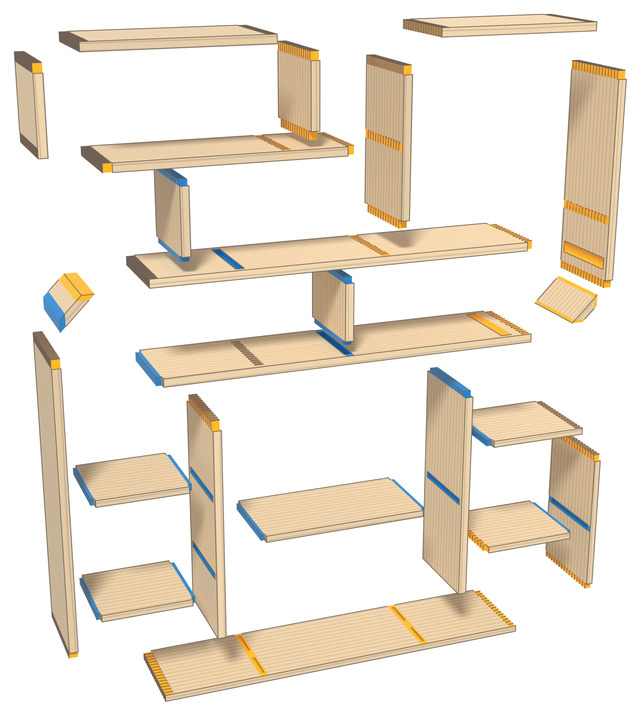}}\\[2pt]
  \parbox{6.875in}{\scriptsize \textbf{Input:} reference image and brief; space 1400\,$\times$\,1600\,$\times$\,320\,mm (W\,$\times$\,H\,$\times$\,D); floor only; no loads given (hidden reference payload $P=110$\,kg).\quad \textbf{Design:} revision 8, 23 parts, 122.4\,dm$^3$ of wood (51.4\,kg); own tests 16/16; benchmark 14/15 \tikz[baseline=0pt]{\fill[suppPass] (0.0pt,0) rectangle +(3.8pt,3.8pt);\fill[suppPass] (4.6pt,0) rectangle +(3.8pt,3.8pt);\fill[suppPass] (9.2pt,0) rectangle +(3.8pt,3.8pt);\fill[suppPass] (13.8pt,0) rectangle +(3.8pt,3.8pt);\fill[suppPass] (18.4pt,0) rectangle +(3.8pt,3.8pt);\fill[suppPass] (25.4pt,0) rectangle +(3.8pt,3.8pt);\fill[suppPass] (30.0pt,0) rectangle +(3.8pt,3.8pt);\fill[suppPass] (34.6pt,0) rectangle +(3.8pt,3.8pt);\fill[suppPass] (39.2pt,0) rectangle +(3.8pt,3.8pt);\fill[suppPass] (43.8pt,0) rectangle +(3.8pt,3.8pt);\fill[suppPass] (50.8pt,0) rectangle +(3.8pt,3.8pt);\fill[suppPass] (55.4pt,0) rectangle +(3.8pt,3.8pt);\fill[suppPass] (60.0pt,0) rectangle +(3.8pt,3.8pt);\fill[suppPass] (64.6pt,0) rectangle +(3.8pt,3.8pt);\fill[suppFail] (69.2pt,0) rectangle +(3.8pt,3.8pt);}}\\[2pt]
  \parbox{6.875in}{\scriptsize \textbf{Joints:} 36 part pairs (21 glued, 15 dry): \textcolor{suppGlue}{\rule{3.2pt}{3.2pt}}\,Blind dado, glued 3; \textcolor{suppDry}{\rule{3.2pt}{3.2pt}}\,Blind dado, dry 15; \textcolor{suppGlue}{\rule{3.2pt}{3.2pt}}\,Finger joint, glued 10; \textcolor{suppGlue}{\rule{3.2pt}{3.2pt}}\,Mortise and tenon, glued 8. Close-ups below: 24 groups of 30.}\\[2pt]
  \noindent\begin{minipage}[t]{1.104in}\includegraphics[width=1.104in,height=0.760in]{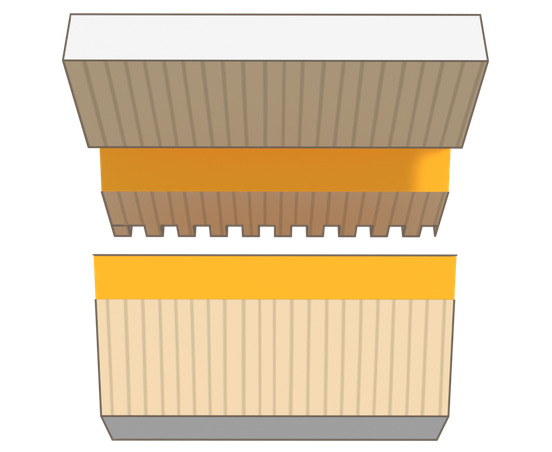}\\[1pt]{\setlength{\fboxsep}{0pt}\fcolorbox{black!35}{white}{\includegraphics[width=0.320in,height=0.360in]{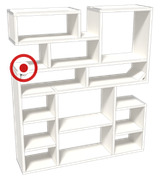}}}\hfill\raisebox{0.180in}{\parbox[c]{0.714in}{\centering\tiny \textcolor{suppGlue}{\rule{3.2pt}{3.2pt}}\,\textbf{Blind dado}, glued, $\times$1\\\textcolor{black!60}{knee middle / middle band top}}}\end{minipage}\hspace*{0.050in}\begin{minipage}[t]{1.104in}\includegraphics[width=1.104in,height=0.760in]{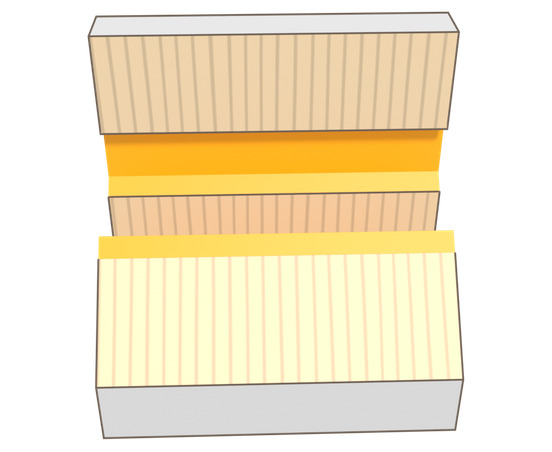}\\[1pt]{\setlength{\fboxsep}{0pt}\fcolorbox{black!35}{white}{\includegraphics[width=0.320in,height=0.360in]{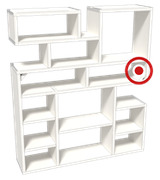}}}\hfill\raisebox{0.180in}{\parbox[c]{0.714in}{\centering\tiny \textcolor{suppGlue}{\rule{3.2pt}{3.2pt}}\,\textbf{Blind dado}, glued, $\times$1\\\textcolor{black!60}{knee middle / upper outer side}}}\end{minipage}\hspace*{0.050in}\begin{minipage}[t]{1.104in}\includegraphics[width=1.104in,height=0.760in]{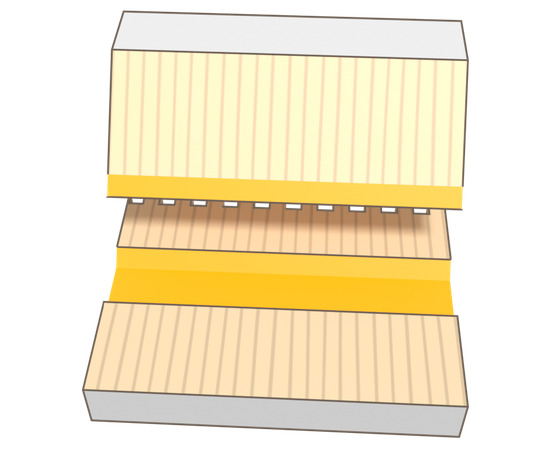}\\[1pt]{\setlength{\fboxsep}{0pt}\fcolorbox{black!35}{white}{\includegraphics[width=0.320in,height=0.360in]{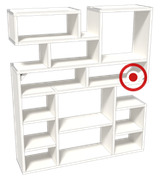}}}\hfill\raisebox{0.180in}{\parbox[c]{0.714in}{\centering\tiny \textcolor{suppGlue}{\rule{3.2pt}{3.2pt}}\,\textbf{Blind dado}, glued, $\times$1\\\textcolor{black!60}{knee middle / middle band bottom}}}\end{minipage}\hspace*{0.050in}\begin{minipage}[t]{1.104in}\includegraphics[width=1.104in,height=0.760in]{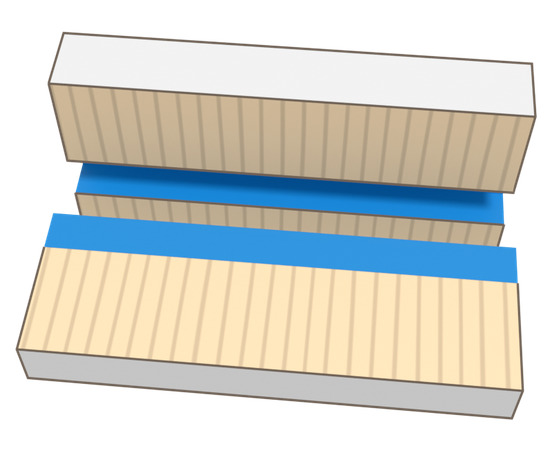}\\[1pt]{\setlength{\fboxsep}{0pt}\fcolorbox{black!35}{white}{\includegraphics[width=0.320in,height=0.360in]{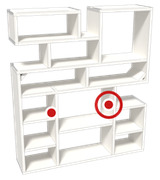}}}\hfill\raisebox{0.180in}{\parbox[c]{0.714in}{\centering\tiny \textcolor{suppDry}{\rule{3.2pt}{3.2pt}}\,\textbf{Blind dado}, dry, $\times$2\\\textcolor{black!60}{lower inner upright / lower upper shelf}}}\end{minipage}\hspace*{0.050in}\begin{minipage}[t]{1.104in}\includegraphics[width=1.104in,height=0.760in]{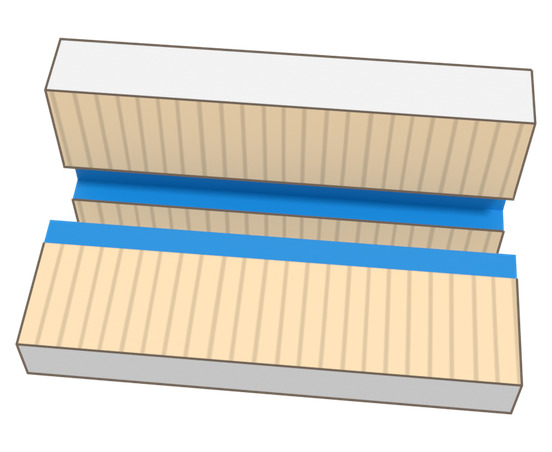}\\[1pt]{\setlength{\fboxsep}{0pt}\fcolorbox{black!35}{white}{\includegraphics[width=0.320in,height=0.360in]{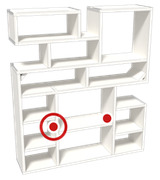}}}\hfill\raisebox{0.180in}{\parbox[c]{0.714in}{\centering\tiny \textcolor{suppDry}{\rule{3.2pt}{3.2pt}}\,\textbf{Blind dado}, dry, $\times$2\\\textcolor{black!60}{lower center shelf / lower inner upright}}}\end{minipage}\hspace*{0.050in}\begin{minipage}[t]{1.104in}\includegraphics[width=1.104in,height=0.760in]{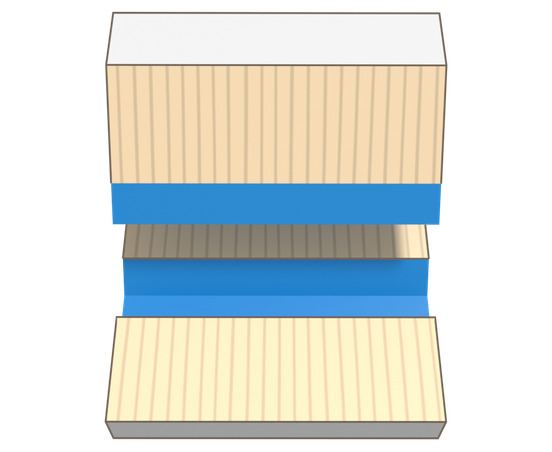}\\[1pt]{\setlength{\fboxsep}{0pt}\fcolorbox{black!35}{white}{\includegraphics[width=0.320in,height=0.360in]{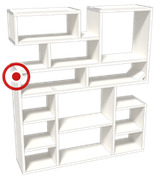}}}\hfill\raisebox{0.180in}{\parbox[c]{0.714in}{\centering\tiny \textcolor{suppDry}{\rule{3.2pt}{3.2pt}}\,\textbf{Blind dado}, dry, $\times$1\\\textcolor{black!60}{knee middle / outer upright}}}\end{minipage}\\[2pt]
  \noindent\begin{minipage}[t]{1.104in}\includegraphics[width=1.104in,height=0.760in]{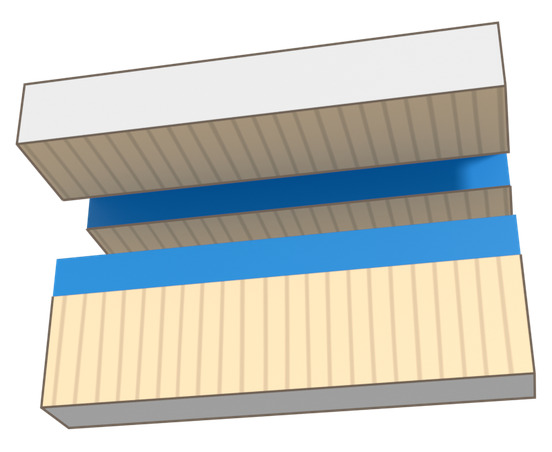}\\[1pt]{\setlength{\fboxsep}{0pt}\fcolorbox{black!35}{white}{\includegraphics[width=0.320in,height=0.360in]{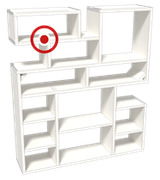}}}\hfill\raisebox{0.180in}{\parbox[c]{0.714in}{\centering\tiny \textcolor{suppDry}{\rule{3.2pt}{3.2pt}}\,\textbf{Blind dado}, dry, $\times$1\\\textcolor{black!60}{upper extended bottom / upper middle support}}}\end{minipage}\hspace*{0.050in}\begin{minipage}[t]{1.104in}\includegraphics[width=1.104in,height=0.760in]{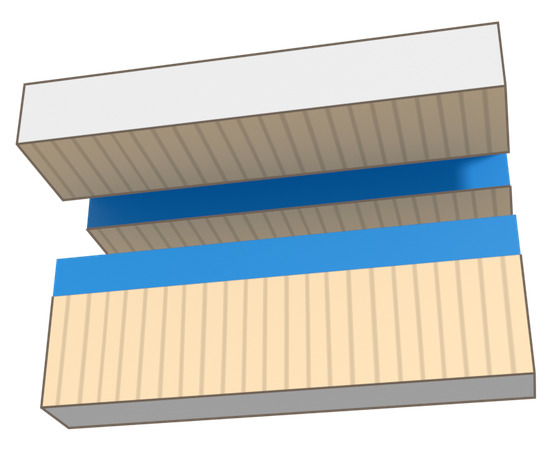}\\[1pt]{\setlength{\fboxsep}{0pt}\fcolorbox{black!35}{white}{\includegraphics[width=0.320in,height=0.360in]{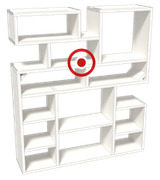}}}\hfill\raisebox{0.180in}{\parbox[c]{0.714in}{\centering\tiny \textcolor{suppDry}{\rule{3.2pt}{3.2pt}}\,\textbf{Blind dado}, dry, $\times$1\\\textcolor{black!60}{middle band divider / middle band top}}}\end{minipage}\hspace*{0.050in}\begin{minipage}[t]{1.104in}\includegraphics[width=1.104in,height=0.760in]{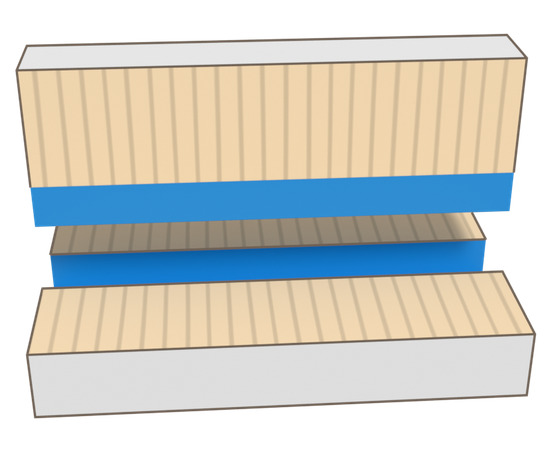}\\[1pt]{\setlength{\fboxsep}{0pt}\fcolorbox{black!35}{white}{\includegraphics[width=0.320in,height=0.360in]{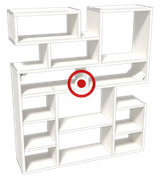}}}\hfill\raisebox{0.180in}{\parbox[c]{0.714in}{\centering\tiny \textcolor{suppDry}{\rule{3.2pt}{3.2pt}}\,\textbf{Blind dado}, dry, $\times$1\\\textcolor{black!60}{middle band bottom / middle band divider}}}\end{minipage}\hspace*{0.050in}\begin{minipage}[t]{1.104in}\includegraphics[width=1.104in,height=0.760in]{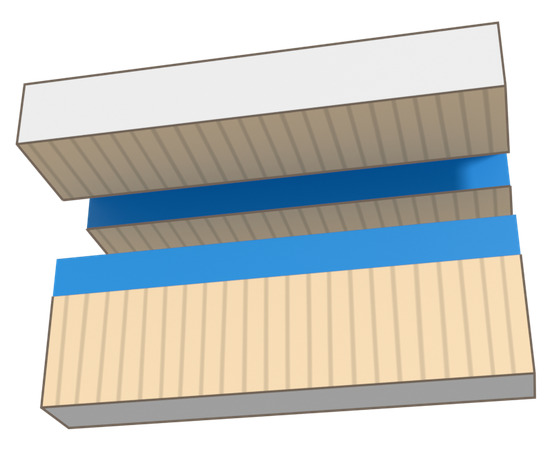}\\[1pt]{\setlength{\fboxsep}{0pt}\fcolorbox{black!35}{white}{\includegraphics[width=0.320in,height=0.360in]{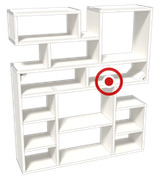}}}\hfill\raisebox{0.180in}{\parbox[c]{0.714in}{\centering\tiny \textcolor{suppDry}{\rule{3.2pt}{3.2pt}}\,\textbf{Blind dado}, dry, $\times$1\\\textcolor{black!60}{lower inner upright / middle band bottom}}}\end{minipage}\hspace*{0.050in}\begin{minipage}[t]{1.104in}\includegraphics[width=1.104in,height=0.760in]{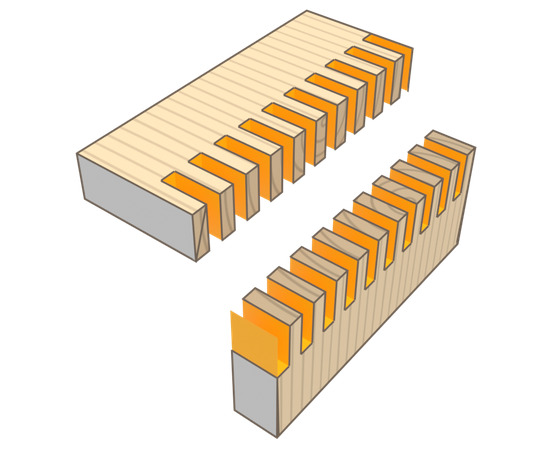}\\[1pt]{\setlength{\fboxsep}{0pt}\fcolorbox{black!35}{white}{\includegraphics[width=0.320in,height=0.360in]{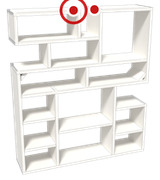}}}\hfill\raisebox{0.180in}{\parbox[c]{0.714in}{\centering\tiny \textcolor{suppGlue}{\rule{3.2pt}{3.2pt}}\,\textbf{Finger joint}, glued, $\times$2\\\textcolor{black!60}{upper inner side / upper top}}}\end{minipage}\hspace*{0.050in}\begin{minipage}[t]{1.104in}\includegraphics[width=1.104in,height=0.760in]{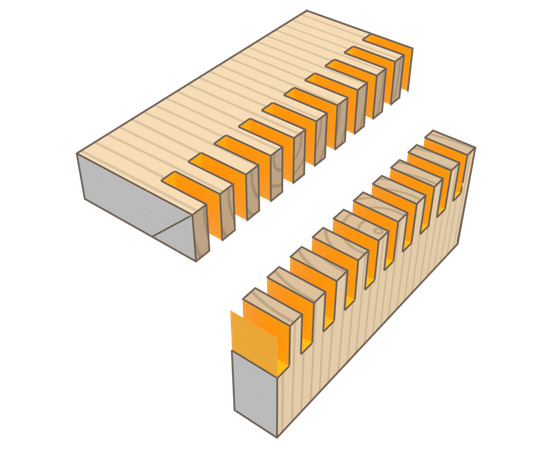}\\[1pt]{\setlength{\fboxsep}{0pt}\fcolorbox{black!35}{white}{\includegraphics[width=0.320in,height=0.360in]{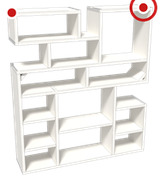}}}\hfill\raisebox{0.180in}{\parbox[c]{0.714in}{\centering\tiny \textcolor{suppGlue}{\rule{3.2pt}{3.2pt}}\,\textbf{Finger joint}, glued, $\times$2\\\textcolor{black!60}{upper outer side / upper top}}}\end{minipage}\\[2pt]
  \noindent\begin{minipage}[t]{1.104in}\includegraphics[width=1.104in,height=0.760in]{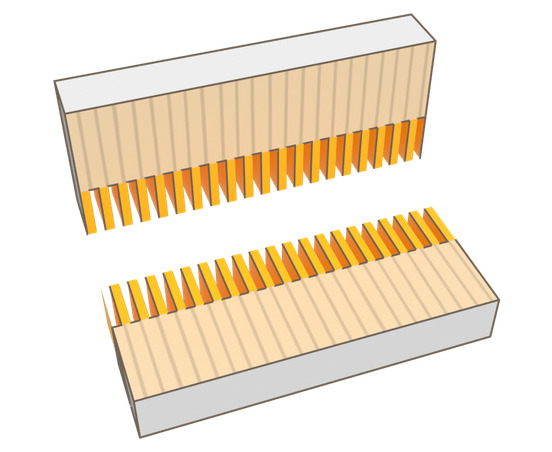}\\[1pt]{\setlength{\fboxsep}{0pt}\fcolorbox{black!35}{white}{\includegraphics[width=0.320in,height=0.360in]{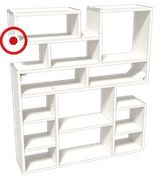}}}\hfill\raisebox{0.180in}{\parbox[c]{0.714in}{\centering\tiny \textcolor{suppGlue}{\rule{3.2pt}{3.2pt}}\,\textbf{Finger joint}, glued, $\times$1\\\textcolor{black!60}{upper extended bottom / upper outer side}}}\end{minipage}\hspace*{0.050in}\begin{minipage}[t]{1.104in}\includegraphics[width=1.104in,height=0.760in]{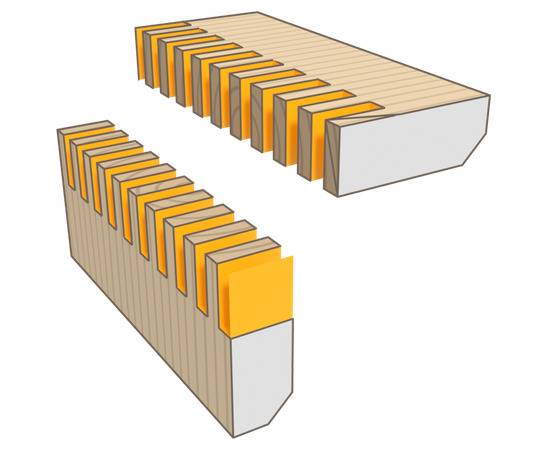}\\[1pt]{\setlength{\fboxsep}{0pt}\fcolorbox{black!35}{white}{\includegraphics[width=0.320in,height=0.360in]{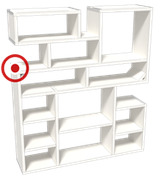}}}\hfill\raisebox{0.180in}{\parbox[c]{0.714in}{\centering\tiny \textcolor{suppGlue}{\rule{3.2pt}{3.2pt}}\,\textbf{Finger joint}, glued, $\times$1\\\textcolor{black!60}{middle band top / outer upright}}}\end{minipage}\hspace*{0.050in}\begin{minipage}[t]{1.104in}\includegraphics[width=1.104in,height=0.760in]{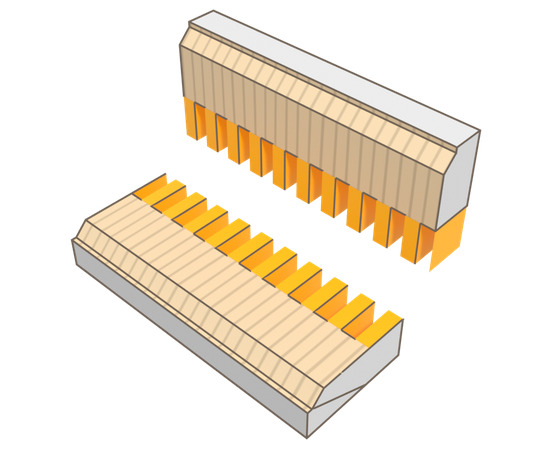}\\[1pt]{\setlength{\fboxsep}{0pt}\fcolorbox{black!35}{white}{\includegraphics[width=0.320in,height=0.360in]{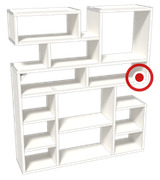}}}\hfill\raisebox{0.180in}{\parbox[c]{0.714in}{\centering\tiny \textcolor{suppGlue}{\rule{3.2pt}{3.2pt}}\,\textbf{Finger joint}, glued, $\times$1\\\textcolor{black!60}{middle band bottom / upper outer side}}}\end{minipage}\hspace*{0.050in}\begin{minipage}[t]{1.104in}\includegraphics[width=1.104in,height=0.760in]{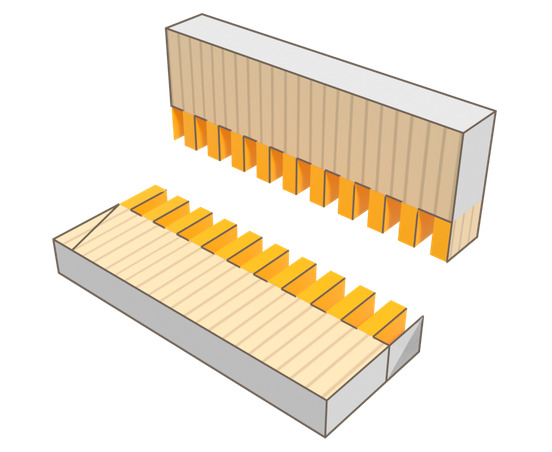}\\[1pt]{\setlength{\fboxsep}{0pt}\fcolorbox{black!35}{white}{\includegraphics[width=0.320in,height=0.360in]{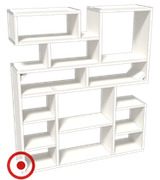}}}\hfill\raisebox{0.180in}{\parbox[c]{0.714in}{\centering\tiny \textcolor{suppGlue}{\rule{3.2pt}{3.2pt}}\,\textbf{Finger joint}, glued, $\times$1\\\textcolor{black!60}{base board / outer upright}}}\end{minipage}\hspace*{0.050in}\begin{minipage}[t]{1.104in}\includegraphics[width=1.104in,height=0.760in]{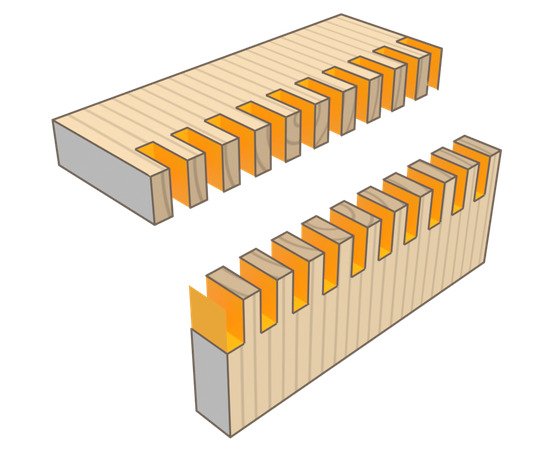}\\[1pt]{\setlength{\fboxsep}{0pt}\fcolorbox{black!35}{white}{\includegraphics[width=0.320in,height=0.360in]{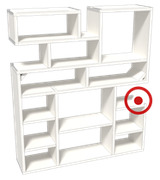}}}\hfill\raisebox{0.180in}{\parbox[c]{0.714in}{\centering\tiny \textcolor{suppGlue}{\rule{3.2pt}{3.2pt}}\,\textbf{Finger joint}, glued, $\times$1\\\textcolor{black!60}{lower outer upright / lower upper shelf}}}\end{minipage}\hspace*{0.050in}\begin{minipage}[t]{1.104in}\includegraphics[width=1.104in,height=0.760in]{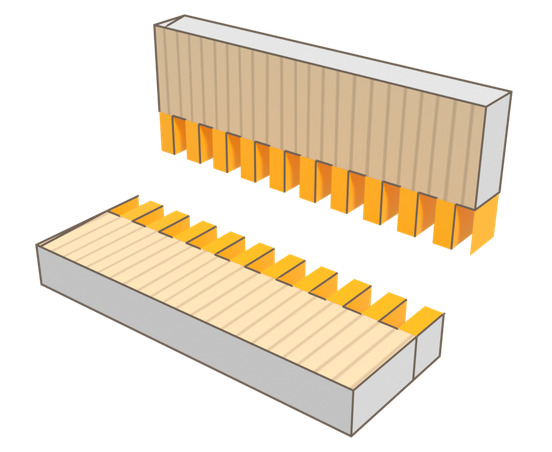}\\[1pt]{\setlength{\fboxsep}{0pt}\fcolorbox{black!35}{white}{\includegraphics[width=0.320in,height=0.360in]{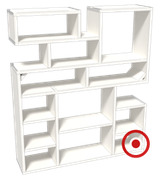}}}\hfill\raisebox{0.180in}{\parbox[c]{0.714in}{\centering\tiny \textcolor{suppGlue}{\rule{3.2pt}{3.2pt}}\,\textbf{Finger joint}, glued, $\times$1\\\textcolor{black!60}{base board / lower outer upright}}}\end{minipage}\\[2pt]
  \noindent\begin{minipage}[t]{1.104in}\includegraphics[width=1.104in,height=0.760in]{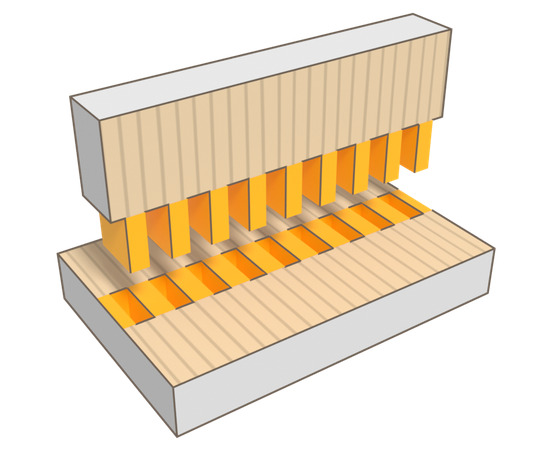}\\[1pt]{\setlength{\fboxsep}{0pt}\fcolorbox{black!35}{white}{\includegraphics[width=0.320in,height=0.360in]{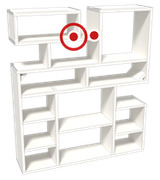}}}\hfill\raisebox{0.180in}{\parbox[c]{0.714in}{\centering\tiny \textcolor{suppGlue}{\rule{3.2pt}{3.2pt}}\,\textbf{Mortise and tenon}, glued, $\times$2\\\textcolor{black!60}{upper extended bottom / upper inner side}}}\end{minipage}\hspace*{0.050in}\begin{minipage}[t]{1.104in}\includegraphics[width=1.104in,height=0.760in]{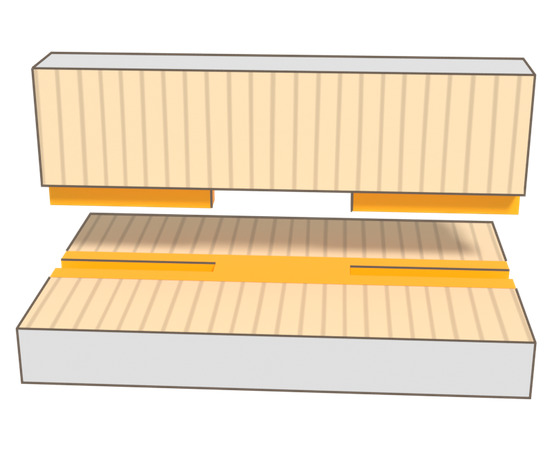}\\[1pt]{\setlength{\fboxsep}{0pt}\fcolorbox{black!35}{white}{\includegraphics[width=0.320in,height=0.360in]{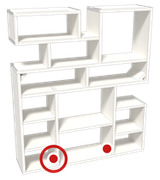}}}\hfill\raisebox{0.180in}{\parbox[c]{0.714in}{\centering\tiny \textcolor{suppGlue}{\rule{3.2pt}{3.2pt}}\,\textbf{Mortise and tenon}, glued, $\times$2\\\textcolor{black!60}{base board / lower inner upright}}}\end{minipage}\hspace*{0.050in}\begin{minipage}[t]{1.104in}\includegraphics[width=1.104in,height=0.760in]{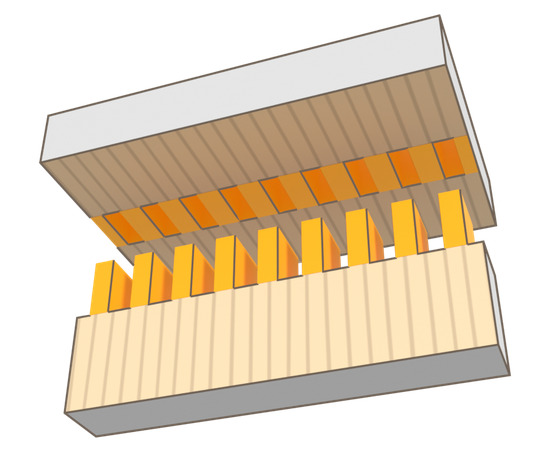}\\[1pt]{\setlength{\fboxsep}{0pt}\fcolorbox{black!35}{white}{\includegraphics[width=0.320in,height=0.360in]{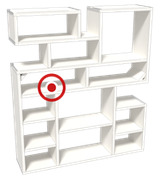}}}\hfill\raisebox{0.180in}{\parbox[c]{0.714in}{\centering\tiny \textcolor{suppGlue}{\rule{3.2pt}{3.2pt}}\,\textbf{Mortise and tenon}, glued, $\times$1\\\textcolor{black!60}{lower inner upright / middle band bottom}}}\end{minipage}\hspace*{0.050in}\begin{minipage}[t]{1.104in}\includegraphics[width=1.104in,height=0.760in]{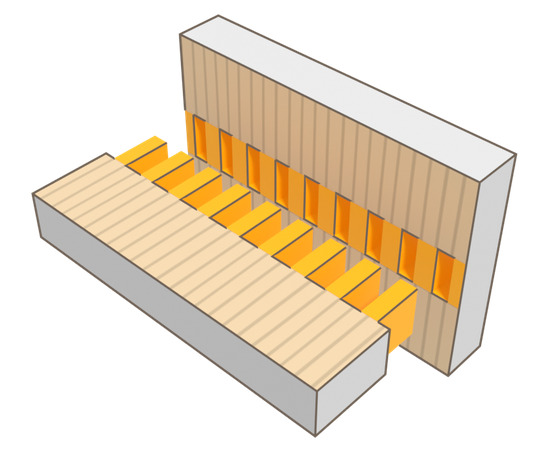}\\[1pt]{\setlength{\fboxsep}{0pt}\fcolorbox{black!35}{white}{\includegraphics[width=0.320in,height=0.360in]{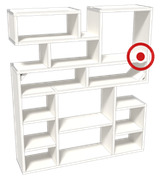}}}\hfill\raisebox{0.180in}{\parbox[c]{0.714in}{\centering\tiny \textcolor{suppGlue}{\rule{3.2pt}{3.2pt}}\,\textbf{Mortise and tenon}, glued, $\times$1\\\textcolor{black!60}{middle band top / upper outer side}}}\end{minipage}\hspace*{0.050in}\begin{minipage}[t]{1.104in}\includegraphics[width=1.104in,height=0.760in]{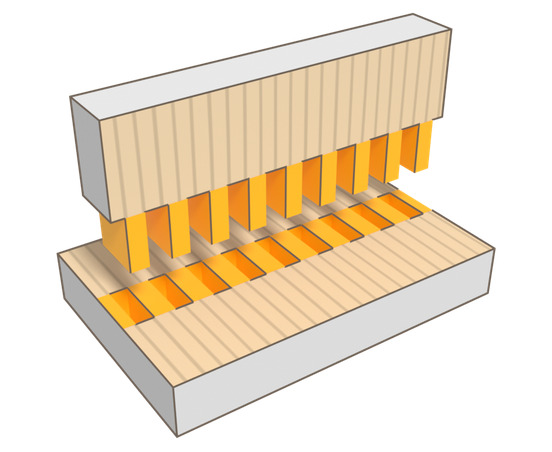}\\[1pt]{\setlength{\fboxsep}{0pt}\fcolorbox{black!35}{white}{\includegraphics[width=0.320in,height=0.360in]{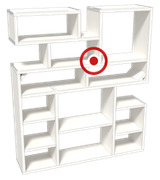}}}\hfill\raisebox{0.180in}{\parbox[c]{0.714in}{\centering\tiny \textcolor{suppGlue}{\rule{3.2pt}{3.2pt}}\,\textbf{Mortise and tenon}, glued, $\times$1\\\textcolor{black!60}{middle band top / upper inner side}}}\end{minipage}\hspace*{0.050in}\begin{minipage}[t]{1.104in}\includegraphics[width=1.104in,height=0.760in]{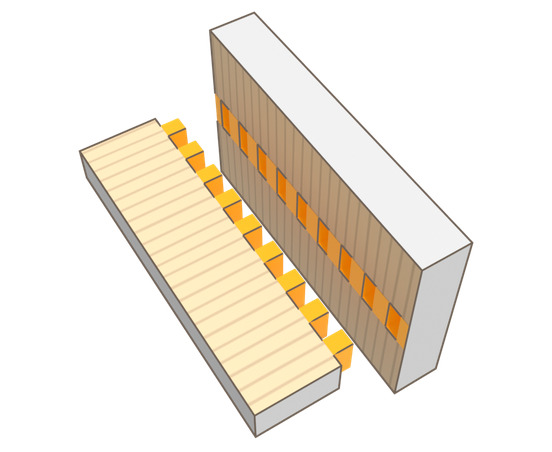}\\[1pt]{\setlength{\fboxsep}{0pt}\fcolorbox{black!35}{white}{\includegraphics[width=0.320in,height=0.360in]{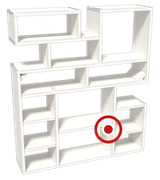}}}\hfill\raisebox{0.180in}{\parbox[c]{0.714in}{\centering\tiny \textcolor{suppGlue}{\rule{3.2pt}{3.2pt}}\,\textbf{Mortise and tenon}, glued, $\times$1\\\textcolor{black!60}{lower inner upright / lower lower shelf}}}\end{minipage}\\[2pt]
  \caption{\textbf{Grid}: input, our delivered design and its joints. Panels, colours and close-ups as in Fig.~\ref{fig:suppl_case01}.}
  \label{fig:suppl_case03}
\end{figure*}

\begin{figure*}[p]
  \centering
  \noindent\parbox[b]{0.989in}{\centering\scriptsize Input: reference image\\[0.5pt]\includegraphics[width=0.989in,height=1.319in]{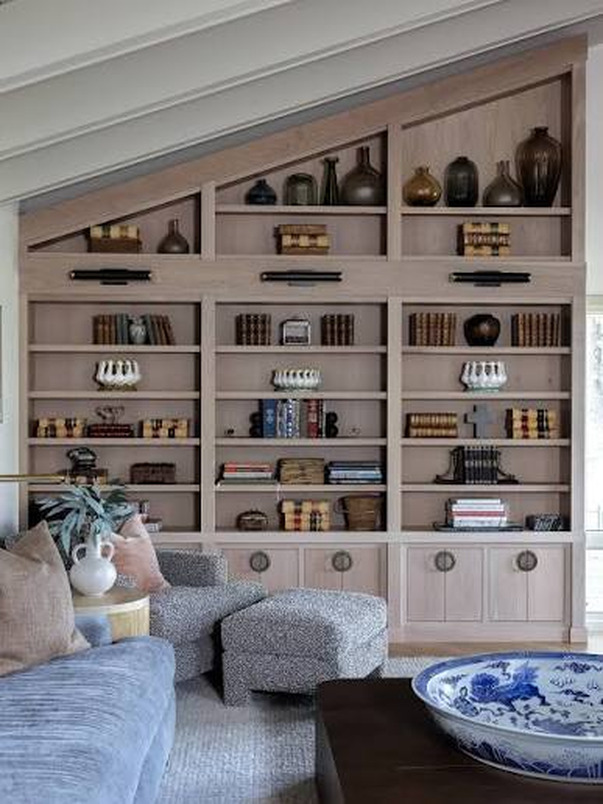}}\hspace*{0.350in}\parbox[b]{1.104in}{\centering\scriptsize Delivered design\\[0.5pt]\includegraphics[width=1.104in,height=1.319in]{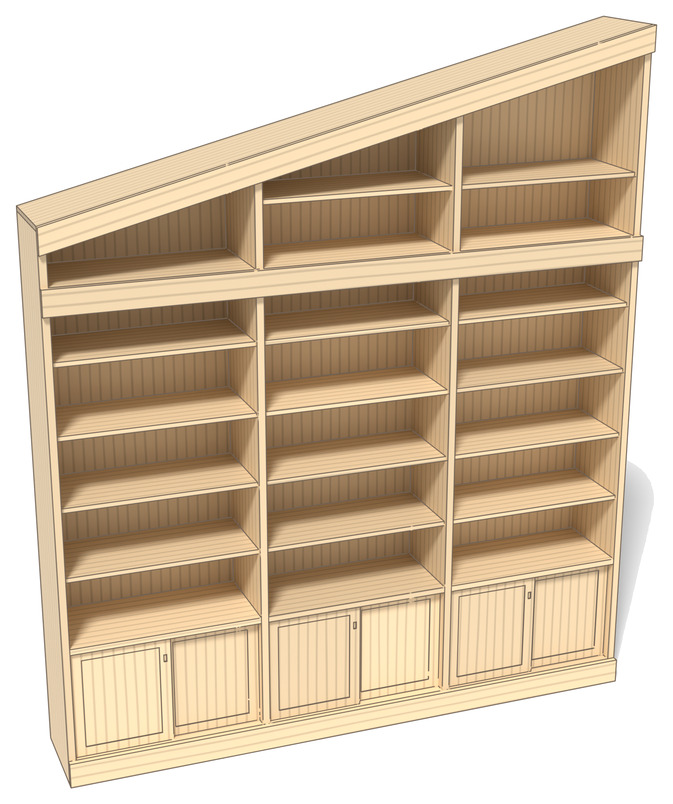}}\hspace*{0.350in}\parbox[b]{1.146in}{\centering\scriptsize Back view\\[0.5pt]\includegraphics[width=1.146in,height=1.319in]{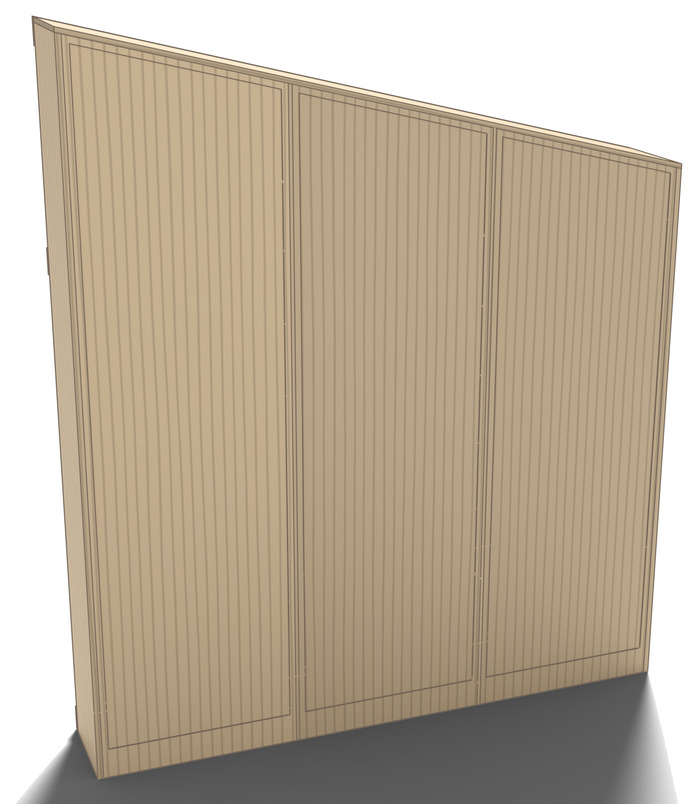}}\hspace*{0.350in}\parbox[b]{1.102in}{\centering\scriptsize Joint map (see-through)\\[0.5pt]\includegraphics[width=1.102in,height=1.319in]{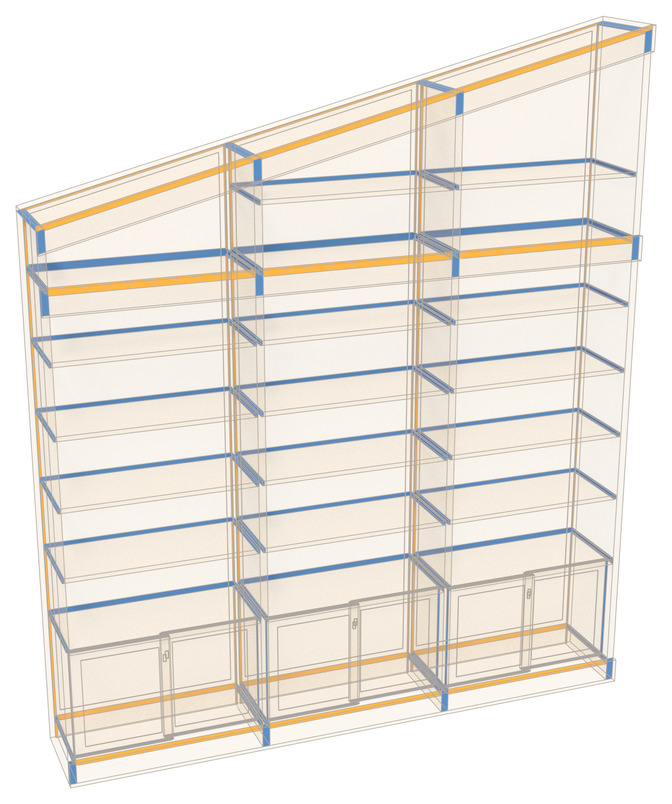}}\hspace*{0.350in}\parbox[b]{1.133in}{\centering\scriptsize Exploded view\\[0.5pt]\includegraphics[width=1.133in,height=1.319in]{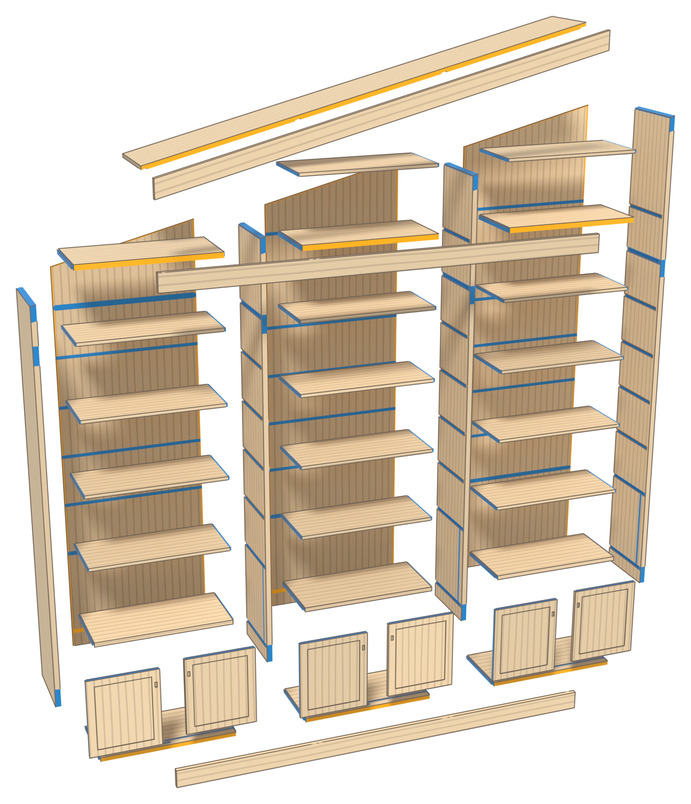}}\\[2pt]
  \parbox{6.875in}{\scriptsize \textbf{Input:} reference image and brief; space 2400\,$\times$\,2800\,$\times$\,400\,mm (W\,$\times$\,H\,$\times$\,D); floor and rear wall; no loads given (hidden reference payload $P=300$\,kg).\quad \textbf{Design:} revision 5, 40 parts, 335.8\,dm$^3$ of wood (141.0\,kg); own tests 13/14; benchmark 15/15 \tikz[baseline=0pt]{\fill[suppPass] (0.0pt,0) rectangle +(3.8pt,3.8pt);\fill[suppPass] (4.6pt,0) rectangle +(3.8pt,3.8pt);\fill[suppPass] (9.2pt,0) rectangle +(3.8pt,3.8pt);\fill[suppPass] (13.8pt,0) rectangle +(3.8pt,3.8pt);\fill[suppPass] (18.4pt,0) rectangle +(3.8pt,3.8pt);\fill[suppPass] (25.4pt,0) rectangle +(3.8pt,3.8pt);\fill[suppPass] (30.0pt,0) rectangle +(3.8pt,3.8pt);\fill[suppPass] (34.6pt,0) rectangle +(3.8pt,3.8pt);\fill[suppPass] (39.2pt,0) rectangle +(3.8pt,3.8pt);\fill[suppPass] (43.8pt,0) rectangle +(3.8pt,3.8pt);\fill[suppPass] (50.8pt,0) rectangle +(3.8pt,3.8pt);\fill[suppPass] (55.4pt,0) rectangle +(3.8pt,3.8pt);\fill[suppPass] (60.0pt,0) rectangle +(3.8pt,3.8pt);\fill[suppPass] (64.6pt,0) rectangle +(3.8pt,3.8pt);\fill[suppPass] (69.2pt,0) rectangle +(3.8pt,3.8pt);}}\\[2pt]
  \parbox{6.875in}{\scriptsize \textbf{Joints:} 81 part pairs (19 glued, 62 dry): \textcolor{suppDry}{\rule{3.2pt}{3.2pt}}\,Dado, dry 32; \textcolor{suppDry}{\rule{3.2pt}{3.2pt}}\,Dovetail, dry 18; \textcolor{suppGlue}{\rule{3.2pt}{3.2pt}}\,Butt joint, glued 10; \textcolor{suppDry}{\rule{3.2pt}{3.2pt}}\,Groove and panel, dry 12; \textcolor{suppGlue}{\rule{3.2pt}{3.2pt}}\,Rabbet, glued 9. Close-ups below: 20 groups of 33.}\\[2pt]
  \noindent\begin{minipage}[t]{1.104in}\includegraphics[width=1.104in,height=0.750in]{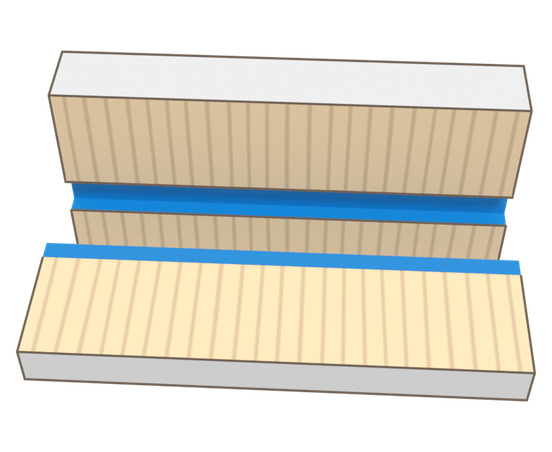}\\[1pt]{\setlength{\fboxsep}{0pt}\fcolorbox{black!35}{white}{\includegraphics[width=0.310in,height=0.360in]{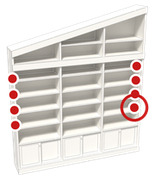}}}\hfill\raisebox{0.180in}{\parbox[c]{0.724in}{\centering\tiny \textcolor{suppDry}{\rule{3.2pt}{3.2pt}}\,\textbf{Dado}, dry, $\times$8\\\textcolor{black!60}{shelf / upright outer}}}\end{minipage}\hspace*{0.050in}\begin{minipage}[t]{1.104in}\includegraphics[width=1.104in,height=0.750in]{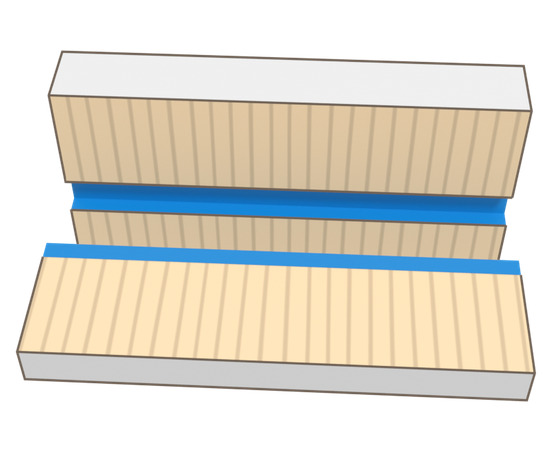}\\[1pt]{\setlength{\fboxsep}{0pt}\fcolorbox{black!35}{white}{\includegraphics[width=0.310in,height=0.360in]{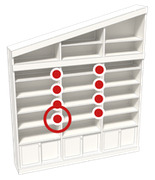}}}\hfill\raisebox{0.180in}{\parbox[c]{0.724in}{\centering\tiny \textcolor{suppDry}{\rule{3.2pt}{3.2pt}}\,\textbf{Dado}, dry, $\times$8\\\textcolor{black!60}{shelf / upright center}}}\end{minipage}\hspace*{0.050in}\begin{minipage}[t]{1.104in}\includegraphics[width=1.104in,height=0.750in]{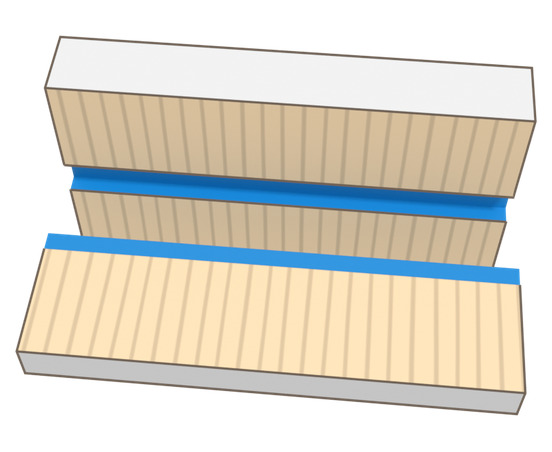}\\[1pt]{\setlength{\fboxsep}{0pt}\fcolorbox{black!35}{white}{\includegraphics[width=0.310in,height=0.360in]{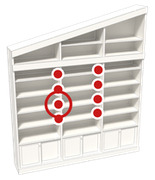}}}\hfill\raisebox{0.180in}{\parbox[c]{0.724in}{\centering\tiny \textcolor{suppDry}{\rule{3.2pt}{3.2pt}}\,\textbf{Dado}, dry, $\times$8\\\textcolor{black!60}{shelf center / upright center}}}\end{minipage}\hspace*{0.050in}\begin{minipage}[t]{1.104in}\includegraphics[width=1.104in,height=0.750in]{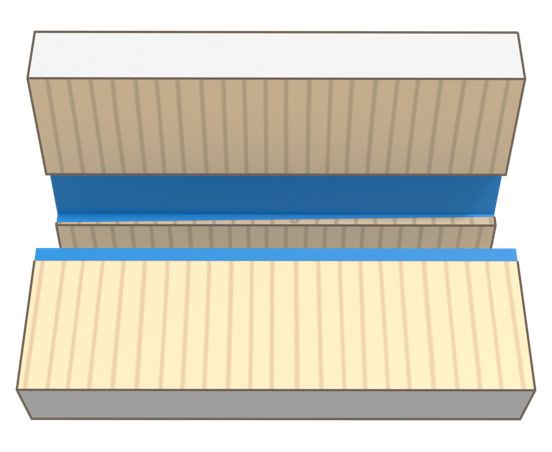}\\[1pt]{\setlength{\fboxsep}{0pt}\fcolorbox{black!35}{white}{\includegraphics[width=0.310in,height=0.360in]{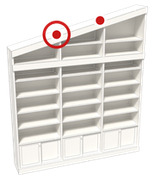}}}\hfill\raisebox{0.180in}{\parbox[c]{0.724in}{\centering\tiny \textcolor{suppDry}{\rule{3.2pt}{3.2pt}}\,\textbf{Dado}, dry, $\times$2\\\textcolor{black!60}{sloping top / upright center}}}\end{minipage}\hspace*{0.050in}\begin{minipage}[t]{1.104in}\includegraphics[width=1.104in,height=0.750in]{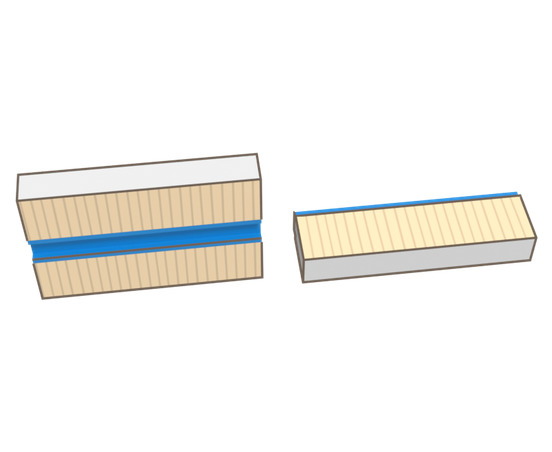}\\[1pt]{\setlength{\fboxsep}{0pt}\fcolorbox{black!35}{white}{\includegraphics[width=0.310in,height=0.360in]{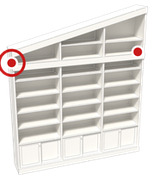}}}\hfill\raisebox{0.180in}{\parbox[c]{0.724in}{\centering\tiny \textcolor{suppDry}{\rule{3.2pt}{3.2pt}}\,\textbf{Dovetail}, dry, $\times$2\\\textcolor{black!60}{upper display base / upright outer}}}\end{minipage}\hspace*{0.050in}\begin{minipage}[t]{1.104in}\includegraphics[width=1.104in,height=0.750in]{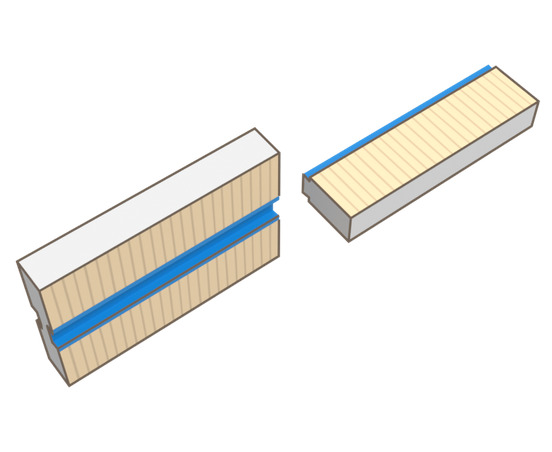}\\[1pt]{\setlength{\fboxsep}{0pt}\fcolorbox{black!35}{white}{\includegraphics[width=0.310in,height=0.360in]{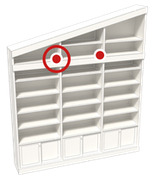}}}\hfill\raisebox{0.180in}{\parbox[c]{0.724in}{\centering\tiny \textcolor{suppDry}{\rule{3.2pt}{3.2pt}}\,\textbf{Dovetail}, dry, $\times$2\\\textcolor{black!60}{upper display base / upright center}}}\end{minipage}\\[2pt]
  \noindent\begin{minipage}[t]{1.104in}\includegraphics[width=1.104in,height=0.750in]{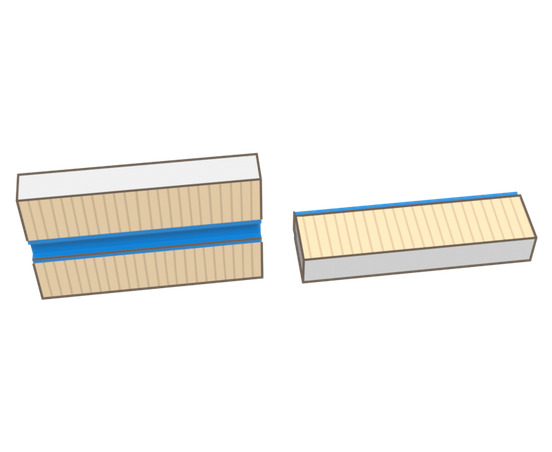}\\[1pt]{\setlength{\fboxsep}{0pt}\fcolorbox{black!35}{white}{\includegraphics[width=0.310in,height=0.360in]{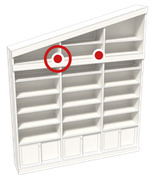}}}\hfill\raisebox{0.180in}{\parbox[c]{0.724in}{\centering\tiny \textcolor{suppDry}{\rule{3.2pt}{3.2pt}}\,\textbf{Dovetail}, dry, $\times$2\\\textcolor{black!60}{upper display base center / upright center}}}\end{minipage}\hspace*{0.050in}\begin{minipage}[t]{1.104in}\includegraphics[width=1.104in,height=0.750in]{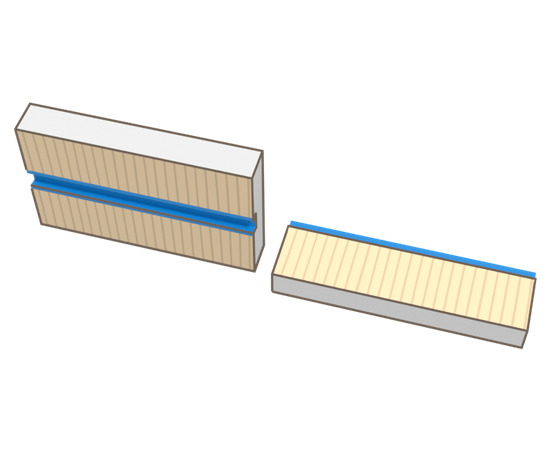}\\[1pt]{\setlength{\fboxsep}{0pt}\fcolorbox{black!35}{white}{\includegraphics[width=0.310in,height=0.360in]{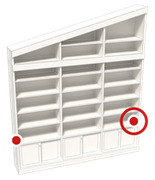}}}\hfill\raisebox{0.180in}{\parbox[c]{0.724in}{\centering\tiny \textcolor{suppDry}{\rule{3.2pt}{3.2pt}}\,\textbf{Dovetail}, dry, $\times$2\\\textcolor{black!60}{cabinet deck / upright outer}}}\end{minipage}\hspace*{0.050in}\begin{minipage}[t]{1.104in}\includegraphics[width=1.104in,height=0.750in]{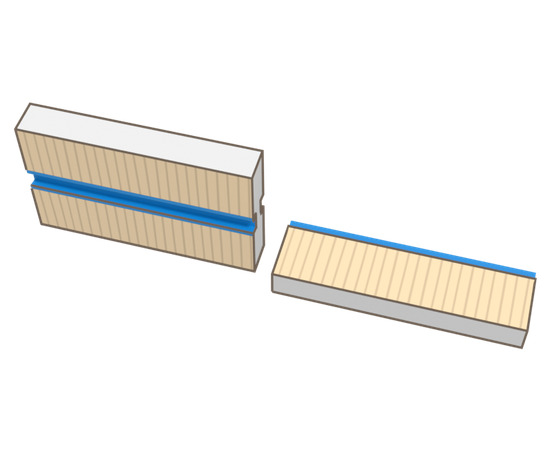}\\[1pt]{\setlength{\fboxsep}{0pt}\fcolorbox{black!35}{white}{\includegraphics[width=0.310in,height=0.360in]{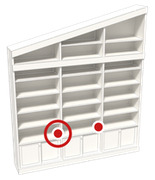}}}\hfill\raisebox{0.180in}{\parbox[c]{0.724in}{\centering\tiny \textcolor{suppDry}{\rule{3.2pt}{3.2pt}}\,\textbf{Dovetail}, dry, $\times$2\\\textcolor{black!60}{cabinet deck / upright center}}}\end{minipage}\hspace*{0.050in}\begin{minipage}[t]{1.104in}\includegraphics[width=1.104in,height=0.750in]{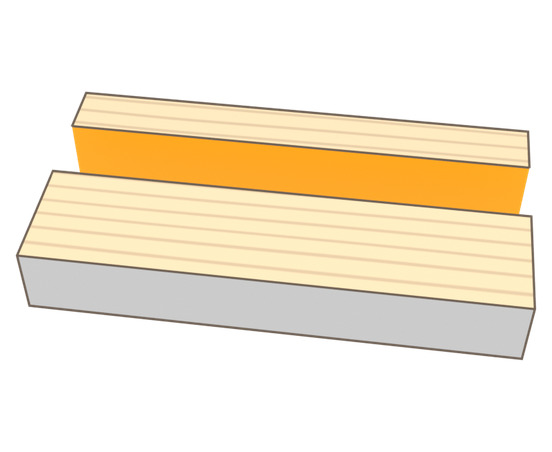}\\[1pt]{\setlength{\fboxsep}{0pt}\fcolorbox{black!35}{white}{\includegraphics[width=0.310in,height=0.360in]{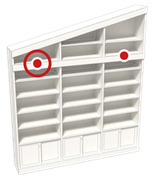}}}\hfill\raisebox{0.180in}{\parbox[c]{0.724in}{\centering\tiny \textcolor{suppGlue}{\rule{3.2pt}{3.2pt}}\,\textbf{Butt joint}, glued, $\times$2\\\textcolor{black!60}{horizontal fascia / upper display base}}}\end{minipage}\hspace*{0.050in}\begin{minipage}[t]{1.104in}\includegraphics[width=1.104in,height=0.750in]{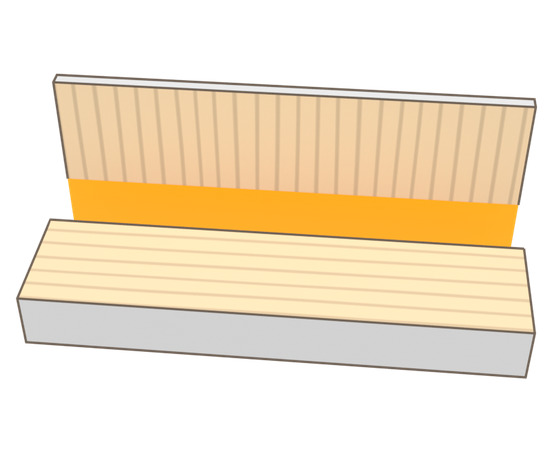}\\[1pt]{\setlength{\fboxsep}{0pt}\fcolorbox{black!35}{white}{\includegraphics[width=0.310in,height=0.360in]{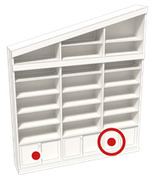}}}\hfill\raisebox{0.180in}{\parbox[c]{0.724in}{\centering\tiny \textcolor{suppGlue}{\rule{3.2pt}{3.2pt}}\,\textbf{Butt joint}, glued, $\times$2\\\textcolor{black!60}{back / bottom}}}\end{minipage}\hspace*{0.050in}\begin{minipage}[t]{1.104in}\includegraphics[width=1.104in,height=0.750in]{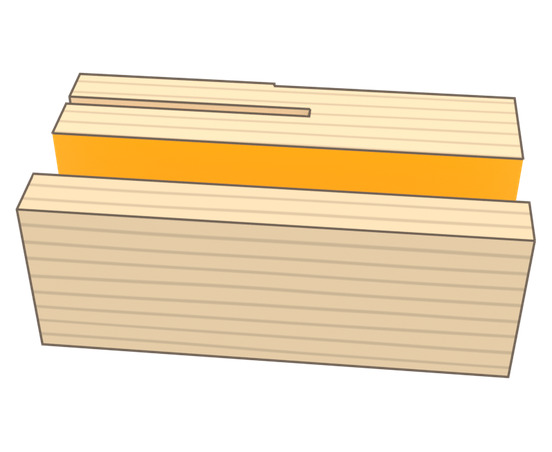}\\[1pt]{\setlength{\fboxsep}{0pt}\fcolorbox{black!35}{white}{\includegraphics[width=0.310in,height=0.360in]{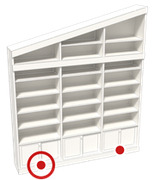}}}\hfill\raisebox{0.180in}{\parbox[c]{0.724in}{\centering\tiny \textcolor{suppGlue}{\rule{3.2pt}{3.2pt}}\,\textbf{Butt joint}, glued, $\times$2\\\textcolor{black!60}{bottom / plinth}}}\end{minipage}\\[2pt]
  \noindent\begin{minipage}[t]{1.104in}\includegraphics[width=1.104in,height=0.750in]{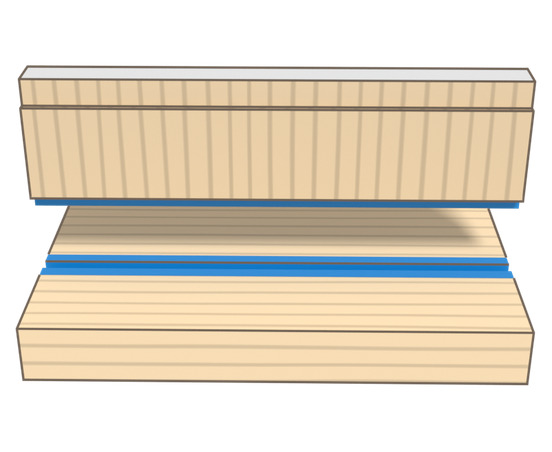}\\[1pt]{\setlength{\fboxsep}{0pt}\fcolorbox{black!35}{white}{\includegraphics[width=0.310in,height=0.360in]{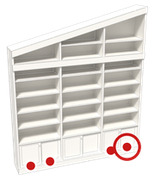}}}\hfill\raisebox{0.180in}{\parbox[c]{0.724in}{\centering\tiny \textcolor{suppDry}{\rule{3.2pt}{3.2pt}}\,\textbf{Groove and panel}, dry, $\times$4\\\textcolor{black!60}{bottom / door leaf}}}\end{minipage}\hspace*{0.050in}\begin{minipage}[t]{1.104in}\includegraphics[width=1.104in,height=0.750in]{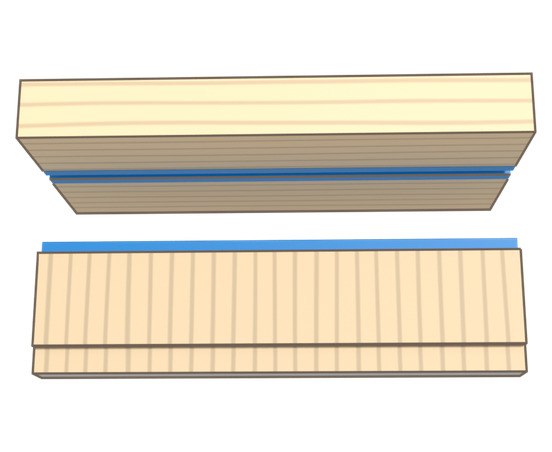}\\[1pt]{\setlength{\fboxsep}{0pt}\fcolorbox{black!35}{white}{\includegraphics[width=0.310in,height=0.360in]{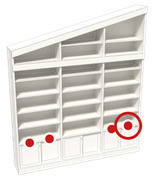}}}\hfill\raisebox{0.180in}{\parbox[c]{0.724in}{\centering\tiny \textcolor{suppDry}{\rule{3.2pt}{3.2pt}}\,\textbf{Groove and panel}, dry, $\times$4\\\textcolor{black!60}{cabinet deck / door leaf}}}\end{minipage}\hspace*{0.050in}\begin{minipage}[t]{1.104in}\includegraphics[width=1.104in,height=0.750in]{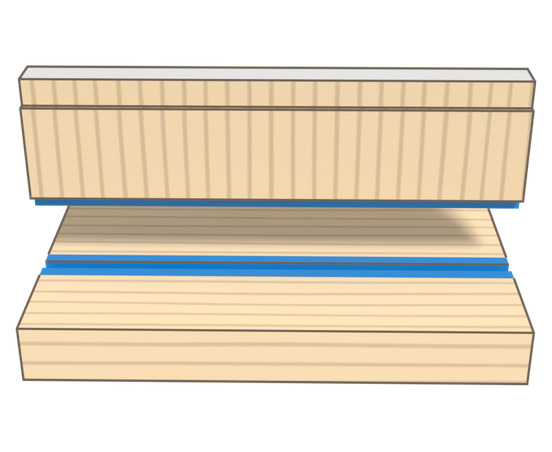}\\[1pt]{\setlength{\fboxsep}{0pt}\fcolorbox{black!35}{white}{\includegraphics[width=0.310in,height=0.360in]{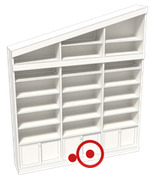}}}\hfill\raisebox{0.180in}{\parbox[c]{0.724in}{\centering\tiny \textcolor{suppDry}{\rule{3.2pt}{3.2pt}}\,\textbf{Groove and panel}, dry, $\times$2\\\textcolor{black!60}{bottom center / door center leaf}}}\end{minipage}\hspace*{0.050in}\begin{minipage}[t]{1.104in}\includegraphics[width=1.104in,height=0.750in]{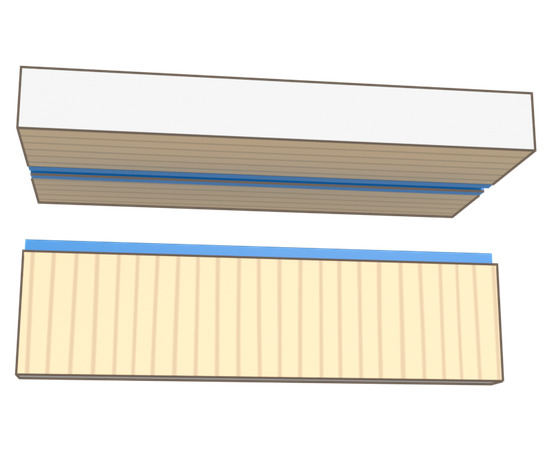}\\[1pt]{\setlength{\fboxsep}{0pt}\fcolorbox{black!35}{white}{\includegraphics[width=0.310in,height=0.360in]{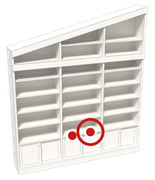}}}\hfill\raisebox{0.180in}{\parbox[c]{0.724in}{\centering\tiny \textcolor{suppDry}{\rule{3.2pt}{3.2pt}}\,\textbf{Groove and panel}, dry, $\times$2\\\textcolor{black!60}{cabinet deck center / door center leaf}}}\end{minipage}\hspace*{0.050in}\begin{minipage}[t]{1.104in}\includegraphics[width=1.104in,height=0.750in]{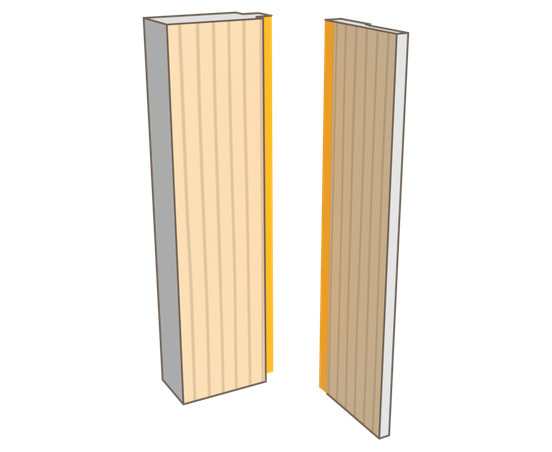}\\[1pt]{\setlength{\fboxsep}{0pt}\fcolorbox{black!35}{white}{\includegraphics[width=0.310in,height=0.360in]{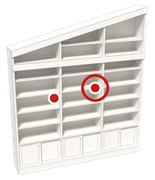}}}\hfill\raisebox{0.180in}{\parbox[c]{0.724in}{\centering\tiny \textcolor{suppGlue}{\rule{3.2pt}{3.2pt}}\,\textbf{Rabbet}, glued, $\times$2\\\textcolor{black!60}{back / upright center}}}\end{minipage}\hspace*{0.050in}\begin{minipage}[t]{1.104in}\includegraphics[width=1.104in,height=0.750in]{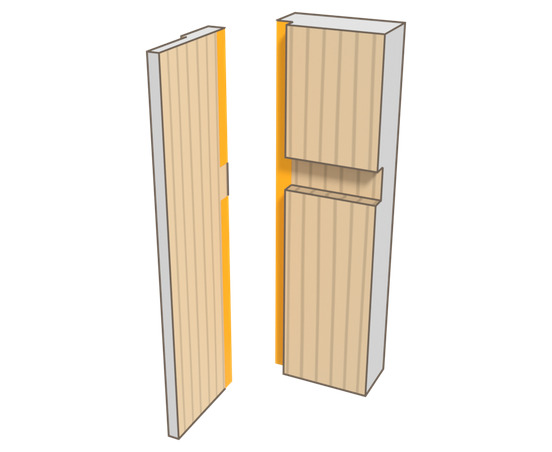}\\[1pt]{\setlength{\fboxsep}{0pt}\fcolorbox{black!35}{white}{\includegraphics[width=0.310in,height=0.360in]{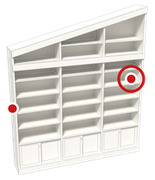}}}\hfill\raisebox{0.180in}{\parbox[c]{0.724in}{\centering\tiny \textcolor{suppGlue}{\rule{3.2pt}{3.2pt}}\,\textbf{Rabbet}, glued, $\times$2\\\textcolor{black!60}{back / upright outer}}}\end{minipage}\\[2pt]
  \noindent\makebox[6.875in][l]{\begin{minipage}[t]{1.104in}\includegraphics[width=1.104in,height=0.750in]{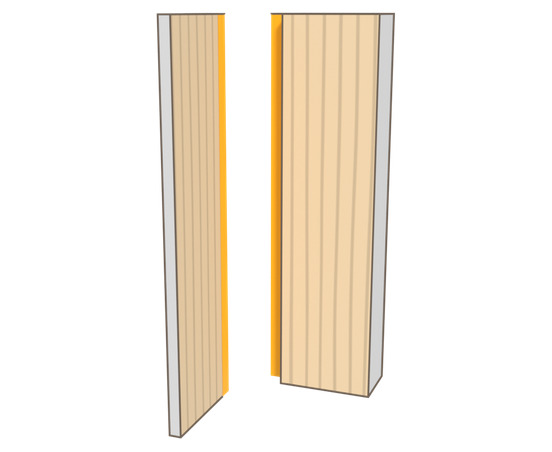}\\[1pt]{\setlength{\fboxsep}{0pt}\fcolorbox{black!35}{white}{\includegraphics[width=0.310in,height=0.360in]{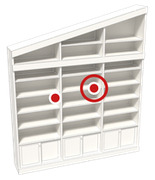}}}\hfill\raisebox{0.180in}{\parbox[c]{0.724in}{\centering\tiny \textcolor{suppGlue}{\rule{3.2pt}{3.2pt}}\,\textbf{Rabbet}, glued, $\times$2\\\textcolor{black!60}{back center / upright center}}}\end{minipage}\hspace*{0.050in}\begin{minipage}[t]{1.104in}\includegraphics[width=1.104in,height=0.750in]{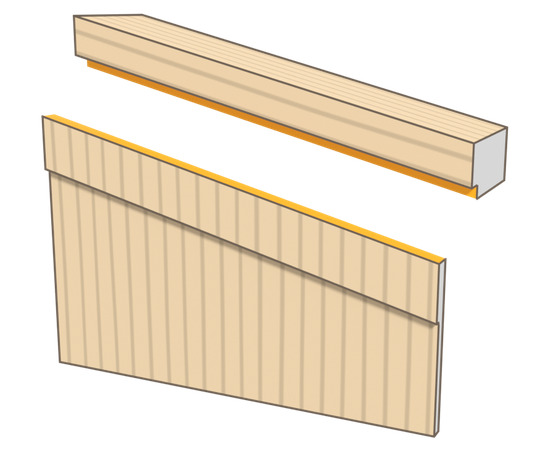}\\[1pt]{\setlength{\fboxsep}{0pt}\fcolorbox{black!35}{white}{\includegraphics[width=0.310in,height=0.360in]{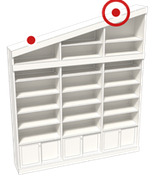}}}\hfill\raisebox{0.180in}{\parbox[c]{0.724in}{\centering\tiny \textcolor{suppGlue}{\rule{3.2pt}{3.2pt}}\,\textbf{Rabbet}, glued, $\times$2\\\textcolor{black!60}{back / sloping top}}}\end{minipage}}\\[2pt]
  \caption{\textbf{Built-in library}: input, our delivered design and its joints. Panels, colours and close-ups as in Fig.~\ref{fig:suppl_case01}.}
  \label{fig:suppl_case04}
\end{figure*}

\begin{figure*}[p]
  \centering
  \noindent\parbox[b]{1.127in}{\centering\scriptsize Input: reference image\\[0.5pt]\includegraphics[width=1.127in,height=1.127in]{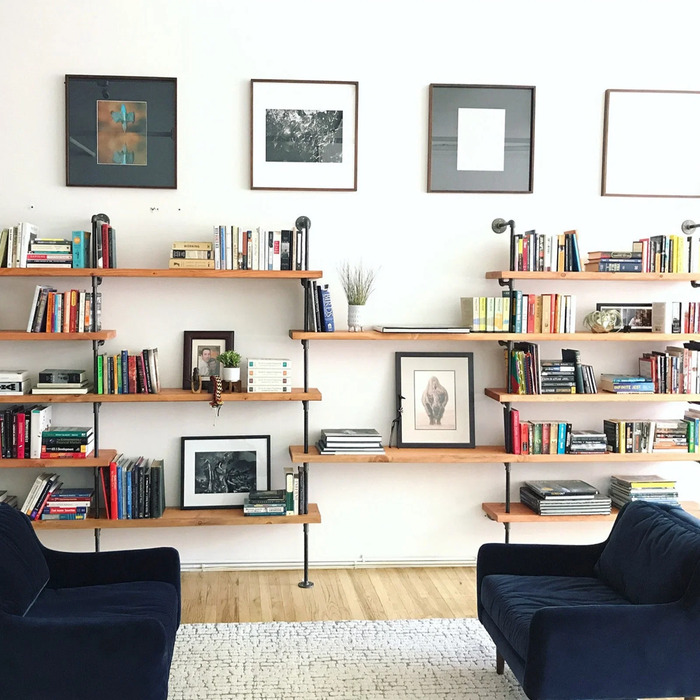}}\hspace*{0.068in}\parbox[b]{1.389in}{\centering\scriptsize Delivered design\\[0.5pt]\includegraphics[width=1.389in,height=1.127in]{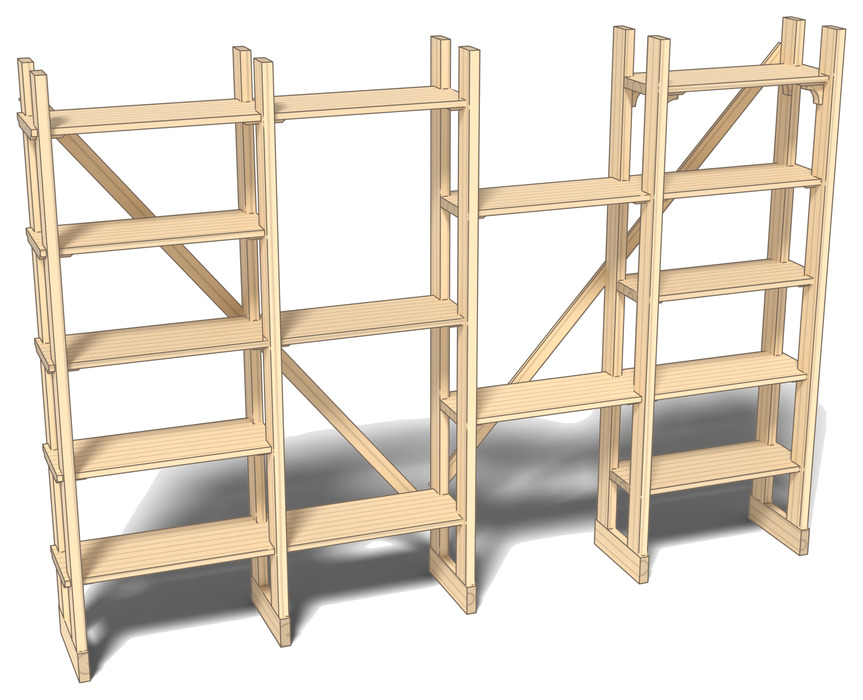}}\hspace*{0.068in}\parbox[b]{1.243in}{\centering\scriptsize Back view\\[0.5pt]\includegraphics[width=1.243in,height=1.127in]{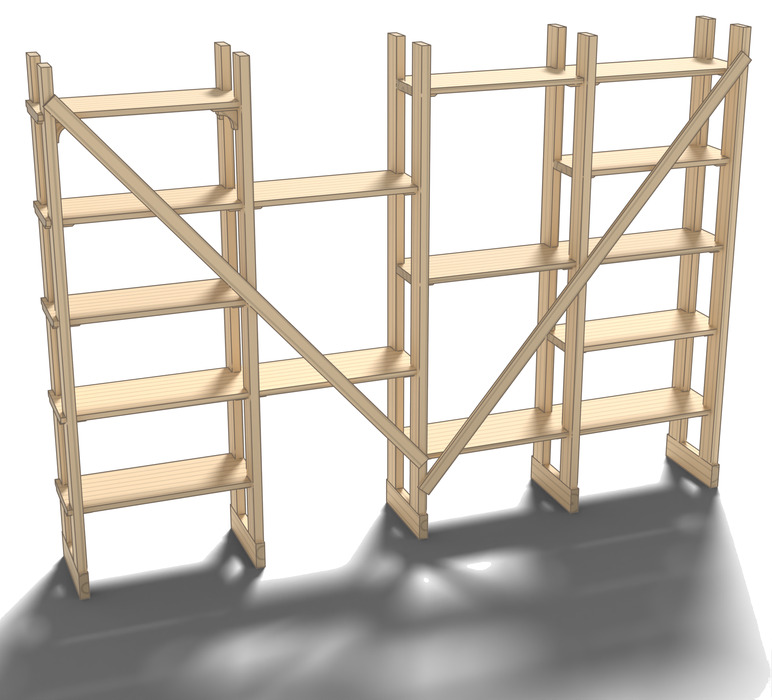}}\hspace*{0.068in}\parbox[b]{1.389in}{\centering\scriptsize Joint map (see-through)\\[0.5pt]\includegraphics[width=1.389in,height=1.127in]{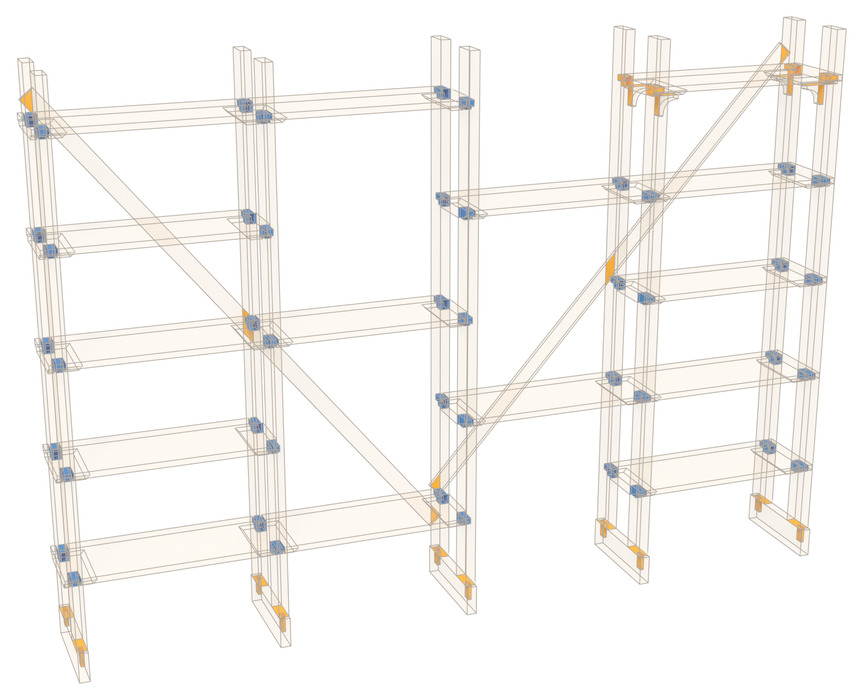}}\hspace*{0.068in}\parbox[b]{1.455in}{\centering\scriptsize Exploded view\\[0.5pt]\includegraphics[width=1.455in,height=1.127in]{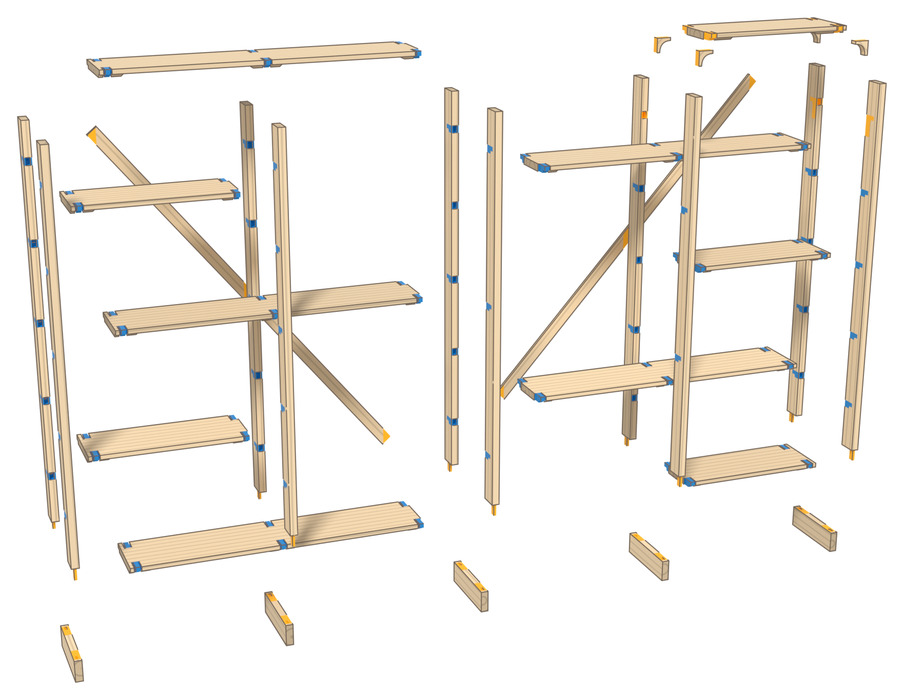}}\\[2pt]
  \parbox{6.875in}{\scriptsize \textbf{Input:} reference image and brief; space 2400\,$\times$\,1700\,$\times$\,320\,mm (W\,$\times$\,H\,$\times$\,D); floor only; no loads given (hidden reference payload $P=150$\,kg).\quad \textbf{Design:} revision 3, 31 parts, 88.9\,dm$^3$ of wood (37.3\,kg); own tests 13/13; benchmark 14/15 \tikz[baseline=0pt]{\fill[suppPass] (0.0pt,0) rectangle +(3.8pt,3.8pt);\fill[suppPass] (4.6pt,0) rectangle +(3.8pt,3.8pt);\fill[suppPass] (9.2pt,0) rectangle +(3.8pt,3.8pt);\fill[suppPass] (13.8pt,0) rectangle +(3.8pt,3.8pt);\fill[suppPass] (18.4pt,0) rectangle +(3.8pt,3.8pt);\fill[suppPass] (25.4pt,0) rectangle +(3.8pt,3.8pt);\fill[suppPass] (30.0pt,0) rectangle +(3.8pt,3.8pt);\fill[suppPass] (34.6pt,0) rectangle +(3.8pt,3.8pt);\fill[suppPass] (39.2pt,0) rectangle +(3.8pt,3.8pt);\fill[suppPass] (43.8pt,0) rectangle +(3.8pt,3.8pt);\fill[suppPass] (50.8pt,0) rectangle +(3.8pt,3.8pt);\fill[suppPass] (55.4pt,0) rectangle +(3.8pt,3.8pt);\fill[suppPass] (60.0pt,0) rectangle +(3.8pt,3.8pt);\fill[suppFail] (64.6pt,0) rectangle +(3.8pt,3.8pt);\fill[suppPass] (69.2pt,0) rectangle +(3.8pt,3.8pt);}}\\[2pt]
  \parbox{6.875in}{\scriptsize \textbf{Joints:} 74 part pairs (28 glued, 46 dry): \textcolor{suppGlue}{\rule{3.2pt}{3.2pt}}\,Blind dado, glued 4; \textcolor{suppDry}{\rule{3.2pt}{3.2pt}}\,Blind dado, dry 46; \textcolor{suppGlue}{\rule{3.2pt}{3.2pt}}\,Glue block, glued 8; \textcolor{suppGlue}{\rule{3.2pt}{3.2pt}}\,Butt joint, glued 6; \textcolor{suppGlue}{\rule{3.2pt}{3.2pt}}\,Mortise and tenon, glued 10. Close-ups below: 16 groups of 17.}\\[2pt]
  \noindent\begin{minipage}[t]{1.104in}\includegraphics[width=1.104in,height=0.820in]{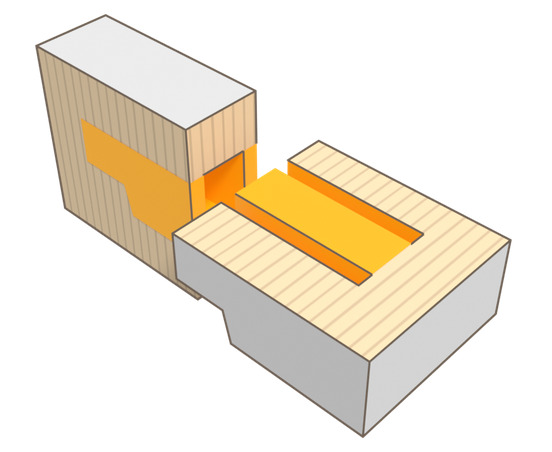}\\[1pt]{\setlength{\fboxsep}{0pt}\fcolorbox{black!35}{white}{\includegraphics[width=0.418in,height=0.348in]{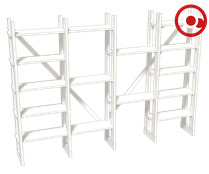}}}\hfill\raisebox{0.174in}{\parbox[c]{0.616in}{\centering\tiny \textcolor{suppGlue}{\rule{3.2pt}{3.2pt}}\,\textbf{Blind dado}, glued, $\times$2\\\textcolor{black!60}{end upright / level short shelf}}}\end{minipage}\hspace*{0.050in}\begin{minipage}[t]{1.104in}\includegraphics[width=1.104in,height=0.820in]{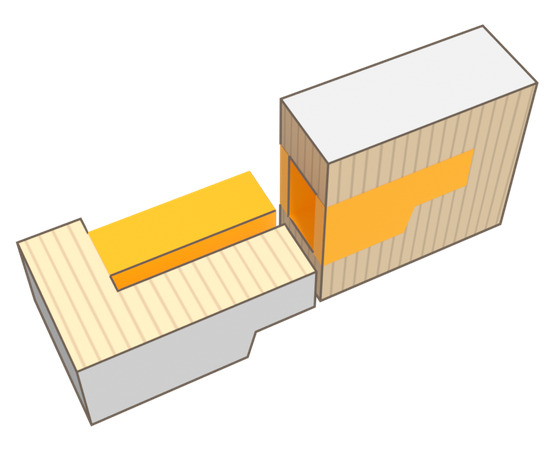}\\[1pt]{\setlength{\fboxsep}{0pt}\fcolorbox{black!35}{white}{\includegraphics[width=0.418in,height=0.348in]{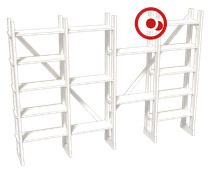}}}\hfill\raisebox{0.174in}{\parbox[c]{0.616in}{\centering\tiny \textcolor{suppGlue}{\rule{3.2pt}{3.2pt}}\,\textbf{Blind dado}, glued, $\times$2\\\textcolor{black!60}{inner upright / level short shelf}}}\end{minipage}\hspace*{0.050in}\begin{minipage}[t]{1.104in}\includegraphics[width=1.104in,height=0.820in]{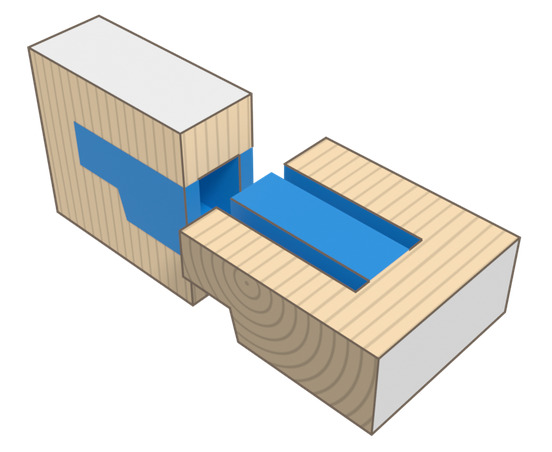}\\[1pt]{\setlength{\fboxsep}{0pt}\fcolorbox{black!35}{white}{\includegraphics[width=0.418in,height=0.348in]{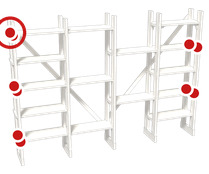}}}\hfill\raisebox{0.174in}{\parbox[c]{0.616in}{\centering\tiny \textcolor{suppDry}{\rule{3.2pt}{3.2pt}}\,\textbf{Blind dado}, dry, $\times$10\\\textcolor{black!60}{end upright / level long shelf}}}\end{minipage}\hspace*{0.050in}\begin{minipage}[t]{1.104in}\includegraphics[width=1.104in,height=0.820in]{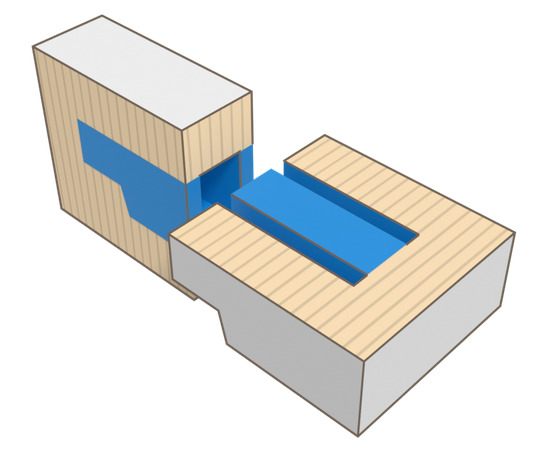}\\[1pt]{\setlength{\fboxsep}{0pt}\fcolorbox{black!35}{white}{\includegraphics[width=0.418in,height=0.348in]{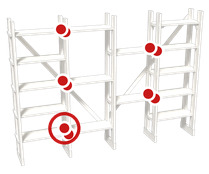}}}\hfill\raisebox{0.174in}{\parbox[c]{0.616in}{\centering\tiny \textcolor{suppDry}{\rule{3.2pt}{3.2pt}}\,\textbf{Blind dado}, dry, $\times$10\\\textcolor{black!60}{inner upright / level long shelf}}}\end{minipage}\hspace*{0.050in}\begin{minipage}[t]{1.104in}\includegraphics[width=1.104in,height=0.820in]{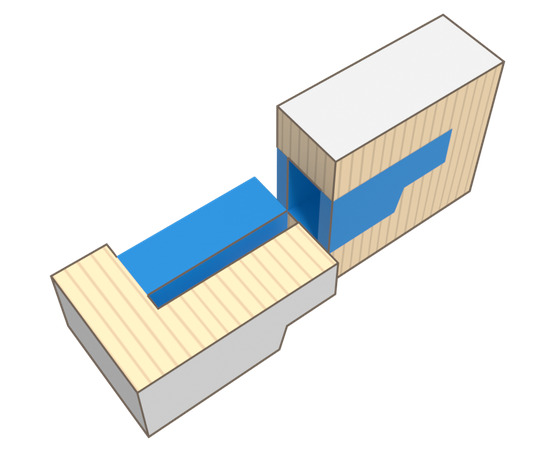}\\[1pt]{\setlength{\fboxsep}{0pt}\fcolorbox{black!35}{white}{\includegraphics[width=0.418in,height=0.348in]{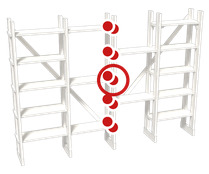}}}\hfill\raisebox{0.174in}{\parbox[c]{0.616in}{\centering\tiny \textcolor{suppDry}{\rule{3.2pt}{3.2pt}}\,\textbf{Blind dado}, dry, $\times$10\\\textcolor{black!60}{center upright / level long shelf}}}\end{minipage}\hspace*{0.050in}\begin{minipage}[t]{1.104in}\includegraphics[width=1.104in,height=0.820in]{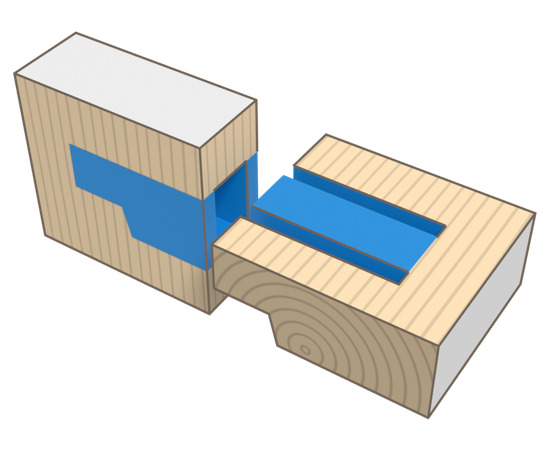}\\[1pt]{\setlength{\fboxsep}{0pt}\fcolorbox{black!35}{white}{\includegraphics[width=0.418in,height=0.348in]{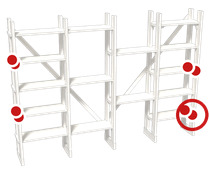}}}\hfill\raisebox{0.174in}{\parbox[c]{0.616in}{\centering\tiny \textcolor{suppDry}{\rule{3.2pt}{3.2pt}}\,\textbf{Blind dado}, dry, $\times$8\\\textcolor{black!60}{end upright / level short shelf}}}\end{minipage}\\[2pt]
  \noindent\begin{minipage}[t]{1.104in}\includegraphics[width=1.104in,height=0.820in]{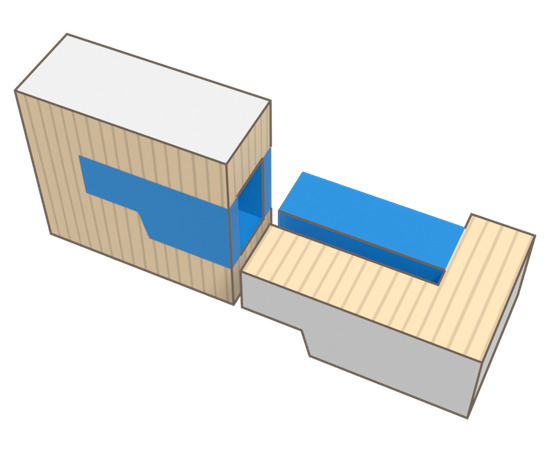}\\[1pt]{\setlength{\fboxsep}{0pt}\fcolorbox{black!35}{white}{\includegraphics[width=0.418in,height=0.348in]{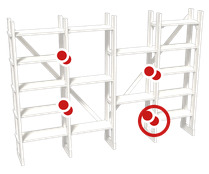}}}\hfill\raisebox{0.174in}{\parbox[c]{0.616in}{\centering\tiny \textcolor{suppDry}{\rule{3.2pt}{3.2pt}}\,\textbf{Blind dado}, dry, $\times$8\\\textcolor{black!60}{inner upright / level short shelf}}}\end{minipage}\hspace*{0.050in}\begin{minipage}[t]{1.104in}\includegraphics[width=1.104in,height=0.820in]{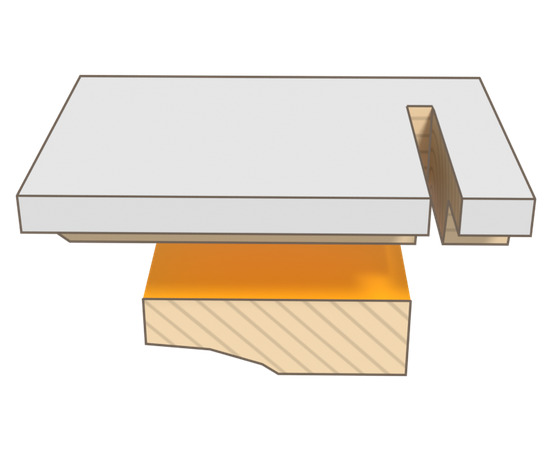}\\[1pt]{\setlength{\fboxsep}{0pt}\fcolorbox{black!35}{white}{\includegraphics[width=0.418in,height=0.348in]{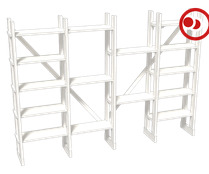}}}\hfill\raisebox{0.174in}{\parbox[c]{0.616in}{\centering\tiny \textcolor{suppGlue}{\rule{3.2pt}{3.2pt}}\,\textbf{Glue block}, glued, $\times$2\\\textcolor{black!60}{corbel l5 end / level short shelf}}}\end{minipage}\hspace*{0.050in}\begin{minipage}[t]{1.104in}\includegraphics[width=1.104in,height=0.820in]{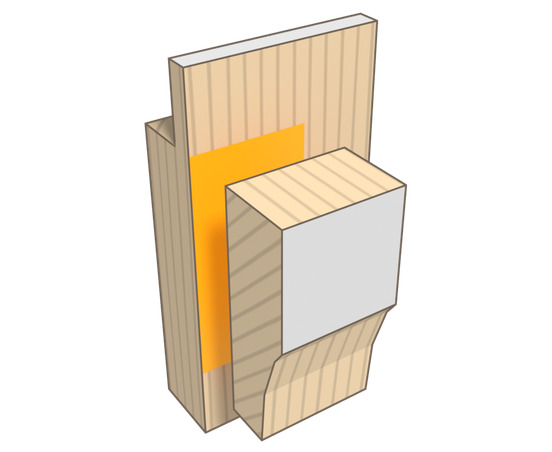}\\[1pt]{\setlength{\fboxsep}{0pt}\fcolorbox{black!35}{white}{\includegraphics[width=0.418in,height=0.348in]{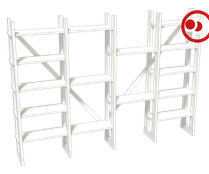}}}\hfill\raisebox{0.174in}{\parbox[c]{0.616in}{\centering\tiny \textcolor{suppGlue}{\rule{3.2pt}{3.2pt}}\,\textbf{Glue block}, glued, $\times$2\\\textcolor{black!60}{corbel l5 end / end upright}}}\end{minipage}\hspace*{0.050in}\begin{minipage}[t]{1.104in}\includegraphics[width=1.104in,height=0.820in]{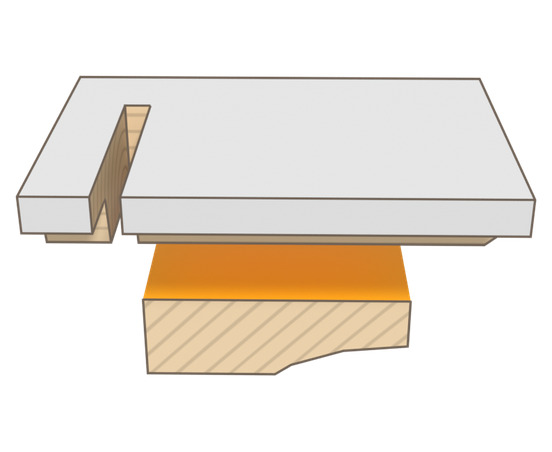}\\[1pt]{\setlength{\fboxsep}{0pt}\fcolorbox{black!35}{white}{\includegraphics[width=0.418in,height=0.348in]{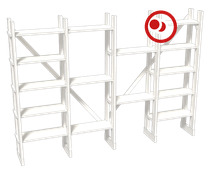}}}\hfill\raisebox{0.174in}{\parbox[c]{0.616in}{\centering\tiny \textcolor{suppGlue}{\rule{3.2pt}{3.2pt}}\,\textbf{Glue block}, glued, $\times$2\\\textcolor{black!60}{corbel l5 inner / level short shelf}}}\end{minipage}\hspace*{0.050in}\begin{minipage}[t]{1.104in}\includegraphics[width=1.104in,height=0.820in]{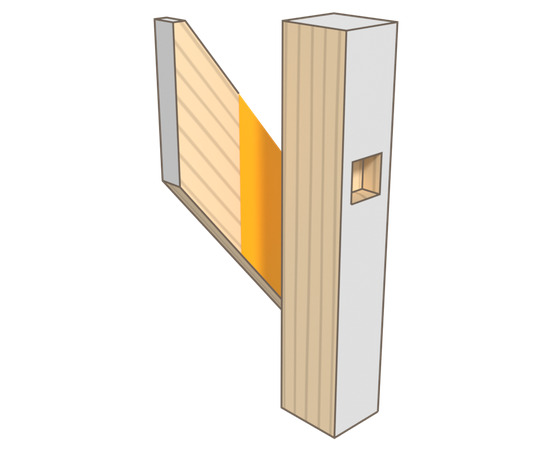}\\[1pt]{\setlength{\fboxsep}{0pt}\fcolorbox{black!35}{white}{\includegraphics[width=0.418in,height=0.348in]{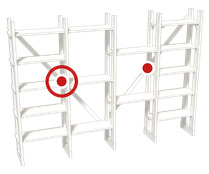}}}\hfill\raisebox{0.174in}{\parbox[c]{0.616in}{\centering\tiny \textcolor{suppGlue}{\rule{3.2pt}{3.2pt}}\,\textbf{Butt joint}, glued, $\times$2\\\textcolor{black!60}{diagonal / inner upright}}}\end{minipage}\hspace*{0.050in}\begin{minipage}[t]{1.104in}\includegraphics[width=1.104in,height=0.820in]{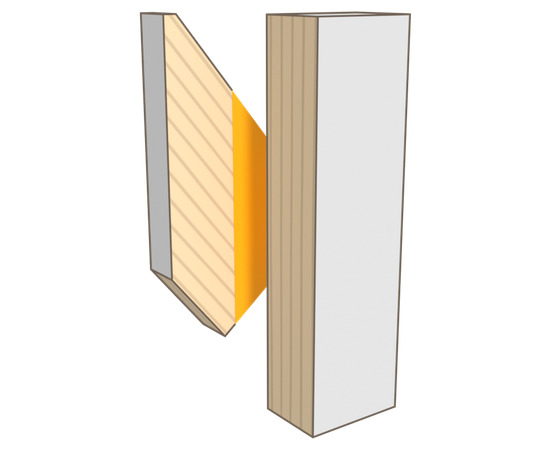}\\[1pt]{\setlength{\fboxsep}{0pt}\fcolorbox{black!35}{white}{\includegraphics[width=0.418in,height=0.348in]{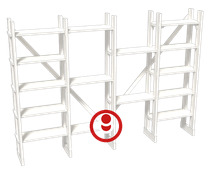}}}\hfill\raisebox{0.174in}{\parbox[c]{0.616in}{\centering\tiny \textcolor{suppGlue}{\rule{3.2pt}{3.2pt}}\,\textbf{Butt joint}, glued, $\times$2\\\textcolor{black!60}{center upright / diagonal}}}\end{minipage}\\[2pt]
  \noindent\makebox[6.875in][l]{\begin{minipage}[t]{1.104in}\includegraphics[width=1.104in,height=0.820in]{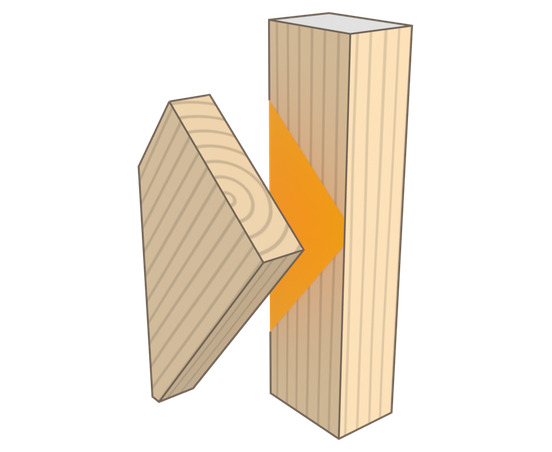}\\[1pt]{\setlength{\fboxsep}{0pt}\fcolorbox{black!35}{white}{\includegraphics[width=0.418in,height=0.348in]{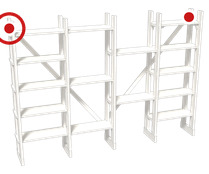}}}\hfill\raisebox{0.174in}{\parbox[c]{0.616in}{\centering\tiny \textcolor{suppGlue}{\rule{3.2pt}{3.2pt}}\,\textbf{Butt joint}, glued, $\times$2\\\textcolor{black!60}{diagonal / end upright}}}\end{minipage}\hspace*{0.050in}\begin{minipage}[t]{1.104in}\includegraphics[width=1.104in,height=0.820in]{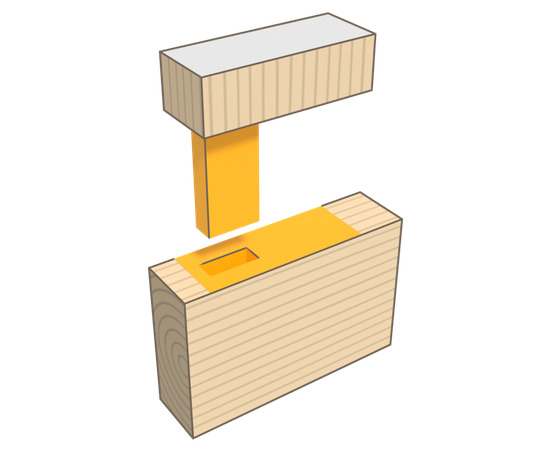}\\[1pt]{\setlength{\fboxsep}{0pt}\fcolorbox{black!35}{white}{\includegraphics[width=0.418in,height=0.348in]{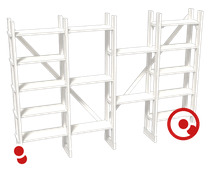}}}\hfill\raisebox{0.174in}{\parbox[c]{0.616in}{\centering\tiny \textcolor{suppGlue}{\rule{3.2pt}{3.2pt}}\,\textbf{Mortise and tenon}, glued, $\times$4\\\textcolor{black!60}{end foot / end upright}}}\end{minipage}\hspace*{0.050in}\begin{minipage}[t]{1.104in}\includegraphics[width=1.104in,height=0.820in]{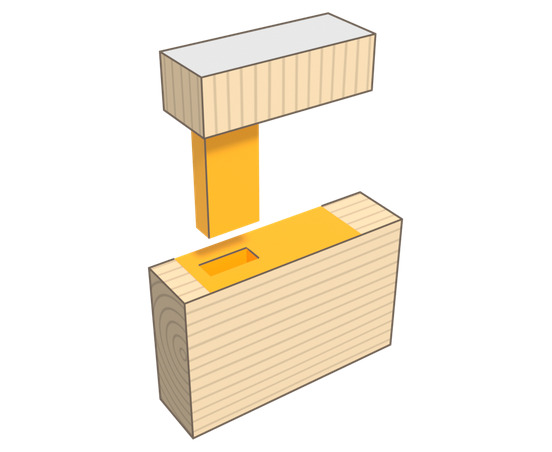}\\[1pt]{\setlength{\fboxsep}{0pt}\fcolorbox{black!35}{white}{\includegraphics[width=0.418in,height=0.348in]{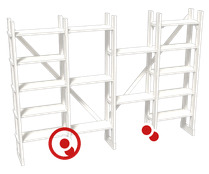}}}\hfill\raisebox{0.174in}{\parbox[c]{0.616in}{\centering\tiny \textcolor{suppGlue}{\rule{3.2pt}{3.2pt}}\,\textbf{Mortise and tenon}, glued, $\times$4\\\textcolor{black!60}{inner foot / inner upright}}}\end{minipage}\hspace*{0.050in}\begin{minipage}[t]{1.104in}\includegraphics[width=1.104in,height=0.820in]{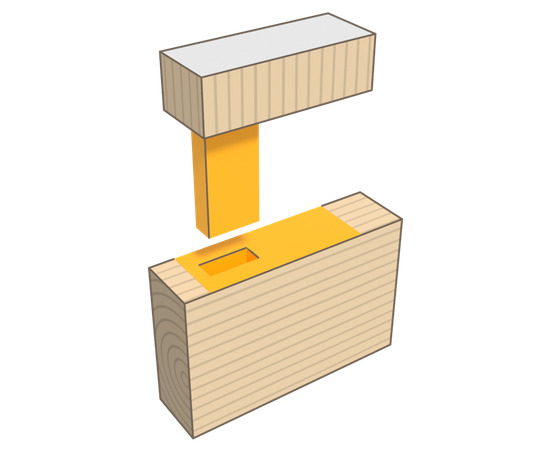}\\[1pt]{\setlength{\fboxsep}{0pt}\fcolorbox{black!35}{white}{\includegraphics[width=0.418in,height=0.348in]{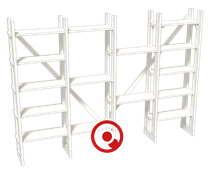}}}\hfill\raisebox{0.174in}{\parbox[c]{0.616in}{\centering\tiny \textcolor{suppGlue}{\rule{3.2pt}{3.2pt}}\,\textbf{Mortise and tenon}, glued, $\times$2\\\textcolor{black!60}{center foot / center upright}}}\end{minipage}}\\[2pt]
  \caption{\textbf{Staggered}: input, our delivered design and its joints. Panels, colours and close-ups as in Fig.~\ref{fig:suppl_case01}.}
  \label{fig:suppl_case05}
\end{figure*}

\begin{figure*}[p]
  \centering
  \noindent\parbox[b]{1.496in}{\centering\scriptsize Input: reference image\\[0.5pt]\includegraphics[width=1.496in,height=1.496in]{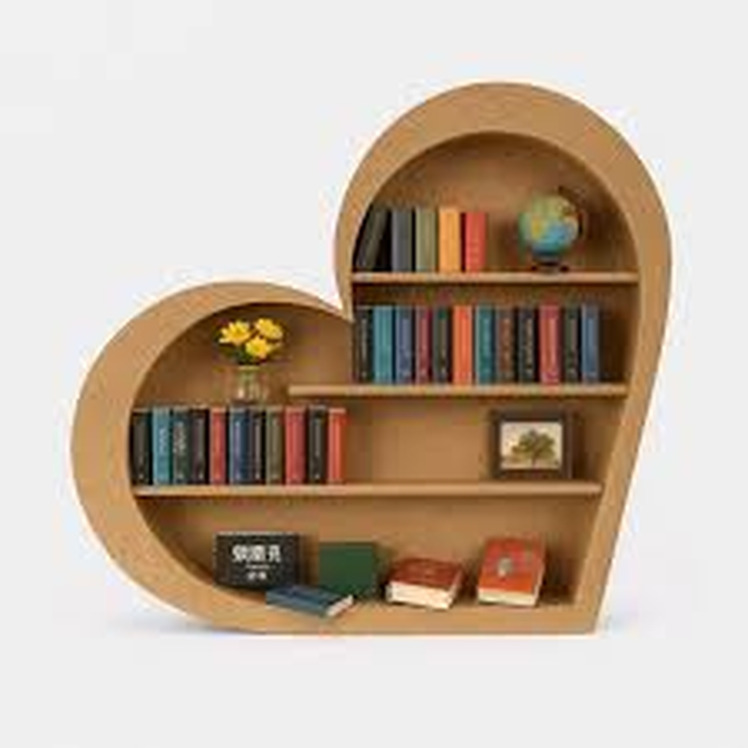}}\hspace*{0.050in}\parbox[b]{1.269in}{\centering\scriptsize Delivered design\\[0.5pt]\includegraphics[width=1.269in,height=1.496in]{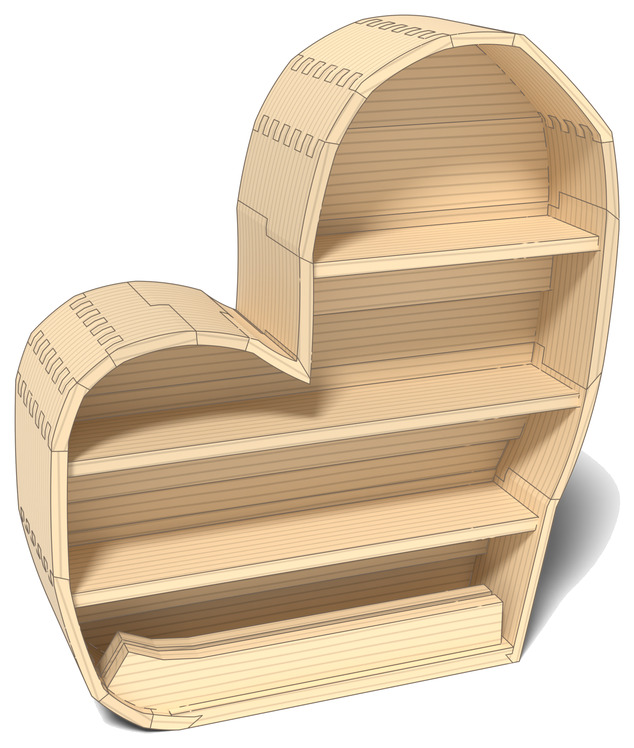}}\hspace*{0.050in}\parbox[b]{1.356in}{\centering\scriptsize Back view\\[0.5pt]\includegraphics[width=1.356in,height=1.496in]{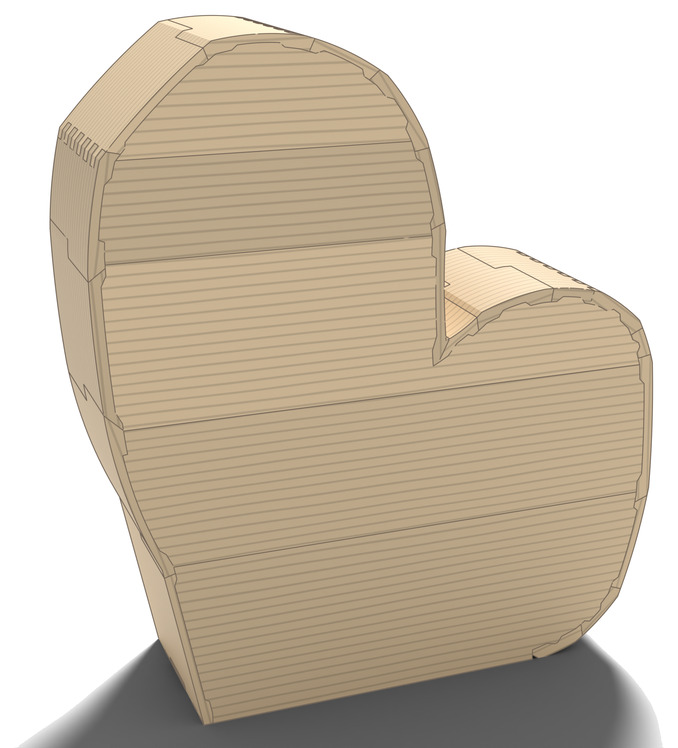}}\hspace*{0.050in}\parbox[b]{1.274in}{\centering\scriptsize Joint map (see-through)\\[0.5pt]\includegraphics[width=1.274in,height=1.496in]{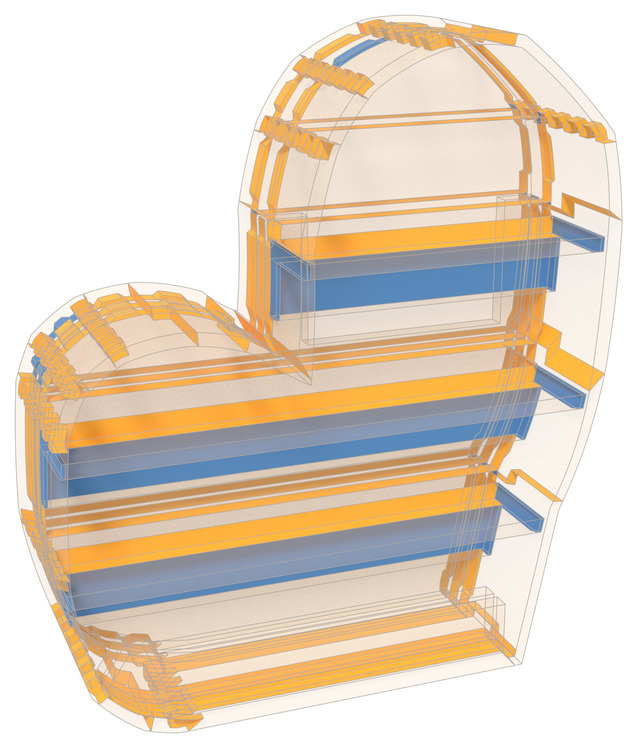}}\hspace*{0.050in}\parbox[b]{1.280in}{\centering\scriptsize Exploded view\\[0.5pt]\includegraphics[width=1.280in,height=1.496in]{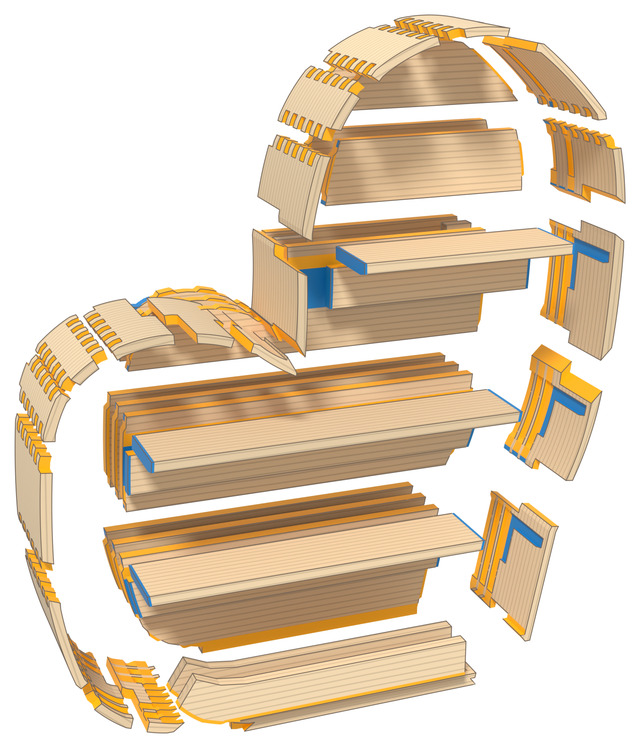}}\\[2pt]
  \parbox{6.875in}{\scriptsize \textbf{Input:} reference image and brief; space 1000\,$\times$\,1100\,$\times$\,300\,mm (W\,$\times$\,H\,$\times$\,D); floor only; no loads given (hidden reference payload $P=40$\,kg).\quad \textbf{Design:} revision 6, 41 parts, 96.9\,dm$^3$ of wood (40.7\,kg); own tests 15/15; benchmark 14/15 \tikz[baseline=0pt]{\fill[suppPass] (0.0pt,0) rectangle +(3.8pt,3.8pt);\fill[suppPass] (4.6pt,0) rectangle +(3.8pt,3.8pt);\fill[suppPass] (9.2pt,0) rectangle +(3.8pt,3.8pt);\fill[suppPass] (13.8pt,0) rectangle +(3.8pt,3.8pt);\fill[suppPass] (18.4pt,0) rectangle +(3.8pt,3.8pt);\fill[suppPass] (25.4pt,0) rectangle +(3.8pt,3.8pt);\fill[suppPass] (30.0pt,0) rectangle +(3.8pt,3.8pt);\fill[suppPass] (34.6pt,0) rectangle +(3.8pt,3.8pt);\fill[suppPass] (39.2pt,0) rectangle +(3.8pt,3.8pt);\fill[suppPass] (43.8pt,0) rectangle +(3.8pt,3.8pt);\fill[suppPass] (50.8pt,0) rectangle +(3.8pt,3.8pt);\fill[suppPass] (55.4pt,0) rectangle +(3.8pt,3.8pt);\fill[suppFail] (60.0pt,0) rectangle +(3.8pt,3.8pt);\fill[suppPass] (64.6pt,0) rectangle +(3.8pt,3.8pt);\fill[suppPass] (69.2pt,0) rectangle +(3.8pt,3.8pt);}}\\[2pt]
  \parbox{6.875in}{\scriptsize \textbf{Joints:} 106 part pairs (90 glued, 16 dry): \textcolor{suppGlue}{\rule{3.2pt}{3.2pt}}\,Blind dado, glued 32; \textcolor{suppDry}{\rule{3.2pt}{3.2pt}}\,Blind dado, dry 14; \textcolor{suppGlue}{\rule{3.2pt}{3.2pt}}\,Finger joint, glued 10; \textcolor{suppGlue}{\rule{3.2pt}{3.2pt}}\,Butt joint, glued 17; \textcolor{suppGlue}{\rule{3.2pt}{3.2pt}}\,Half-lap, glued 10; \textcolor{suppGlue}{\rule{3.2pt}{3.2pt}}\,Rabbet, glued 21; \textcolor{suppDry}{\rule{3.2pt}{3.2pt}}\,Rabbet, dry 2. Close-ups below: 12 groups of 100.}\\[2pt]
  \noindent\begin{minipage}[t]{1.104in}\includegraphics[width=1.104in,height=0.905in]{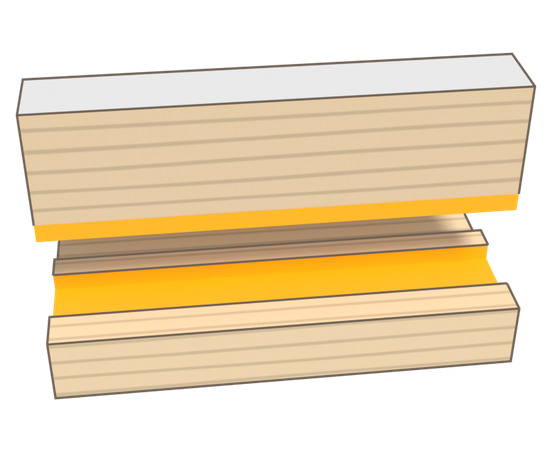}\\[1pt]{\setlength{\fboxsep}{0pt}\fcolorbox{black!35}{white}{\includegraphics[width=0.314in,height=0.360in]{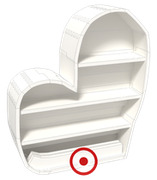}}}\hfill\raisebox{0.180in}{\parbox[c]{0.720in}{\centering\tiny \textcolor{suppGlue}{\rule{3.2pt}{3.2pt}}\,\textbf{Blind dado}, glued, $\times$1\\\textcolor{black!60}{base balance / bottom board}}}\end{minipage}\hspace*{0.050in}\begin{minipage}[t]{1.104in}\includegraphics[width=1.104in,height=0.905in]{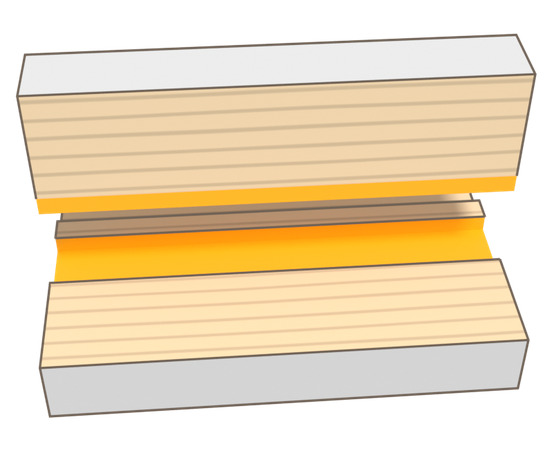}\\[1pt]{\setlength{\fboxsep}{0pt}\fcolorbox{black!35}{white}{\includegraphics[width=0.314in,height=0.360in]{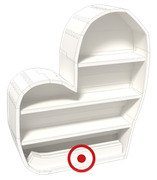}}}\hfill\raisebox{0.180in}{\parbox[c]{0.720in}{\centering\tiny \textcolor{suppGlue}{\rule{3.2pt}{3.2pt}}\,\textbf{Blind dado}, glued, $\times$1\\\textcolor{black!60}{base balance inner / bottom board}}}\end{minipage}\hspace*{0.050in}\begin{minipage}[t]{1.104in}\includegraphics[width=1.104in,height=0.905in]{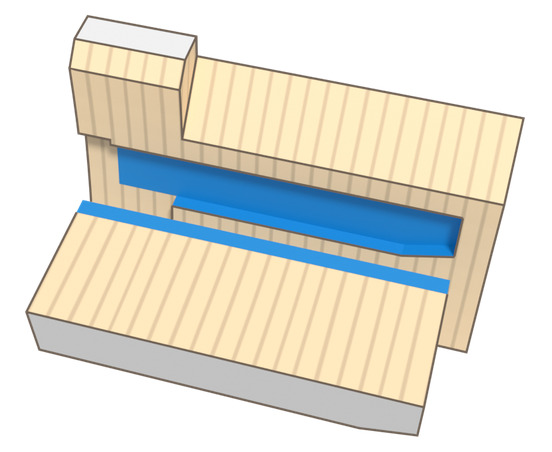}\\[1pt]{\setlength{\fboxsep}{0pt}\fcolorbox{black!35}{white}{\includegraphics[width=0.314in,height=0.360in]{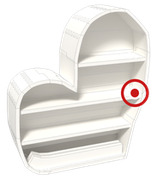}}}\hfill\raisebox{0.180in}{\parbox[c]{0.720in}{\centering\tiny \textcolor{suppDry}{\rule{3.2pt}{3.2pt}}\,\textbf{Blind dado}, dry, $\times$1\\\textcolor{black!60}{middle shelf / side middle}}}\end{minipage}\hspace*{0.050in}\begin{minipage}[t]{1.104in}\includegraphics[width=1.104in,height=0.905in]{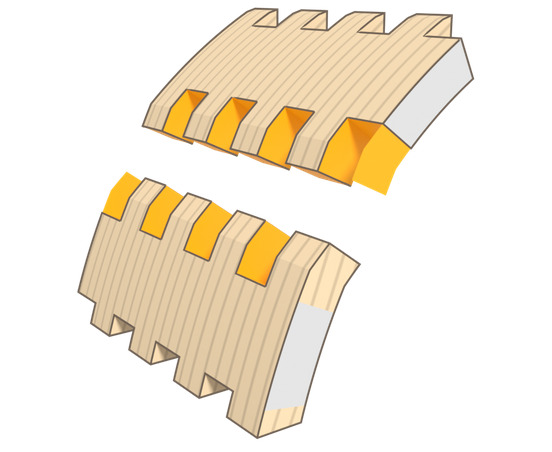}\\[1pt]{\setlength{\fboxsep}{0pt}\fcolorbox{black!35}{white}{\includegraphics[width=0.314in,height=0.360in]{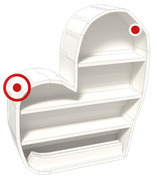}}}\hfill\raisebox{0.180in}{\parbox[c]{0.720in}{\centering\tiny \textcolor{suppGlue}{\rule{3.2pt}{3.2pt}}\,\textbf{Finger joint}, glued, $\times$2\\\textcolor{black!60}{crown outer / outer upper}}}\end{minipage}\hspace*{0.050in}\begin{minipage}[t]{1.104in}\includegraphics[width=1.104in,height=0.905in]{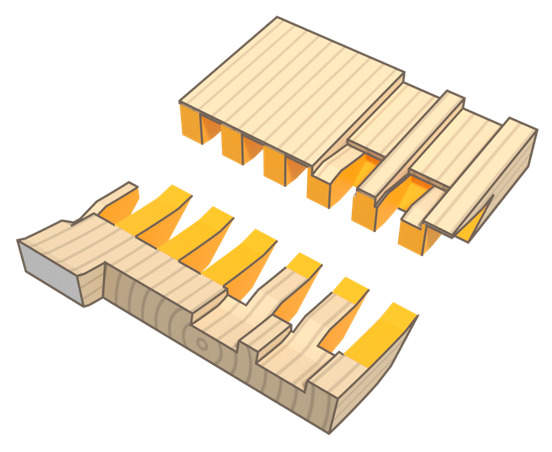}\\[1pt]{\setlength{\fboxsep}{0pt}\fcolorbox{black!35}{white}{\includegraphics[width=0.314in,height=0.360in]{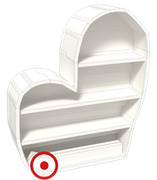}}}\hfill\raisebox{0.180in}{\parbox[c]{0.720in}{\centering\tiny \textcolor{suppGlue}{\rule{3.2pt}{3.2pt}}\,\textbf{Finger joint}, glued, $\times$1\\\textcolor{black!60}{bottom board / heel}}}\end{minipage}\hspace*{0.050in}\begin{minipage}[t]{1.104in}\includegraphics[width=1.104in,height=0.905in]{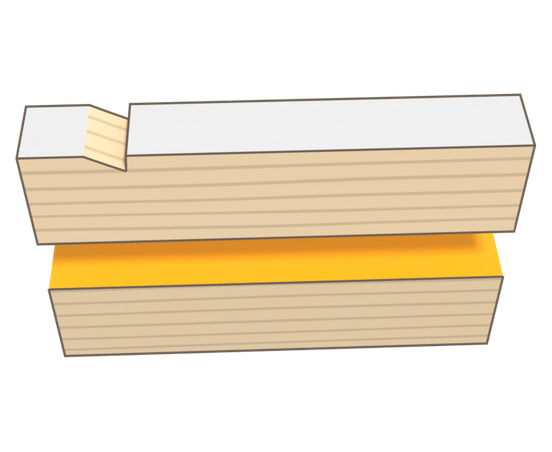}\\[1pt]{\setlength{\fboxsep}{0pt}\fcolorbox{black!35}{white}{\includegraphics[width=0.314in,height=0.360in]{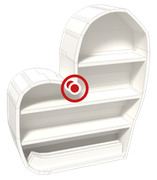}}}\hfill\raisebox{0.180in}{\parbox[c]{0.720in}{\centering\tiny \textcolor{suppGlue}{\rule{3.2pt}{3.2pt}}\,\textbf{Butt joint}, glued, $\times$2\\\textcolor{black!60}{back lower middle / back upper middle}}}\end{minipage}\\[2pt]
  \noindent\begin{minipage}[t]{1.104in}\includegraphics[width=1.104in,height=0.905in]{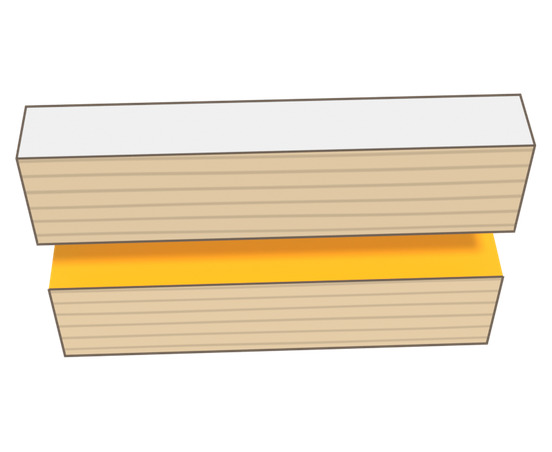}\\[1pt]{\setlength{\fboxsep}{0pt}\fcolorbox{black!35}{white}{\includegraphics[width=0.314in,height=0.360in]{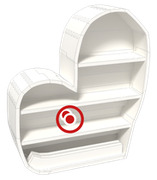}}}\hfill\raisebox{0.180in}{\parbox[c]{0.720in}{\centering\tiny \textcolor{suppGlue}{\rule{3.2pt}{3.2pt}}\,\textbf{Butt joint}, glued, $\times$2\\\textcolor{black!60}{back bottom / back lower middle}}}\end{minipage}\hspace*{0.050in}\begin{minipage}[t]{1.104in}\includegraphics[width=1.104in,height=0.905in]{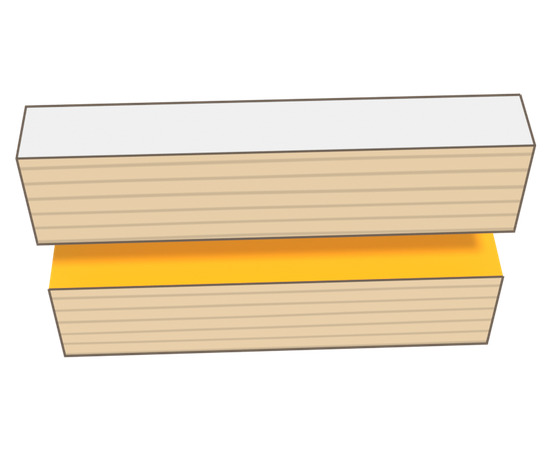}\\[1pt]{\setlength{\fboxsep}{0pt}\fcolorbox{black!35}{white}{\includegraphics[width=0.314in,height=0.360in]{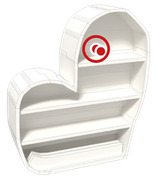}}}\hfill\raisebox{0.180in}{\parbox[c]{0.720in}{\centering\tiny \textcolor{suppGlue}{\rule{3.2pt}{3.2pt}}\,\textbf{Butt joint}, glued, $\times$2\\\textcolor{black!60}{back upper / back upper middle}}}\end{minipage}\hspace*{0.050in}\begin{minipage}[t]{1.104in}\includegraphics[width=1.104in,height=0.905in]{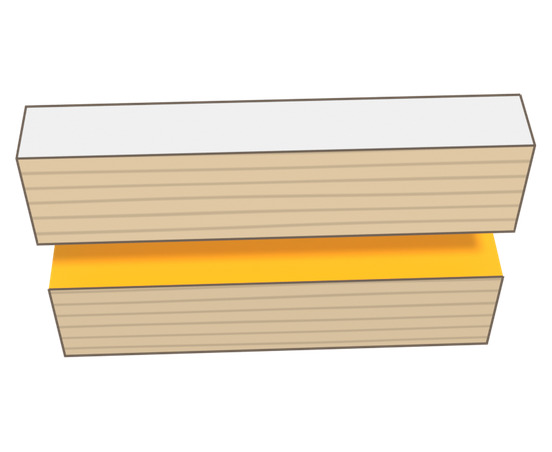}\\[1pt]{\setlength{\fboxsep}{0pt}\fcolorbox{black!35}{white}{\includegraphics[width=0.314in,height=0.360in]{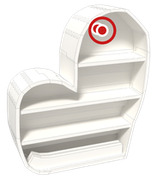}}}\hfill\raisebox{0.180in}{\parbox[c]{0.720in}{\centering\tiny \textcolor{suppGlue}{\rule{3.2pt}{3.2pt}}\,\textbf{Butt joint}, glued, $\times$2\\\textcolor{black!60}{back crown / back upper}}}\end{minipage}\hspace*{0.050in}\begin{minipage}[t]{1.104in}\includegraphics[width=1.104in,height=0.905in]{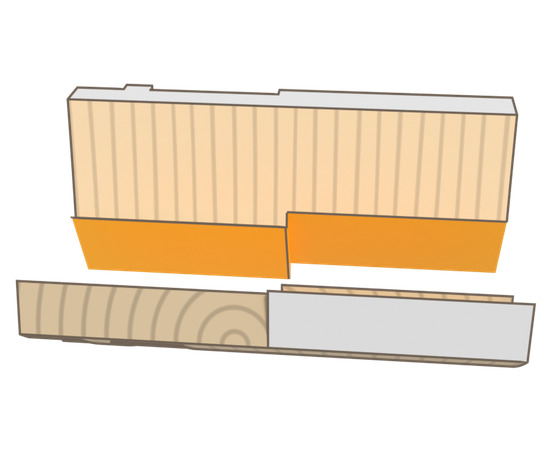}\\[1pt]{\setlength{\fboxsep}{0pt}\fcolorbox{black!35}{white}{\includegraphics[width=0.314in,height=0.360in]{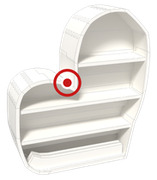}}}\hfill\raisebox{0.180in}{\parbox[c]{0.720in}{\centering\tiny \textcolor{suppGlue}{\rule{3.2pt}{3.2pt}}\,\textbf{Half-lap}, glued, $\times$1\\\textcolor{black!60}{inner lower / notch return}}}\end{minipage}\hspace*{0.050in}\begin{minipage}[t]{1.104in}\includegraphics[width=1.104in,height=0.905in]{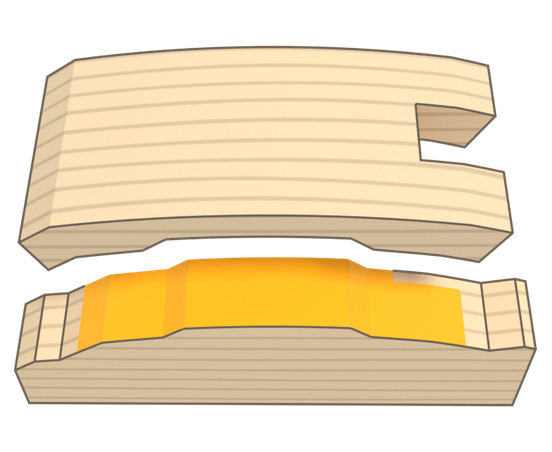}\\[1pt]{\setlength{\fboxsep}{0pt}\fcolorbox{black!35}{white}{\includegraphics[width=0.314in,height=0.360in]{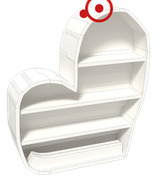}}}\hfill\raisebox{0.180in}{\parbox[c]{0.720in}{\centering\tiny \textcolor{suppGlue}{\rule{3.2pt}{3.2pt}}\,\textbf{Rabbet}, glued, $\times$2\\\textcolor{black!60}{back crown / crown top}}}\end{minipage}\hspace*{0.050in}\begin{minipage}[t]{1.104in}\includegraphics[width=1.104in,height=0.905in]{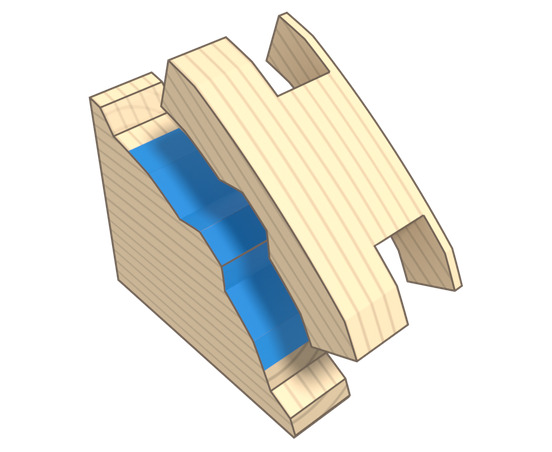}\\[1pt]{\setlength{\fboxsep}{0pt}\fcolorbox{black!35}{white}{\includegraphics[width=0.314in,height=0.360in]{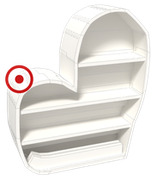}}}\hfill\raisebox{0.180in}{\parbox[c]{0.720in}{\centering\tiny \textcolor{suppDry}{\rule{3.2pt}{3.2pt}}\,\textbf{Rabbet}, dry, $\times$1\\\textcolor{black!60}{back upper middle / crown outer}}}\end{minipage}\\[2pt]
  \caption{\textbf{Heart}: input, our delivered design and its joints. Panels, colours and close-ups as in Fig.~\ref{fig:suppl_case01}.}
  \label{fig:suppl_case06}
\end{figure*}

\begin{figure*}[p]
  \centering
  \noindent\parbox[b]{1.486in}{\centering\scriptsize Input: reference image\\[0.5pt]\includegraphics[width=1.486in,height=1.120in]{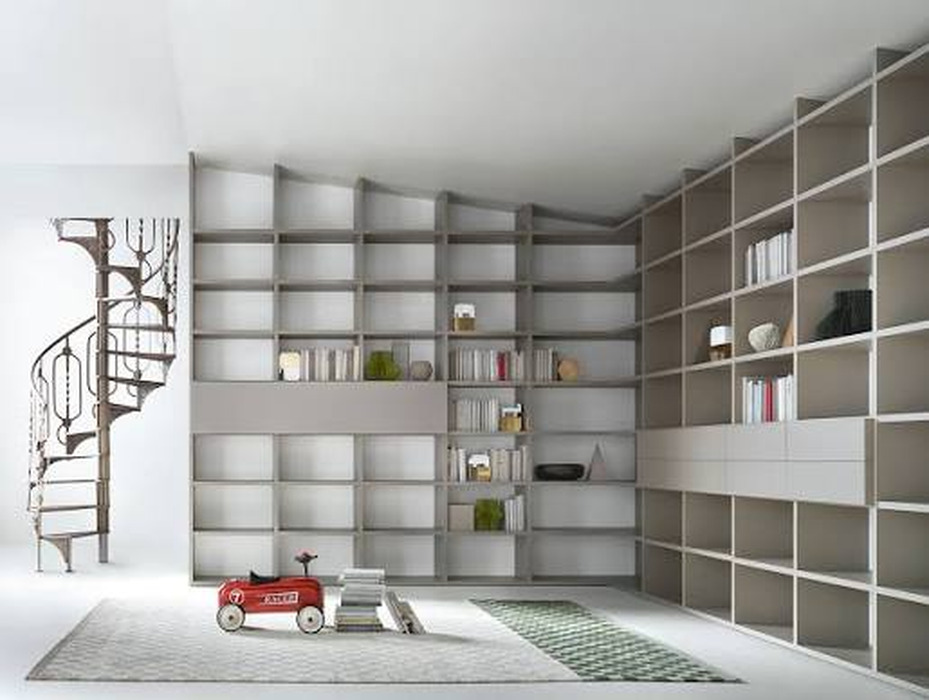}}\hspace*{0.070in}\parbox[b]{1.267in}{\centering\scriptsize Delivered design\\[0.5pt]\includegraphics[width=1.267in,height=1.120in]{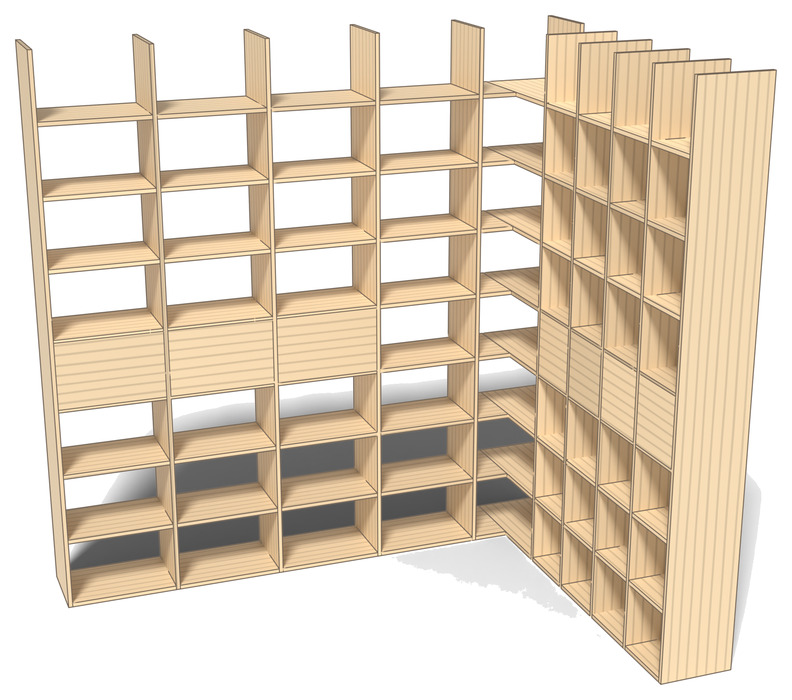}}\hspace*{0.070in}\parbox[b]{1.117in}{\centering\scriptsize Back view\\[0.5pt]\includegraphics[width=1.117in,height=1.120in]{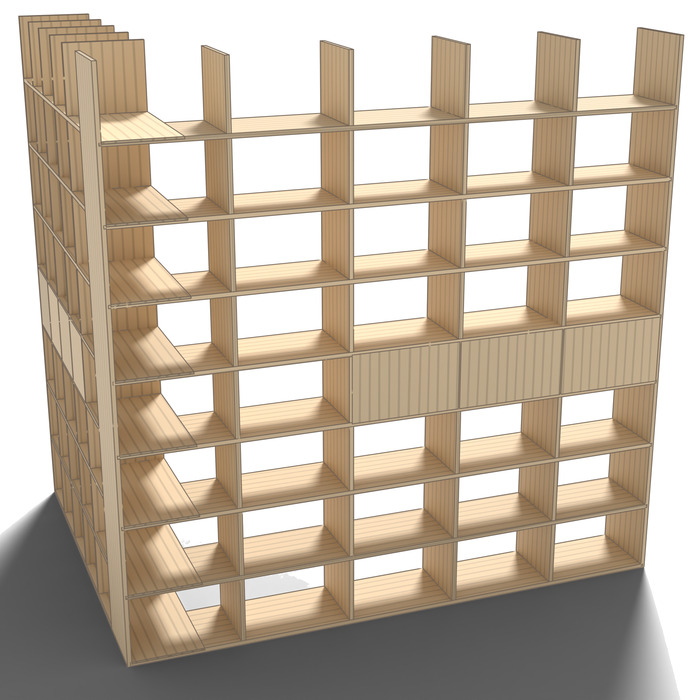}}\hspace*{0.070in}\parbox[b]{1.267in}{\centering\scriptsize Joint map (see-through)\\[0.5pt]\includegraphics[width=1.267in,height=1.120in]{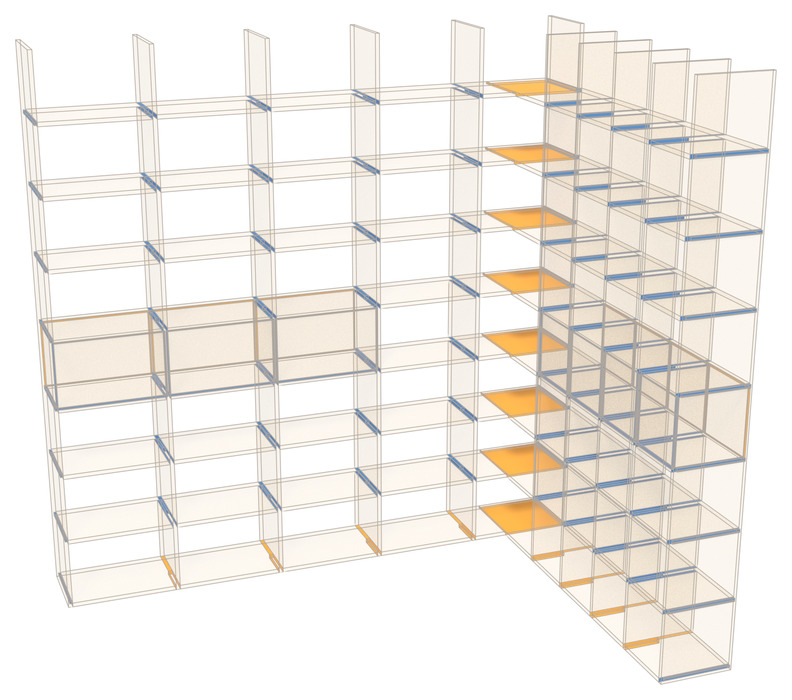}}\hspace*{0.070in}\parbox[b]{1.459in}{\centering\scriptsize Exploded view\\[0.5pt]\includegraphics[width=1.459in,height=1.120in]{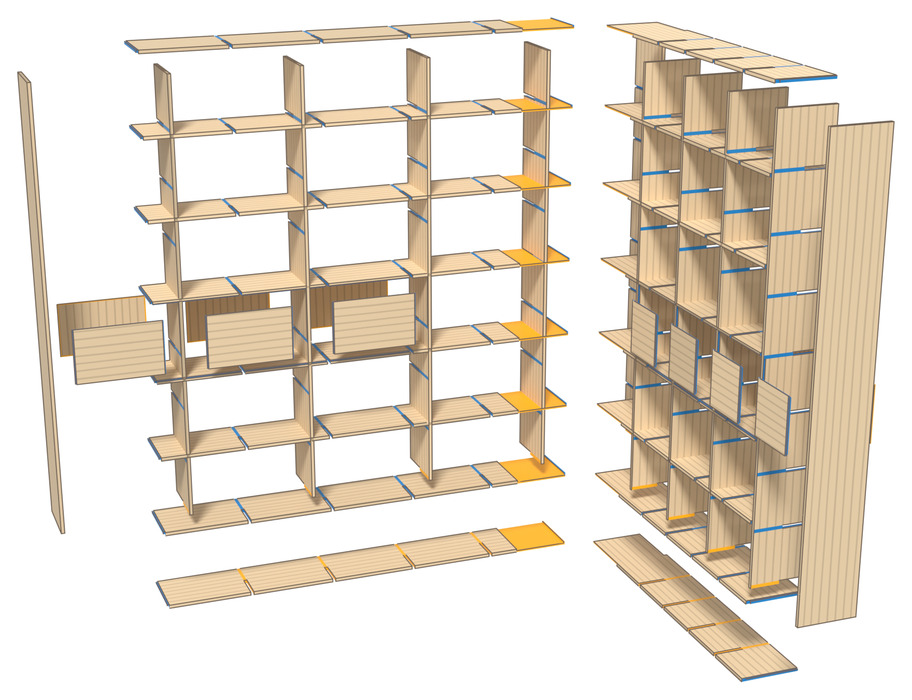}}\\[2pt]
  \parbox{6.875in}{\scriptsize \textbf{Input:} reference image and brief; space L-shaped, runs up to 2400 and 1800\,mm, 320\,mm deep, up to 2400\,mm high; floor and two walls (room corner); no loads given (hidden reference payload $P=500$\,kg).\quad \textbf{Design:} revision 3, 41 parts, 334.3\,dm$^3$ of wood (140.4\,kg); own tests 14/14; benchmark 9/15 \tikz[baseline=0pt]{\fill[suppPass] (0.0pt,0) rectangle +(3.8pt,3.8pt);\fill[suppPass] (4.6pt,0) rectangle +(3.8pt,3.8pt);\fill[suppPass] (9.2pt,0) rectangle +(3.8pt,3.8pt);\fill[suppPass] (13.8pt,0) rectangle +(3.8pt,3.8pt);\fill[suppPass] (18.4pt,0) rectangle +(3.8pt,3.8pt);\fill[suppFail] (25.4pt,0) rectangle +(3.8pt,3.8pt);\fill[suppFail] (30.0pt,0) rectangle +(3.8pt,3.8pt);\fill[suppPass] (34.6pt,0) rectangle +(3.8pt,3.8pt);\fill[suppFail] (39.2pt,0) rectangle +(3.8pt,3.8pt);\fill[suppPass] (43.8pt,0) rectangle +(3.8pt,3.8pt);\fill[suppFail] (50.8pt,0) rectangle +(3.8pt,3.8pt);\fill[suppPass] (55.4pt,0) rectangle +(3.8pt,3.8pt);\fill[suppFail] (60.0pt,0) rectangle +(3.8pt,3.8pt);\fill[suppFail] (64.6pt,0) rectangle +(3.8pt,3.8pt);\fill[suppPass] (69.2pt,0) rectangle +(3.8pt,3.8pt);}}\\[2pt]
  \parbox{6.875in}{\scriptsize \textbf{Joints:} 153 part pairs (46 glued, 107 dry): \textcolor{suppGlue}{\rule{3.2pt}{3.2pt}}\,Cross-halving, glued 8; \textcolor{suppDry}{\rule{3.2pt}{3.2pt}}\,Cross-halving, dry 56; \textcolor{suppGlue}{\rule{3.2pt}{3.2pt}}\,Dado, glued 1; \textcolor{suppDry}{\rule{3.2pt}{3.2pt}}\,Dovetail, dry 23; \textcolor{suppGlue}{\rule{3.2pt}{3.2pt}}\,Butt joint, glued 1; \textcolor{suppGlue}{\rule{3.2pt}{3.2pt}}\,Half-lap, glued 8; \textcolor{suppGlue}{\rule{3.2pt}{3.2pt}}\,Rabbet, glued 28; \textcolor{suppDry}{\rule{3.2pt}{3.2pt}}\,Rabbet, dry 14; \textcolor{suppDry}{\rule{3.2pt}{3.2pt}}\,Tongue and groove, dry 14. Close-ups below: 15 groups of 47.}\\[2pt]
  \noindent\begin{minipage}[t]{1.104in}\includegraphics[width=1.104in,height=0.820in]{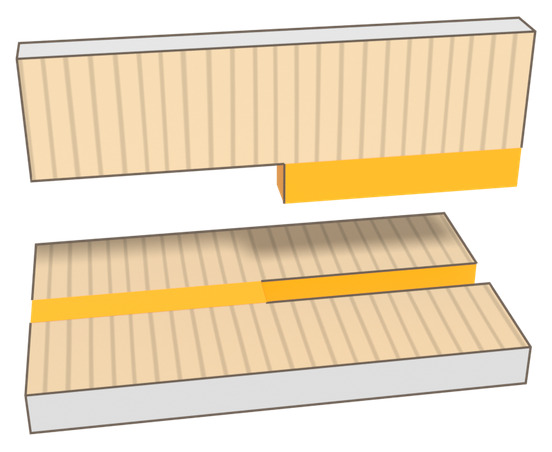}\\[1pt]{\setlength{\fboxsep}{0pt}\fcolorbox{black!35}{white}{\includegraphics[width=0.400in,height=0.360in]{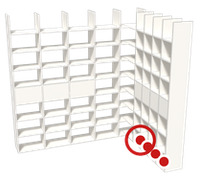}}}\hfill\raisebox{0.180in}{\parbox[c]{0.634in}{\centering\tiny \textcolor{suppGlue}{\rule{3.2pt}{3.2pt}}\,\textbf{Cross-halving}, glued, $\times$4\\\textcolor{black!60}{return bottom shelf / return divider}}}\end{minipage}\hspace*{0.050in}\begin{minipage}[t]{1.104in}\includegraphics[width=1.104in,height=0.820in]{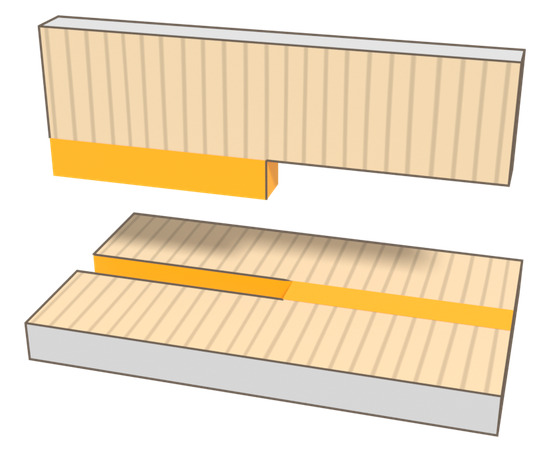}\\[1pt]{\setlength{\fboxsep}{0pt}\fcolorbox{black!35}{white}{\includegraphics[width=0.400in,height=0.360in]{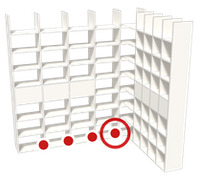}}}\hfill\raisebox{0.180in}{\parbox[c]{0.634in}{\centering\tiny \textcolor{suppGlue}{\rule{3.2pt}{3.2pt}}\,\textbf{Cross-halving}, glued, $\times$4\\\textcolor{black!60}{bottom shelf / divider}}}\end{minipage}\hspace*{0.050in}\begin{minipage}[t]{1.104in}\includegraphics[width=1.104in,height=0.820in]{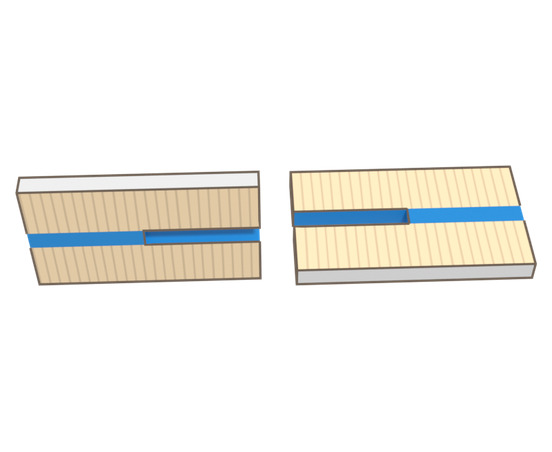}\\[1pt]{\setlength{\fboxsep}{0pt}\fcolorbox{black!35}{white}{\includegraphics[width=0.400in,height=0.360in]{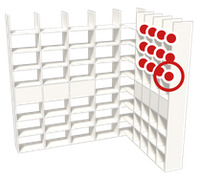}}}\hfill\raisebox{0.180in}{\parbox[c]{0.634in}{\centering\tiny \textcolor{suppDry}{\rule{3.2pt}{3.2pt}}\,\textbf{Cross-halving}, dry, $\times$12\\\textcolor{black!60}{return divider / return upper shelf}}}\end{minipage}\hspace*{0.050in}\begin{minipage}[t]{1.104in}\includegraphics[width=1.104in,height=0.820in]{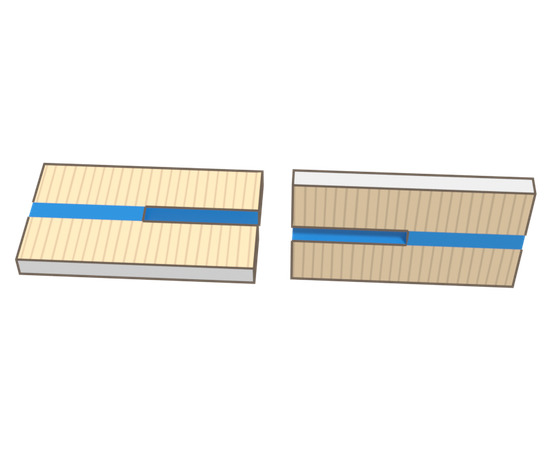}\\[1pt]{\setlength{\fboxsep}{0pt}\fcolorbox{black!35}{white}{\includegraphics[width=0.400in,height=0.360in]{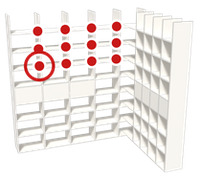}}}\hfill\raisebox{0.180in}{\parbox[c]{0.634in}{\centering\tiny \textcolor{suppDry}{\rule{3.2pt}{3.2pt}}\,\textbf{Cross-halving}, dry, $\times$12\\\textcolor{black!60}{divider / upper shelf}}}\end{minipage}\hspace*{0.050in}\begin{minipage}[t]{1.104in}\includegraphics[width=1.104in,height=0.820in]{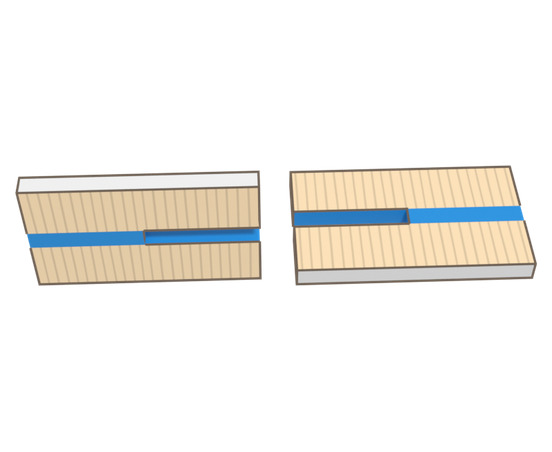}\\[1pt]{\setlength{\fboxsep}{0pt}\fcolorbox{black!35}{white}{\includegraphics[width=0.400in,height=0.360in]{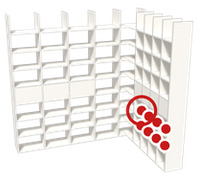}}}\hfill\raisebox{0.180in}{\parbox[c]{0.634in}{\centering\tiny \textcolor{suppDry}{\rule{3.2pt}{3.2pt}}\,\textbf{Cross-halving}, dry, $\times$8\\\textcolor{black!60}{return divider / return lower shelf}}}\end{minipage}\hspace*{0.050in}\begin{minipage}[t]{1.104in}\includegraphics[width=1.104in,height=0.820in]{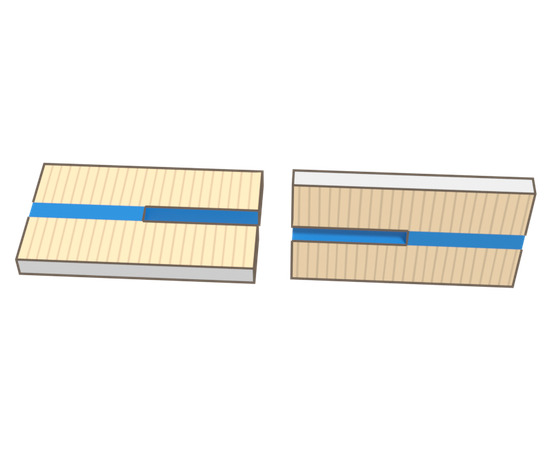}\\[1pt]{\setlength{\fboxsep}{0pt}\fcolorbox{black!35}{white}{\includegraphics[width=0.400in,height=0.360in]{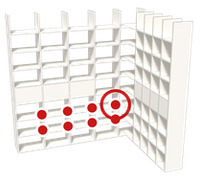}}}\hfill\raisebox{0.180in}{\parbox[c]{0.634in}{\centering\tiny \textcolor{suppDry}{\rule{3.2pt}{3.2pt}}\,\textbf{Cross-halving}, dry, $\times$8\\\textcolor{black!60}{divider / lower shelf}}}\end{minipage}\\[2pt]
  \noindent\begin{minipage}[t]{1.104in}\includegraphics[width=1.104in,height=0.820in]{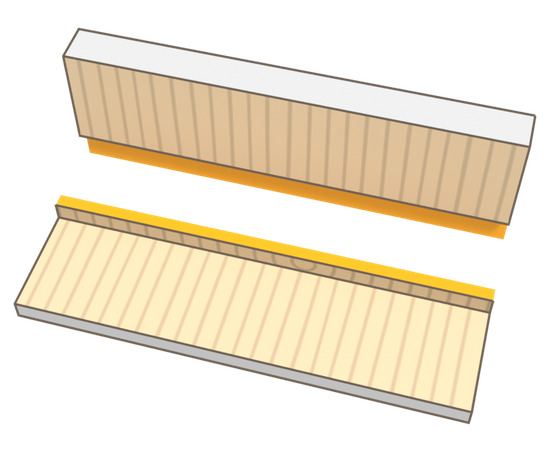}\\[1pt]{\setlength{\fboxsep}{0pt}\fcolorbox{black!35}{white}{\includegraphics[width=0.400in,height=0.360in]{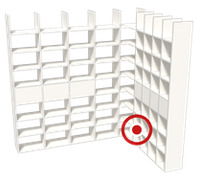}}}\hfill\raisebox{0.180in}{\parbox[c]{0.634in}{\centering\tiny \textcolor{suppGlue}{\rule{3.2pt}{3.2pt}}\,\textbf{Dado}, glued, $\times$1\\\textcolor{black!60}{bottom shelf / corner upright}}}\end{minipage}\hspace*{0.050in}\begin{minipage}[t]{1.104in}\includegraphics[width=1.104in,height=0.820in]{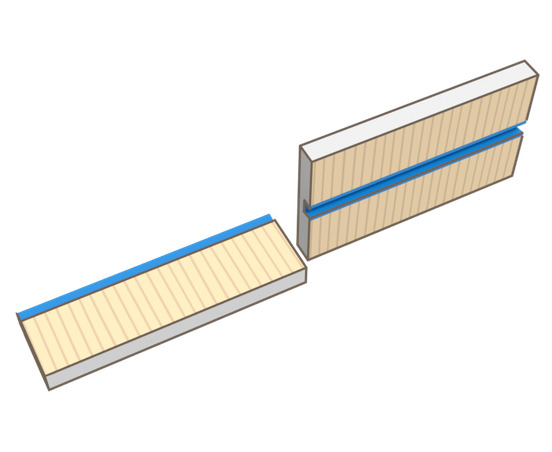}\\[1pt]{\setlength{\fboxsep}{0pt}\fcolorbox{black!35}{white}{\includegraphics[width=0.400in,height=0.360in]{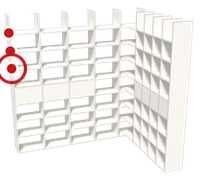}}}\hfill\raisebox{0.180in}{\parbox[c]{0.634in}{\centering\tiny \textcolor{suppDry}{\rule{3.2pt}{3.2pt}}\,\textbf{Dovetail}, dry, $\times$3\\\textcolor{black!60}{outer upright / upper shelf}}}\end{minipage}\hspace*{0.050in}\begin{minipage}[t]{1.104in}\includegraphics[width=1.104in,height=0.820in]{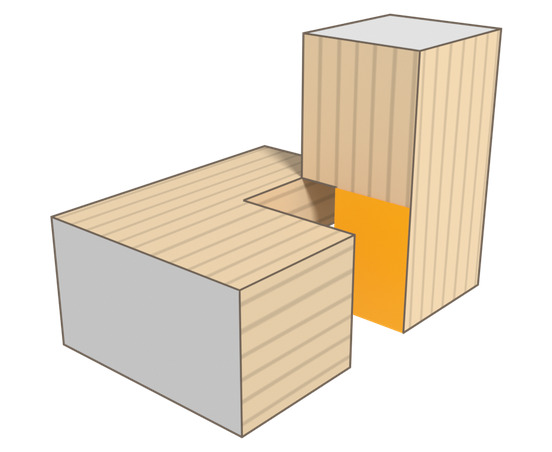}\\[1pt]{\setlength{\fboxsep}{0pt}\fcolorbox{black!35}{white}{\includegraphics[width=0.400in,height=0.360in]{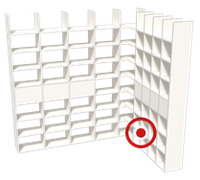}}}\hfill\raisebox{0.180in}{\parbox[c]{0.634in}{\centering\tiny \textcolor{suppGlue}{\rule{3.2pt}{3.2pt}}\,\textbf{Butt joint}, glued, $\times$1\\\textcolor{black!60}{corner upright / return bottom shelf}}}\end{minipage}\hspace*{0.050in}\begin{minipage}[t]{1.104in}\includegraphics[width=1.104in,height=0.820in]{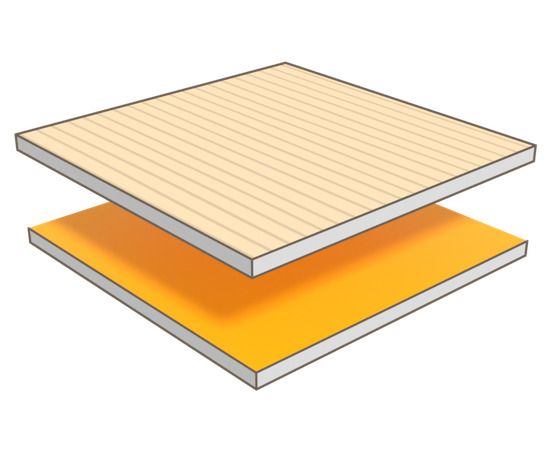}\\[1pt]{\setlength{\fboxsep}{0pt}\fcolorbox{black!35}{white}{\includegraphics[width=0.400in,height=0.360in]{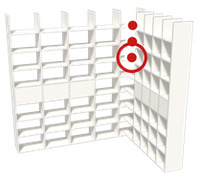}}}\hfill\raisebox{0.180in}{\parbox[c]{0.634in}{\centering\tiny \textcolor{suppGlue}{\rule{3.2pt}{3.2pt}}\,\textbf{Half-lap}, glued, $\times$3\\\textcolor{black!60}{return upper shelf / upper shelf}}}\end{minipage}\hspace*{0.050in}\begin{minipage}[t]{1.104in}\includegraphics[width=1.104in,height=0.820in]{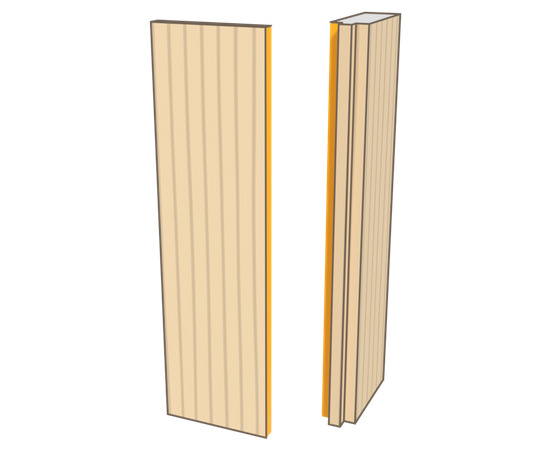}\\[1pt]{\setlength{\fboxsep}{0pt}\fcolorbox{black!35}{white}{\includegraphics[width=0.400in,height=0.360in]{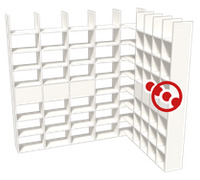}}}\hfill\raisebox{0.180in}{\parbox[c]{0.634in}{\centering\tiny \textcolor{suppGlue}{\rule{3.2pt}{3.2pt}}\,\textbf{Rabbet}, glued, $\times$7\\\textcolor{black!60}{return band back / return divider}}}\end{minipage}\hspace*{0.050in}\begin{minipage}[t]{1.104in}\includegraphics[width=1.104in,height=0.820in]{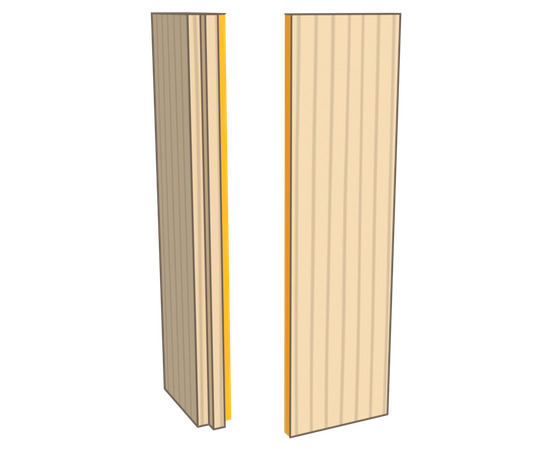}\\[1pt]{\setlength{\fboxsep}{0pt}\fcolorbox{black!35}{white}{\includegraphics[width=0.400in,height=0.360in]{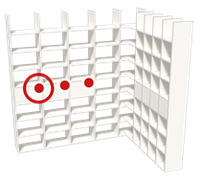}}}\hfill\raisebox{0.180in}{\parbox[c]{0.634in}{\centering\tiny \textcolor{suppGlue}{\rule{3.2pt}{3.2pt}}\,\textbf{Rabbet}, glued, $\times$5\\\textcolor{black!60}{band back / divider}}}\end{minipage}\\[2pt]
  \noindent\makebox[6.875in][l]{\begin{minipage}[t]{1.104in}\includegraphics[width=1.104in,height=0.820in]{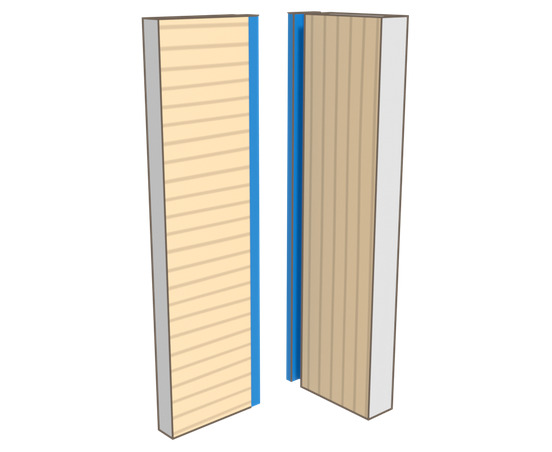}\\[1pt]{\setlength{\fboxsep}{0pt}\fcolorbox{black!35}{white}{\includegraphics[width=0.400in,height=0.360in]{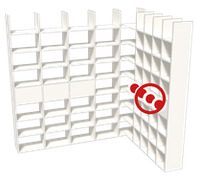}}}\hfill\raisebox{0.180in}{\parbox[c]{0.634in}{\centering\tiny \textcolor{suppDry}{\rule{3.2pt}{3.2pt}}\,\textbf{Rabbet}, dry, $\times$7\\\textcolor{black!60}{return band / return divider}}}\end{minipage}\hspace*{0.050in}\begin{minipage}[t]{1.104in}\includegraphics[width=1.104in,height=0.820in]{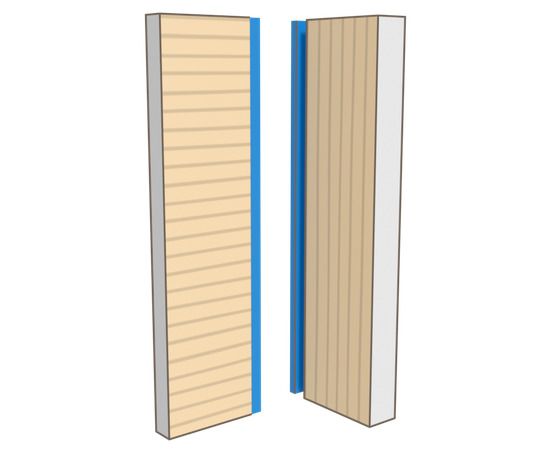}\\[1pt]{\setlength{\fboxsep}{0pt}\fcolorbox{black!35}{white}{\includegraphics[width=0.400in,height=0.360in]{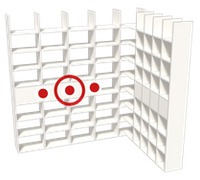}}}\hfill\raisebox{0.180in}{\parbox[c]{0.634in}{\centering\tiny \textcolor{suppDry}{\rule{3.2pt}{3.2pt}}\,\textbf{Rabbet}, dry, $\times$5\\\textcolor{black!60}{band / divider}}}\end{minipage}\hspace*{0.050in}\begin{minipage}[t]{1.104in}\includegraphics[width=1.104in,height=0.820in]{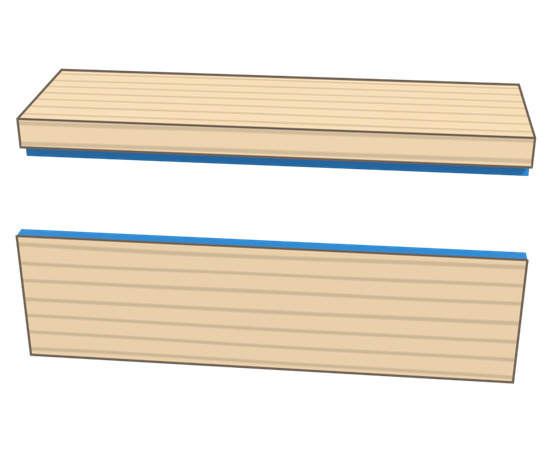}\\[1pt]{\setlength{\fboxsep}{0pt}\fcolorbox{black!35}{white}{\includegraphics[width=0.400in,height=0.360in]{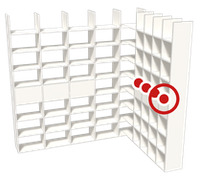}}}\hfill\raisebox{0.180in}{\parbox[c]{0.634in}{\centering\tiny \textcolor{suppDry}{\rule{3.2pt}{3.2pt}}\,\textbf{Tongue and groove}, dry, $\times$4\\\textcolor{black!60}{return band / return band top}}}\end{minipage}}\\[2pt]
  \caption{\textbf{Corner}: input, our delivered design and its joints. Panels, colours and close-ups as in Fig.~\ref{fig:suppl_case01}.}
  \label{fig:suppl_case08}
\end{figure*}

\begin{figure*}[p]
  \centering
  \noindent\parbox[b]{1.332in}{\centering\scriptsize Input: reference image\\[0.5pt]\includegraphics[width=1.332in,height=1.251in]{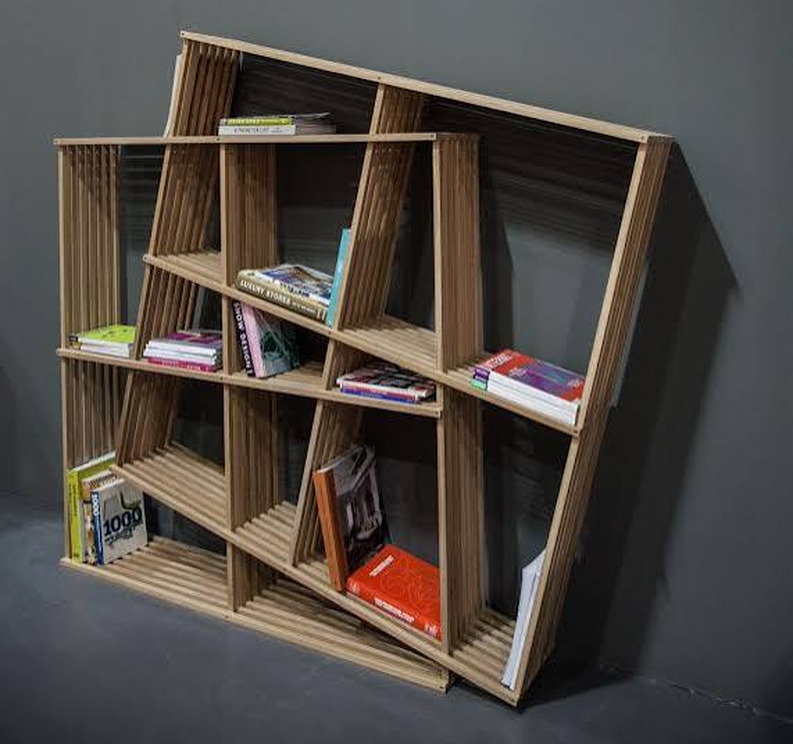}}\hspace*{0.317in}\parbox[b]{1.059in}{\centering\scriptsize Delivered design\\[0.5pt]\includegraphics[width=1.059in,height=1.251in]{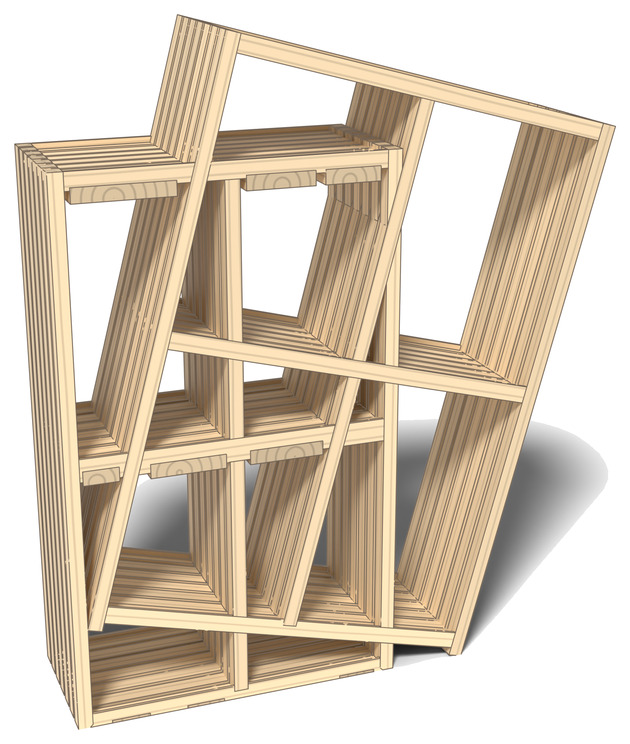}}\hspace*{0.317in}\parbox[b]{1.083in}{\centering\scriptsize Back view\\[0.5pt]\includegraphics[width=1.083in,height=1.251in]{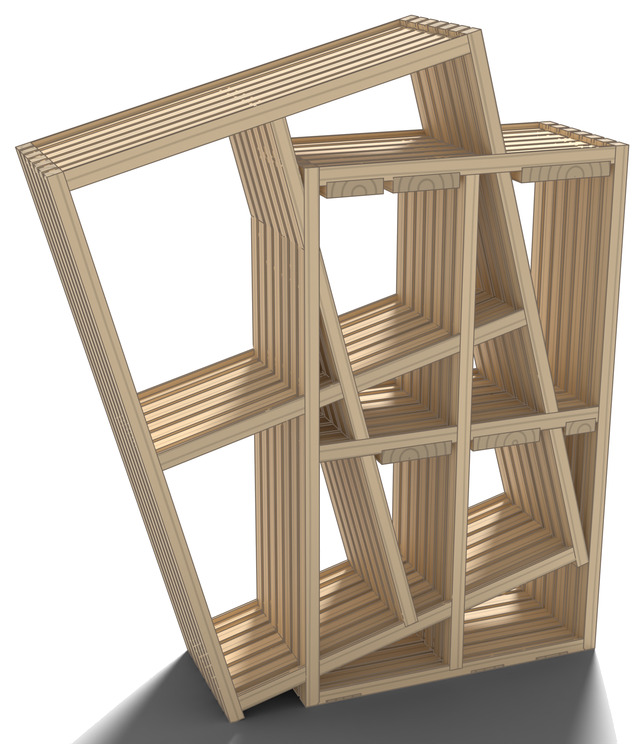}}\hspace*{0.317in}\parbox[b]{1.058in}{\centering\scriptsize Joint map (see-through)\\[0.5pt]\includegraphics[width=1.058in,height=1.251in]{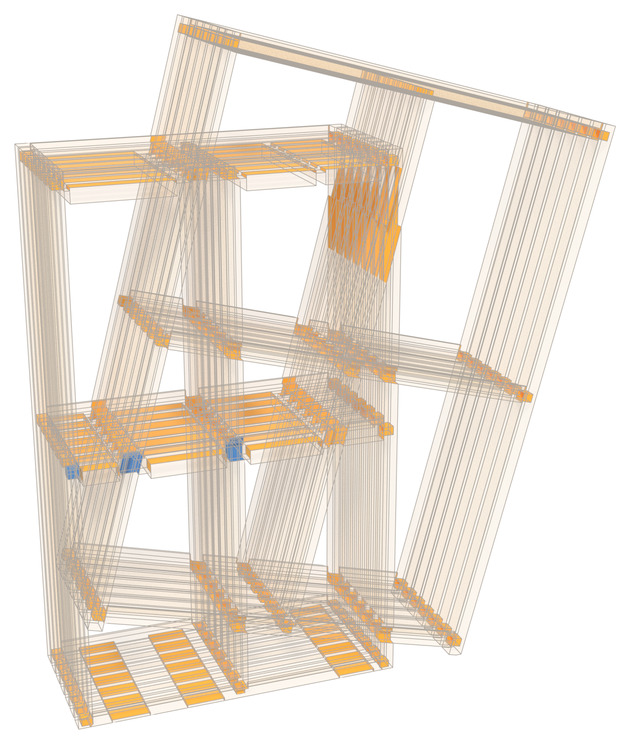}}\hspace*{0.317in}\parbox[b]{1.075in}{\centering\scriptsize Exploded view\\[0.5pt]\includegraphics[width=1.075in,height=1.251in]{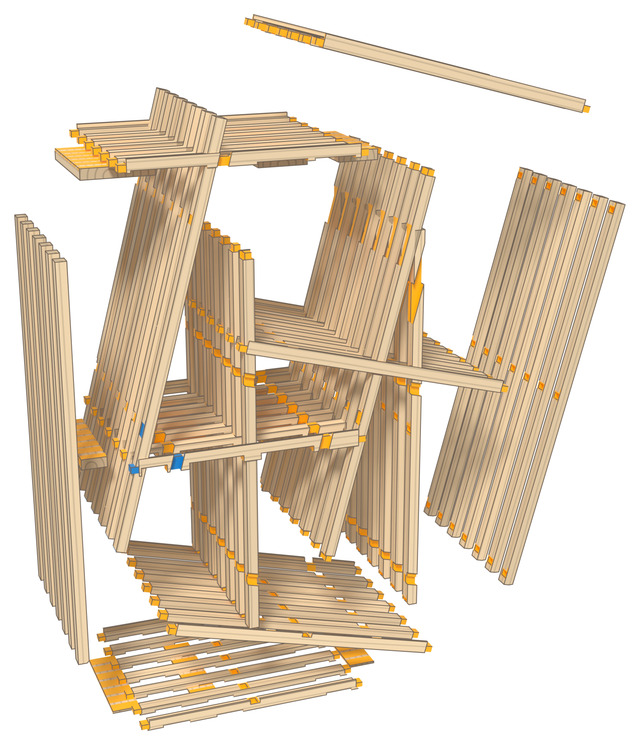}}\\[2pt]
  \parbox{6.875in}{\scriptsize \textbf{Input:} reference image and brief; space 1200\,$\times$\,1400\,$\times$\,320\,mm (W\,$\times$\,H\,$\times$\,D); floor only; no loads given (hidden reference payload $P=55$\,kg).\quad \textbf{Design:} revision 5, 93 parts, 81.1\,dm$^3$ of wood (34.1\,kg); own tests 12/12; benchmark 13/15 \tikz[baseline=0pt]{\fill[suppPass] (0.0pt,0) rectangle +(3.8pt,3.8pt);\fill[suppPass] (4.6pt,0) rectangle +(3.8pt,3.8pt);\fill[suppPass] (9.2pt,0) rectangle +(3.8pt,3.8pt);\fill[suppPass] (13.8pt,0) rectangle +(3.8pt,3.8pt);\fill[suppPass] (18.4pt,0) rectangle +(3.8pt,3.8pt);\fill[suppPass] (25.4pt,0) rectangle +(3.8pt,3.8pt);\fill[suppPass] (30.0pt,0) rectangle +(3.8pt,3.8pt);\fill[suppPass] (34.6pt,0) rectangle +(3.8pt,3.8pt);\fill[suppPass] (39.2pt,0) rectangle +(3.8pt,3.8pt);\fill[suppPass] (43.8pt,0) rectangle +(3.8pt,3.8pt);\fill[suppPass] (50.8pt,0) rectangle +(3.8pt,3.8pt);\fill[suppPass] (55.4pt,0) rectangle +(3.8pt,3.8pt);\fill[suppPass] (60.0pt,0) rectangle +(3.8pt,3.8pt);\fill[suppFail] (64.6pt,0) rectangle +(3.8pt,3.8pt);\fill[suppFail] (69.2pt,0) rectangle +(3.8pt,3.8pt);}}\\[2pt]
  \parbox{6.875in}{\scriptsize \textbf{Joints:} 245 part pairs (242 glued, 3 dry): \textcolor{suppGlue}{\rule{3.2pt}{3.2pt}}\,Dado, glued 63; \textcolor{suppGlue}{\rule{3.2pt}{3.2pt}}\,Half-lap, glued 68; \textcolor{suppDry}{\rule{3.2pt}{3.2pt}}\,Half-lap, dry 2; \textcolor{suppGlue}{\rule{3.2pt}{3.2pt}}\,Mortise and tenon, glued 111; \textcolor{suppDry}{\rule{3.2pt}{3.2pt}}\,Mortise and tenon, dry 1. Close-ups below: 23 groups of 29.}\\[2pt]
  \noindent\begin{minipage}[t]{1.104in}\includegraphics[width=1.104in,height=0.755in]{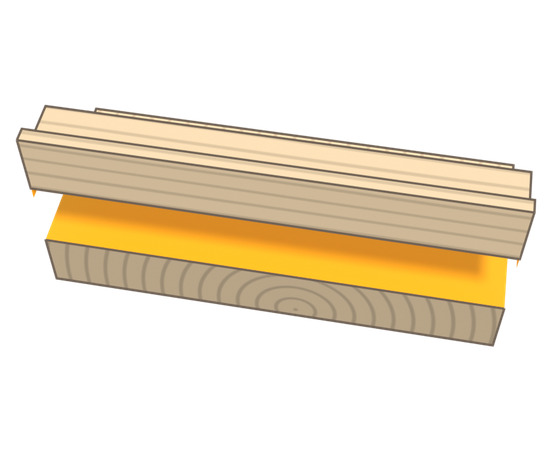}\\[1pt]{\setlength{\fboxsep}{0pt}\fcolorbox{black!35}{white}{\includegraphics[width=0.310in,height=0.360in]{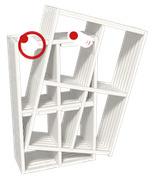}}}\hfill\raisebox{0.180in}{\parbox[c]{0.724in}{\centering\tiny \textcolor{suppGlue}{\rule{3.2pt}{3.2pt}}\,\textbf{Dado}, glued, $\times$14\\\textcolor{black!60}{upright depth tie top / upright top}}}\end{minipage}\hspace*{0.050in}\begin{minipage}[t]{1.104in}\includegraphics[width=1.104in,height=0.755in]{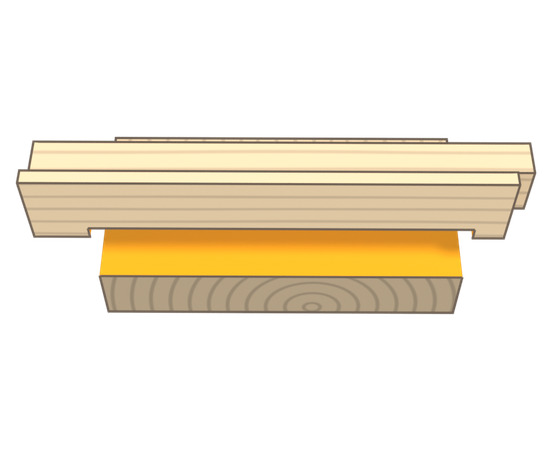}\\[1pt]{\setlength{\fboxsep}{0pt}\fcolorbox{black!35}{white}{\includegraphics[width=0.310in,height=0.360in]{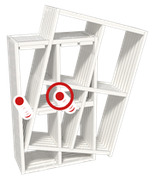}}}\hfill\raisebox{0.180in}{\parbox[c]{0.724in}{\centering\tiny \textcolor{suppGlue}{\rule{3.2pt}{3.2pt}}\,\textbf{Dado}, glued, $\times$14\\\textcolor{black!60}{upright depth tie middle / upright middle}}}\end{minipage}\hspace*{0.050in}\begin{minipage}[t]{1.104in}\includegraphics[width=1.104in,height=0.755in]{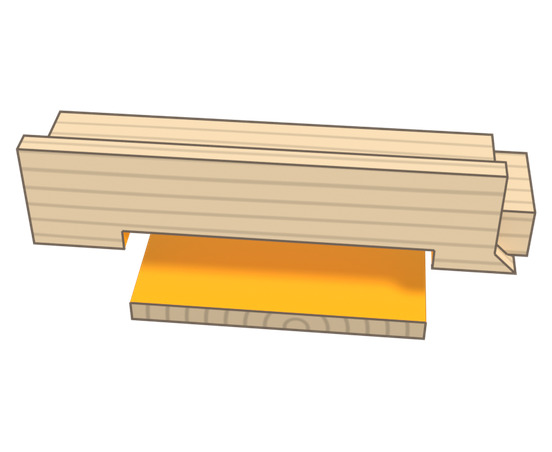}\\[1pt]{\setlength{\fboxsep}{0pt}\fcolorbox{black!35}{white}{\includegraphics[width=0.310in,height=0.360in]{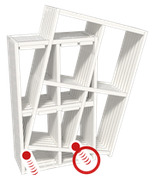}}}\hfill\raisebox{0.180in}{\parbox[c]{0.724in}{\centering\tiny \textcolor{suppGlue}{\rule{3.2pt}{3.2pt}}\,\textbf{Dado}, glued, $\times$14\\\textcolor{black!60}{upright bottom / upright depth tie base}}}\end{minipage}\hspace*{0.050in}\begin{minipage}[t]{1.104in}\includegraphics[width=1.104in,height=0.755in]{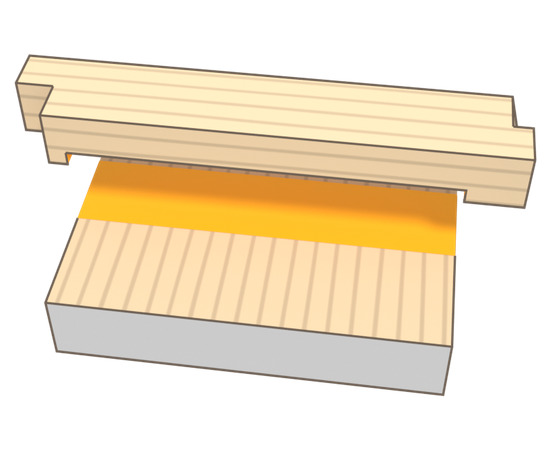}\\[1pt]{\setlength{\fboxsep}{0pt}\fcolorbox{black!35}{white}{\includegraphics[width=0.310in,height=0.360in]{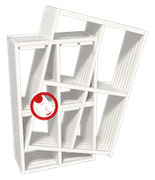}}}\hfill\raisebox{0.180in}{\parbox[c]{0.724in}{\centering\tiny \textcolor{suppGlue}{\rule{3.2pt}{3.2pt}}\,\textbf{Dado}, glued, $\times$7\\\textcolor{black!60}{upright depth tie middle divider / upright middle}}}\end{minipage}\hspace*{0.050in}\begin{minipage}[t]{1.104in}\includegraphics[width=1.104in,height=0.755in]{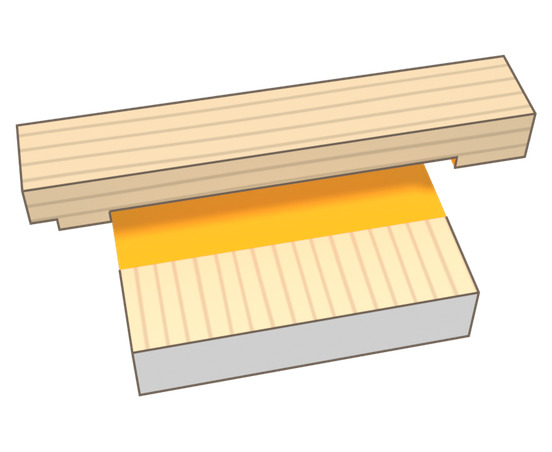}\\[1pt]{\setlength{\fboxsep}{0pt}\fcolorbox{black!35}{white}{\includegraphics[width=0.310in,height=0.360in]{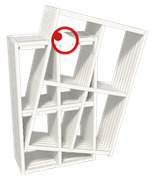}}}\hfill\raisebox{0.180in}{\parbox[c]{0.724in}{\centering\tiny \textcolor{suppGlue}{\rule{3.2pt}{3.2pt}}\,\textbf{Dado}, glued, $\times$7\\\textcolor{black!60}{upright depth tie top divider / upright top}}}\end{minipage}\hspace*{0.050in}\begin{minipage}[t]{1.104in}\includegraphics[width=1.104in,height=0.755in]{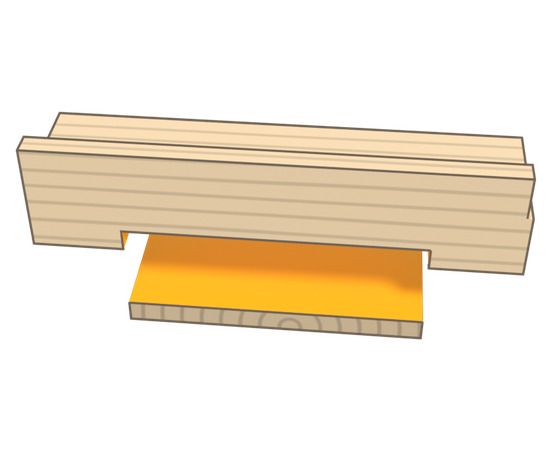}\\[1pt]{\setlength{\fboxsep}{0pt}\fcolorbox{black!35}{white}{\includegraphics[width=0.310in,height=0.360in]{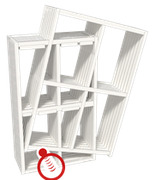}}}\hfill\raisebox{0.180in}{\parbox[c]{0.724in}{\centering\tiny \textcolor{suppGlue}{\rule{3.2pt}{3.2pt}}\,\textbf{Dado}, glued, $\times$7\\\textcolor{black!60}{upright bottom / upright depth tie base divider}}}\end{minipage}\\[2pt]
  \noindent\begin{minipage}[t]{1.104in}\includegraphics[width=1.104in,height=0.755in]{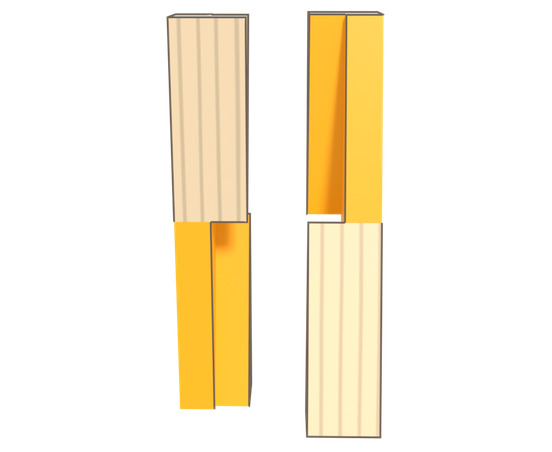}\\[1pt]{\setlength{\fboxsep}{0pt}\fcolorbox{black!35}{white}{\includegraphics[width=0.310in,height=0.360in]{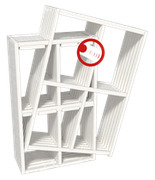}}}\hfill\raisebox{0.180in}{\parbox[c]{0.724in}{\centering\tiny \textcolor{suppGlue}{\rule{3.2pt}{3.2pt}}\,\textbf{Half-lap}, glued, $\times$7\\\textcolor{black!60}{tilted divider / upright}}}\end{minipage}\hspace*{0.050in}\begin{minipage}[t]{1.104in}\includegraphics[width=1.104in,height=0.755in]{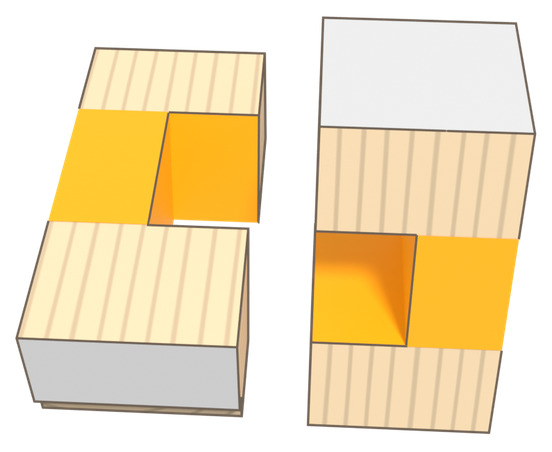}\\[1pt]{\setlength{\fboxsep}{0pt}\fcolorbox{black!35}{white}{\includegraphics[width=0.310in,height=0.360in]{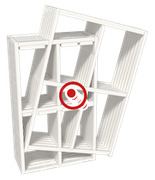}}}\hfill\raisebox{0.180in}{\parbox[c]{0.724in}{\centering\tiny \textcolor{suppGlue}{\rule{3.2pt}{3.2pt}}\,\textbf{Half-lap}, glued, $\times$7\\\textcolor{black!60}{tilted divider / upright middle}}}\end{minipage}\hspace*{0.050in}\begin{minipage}[t]{1.104in}\includegraphics[width=1.104in,height=0.755in]{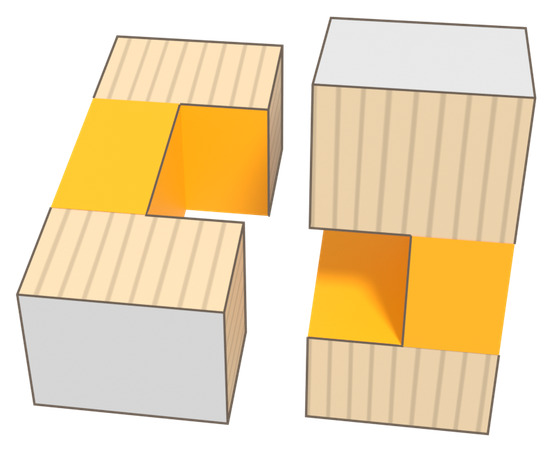}\\[1pt]{\setlength{\fboxsep}{0pt}\fcolorbox{black!35}{white}{\includegraphics[width=0.310in,height=0.360in]{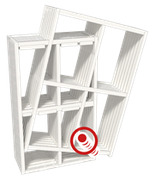}}}\hfill\raisebox{0.180in}{\parbox[c]{0.724in}{\centering\tiny \textcolor{suppGlue}{\rule{3.2pt}{3.2pt}}\,\textbf{Half-lap}, glued, $\times$7\\\textcolor{black!60}{tilted bottom / upright}}}\end{minipage}\hspace*{0.050in}\begin{minipage}[t]{1.104in}\includegraphics[width=1.104in,height=0.755in]{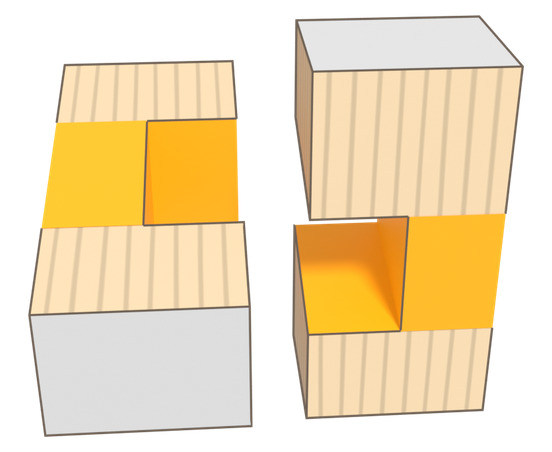}\\[1pt]{\setlength{\fboxsep}{0pt}\fcolorbox{black!35}{white}{\includegraphics[width=0.310in,height=0.360in]{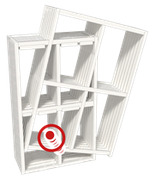}}}\hfill\raisebox{0.180in}{\parbox[c]{0.724in}{\centering\tiny \textcolor{suppGlue}{\rule{3.2pt}{3.2pt}}\,\textbf{Half-lap}, glued, $\times$7\\\textcolor{black!60}{tilted bottom / upright divider}}}\end{minipage}\hspace*{0.050in}\begin{minipage}[t]{1.104in}\includegraphics[width=1.104in,height=0.755in]{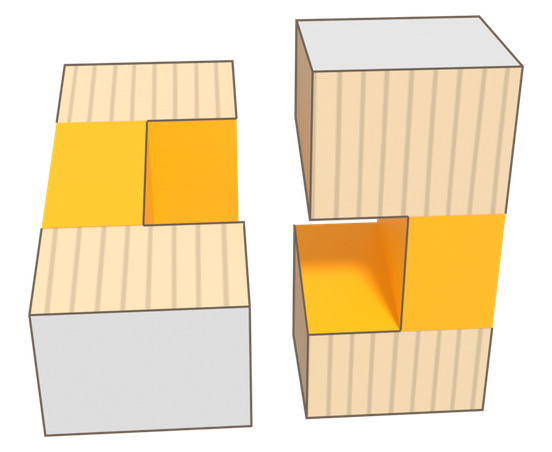}\\[1pt]{\setlength{\fboxsep}{0pt}\fcolorbox{black!35}{white}{\includegraphics[width=0.310in,height=0.360in]{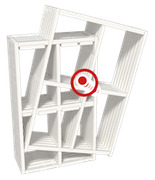}}}\hfill\raisebox{0.180in}{\parbox[c]{0.724in}{\centering\tiny \textcolor{suppGlue}{\rule{3.2pt}{3.2pt}}\,\textbf{Half-lap}, glued, $\times$7\\\textcolor{black!60}{tilted middle / upright}}}\end{minipage}\hspace*{0.050in}\begin{minipage}[t]{1.104in}\includegraphics[width=1.104in,height=0.755in]{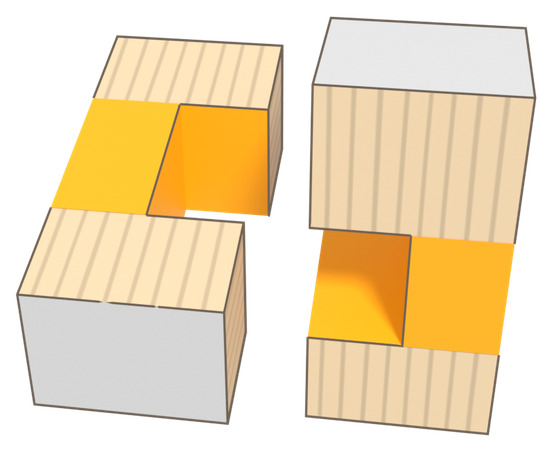}\\[1pt]{\setlength{\fboxsep}{0pt}\fcolorbox{black!35}{white}{\includegraphics[width=0.310in,height=0.360in]{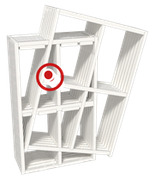}}}\hfill\raisebox{0.180in}{\parbox[c]{0.724in}{\centering\tiny \textcolor{suppGlue}{\rule{3.2pt}{3.2pt}}\,\textbf{Half-lap}, glued, $\times$7\\\textcolor{black!60}{tilted middle / upright divider}}}\end{minipage}\\[2pt]
  \noindent\begin{minipage}[t]{1.104in}\includegraphics[width=1.104in,height=0.755in]{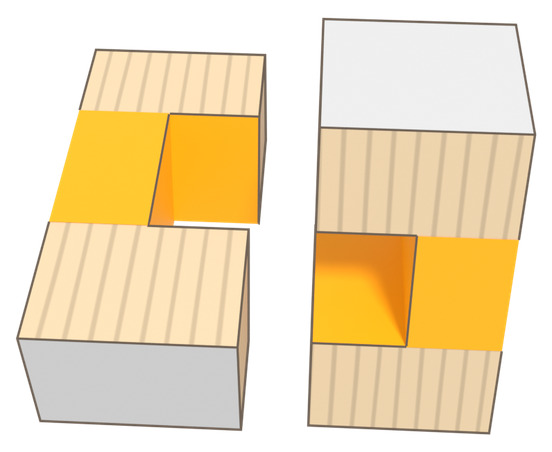}\\[1pt]{\setlength{\fboxsep}{0pt}\fcolorbox{black!35}{white}{\includegraphics[width=0.310in,height=0.360in]{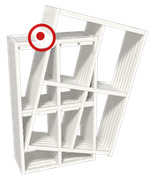}}}\hfill\raisebox{0.180in}{\parbox[c]{0.724in}{\centering\tiny \textcolor{suppGlue}{\rule{3.2pt}{3.2pt}}\,\textbf{Half-lap}, glued, $\times$7\\\textcolor{black!60}{tilted / upright top}}}\end{minipage}\hspace*{0.050in}\begin{minipage}[t]{1.104in}\includegraphics[width=1.104in,height=0.755in]{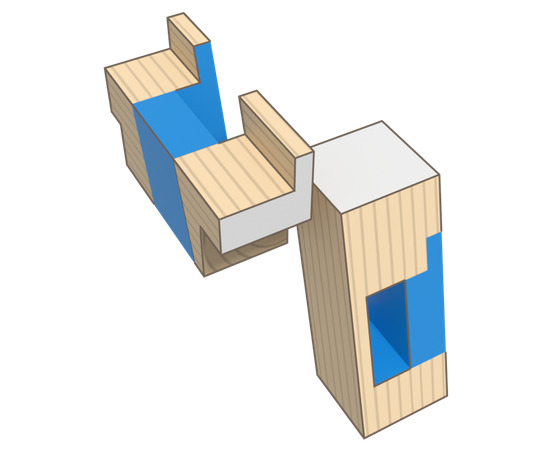}\\[1pt]{\setlength{\fboxsep}{0pt}\fcolorbox{black!35}{white}{\includegraphics[width=0.310in,height=0.360in]{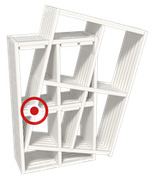}}}\hfill\raisebox{0.180in}{\parbox[c]{0.724in}{\centering\tiny \textcolor{suppDry}{\rule{3.2pt}{3.2pt}}\,\textbf{Half-lap}, dry, $\times$1\\\textcolor{black!60}{tilted / upright middle}}}\end{minipage}\hspace*{0.050in}\begin{minipage}[t]{1.104in}\includegraphics[width=1.104in,height=0.755in]{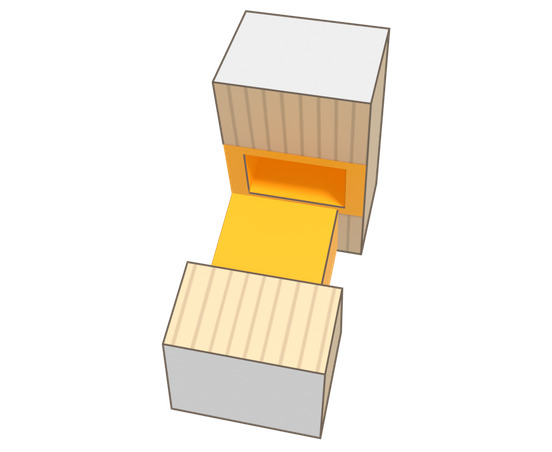}\\[1pt]{\setlength{\fboxsep}{0pt}\fcolorbox{black!35}{white}{\includegraphics[width=0.310in,height=0.360in]{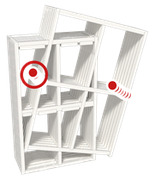}}}\hfill\raisebox{0.180in}{\parbox[c]{0.724in}{\centering\tiny \textcolor{suppGlue}{\rule{3.2pt}{3.2pt}}\,\textbf{Mortise and tenon}, glued, $\times$14\\\textcolor{black!60}{tilted / tilted middle}}}\end{minipage}\hspace*{0.050in}\begin{minipage}[t]{1.104in}\includegraphics[width=1.104in,height=0.755in]{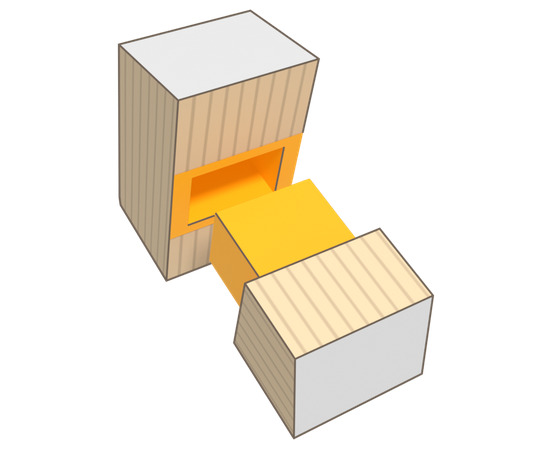}\\[1pt]{\setlength{\fboxsep}{0pt}\fcolorbox{black!35}{white}{\includegraphics[width=0.310in,height=0.360in]{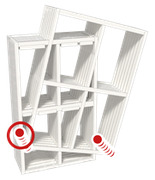}}}\hfill\raisebox{0.180in}{\parbox[c]{0.724in}{\centering\tiny \textcolor{suppGlue}{\rule{3.2pt}{3.2pt}}\,\textbf{Mortise and tenon}, glued, $\times$14\\\textcolor{black!60}{tilted / tilted bottom}}}\end{minipage}\hspace*{0.050in}\begin{minipage}[t]{1.104in}\includegraphics[width=1.104in,height=0.755in]{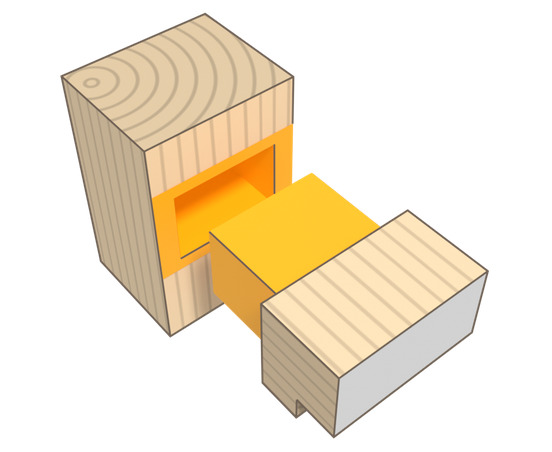}\\[1pt]{\setlength{\fboxsep}{0pt}\fcolorbox{black!35}{white}{\includegraphics[width=0.310in,height=0.360in]{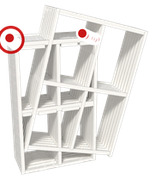}}}\hfill\raisebox{0.180in}{\parbox[c]{0.724in}{\centering\tiny \textcolor{suppGlue}{\rule{3.2pt}{3.2pt}}\,\textbf{Mortise and tenon}, glued, $\times$14\\\textcolor{black!60}{upright / upright top}}}\end{minipage}\hspace*{0.050in}\begin{minipage}[t]{1.104in}\includegraphics[width=1.104in,height=0.755in]{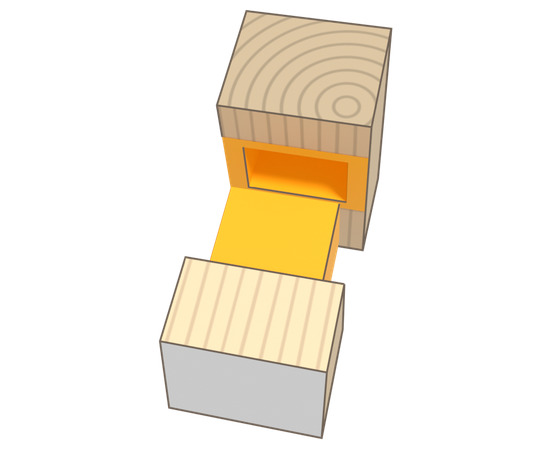}\\[1pt]{\setlength{\fboxsep}{0pt}\fcolorbox{black!35}{white}{\includegraphics[width=0.310in,height=0.360in]{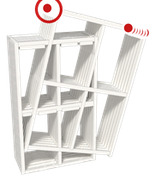}}}\hfill\raisebox{0.180in}{\parbox[c]{0.724in}{\centering\tiny \textcolor{suppGlue}{\rule{3.2pt}{3.2pt}}\,\textbf{Mortise and tenon}, glued, $\times$14\\\textcolor{black!60}{tilted / tilted top}}}\end{minipage}\\[2pt]
  \noindent\makebox[6.875in][l]{\begin{minipage}[t]{1.104in}\includegraphics[width=1.104in,height=0.755in]{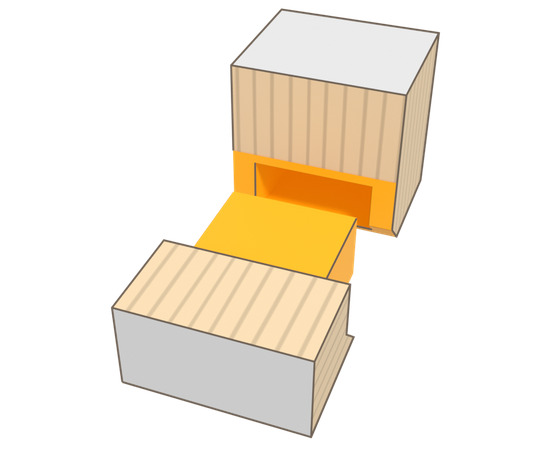}\\[1pt]{\setlength{\fboxsep}{0pt}\fcolorbox{black!35}{white}{\includegraphics[width=0.310in,height=0.360in]{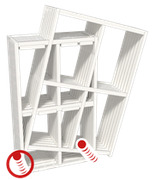}}}\hfill\raisebox{0.180in}{\parbox[c]{0.724in}{\centering\tiny \textcolor{suppGlue}{\rule{3.2pt}{3.2pt}}\,\textbf{Mortise and tenon}, glued, $\times$14\\\textcolor{black!60}{upright / upright bottom}}}\end{minipage}\hspace*{0.050in}\begin{minipage}[t]{1.104in}\includegraphics[width=1.104in,height=0.755in]{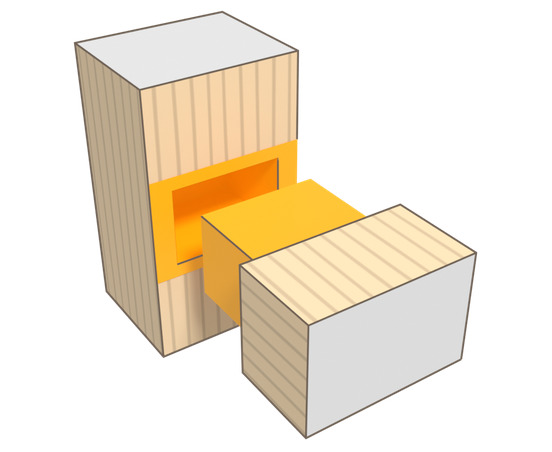}\\[1pt]{\setlength{\fboxsep}{0pt}\fcolorbox{black!35}{white}{\includegraphics[width=0.310in,height=0.360in]{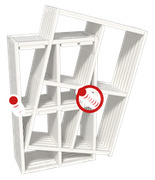}}}\hfill\raisebox{0.180in}{\parbox[c]{0.724in}{\centering\tiny \textcolor{suppGlue}{\rule{3.2pt}{3.2pt}}\,\textbf{Mortise and tenon}, glued, $\times$13\\\textcolor{black!60}{upright / upright middle}}}\end{minipage}\hspace*{0.050in}\begin{minipage}[t]{1.104in}\includegraphics[width=1.104in,height=0.755in]{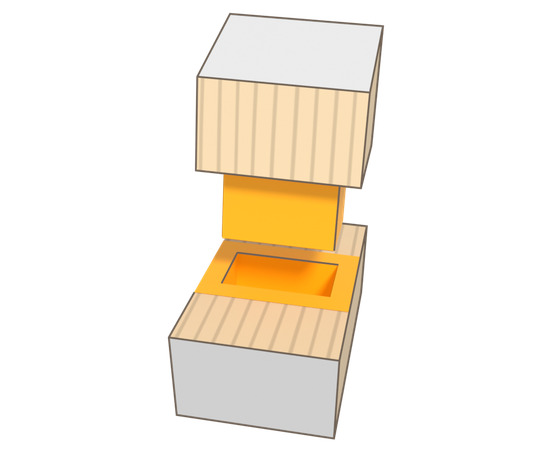}\\[1pt]{\setlength{\fboxsep}{0pt}\fcolorbox{black!35}{white}{\includegraphics[width=0.310in,height=0.360in]{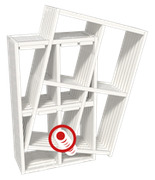}}}\hfill\raisebox{0.180in}{\parbox[c]{0.724in}{\centering\tiny \textcolor{suppGlue}{\rule{3.2pt}{3.2pt}}\,\textbf{Mortise and tenon}, glued, $\times$7\\\textcolor{black!60}{tilted bottom / tilted divider}}}\end{minipage}\hspace*{0.050in}\begin{minipage}[t]{1.104in}\includegraphics[width=1.104in,height=0.755in]{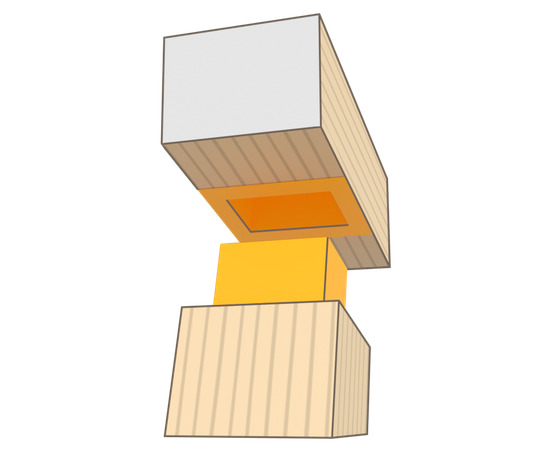}\\[1pt]{\setlength{\fboxsep}{0pt}\fcolorbox{black!35}{white}{\includegraphics[width=0.310in,height=0.360in]{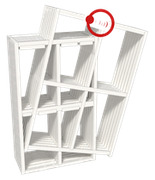}}}\hfill\raisebox{0.180in}{\parbox[c]{0.724in}{\centering\tiny \textcolor{suppGlue}{\rule{3.2pt}{3.2pt}}\,\textbf{Mortise and tenon}, glued, $\times$7\\\textcolor{black!60}{tilted divider / tilted top}}}\end{minipage}\hspace*{0.050in}\begin{minipage}[t]{1.104in}\includegraphics[width=1.104in,height=0.755in]{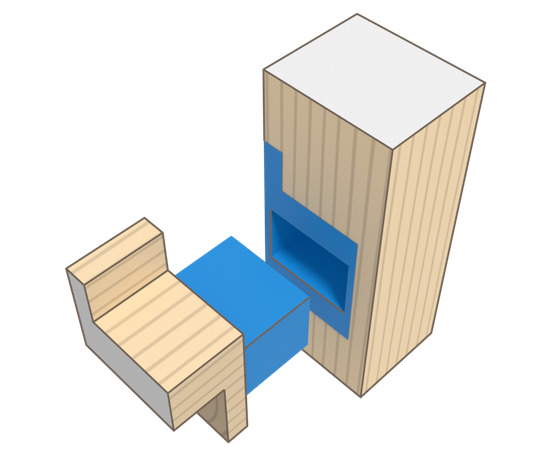}\\[1pt]{\setlength{\fboxsep}{0pt}\fcolorbox{black!35}{white}{\includegraphics[width=0.310in,height=0.360in]{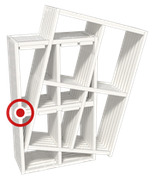}}}\hfill\raisebox{0.180in}{\parbox[c]{0.724in}{\centering\tiny \textcolor{suppDry}{\rule{3.2pt}{3.2pt}}\,\textbf{Mortise and tenon}, dry, $\times$1\\\textcolor{black!60}{upright / upright middle}}}\end{minipage}}\\[2pt]
  \caption{\textbf{Tilted frames}: input, our delivered design and its joints. Panels, colours and close-ups as in Fig.~\ref{fig:suppl_case01}.}
  \label{fig:suppl_case09}
\end{figure*}

\begin{figure*}[p]
  \centering
  \noindent\parbox[b]{1.350in}{\centering\scriptsize Input: reference image\\[0.5pt]\includegraphics[width=1.350in,height=1.350in]{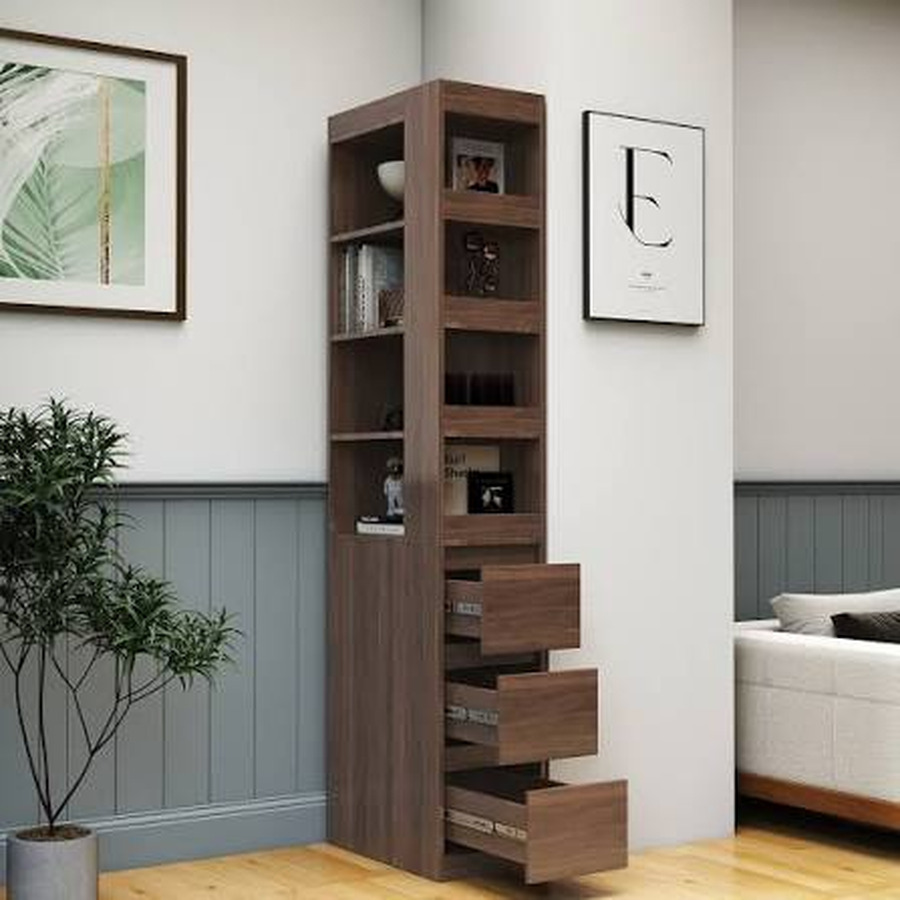}}\hspace*{0.631in}\parbox[b]{0.802in}{\centering\scriptsize Delivered design\\[0.5pt]\includegraphics[width=0.582in,height=1.350in]{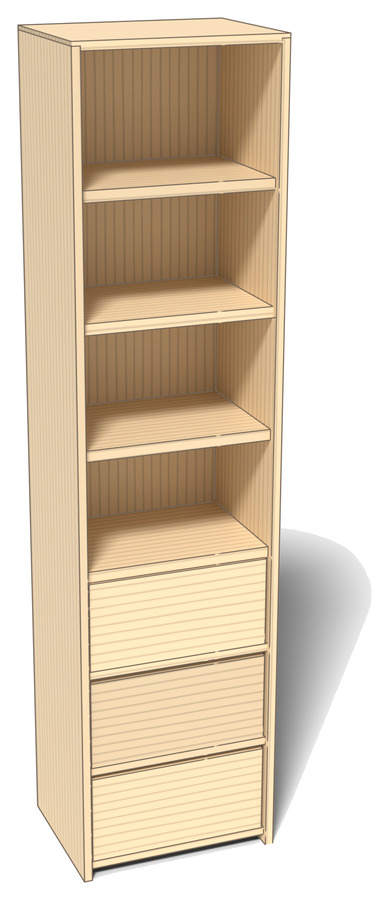}}\hspace*{0.631in}\parbox[b]{0.535in}{\centering\scriptsize Back view\\[0.5pt]\includegraphics[width=0.535in,height=1.350in]{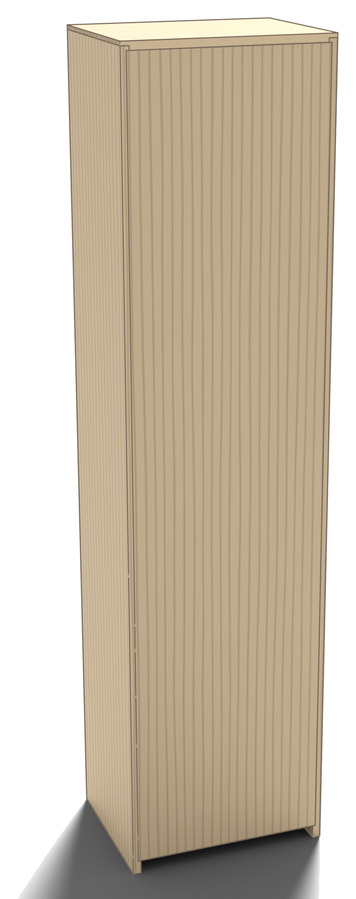}}\hspace*{0.631in}\parbox[b]{1.131in}{\centering\scriptsize Joint map (see-through)\\[0.5pt]\includegraphics[width=0.464in,height=1.350in]{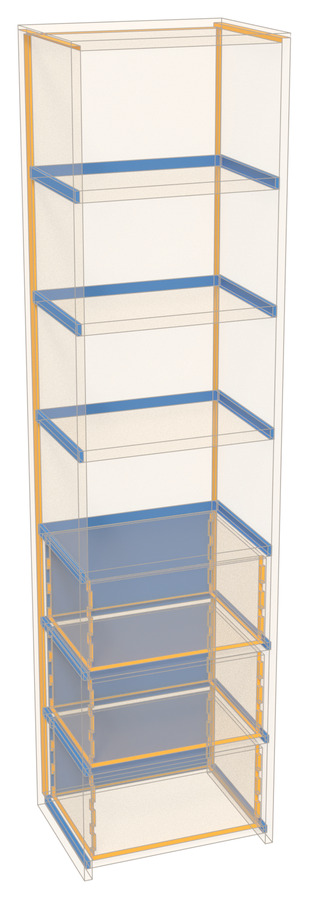}}\hspace*{0.631in}\parbox[b]{0.531in}{\centering\scriptsize Exploded view\\[0.5pt]\includegraphics[width=0.531in,height=1.350in]{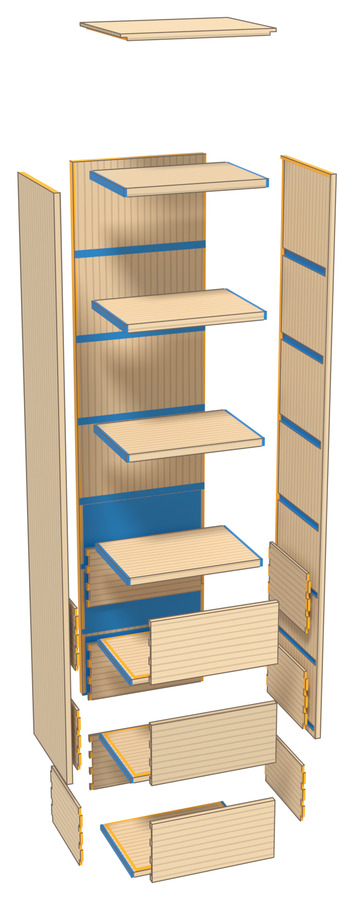}}\\[2pt]
  \parbox{6.875in}{\scriptsize \textbf{Input:} reference image and brief; space 450\,$\times$\,1800\,$\times$\,350\,mm (W\,$\times$\,H\,$\times$\,D); floor only; no loads given (hidden reference payload $P=55$\,kg).\quad \textbf{Design:} revision 2, 23 parts, 75.5\,dm$^3$ of wood (31.7\,kg); own tests 14/14; benchmark 14/15 \tikz[baseline=0pt]{\fill[suppPass] (0.0pt,0) rectangle +(3.8pt,3.8pt);\fill[suppPass] (4.6pt,0) rectangle +(3.8pt,3.8pt);\fill[suppPass] (9.2pt,0) rectangle +(3.8pt,3.8pt);\fill[suppPass] (13.8pt,0) rectangle +(3.8pt,3.8pt);\fill[suppPass] (18.4pt,0) rectangle +(3.8pt,3.8pt);\fill[suppPass] (25.4pt,0) rectangle +(3.8pt,3.8pt);\fill[suppPass] (30.0pt,0) rectangle +(3.8pt,3.8pt);\fill[suppPass] (34.6pt,0) rectangle +(3.8pt,3.8pt);\fill[suppPass] (39.2pt,0) rectangle +(3.8pt,3.8pt);\fill[suppPass] (43.8pt,0) rectangle +(3.8pt,3.8pt);\fill[suppPass] (50.8pt,0) rectangle +(3.8pt,3.8pt);\fill[suppPass] (55.4pt,0) rectangle +(3.8pt,3.8pt);\fill[suppPass] (60.0pt,0) rectangle +(3.8pt,3.8pt);\fill[suppFail] (64.6pt,0) rectangle +(3.8pt,3.8pt);\fill[suppPass] (69.2pt,0) rectangle +(3.8pt,3.8pt);}}\\[2pt]
  \parbox{6.875in}{\scriptsize \textbf{Joints:} 43 part pairs (29 glued, 14 dry): \textcolor{suppDry}{\rule{3.2pt}{3.2pt}}\,Dado, dry 14; \textcolor{suppGlue}{\rule{3.2pt}{3.2pt}}\,Dovetail, glued 12; \textcolor{suppGlue}{\rule{3.2pt}{3.2pt}}\,Butt joint, glued 13; \textcolor{suppGlue}{\rule{3.2pt}{3.2pt}}\,Rabbet, glued 4. Close-ups below: 18 groups of 19.}\\[2pt]
  \noindent\begin{minipage}[t]{1.104in}\includegraphics[width=1.104in,height=0.725in]{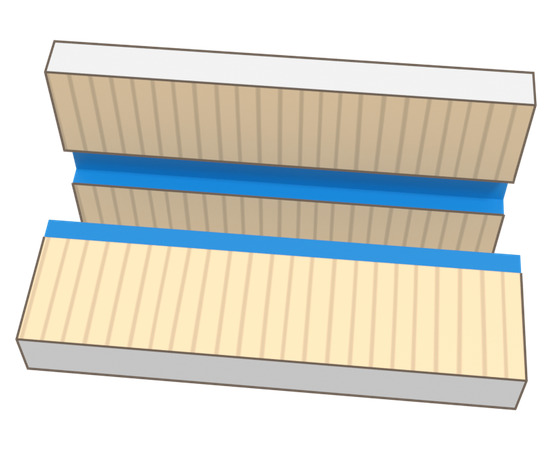}\\[1pt]{\setlength{\fboxsep}{0pt}\fcolorbox{black!35}{white}{\includegraphics[width=0.134in,height=0.360in]{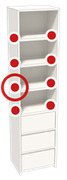}}}\hfill\raisebox{0.180in}{\parbox[c]{0.900in}{\centering\tiny \textcolor{suppDry}{\rule{3.2pt}{3.2pt}}\,\textbf{Dado}, dry, $\times$8\\\textcolor{black!60}{side / upper shelf}}}\end{minipage}\hspace*{0.050in}\begin{minipage}[t]{1.104in}\includegraphics[width=1.104in,height=0.725in]{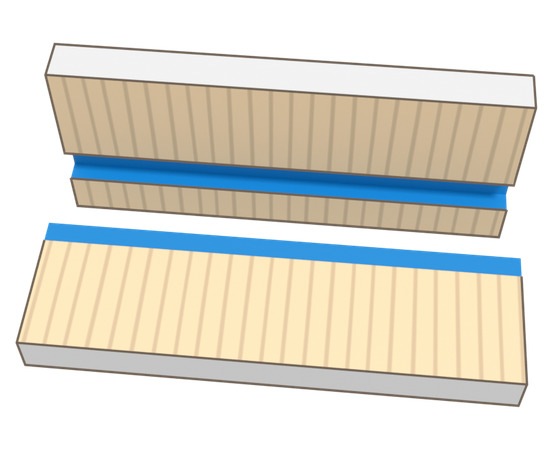}\\[1pt]{\setlength{\fboxsep}{0pt}\fcolorbox{black!35}{white}{\includegraphics[width=0.134in,height=0.360in]{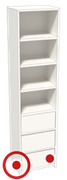}}}\hfill\raisebox{0.180in}{\parbox[c]{0.900in}{\centering\tiny \textcolor{suppDry}{\rule{3.2pt}{3.2pt}}\,\textbf{Dado}, dry, $\times$2\\\textcolor{black!60}{drawer lower bottom / side}}}\end{minipage}\hspace*{0.050in}\begin{minipage}[t]{1.104in}\includegraphics[width=1.104in,height=0.725in]{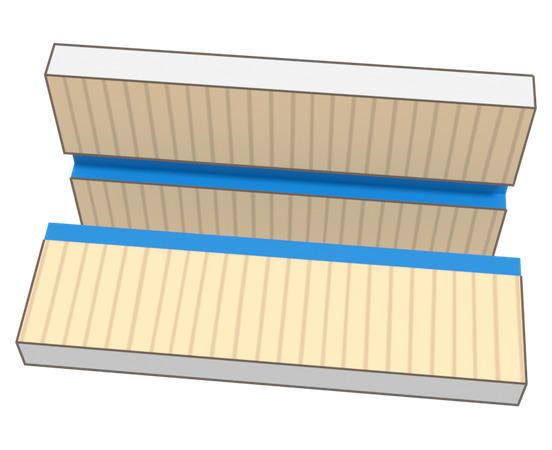}\\[1pt]{\setlength{\fboxsep}{0pt}\fcolorbox{black!35}{white}{\includegraphics[width=0.134in,height=0.360in]{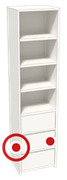}}}\hfill\raisebox{0.180in}{\parbox[c]{0.900in}{\centering\tiny \textcolor{suppDry}{\rule{3.2pt}{3.2pt}}\,\textbf{Dado}, dry, $\times$2\\\textcolor{black!60}{drawer middle bottom / side}}}\end{minipage}\hspace*{0.050in}\begin{minipage}[t]{1.104in}\includegraphics[width=1.104in,height=0.725in]{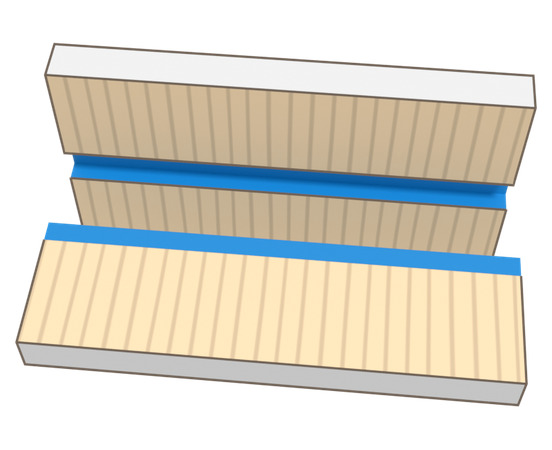}\\[1pt]{\setlength{\fboxsep}{0pt}\fcolorbox{black!35}{white}{\includegraphics[width=0.134in,height=0.360in]{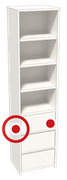}}}\hfill\raisebox{0.180in}{\parbox[c]{0.900in}{\centering\tiny \textcolor{suppDry}{\rule{3.2pt}{3.2pt}}\,\textbf{Dado}, dry, $\times$2\\\textcolor{black!60}{drawer upper bottom / side}}}\end{minipage}\hspace*{0.050in}\begin{minipage}[t]{1.104in}\includegraphics[width=1.104in,height=0.725in]{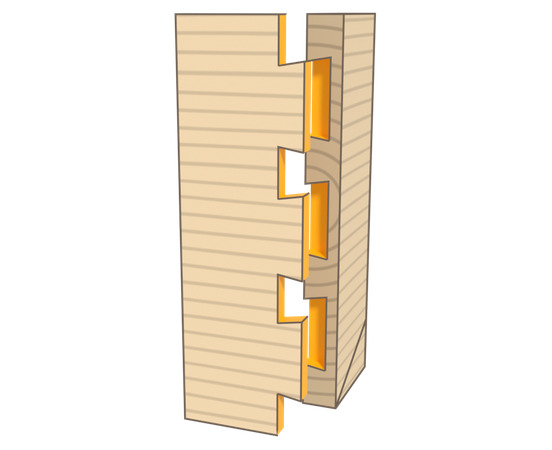}\\[1pt]{\setlength{\fboxsep}{0pt}\fcolorbox{black!35}{white}{\includegraphics[width=0.134in,height=0.360in]{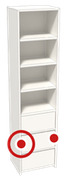}}}\hfill\raisebox{0.180in}{\parbox[c]{0.900in}{\centering\tiny \textcolor{suppGlue}{\rule{3.2pt}{3.2pt}}\,\textbf{Dovetail}, glued, $\times$2\\\textcolor{black!60}{drawer middle / drawer middle}}}\end{minipage}\hspace*{0.050in}\begin{minipage}[t]{1.104in}\includegraphics[width=1.104in,height=0.725in]{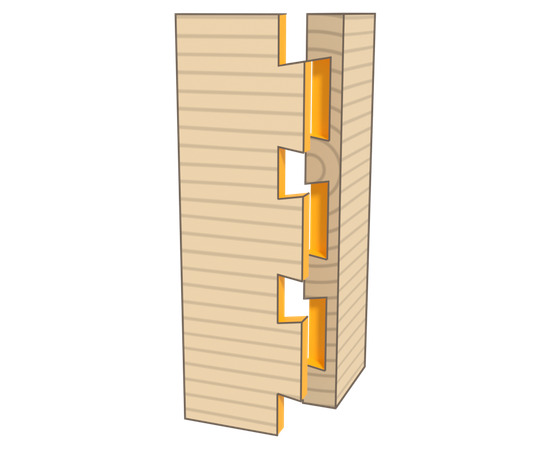}\\[1pt]{\setlength{\fboxsep}{0pt}\fcolorbox{black!35}{white}{\includegraphics[width=0.134in,height=0.360in]{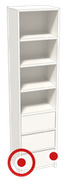}}}\hfill\raisebox{0.180in}{\parbox[c]{0.900in}{\centering\tiny \textcolor{suppGlue}{\rule{3.2pt}{3.2pt}}\,\textbf{Dovetail}, glued, $\times$2\\\textcolor{black!60}{drawer lower / drawer lower}}}\end{minipage}\\[2pt]
  \noindent\begin{minipage}[t]{1.104in}\includegraphics[width=1.104in,height=0.725in]{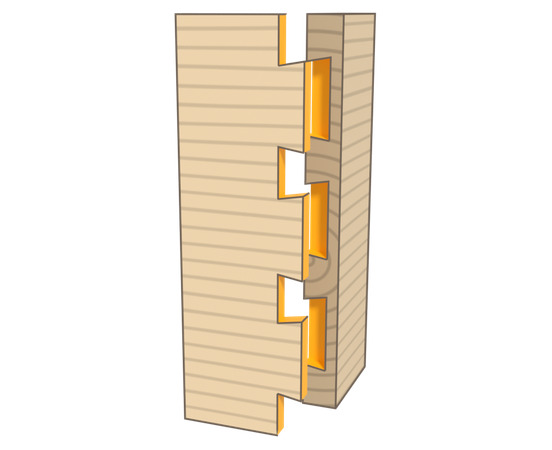}\\[1pt]{\setlength{\fboxsep}{0pt}\fcolorbox{black!35}{white}{\includegraphics[width=0.134in,height=0.360in]{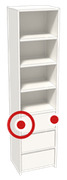}}}\hfill\raisebox{0.180in}{\parbox[c]{0.900in}{\centering\tiny \textcolor{suppGlue}{\rule{3.2pt}{3.2pt}}\,\textbf{Dovetail}, glued, $\times$2\\\textcolor{black!60}{drawer upper / drawer upper}}}\end{minipage}\hspace*{0.050in}\begin{minipage}[t]{1.104in}\includegraphics[width=1.104in,height=0.725in]{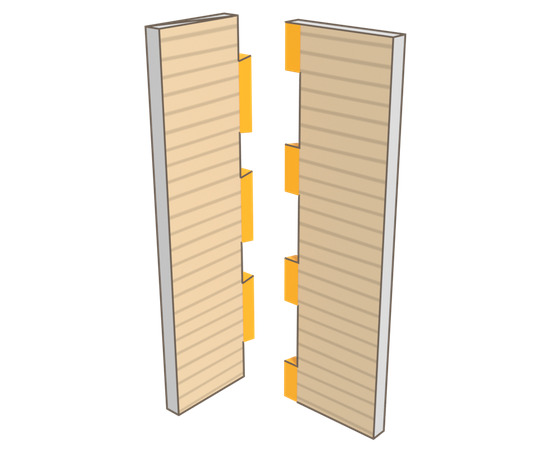}\\[1pt]{\setlength{\fboxsep}{0pt}\fcolorbox{black!35}{white}{\includegraphics[width=0.134in,height=0.360in]{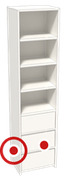}}}\hfill\raisebox{0.180in}{\parbox[c]{0.900in}{\centering\tiny \textcolor{suppGlue}{\rule{3.2pt}{3.2pt}}\,\textbf{Dovetail}, glued, $\times$2\\\textcolor{black!60}{drawer lower / drawer lower back}}}\end{minipage}\hspace*{0.050in}\begin{minipage}[t]{1.104in}\includegraphics[width=1.104in,height=0.725in]{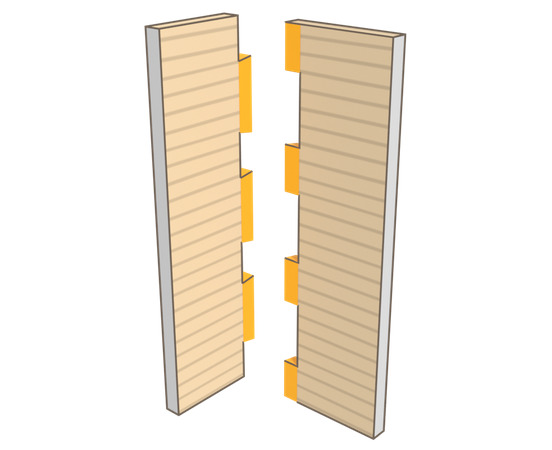}\\[1pt]{\setlength{\fboxsep}{0pt}\fcolorbox{black!35}{white}{\includegraphics[width=0.134in,height=0.360in]{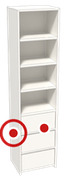}}}\hfill\raisebox{0.180in}{\parbox[c]{0.900in}{\centering\tiny \textcolor{suppGlue}{\rule{3.2pt}{3.2pt}}\,\textbf{Dovetail}, glued, $\times$2\\\textcolor{black!60}{drawer middle / drawer middle back}}}\end{minipage}\hspace*{0.050in}\begin{minipage}[t]{1.104in}\includegraphics[width=1.104in,height=0.725in]{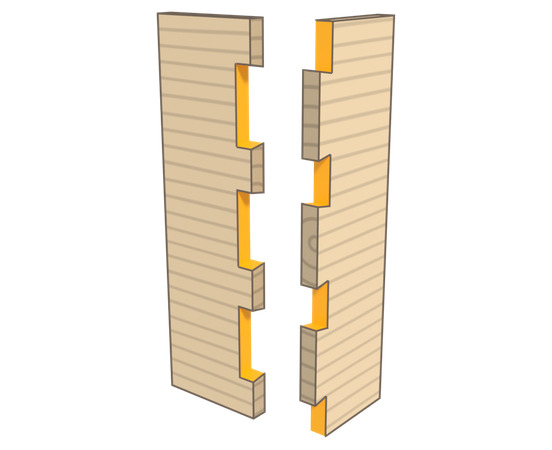}\\[1pt]{\setlength{\fboxsep}{0pt}\fcolorbox{black!35}{white}{\includegraphics[width=0.134in,height=0.360in]{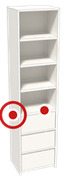}}}\hfill\raisebox{0.180in}{\parbox[c]{0.900in}{\centering\tiny \textcolor{suppGlue}{\rule{3.2pt}{3.2pt}}\,\textbf{Dovetail}, glued, $\times$2\\\textcolor{black!60}{drawer upper / drawer upper back}}}\end{minipage}\hspace*{0.050in}\begin{minipage}[t]{1.104in}\includegraphics[width=1.104in,height=0.725in]{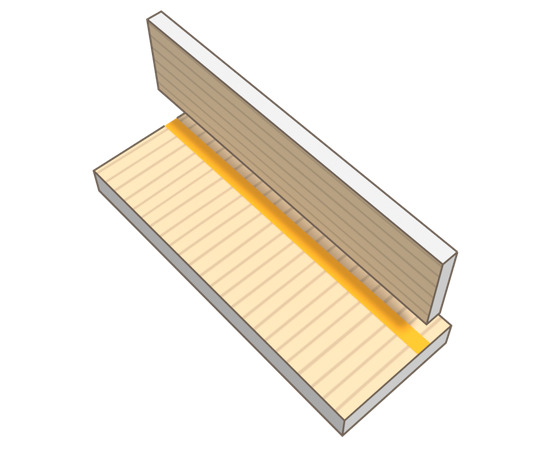}\\[1pt]{\setlength{\fboxsep}{0pt}\fcolorbox{black!35}{white}{\includegraphics[width=0.134in,height=0.360in]{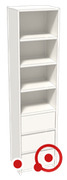}}}\hfill\raisebox{0.180in}{\parbox[c]{0.900in}{\centering\tiny \textcolor{suppGlue}{\rule{3.2pt}{3.2pt}}\,\textbf{Butt joint}, glued, $\times$3\\\textcolor{black!60}{drawer lower / drawer lower bottom}}}\end{minipage}\hspace*{0.050in}\begin{minipage}[t]{1.104in}\includegraphics[width=1.104in,height=0.725in]{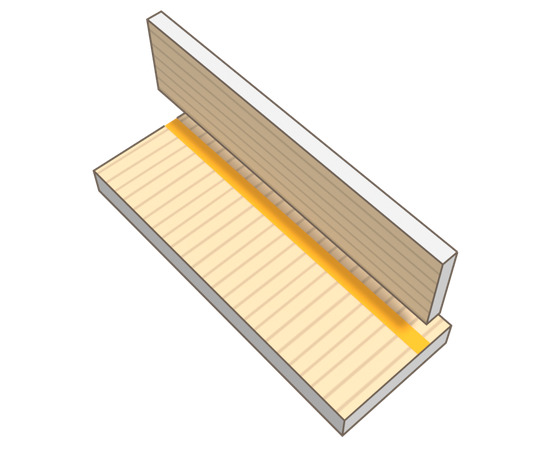}\\[1pt]{\setlength{\fboxsep}{0pt}\fcolorbox{black!35}{white}{\includegraphics[width=0.134in,height=0.360in]{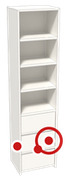}}}\hfill\raisebox{0.180in}{\parbox[c]{0.900in}{\centering\tiny \textcolor{suppGlue}{\rule{3.2pt}{3.2pt}}\,\textbf{Butt joint}, glued, $\times$3\\\textcolor{black!60}{drawer middle / drawer middle bottom}}}\end{minipage}\\[2pt]
  \noindent\begin{minipage}[t]{1.104in}\includegraphics[width=1.104in,height=0.725in]{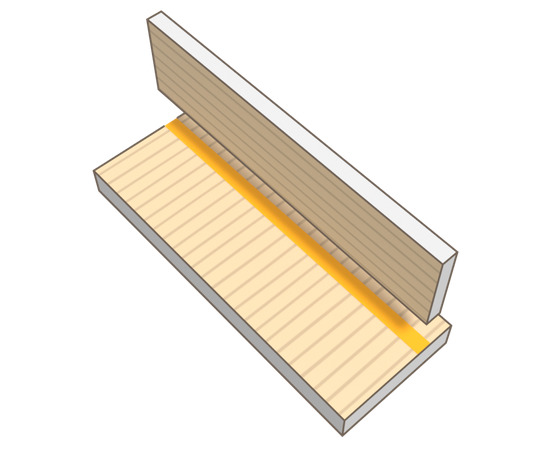}\\[1pt]{\setlength{\fboxsep}{0pt}\fcolorbox{black!35}{white}{\includegraphics[width=0.134in,height=0.360in]{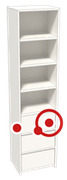}}}\hfill\raisebox{0.180in}{\parbox[c]{0.900in}{\centering\tiny \textcolor{suppGlue}{\rule{3.2pt}{3.2pt}}\,\textbf{Butt joint}, glued, $\times$3\\\textcolor{black!60}{drawer upper / drawer upper bottom}}}\end{minipage}\hspace*{0.050in}\begin{minipage}[t]{1.104in}\includegraphics[width=1.104in,height=0.725in]{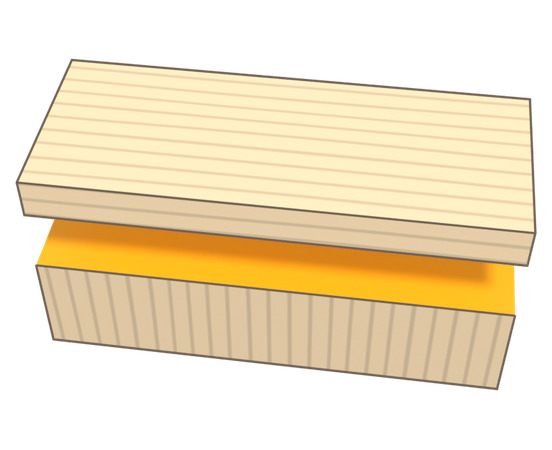}\\[1pt]{\setlength{\fboxsep}{0pt}\fcolorbox{black!35}{white}{\includegraphics[width=0.134in,height=0.360in]{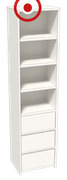}}}\hfill\raisebox{0.180in}{\parbox[c]{0.900in}{\centering\tiny \textcolor{suppGlue}{\rule{3.2pt}{3.2pt}}\,\textbf{Butt joint}, glued, $\times$1\\\textcolor{black!60}{back panel / top}}}\end{minipage}\hspace*{0.050in}\begin{minipage}[t]{1.104in}\includegraphics[width=1.104in,height=0.725in]{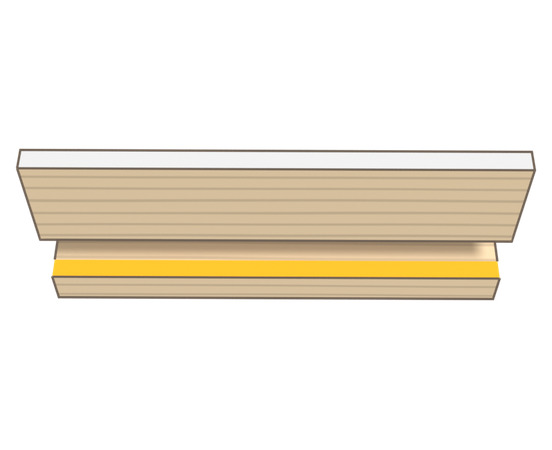}\\[1pt]{\setlength{\fboxsep}{0pt}\fcolorbox{black!35}{white}{\includegraphics[width=0.134in,height=0.360in]{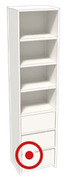}}}\hfill\raisebox{0.180in}{\parbox[c]{0.900in}{\centering\tiny \textcolor{suppGlue}{\rule{3.2pt}{3.2pt}}\,\textbf{Butt joint}, glued, $\times$1\\\textcolor{black!60}{drawer lower back / drawer lower bottom}}}\end{minipage}\hspace*{0.050in}\begin{minipage}[t]{1.104in}\includegraphics[width=1.104in,height=0.725in]{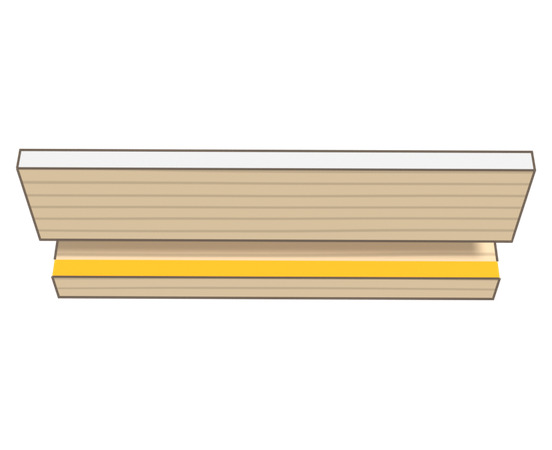}\\[1pt]{\setlength{\fboxsep}{0pt}\fcolorbox{black!35}{white}{\includegraphics[width=0.134in,height=0.360in]{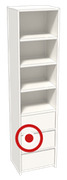}}}\hfill\raisebox{0.180in}{\parbox[c]{0.900in}{\centering\tiny \textcolor{suppGlue}{\rule{3.2pt}{3.2pt}}\,\textbf{Butt joint}, glued, $\times$1\\\textcolor{black!60}{drawer middle back / drawer middle bottom}}}\end{minipage}\hspace*{0.050in}\begin{minipage}[t]{1.104in}\includegraphics[width=1.104in,height=0.725in]{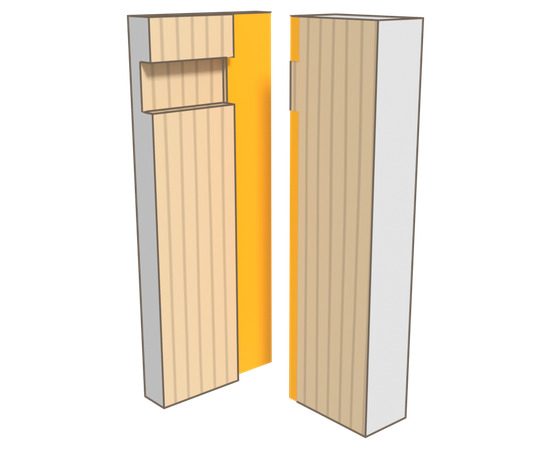}\\[1pt]{\setlength{\fboxsep}{0pt}\fcolorbox{black!35}{white}{\includegraphics[width=0.134in,height=0.360in]{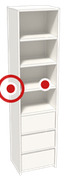}}}\hfill\raisebox{0.180in}{\parbox[c]{0.900in}{\centering\tiny \textcolor{suppGlue}{\rule{3.2pt}{3.2pt}}\,\textbf{Rabbet}, glued, $\times$2\\\textcolor{black!60}{back panel / side}}}\end{minipage}\hspace*{0.050in}\begin{minipage}[t]{1.104in}\includegraphics[width=1.104in,height=0.725in]{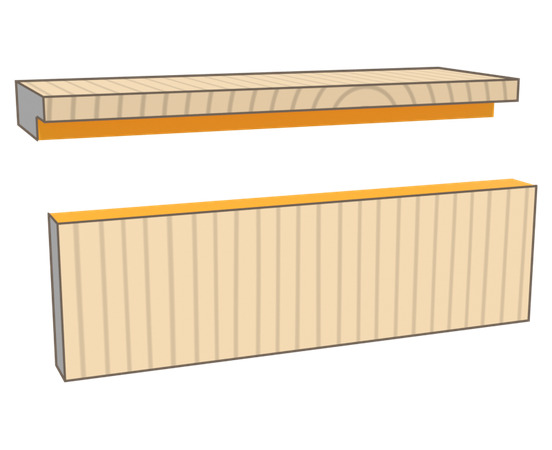}\\[1pt]{\setlength{\fboxsep}{0pt}\fcolorbox{black!35}{white}{\includegraphics[width=0.134in,height=0.360in]{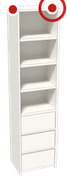}}}\hfill\raisebox{0.180in}{\parbox[c]{0.900in}{\centering\tiny \textcolor{suppGlue}{\rule{3.2pt}{3.2pt}}\,\textbf{Rabbet}, glued, $\times$2\\\textcolor{black!60}{side / top}}}\end{minipage}\\[2pt]
  \caption{\textbf{Bookcase with boxes}: input, our delivered design and its joints. Panels, colours and close-ups as in Fig.~\ref{fig:suppl_case01}.}
  \label{fig:suppl_case10}
\end{figure*}

\begin{figure*}[p]
  \centering
  \noindent\parbox[b]{0.874in}{\centering\scriptsize Input: reference image\\[0.5pt]\includegraphics[width=0.874in,height=1.092in]{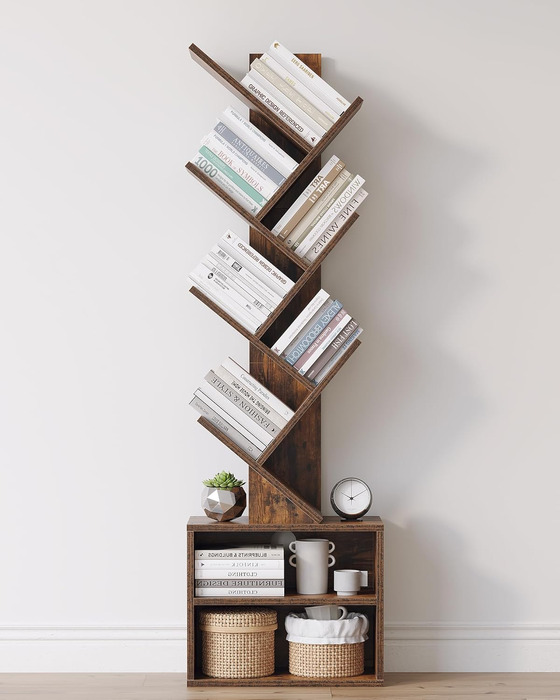}}\hspace*{0.696in}\parbox[b]{0.802in}{\centering\scriptsize Delivered design\\[0.5pt]\includegraphics[width=0.484in,height=1.092in]{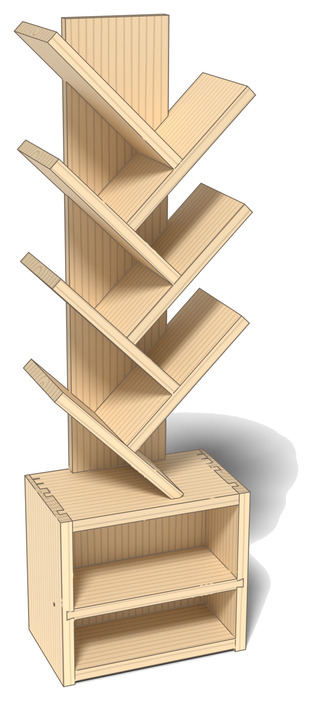}}\hspace*{0.696in}\parbox[b]{0.480in}{\centering\scriptsize Back view\\[0.5pt]\includegraphics[width=0.480in,height=1.092in]{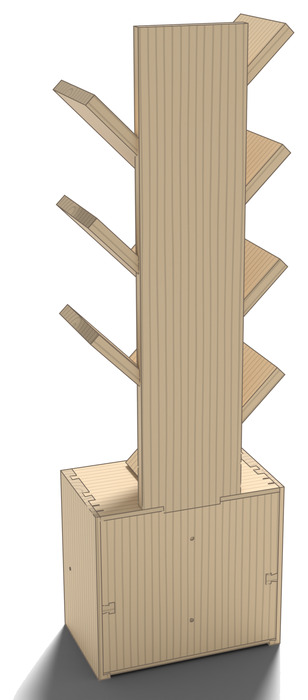}}\hspace*{0.696in}\parbox[b]{1.131in}{\centering\scriptsize Joint map (see-through)\\[0.5pt]\includegraphics[width=0.420in,height=1.092in]{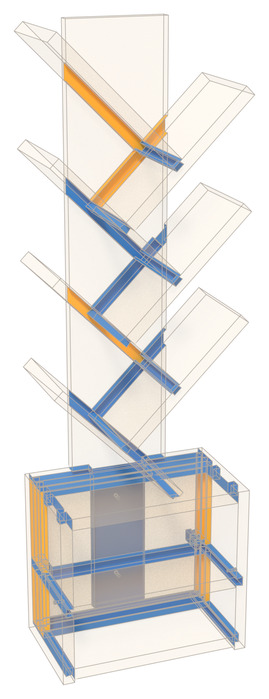}}\hspace*{0.696in}\parbox[b]{0.802in}{\centering\scriptsize Exploded view\\[0.5pt]\includegraphics[width=0.464in,height=1.092in]{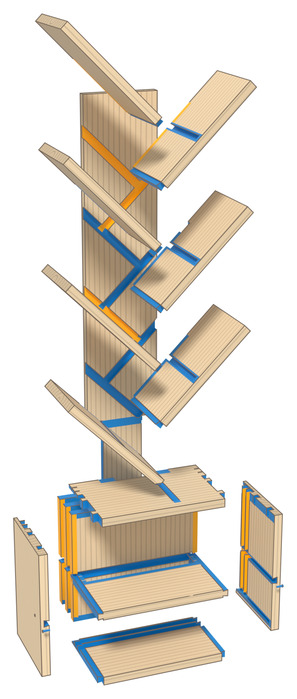}}\\[2pt]
  \parbox{6.875in}{\scriptsize \textbf{Input:} reference image and brief; space 500\,$\times$\,1600\,$\times$\,300\,mm (W\,$\times$\,H\,$\times$\,D); floor only; no loads given (hidden reference payload $P=50$\,kg).\quad \textbf{Design:} revision 6, 20 parts, 64.6\,dm$^3$ of wood (27.1\,kg); own tests 13/13; benchmark 11/15 \tikz[baseline=0pt]{\fill[suppPass] (0.0pt,0) rectangle +(3.8pt,3.8pt);\fill[suppPass] (4.6pt,0) rectangle +(3.8pt,3.8pt);\fill[suppPass] (9.2pt,0) rectangle +(3.8pt,3.8pt);\fill[suppPass] (13.8pt,0) rectangle +(3.8pt,3.8pt);\fill[suppPass] (18.4pt,0) rectangle +(3.8pt,3.8pt);\fill[suppPass] (25.4pt,0) rectangle +(3.8pt,3.8pt);\fill[suppFail] (30.0pt,0) rectangle +(3.8pt,3.8pt);\fill[suppPass] (34.6pt,0) rectangle +(3.8pt,3.8pt);\fill[suppPass] (39.2pt,0) rectangle +(3.8pt,3.8pt);\fill[suppPass] (43.8pt,0) rectangle +(3.8pt,3.8pt);\fill[suppFail] (50.8pt,0) rectangle +(3.8pt,3.8pt);\fill[suppPass] (55.4pt,0) rectangle +(3.8pt,3.8pt);\fill[suppFail] (60.0pt,0) rectangle +(3.8pt,3.8pt);\fill[suppFail] (64.6pt,0) rectangle +(3.8pt,3.8pt);\fill[suppPass] (69.2pt,0) rectangle +(3.8pt,3.8pt);}}\\[2pt]
  \parbox{6.875in}{\scriptsize \textbf{Joints:} 45 part pairs (9 glued, 36 dry): \textcolor{suppGlue}{\rule{3.2pt}{3.2pt}}\,Blind dado, glued 7; \textcolor{suppDry}{\rule{3.2pt}{3.2pt}}\,Blind dado, dry 12; \textcolor{suppDry}{\rule{3.2pt}{3.2pt}}\,Dado, dry 2; \textcolor{suppDry}{\rule{3.2pt}{3.2pt}}\,Dovetail, dry 11; \textcolor{suppDry}{\rule{3.2pt}{3.2pt}}\,Dowel, dry 10; \textcolor{suppDry}{\rule{3.2pt}{3.2pt}}\,Mortise and tenon, dry 1; \textcolor{suppGlue}{\rule{3.2pt}{3.2pt}}\,Rabbet, glued 2. Close-ups below: 16 groups of 21.}\\[2pt]
  \noindent\begin{minipage}[t]{1.681in}\includegraphics[width=1.681in,height=0.810in]{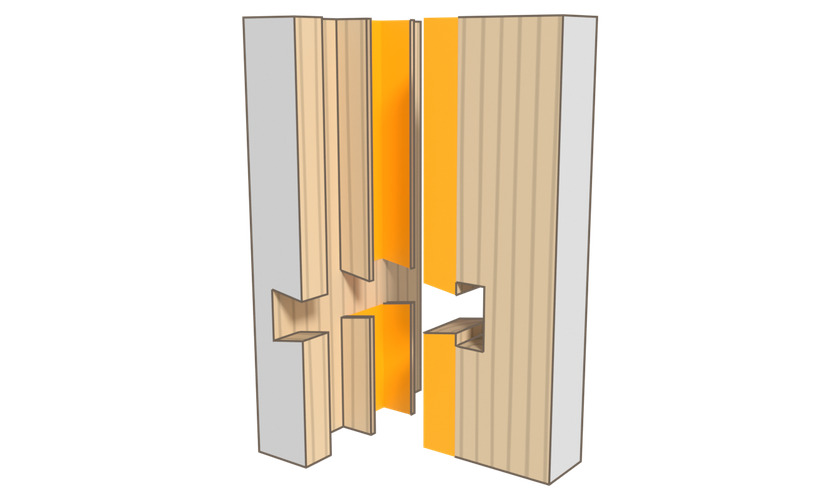}\\[1pt]{\setlength{\fboxsep}{0pt}\fcolorbox{black!35}{white}{\includegraphics[width=0.150in,height=0.360in]{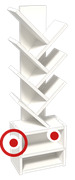}}}\hfill\raisebox{0.180in}{\parbox[c]{1.461in}{\centering\scriptsize \textcolor{suppGlue}{\rule{3.2pt}{3.2pt}}\,\textbf{Blind dado}, glued, $\times$4\\\textcolor{black!60}{cabinet ballast / cabinet side}}}\end{minipage}\hspace*{0.050in}\begin{minipage}[t]{1.681in}\includegraphics[width=1.681in,height=0.810in]{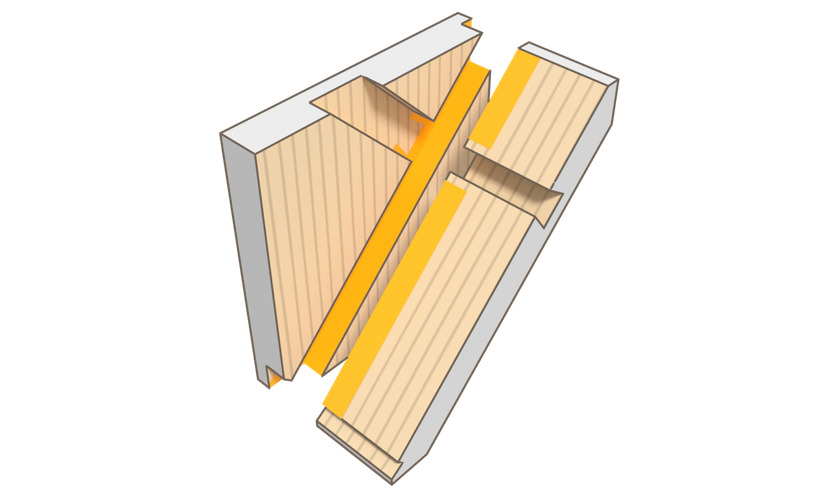}\\[1pt]{\setlength{\fboxsep}{0pt}\fcolorbox{black!35}{white}{\includegraphics[width=0.150in,height=0.360in]{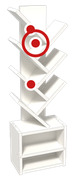}}}\hfill\raisebox{0.180in}{\parbox[c]{1.461in}{\centering\scriptsize \textcolor{suppGlue}{\rule{3.2pt}{3.2pt}}\,\textbf{Blind dado}, glued, $\times$3\\\textcolor{black!60}{central spine / diagonal board}}}\end{minipage}\hspace*{0.050in}\begin{minipage}[t]{1.681in}\includegraphics[width=1.681in,height=0.810in]{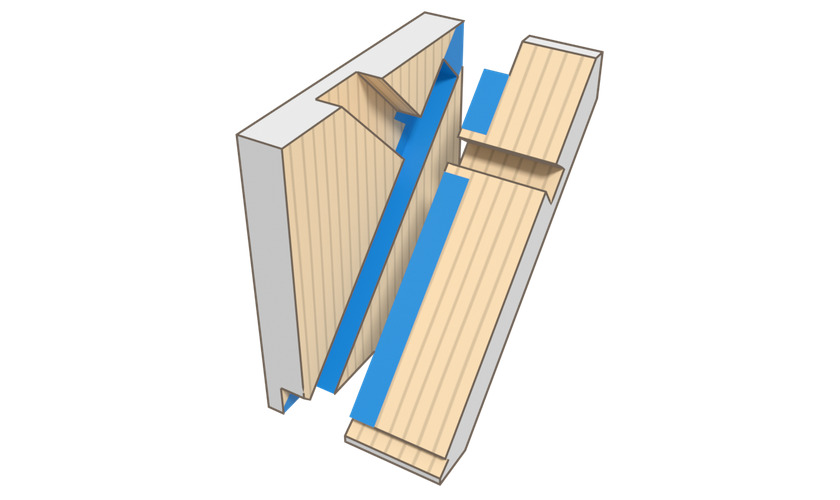}\\[1pt]{\setlength{\fboxsep}{0pt}\fcolorbox{black!35}{white}{\includegraphics[width=0.150in,height=0.360in]{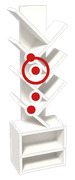}}}\hfill\raisebox{0.180in}{\parbox[c]{1.461in}{\centering\scriptsize \textcolor{suppDry}{\rule{3.2pt}{3.2pt}}\,\textbf{Blind dado}, dry, $\times$4\\\textcolor{black!60}{central spine / diagonal board}}}\end{minipage}\hspace*{0.050in}\begin{minipage}[t]{1.681in}\includegraphics[width=1.681in,height=0.810in]{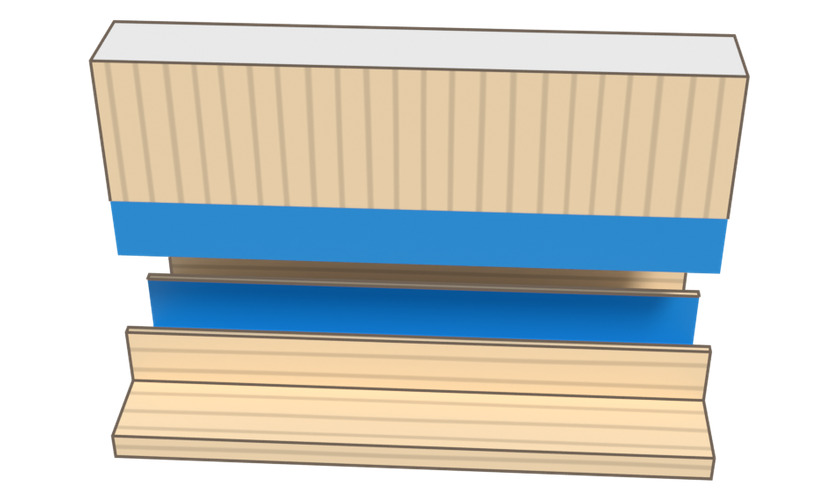}\\[1pt]{\setlength{\fboxsep}{0pt}\fcolorbox{black!35}{white}{\includegraphics[width=0.150in,height=0.360in]{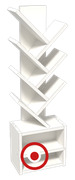}}}\hfill\raisebox{0.180in}{\parbox[c]{1.461in}{\centering\scriptsize \textcolor{suppDry}{\rule{3.2pt}{3.2pt}}\,\textbf{Blind dado}, dry, $\times$2\\\textcolor{black!60}{cabinet ballast / cabinet bottom}}}\end{minipage}\\[2pt]
  \noindent\begin{minipage}[t]{1.681in}\includegraphics[width=1.681in,height=0.810in]{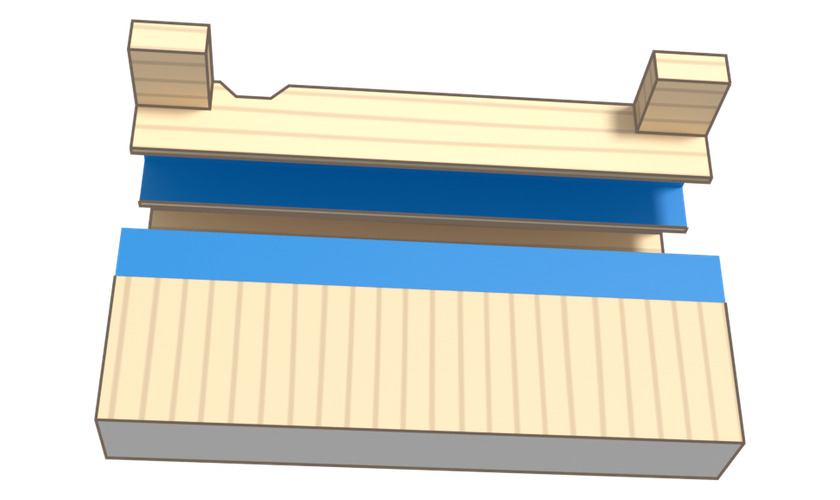}\\[1pt]{\setlength{\fboxsep}{0pt}\fcolorbox{black!35}{white}{\includegraphics[width=0.150in,height=0.360in]{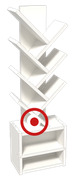}}}\hfill\raisebox{0.180in}{\parbox[c]{1.461in}{\centering\scriptsize \textcolor{suppDry}{\rule{3.2pt}{3.2pt}}\,\textbf{Blind dado}, dry, $\times$2\\\textcolor{black!60}{cabinet ballast / cabinet top}}}\end{minipage}\hspace*{0.050in}\begin{minipage}[t]{1.681in}\includegraphics[width=1.681in,height=0.810in]{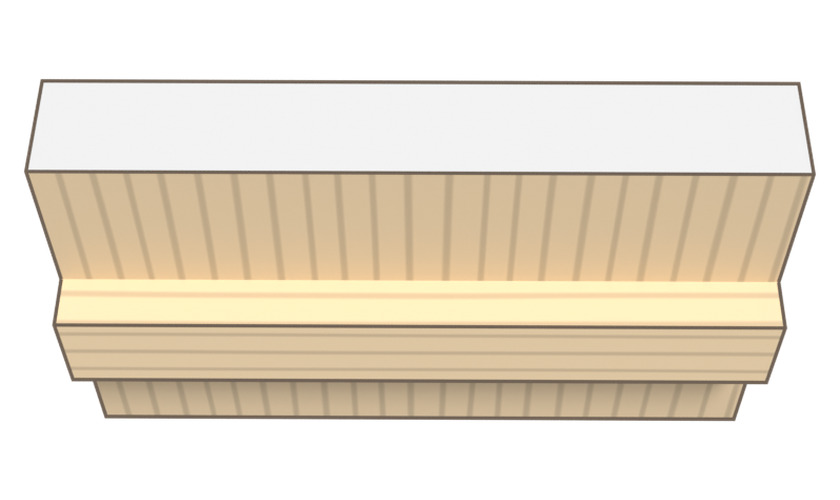}\\[1pt]{\setlength{\fboxsep}{0pt}\fcolorbox{black!35}{white}{\includegraphics[width=0.150in,height=0.360in]{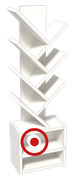}}}\hfill\raisebox{0.180in}{\parbox[c]{1.461in}{\centering\scriptsize \textcolor{suppDry}{\rule{3.2pt}{3.2pt}}\,\textbf{Dado}, dry, $\times$2\\\textcolor{black!60}{cabinet ballast / cabinet middle shelf}}}\end{minipage}\hspace*{0.050in}\begin{minipage}[t]{1.681in}\includegraphics[width=1.681in,height=0.810in]{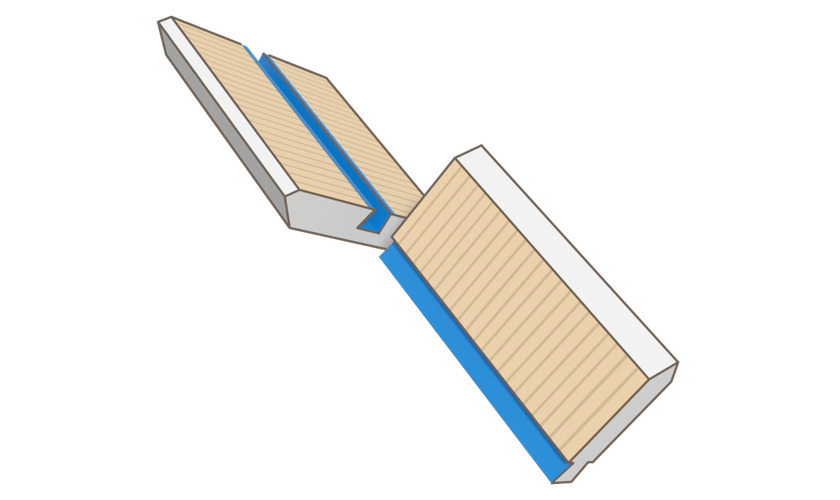}\\[1pt]{\setlength{\fboxsep}{0pt}\fcolorbox{black!35}{white}{\includegraphics[width=0.150in,height=0.360in]{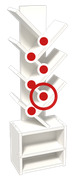}}}\hfill\raisebox{0.180in}{\parbox[c]{1.461in}{\centering\scriptsize \textcolor{suppDry}{\rule{3.2pt}{3.2pt}}\,\textbf{Dovetail}, dry, $\times$6\\\textcolor{black!60}{diagonal board / diagonal board}}}\end{minipage}\hspace*{0.050in}\begin{minipage}[t]{1.681in}\includegraphics[width=1.681in,height=0.810in]{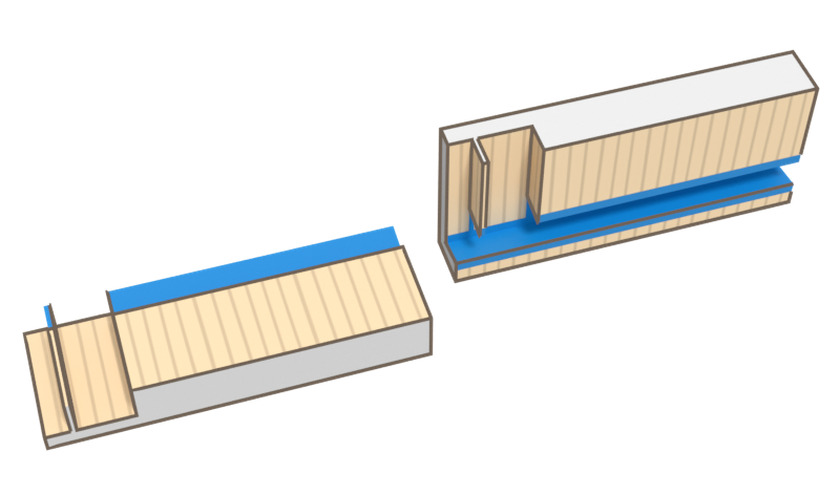}\\[1pt]{\setlength{\fboxsep}{0pt}\fcolorbox{black!35}{white}{\includegraphics[width=0.150in,height=0.360in]{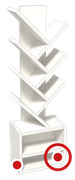}}}\hfill\raisebox{0.180in}{\parbox[c]{1.461in}{\centering\scriptsize \textcolor{suppDry}{\rule{3.2pt}{3.2pt}}\,\textbf{Dovetail}, dry, $\times$2\\\textcolor{black!60}{cabinet bottom / cabinet side}}}\end{minipage}\\[2pt]
  \noindent\begin{minipage}[t]{1.681in}\includegraphics[width=1.681in,height=0.810in]{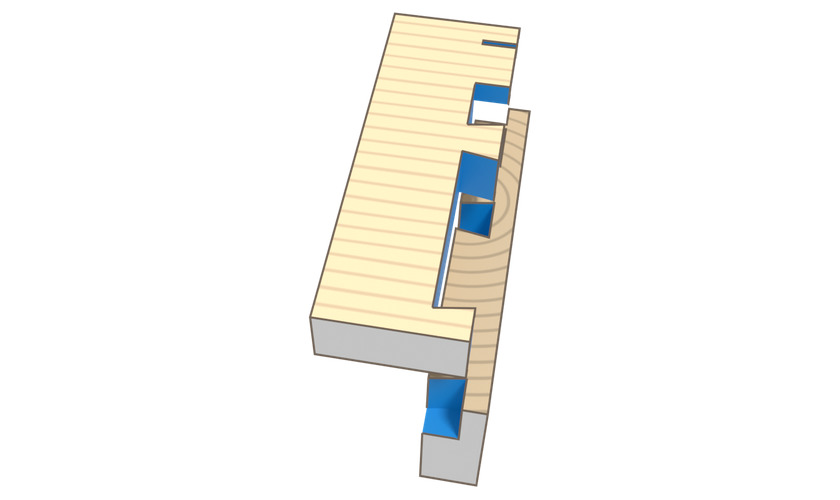}\\[1pt]{\setlength{\fboxsep}{0pt}\fcolorbox{black!35}{white}{\includegraphics[width=0.150in,height=0.360in]{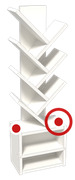}}}\hfill\raisebox{0.180in}{\parbox[c]{1.461in}{\centering\scriptsize \textcolor{suppDry}{\rule{3.2pt}{3.2pt}}\,\textbf{Dovetail}, dry, $\times$2\\\textcolor{black!60}{cabinet side / cabinet top}}}\end{minipage}\hspace*{0.050in}\begin{minipage}[t]{1.681in}\includegraphics[width=1.681in,height=0.810in]{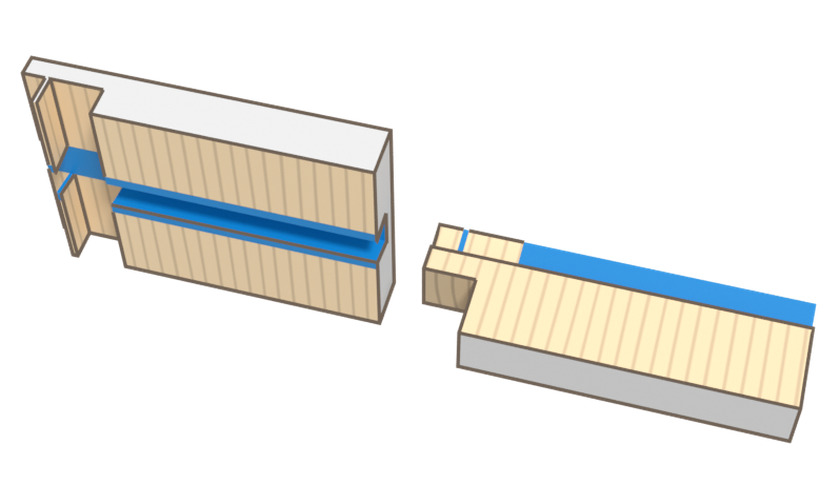}\\[1pt]{\setlength{\fboxsep}{0pt}\fcolorbox{black!35}{white}{\includegraphics[width=0.150in,height=0.360in]{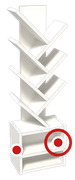}}}\hfill\raisebox{0.180in}{\parbox[c]{1.461in}{\centering\scriptsize \textcolor{suppDry}{\rule{3.2pt}{3.2pt}}\,\textbf{Dowel}, dry, $\times$2\\\textcolor{black!60}{cabinet middle shelf / cabinet side}}}\end{minipage}\hspace*{0.050in}\begin{minipage}[t]{1.681in}\includegraphics[width=1.681in,height=0.810in]{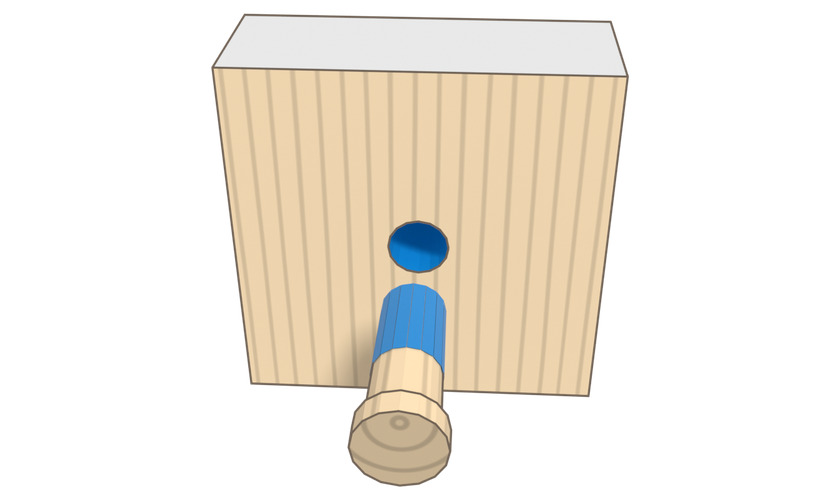}\\[1pt]{\setlength{\fboxsep}{0pt}\fcolorbox{black!35}{white}{\includegraphics[width=0.150in,height=0.360in]{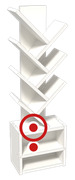}}}\hfill\raisebox{0.180in}{\parbox[c]{1.461in}{\centering\scriptsize \textcolor{suppDry}{\rule{3.2pt}{3.2pt}}\,\textbf{Dowel}, dry, $\times$2\\\textcolor{black!60}{central spine / joint piece}}}\end{minipage}\hspace*{0.050in}\begin{minipage}[t]{1.681in}\includegraphics[width=1.681in,height=0.810in]{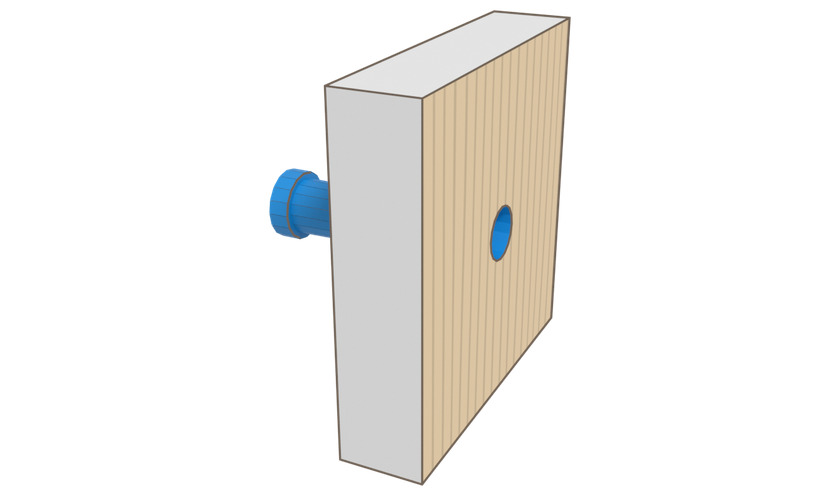}\\[1pt]{\setlength{\fboxsep}{0pt}\fcolorbox{black!35}{white}{\includegraphics[width=0.150in,height=0.360in]{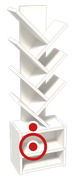}}}\hfill\raisebox{0.180in}{\parbox[c]{1.461in}{\centering\scriptsize \textcolor{suppDry}{\rule{3.2pt}{3.2pt}}\,\textbf{Dowel}, dry, $\times$2\\\textcolor{black!60}{cabinet ballast / joint piece}}}\end{minipage}\\[2pt]
  \noindent\begin{minipage}[t]{1.681in}\includegraphics[width=1.681in,height=0.810in]{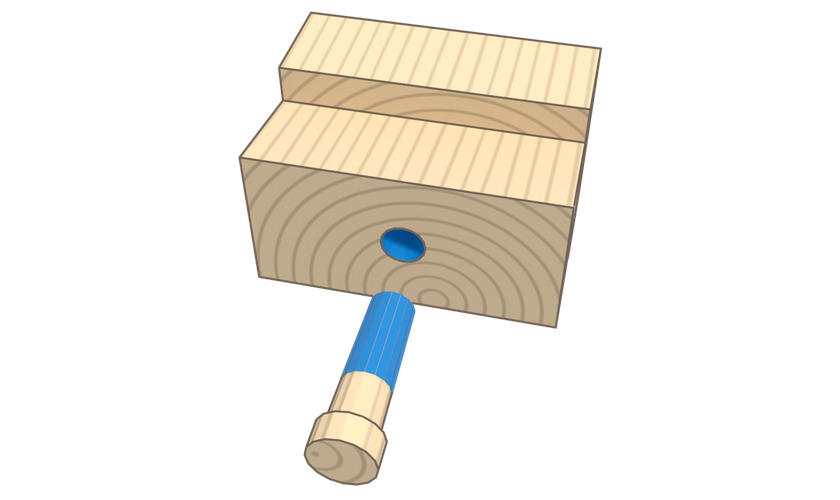}\\[1pt]{\setlength{\fboxsep}{0pt}\fcolorbox{black!35}{white}{\includegraphics[width=0.150in,height=0.360in]{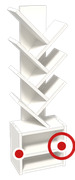}}}\hfill\raisebox{0.180in}{\parbox[c]{1.461in}{\centering\scriptsize \textcolor{suppDry}{\rule{3.2pt}{3.2pt}}\,\textbf{Dowel}, dry, $\times$2\\\textcolor{black!60}{cabinet middle shelf / joint piece}}}\end{minipage}\hspace*{0.050in}\begin{minipage}[t]{1.681in}\includegraphics[width=1.681in,height=0.810in]{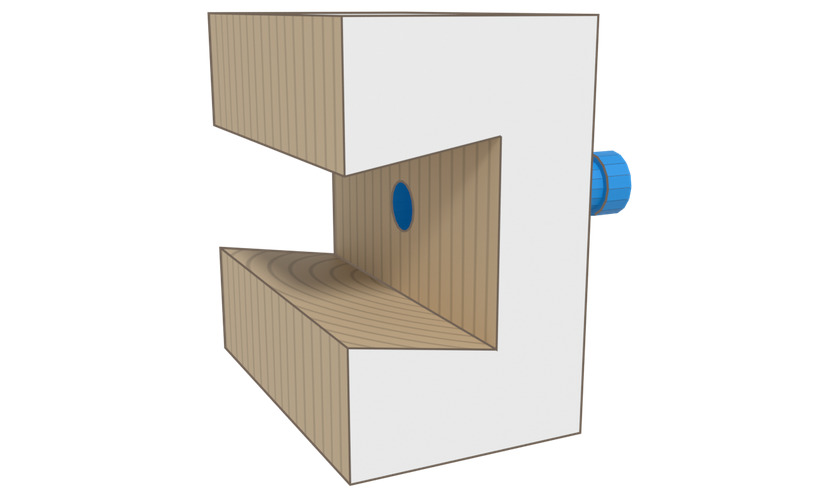}\\[1pt]{\setlength{\fboxsep}{0pt}\fcolorbox{black!35}{white}{\includegraphics[width=0.150in,height=0.360in]{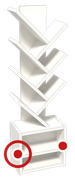}}}\hfill\raisebox{0.180in}{\parbox[c]{1.461in}{\centering\scriptsize \textcolor{suppDry}{\rule{3.2pt}{3.2pt}}\,\textbf{Dowel}, dry, $\times$2\\\textcolor{black!60}{cabinet side / joint piece}}}\end{minipage}\hspace*{0.050in}\begin{minipage}[t]{1.681in}\includegraphics[width=1.681in,height=0.810in]{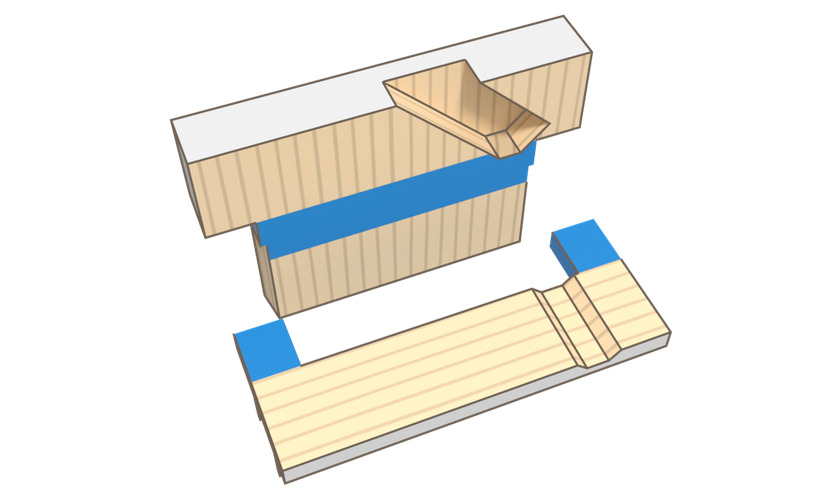}\\[1pt]{\setlength{\fboxsep}{0pt}\fcolorbox{black!35}{white}{\includegraphics[width=0.150in,height=0.360in]{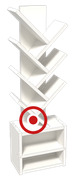}}}\hfill\raisebox{0.180in}{\parbox[c]{1.461in}{\centering\scriptsize \textcolor{suppDry}{\rule{3.2pt}{3.2pt}}\,\textbf{Mortise and tenon}, dry, $\times$1\\\textcolor{black!60}{cabinet top / central spine}}}\end{minipage}\hspace*{0.050in}\begin{minipage}[t]{1.681in}\includegraphics[width=1.681in,height=0.810in]{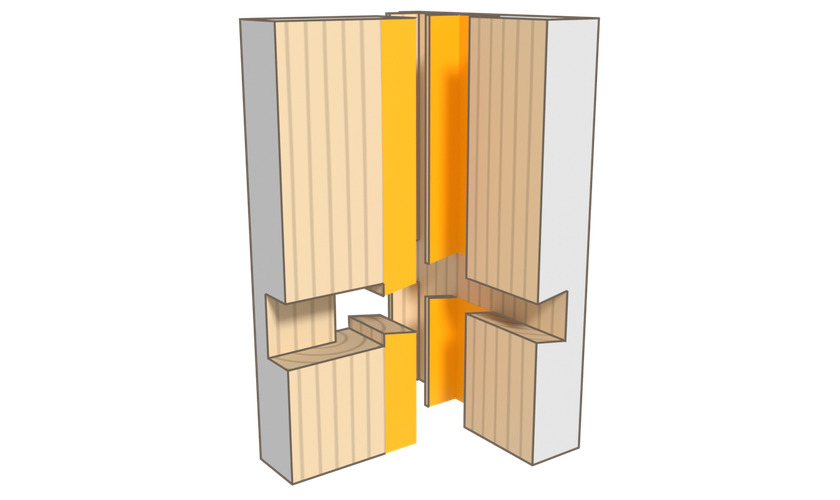}\\[1pt]{\setlength{\fboxsep}{0pt}\fcolorbox{black!35}{white}{\includegraphics[width=0.150in,height=0.360in]{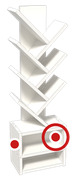}}}\hfill\raisebox{0.180in}{\parbox[c]{1.461in}{\centering\scriptsize \textcolor{suppGlue}{\rule{3.2pt}{3.2pt}}\,\textbf{Rabbet}, glued, $\times$2\\\textcolor{black!60}{cabinet back / cabinet side}}}\end{minipage}\\[2pt]
  \caption{\textbf{Tree on a cabinet}: input, our delivered design and its joints. Panels, colours and close-ups as in Fig.~\ref{fig:suppl_case01}.}
  \label{fig:suppl_case11}
\end{figure*}

\end{document}